\documentclass[11pt]{article}
\usepackage[T1]{fontenc}
\usepackage{lmodern,amsmath,amsfonts,amssymb,amsthm,mathtools,microtype,booktabs,array,xcolor,graphicx,geometry,fancyhdr}
\usepackage[hidelinks]{hyperref}
\newcommand{\E}{\mathbb E}
\newcommand{\PP}{\mathbb P}
\newcommand{\ind}{\mathbf 1}
\newcommand{\supp}{\operatorname{supp}}
\newcommand{\Var}{\operatorname{Var}}

\newcommand{\pos}[1]{(#1)_+}
\numberwithin{equation}{section}
\newtheorem{theorem}{Theorem}[section]
\newtheorem{lemma}[theorem]{Lemma}
\newtheorem{proposition}[theorem]{Proposition}
\newtheorem{corollary}[theorem]{Corollary}
\theoremstyle{definition}

\newtheorem{example}[theorem]{Example}
\theoremstyle{remark}
\newtheorem{remark}[theorem]{Remark}
\allowdisplaybreaks[2]
\usepackage{tikz}
\definecolor{blueink}{HTML}{153D59}
\definecolor{tealink}{HTML}{006862}
\definecolor{rustink}{HTML}{9F4621}
\colorlet{navy}{blueink}\colorlet{sea}{tealink}\colorlet{rust}{rustink}
\hypersetup{colorlinks=true,linkcolor=tealink,citecolor=tealink,urlcolor=tealink,
pdftitle={The sharp prophet secretary inequality},pdfauthor={Navneel Singhal},pdfsubject={Optimal stopping in random order},bookmarksopen=false,bookmarksnumbered=true}
\ifdefined\pdfinfoomitdate\pdfinfoomitdate=1\fi
\ifdefined\pdftrailerid\pdftrailerid{}\fi
\fancypagestyle{opening}{\fancyhf{}\fancyfoot[C]{\thepage}\fancyfoot[R]{\small\hyperref[index]{Contents}}}
\newcommand{\Cpois}{C_{\rm P}}
\newcommand{\Upois}{U_{\rm P}}
\newcommand{\Ppois}{P_{\rm P}}
\newcommand{\cstar}{c_*}
\newcommand{\onlineupper}{1.44070484605476048294736829101710419568}
\newcommand{\prophetlower}{1.99368157245846325439643534349252996380}
\newcommand{\certlow}{0.7226353826795860626343151147862}
\newcommand{\certhigh}{0.722635382679586062634315114799230706}
\newcommand{\certrounded}{0.7226353826795860626343151148}
\newcommand{\qanchor}{0.4071469833084699873}
\newcommand{\step}[1]{\par\smallskip\noindent\textbf{#1}\enspace}
\colorlet{rankblue}{blueink}
\newcommand{\paperpart}[2]{%
  \clearpage
  \part{#1}\label{#2}%
  \thispagestyle{opening}}

\begin{document}
\title{\vspace{-2.5em}\bfseries The sharp prophet secretary inequality}
\author{Navneel Singhal}
\date{}
\maketitle
\vspace{-2.45em}
\thispagestyle{opening}
\begin{abstract}
In the prophet secretary problem, a player observes independent
nonnegative random variables in uniformly random order and may
stop at one of them. The player knows their laws and observes
each variable's index and value. Assume the expected maximum is positive and finite. Let $c$ be the
largest fraction of the expected maximum that the player can
guarantee for every such instance. We prove that the guarantee
remains $c$ if one variable is constant and all the others are
identically distributed. For every fixed number of variables,
the sharp guarantee is strictly larger. We obtain
$c=\certrounded$ to 28 decimal places.

Replacing individual offers by a Poisson process can increase
the player's reward even if the maximum has the same law.
We first obtain a game attaining the infimum by allowing both
individual offers and a Poisson process, as well as a running
reward. In such a game optimality prescribes how often the
player must select an offer of each value. We use this
restriction to identify a constant offer and to show that
all the other positive offers come from the process.

For one constant and IID draws, the infimum is the same with
Poisson arrivals. A rank rule gives the lower bound and a
distribution with a rare large prize gives the upper bound.

The Lean~4 formalization and earlier versions of this work
are available on \href{https://github.com/NavneelSinghal/prophet-inequalities}{GitHub}.
\end{abstract}

\par\medskip
\thispagestyle{plain}
\phantomsection\label{index}\pdfbookmark[1]{Contents}{toc}
\noindent{\large\bfseries Contents\par}
\newcommand{\entry}[2]{\noindent\makebox[2.15em][l]{\ref{#1}}\hyperref[#1]{#2}\enspace\dotfill\enspace\pageref{#1}\par}
\newcommand{\unnumberedentry}[2]{\noindent\hspace*{2.15em}\hyperref[#1]{#2}\enspace\dotfill\enspace\pageref{#1}\par}
\newcommand{\grouptitle}[2]{\par\smallskip\noindent{\bfseries\hyperref[#1]{#2}}\par\nopagebreak}
\begingroup\fontsize{9.5}{10.5}\selectfont\parskip=0pt
\grouptitle{part:reduction}{Part I. Reduction to one constant and IID draws}
\entry{sec:intro}{The problem and the main result}
\entry{sec:model}{Limits of finite games}
\entry{at:compact}{Attaining the infimum in a larger class}
\entry{sec:route}{Selection in a worst game}
\entry{at:structure}{A distinguished offer with a separated minimum}
\entry{sec:rank}{Winning probability and the percentile of an offer}
\entry{win:sec}{Final acceptance windows}
\entry{cap:lower}{The probability of an ordinary success}
\entry{ran:setting}{Why the distinguished amount is constant}
\entry{sec:fixed}{A fixed distinguished offer}
\entry{sec:affine}{Direct comparison in descending order of the marks}
\entry{sec:raised}{Comparison with a stream whose lowest marks are raised}
\entry{sec:finitegames}{Returning to finite games}
\unnumberedentry{notation}{Notation}
\grouptitle{app:guide}{Numerical estimates for Part I}
\entry{app:witness}{One finite example below the comparison threshold}
\entry{win:num}{Verification of the window inequalities}
\entry{cap:num}{The mass at the distinguished minimum}
\entry{ran:num}{Ruling out a second distinguished amount}
\entry{sec:fixnum}{Verification of the fixed-offer comparisons}
\grouptitle{part:ratio}{Part II. Evaluation of the sharp ratio}
\entry{sec:recursions}{The finite and Poisson models}
\entry{sec:compare}{Finite and Poisson ratios coincide}
\entry{sec:upper}{An upper bound from a rare prize and a continuous distribution}
\entry{sec:lower}{A lower bound from the probability of accepting nothing}
\entry{sec:finiten}{The ratio at a fixed number of IID draws}
\entry{app:numerics}{Validated numerics}
\entry{app:data}{Data for the upper-bound instance}
\entry{app:critical-schedule}{Admission times after rejection on the middle interval}
\unnumberedentry{refs}{References}
\endgroup
\clearpage

\paperpart{Reduction to one constant and IID draws}{part:reduction}

\section{The problem and the main result}\label{sec:intro}

Suppose that $X_1,\ldots,X_n$ are independent, nonnegative,
integrable random variables. A player who knows their laws
observes them in uniformly random order, independently of their
values. On observing $X_i$ the player learns both its label $i$
and its value, and must decide immediately whether to take it
or to continue. The first acceptance ends the game. A player
who accepts nothing earns zero.

Write $V_n$ for the supremum of the expected reward over all
stopping rules, allowing independent randomization. A prophet
who knows all the realizations in advance earns
$P_n=\E\max_{1\le i\le n}X_i$ in expectation. The sharp
\emph{prophet secretary constant} is
\[
 c=\inf_{n,X_1,\ldots,X_n\,:\,P_n>0}\frac{V_n}{P_n}.
\]
With different laws the player can use the identities of all the
offers already seen. In the examples of Giambartolomei, Mallmann-Trenn, and
Saona~\cite{separation}, one offer is a known constant $d$
and the others are independent draws from a common law.
The entire history relevant to future decisions then consists
of the number of draws left and whether $d$ has appeared.
Let $C$ be the infimum restricted to one constant $d\ge0$
and one or more independent, identically distributed (IID)
draws, with their common law arbitrary.

\phantomsection\label{earlier}\pdfbookmark[2]{Earlier guarantees}{earlier-guarantees}
\paragraph{Earlier guarantees.}
Esfandiari, Hajiaghayi, Liaghat, and Monemizadeh~\cite{original}
introduced the problem and gave a sequence of thresholds with
guarantee tending to $1-1/e$. Azar, Chiplunkar, and
Kaplan~\cite{azar} improved on $1-1/e$. Choosing thresholds by
quantiles of the maximum led to guarantees of $0.669$~\cite{blind}
and $0.6724$~\cite{harb}. Chen et al.~\cite{chen} obtained $0.688$.

Even a player who knows only $n$ and $P_n$ can guarantee
$0.6902$ with a time-dependent threshold
\cite[Theorem 1.2]{feng}. With the same information,
Li~\cite[Theorem 5.2]{li} obtains more than $0.7005$ by requiring
in addition, early in the game, that an acceptable offer exceed
all previous offers (with random tie-breaking).

In the examples of~\cite[Theorem 1.1]{separation}, each IID draw
can take just three values---zero, a fixed positive amount, and
a large prize of small probability. The limiting ratio is at most
$0.7235$. Theorem~\ref{thm:main} shows that varying the common law
within this one-constant model suffices to approach the sharp
ratio. Section~\ref{sec:finitegames} constructs such a sequence.

\begin{theorem}\label{thm:main}
The unrestricted prophet secretary constant satisfies $c=C$.
For each fixed $n$, the infimum over families of $n$ offers with
positive benchmark is strictly larger than $c$.
\end{theorem}

By definition $c\le C$. The proof of the converse uses only
$C<0.72263539$, for which Appendix~\ref{app:witness} gives a finite
example. The bounds in Part~\ref{part:ratio} (Theorem~\ref{thm:ratio}) then give
\[
 c=C=\certrounded\qquad\text{to 28 decimal places}.
\]

\clearpage\phantomsection\label{intro:proof}
\pdfbookmark[2]{How the reduction works}{proof-outline}
\subsection*{How the reduction works}

We want to show that one constant and IID draws can be as hard
as arbitrary independent offers. Suppose each rival of a constant
offer pays a fixed prize or zero. As in Section~\ref{intro:replacement},
try replacing the rivals by a \emph{stream} of IID prizes arriving
according to a Poisson process, with the same maximum in law.
This gives the player at least the fraction
$C$ of the expected maximum (Proposition~\ref{thm:restricted}).
We could transfer this guarantee if replacement never helped the
player. But in Example~\ref{ex:two} the stream can offer the same
prize several times. The first chance comes earlier on average,
helping the player without helping the prophet.

Instead we make the comparison only in a \emph{worst game}, one
attaining $c$. We allow individual offers, a stream and a reward
for time spent waiting to account for rare large prizes.
The infimum stays the same (Proposition~\ref{at:universal}).
There is now a worst game with positive waiting reward
(Proposition~\ref{at:compactprop}). No change of law can lower
its ratio. By Lemma~\ref{lem:cal}, the player takes each positive
prize a fraction $c$ as often as it wins.

By Theorem~\ref{thm:attain} we may choose a worst game with one
offer whose positive minimum lies below every positive rival
prize. When this offer pays its minimum, it wins exactly when all rivals pay zero.
Sections~\ref{sec:rank}--\ref{cap:lower} limit how often rivals
can pay. If they paid too often, we could reserve the minimum for
late arrivals and still take it often enough. The extra time to
wait for more would give a better ratio than our finite example
(Corollary~\ref{cap:remaining}), impossible since $c$ is the infimum
over all finite games. Lemma~\ref{lem:moment} excludes the other
extreme. If rivals hardly ever paid, waiting for this one offer
would give nearly the maximum plus half the waiting reward on average.

To show that this offer is constant, Section~\ref{ran:setting} compares
its minimum with the lowest positive rival prizes. When the
player takes a rival prize, the average gain over waiting equals
the average margin by which that prize wins for the prophet
(Lemma~\ref{lem:cal}).
At the bottom of the rival prizes this margin is just the gap
above the minimum (Lemma~\ref{lem:contact}).
Yet late in the game a player who declined the minimum can gain
nearly the whole prize. So the gap cannot be too small.

If the offer could pay more, Lemma~\ref{ran:area} would also equate
mean gains on decisions changed by raising the minimum to the
highest possible amount. The prophet gives up a rival prize,
whereas the player often gives up less, a continuation value
inside the gap. The two averages can agree only for a smaller gap than
the first comparison permits (Appendix~\ref{ran:num}).

With the constant secured, we can finally compare the two games
(Sections~\ref{sec:fixed}--\ref{sec:raised}). We follow stream
thresholds, sometimes raising the lowest stream prizes first.
At the constant we decide afresh according to which rivals remain.
Learning that a rival paid zero can tip the decision towards
acceptance. In Example~\ref{ex:two} this information was worthless
since taking the constant was already optimal. The gain and the
loss of extra chances can be of the same order. A rare prize
seldom recurs in the stream, but ruling it out may change the decision
only in a short interval.

By Theorem~\ref{thm:fixed}, the player's value $V$ satisfies $V\ge CP$, where the prophet's benchmark $P$ includes
the full running reward. The inequality is strict if any individual rival can pay a
positive amount. Since $V=cP$ and $c\le C$, we have $c=C$ and all positive rival prizes
come from the stream. Computer calculations in the appendices certify
the estimates for this comparison, for constancy and for how
often rivals pay.

For the second assertion, approaching $c$ with a fixed number
of offers would give a worst game without a stream
(Theorem~\ref{thm:attain}). Yet rivals sometimes pay and only
the stream can supply their prizes (Section~\ref{sec:assembly}).

The Lean~4 proofs of the numbered results, including the numerical
estimates, are indexed in
\href{https://github.com/NavneelSinghal/prophet-inequalities/blob/main/lean/THEOREMS.md#prophet-secretary}{\texttt{lean/THEOREMS.md}}.

\section{Limits of finite games}\label{sec:model}

There is no reason for a sequence approaching the infimum to have
a bounded number of offers, or even bounded prizes after we fix
the expected maximum. To compare games of different sizes, we
put their arrivals on a common time interval.

Let $T_1,\ldots,T_n$ be independent uniform random variables on
$[0,1]$, independent of the offers. Revealing the $T_i$ as the
offers arrive in increasing order of $T_i$ leaves $V_n$ unchanged.
Indeed, the player may ignore the times and, conversely, a player
given only the order may simulate them. The order statistics of an
independent uniform sample have precisely the required law, since
the actual order statistics are independent of the permutation
and of the offers.

We call $T_i$ the arrival time (or clock) of $i$. The label is
\emph{pending} until $T_i$. Throughout, $t$ denotes elapsed time
and $s=1-t$ the time remaining.

In addition to the individual offers, allow an independent
Poisson process on time and amount with intensity $dt\,\nu(dx)$.
We call this process the \emph{stream}, its amounts \emph{marks},
and $\nu$ its \emph{mark measure}. The player observes each time
and mark on arrival. Counts in disjoint regions are independent.
In an interval of length $s$ the number of marks in $B$ has
Poisson law of mean $s\nu(B)$ whenever $\nu(B)<\infty$. Zero marks are allowed, subject to
$\nu(\{0\})<\infty$. For $0<\gamma=\nu([0,\infty))<\infty$,
the marks are independent draws from $\nu/\gamma$. The maximum
of an empty set of offers is zero.

\subsection{Replacing individual offers by a single stream}\label{intro:replacement}

Suppose each rival of a constant offer pays just one positive
amount or zero. Replace a rival paying $x>0$ with probability
$\pi\in(0,1)$ by a stream of $x$'s at rate $-\log(1-\pi)$.
The probability of no $x$ remains $1-\pi$, so the prophet's
reward is unchanged. We want each replacement to \emph{lower}
the player's value, or leave it unchanged. Indeed, the combined
stream gives IID draws conditional on their number. If we can
approximate it by a fixed number of IID draws, their guarantee
$C$ will then hold in the original game.

One advantage the player stands to lose is the information in a
zero, which we call a \emph{failure}. Consider
\[
        X_1=1,\qquad X_2=0,\qquad
        \PP(X_3=0)=\PP(X_3=4)=\tfrac12 .
\]
Suppose the first two observed values are $0,1$. If the zero
was $X_3$, the player should take the $1$. If it was $X_2$, the
player should wait for $X_3$. The \emph{continuation value} on
rejecting the $1$ is zero in the first case and two in the second.
In general we call the supremum of expected future rewards on
rejection, excluding any reward already earned, the
\emph{rejection price} of the current offer.

The difficulty is that the stream can also offer $x$ several
times. Even a player who always takes the first $x$ can profit
from this change.

\begin{example}[Preserving the maximum can increase the online value]\label{ex:two}
There is a constant offer of $1$ and an independent offer paying $2$ with
probability $1/2$ and $0$ otherwise. If the constant comes first, the
player is indifferent between accepting and waiting. If the other
offer comes first, the player gets the larger amount. The online value is
\[
 \tfrac12\cdot 1+\tfrac12\cdot\tfrac32=\tfrac54 .
\]
Now replace the second offer by a Poisson stream of $2$'s
at rate $\log 2$ on $[0,1]$. The prophet still earns $3/2$ in
expectation, since the probability of seeing no $2$ is still
$1/2$. The player, however, should take whichever comes first.
Indeed, with $s$ units of time left, rejecting the $1$ is
worth only $2(1-2^{-s})\le1$. Conditional on the arrival time
$t$ of the $1$, the player gets $2$ with probability $1-2^{-t}$,
so the expected reward is
\[
 \int_0^1 [2(1-2^{-t})+2^{-t}]\,dt
   =2-\frac1{2\log 2}>\frac54 .
\]
\end{example}

Conditional on seeing a single $2$, its time is uniform.
With several $2$'s the first is more likely to precede the $1$.
Here learning of a failure is worthless since taking the $1$
is optimal even with the rival still pending. In the game with
two possible sources of a zero, learning that $X_3$ failed
changes the decision.

We shall compare these effects in a game attaining the infimum.
There we have the extra information that no change of law can
lower the ratio. To obtain such a game we need to account for
prizes that disappear in the limit.

\subsection{Rare prizes and the running reward}

An offer whose probability of appearing tends to zero can still
contribute to the limiting expected maximum. Its contribution to
the stopping value depends on how long the player waits. Suppose
for now that all offers, which we call \emph{regular}, are
bounded by $B$. Add an independent stream of prizes of size
$H_{\rm prize}>B$ at rate $J/H_{\rm prize}$, with $J\ge0$ fixed.
For a rule on the regular game, let $\tau$ be the stopping time and
$Y$ the amount taken. Set $(\tau,Y)=(1,0)$ on \emph{expiry}, the
event of reaching the end without a selection.

Follow the regular rule until it stops or a prize arrives,
whichever comes first, taking the prize in the latter case.
Conditional on the entire regular play, the only remaining
uncertainty is whether a prize arrives before $\tau$. With
$z=J\tau/H_{\rm prize}$ the probability of no such arrival is
$e^{-z}$, giving the conditional reward
\begin{equation}\label{eq:jackpot}
 e^{-z}Y+H_{\rm prize}(1-e^{-z})\ \longrightarrow\ Y+J\tau
 \qquad(H_{\rm prize}\to\infty).
\end{equation}
The inequalities $e^z\ge 1+z$ and $1-e^{-z}\le z$ give
\[
 e^{-z}(Y+J\tau)\le e^{-z}Y+H_{\rm prize}(1-e^{-z})\le Y+J\tau .
\]
The upper bound applies to \emph{every} rule in the game
with prizes. Indeed, run the rule on the same regular offers
with all prizes withheld, and denote the resulting stopping
time and reward by $\tau,Y$. The two plays agree up to the
first prize, after which even the best possible outcome is
worth at most $H_{\rm prize}$. This gives the same middle
expression as an upper bound.

For the prophet simply use $\tau=1$ and the regular maximum
$Y=M$ in \eqref{eq:jackpot}.

This leads to a game in which the player earns a \emph{running reward}
at rate $J\ge0$ until stopping. Its online value and benchmark are
\begin{equation}\label{eq:VP}
                 V=\sup \E(Y+J\tau),\qquad P=J+\E M.
\end{equation}
The supremum is over rules that use only observations up to the
current time. Waiting for expiry guarantees $J$, so $V\ge J$.
Write $V_{\rm prize},P_{\rm prize}$ for the corresponding values
with the prize stream in place of the running reward. Since
$\tau\le1$, we have $e^{-z}\ge e^{-J/H_{\rm prize}}$. Taking
expectations and then suprema gives
\begin{equation}\label{eq:prizebounds}
 e^{-J/H_{\rm prize}}V\le V_{\rm prize}\le V,\qquad
 e^{-J/H_{\rm prize}}P\le P_{\rm prize}\le P .
\end{equation}
For $J\le1$ we have $V\le B+1$ and
$1-e^{-J/H_{\rm prize}}\le 1/H_{\rm prize}$, so
$V-V_{\rm prize}\le (B+1)/H_{\rm prize}$.

\subsection{The enlarged class}

In taking a limit of arbitrary games we cannot decide in advance
which offers to keep as individual variables. Even two offers of
the same size may play different roles if one retains a positive
probability of success while the other is one of many increasingly
rare offers. In an \emph{enlarged game}, any finite or countable family of
independent individual offers may compete with the stream. The
\emph{regular} offers are the individual and stream offers apart
from prizes already represented by the running reward. Their amounts
have a common finite bound within each game. For every $x>0$, the
expected number of regular offers strictly above $x$ must be finite.
This allows infinitely many small offers. In~\eqref{eq:VP}, take
$M$ to be the supremum of the regular amounts.

At each arrival the rule decides whether to accept, using the
current offer, the entire history of earlier arrivals and an
independent random seed. The history includes the identities of
failed labels. A stream arrival reveals its time and amount.
We require the decisions and the selected offer to be measurable.
The rule takes the first offer it would accept, or expires at
time one if there is none. With infinitely many arrivals, the
set of acceptable offers could be nonempty yet have no earliest
member. We require this event to have probability zero.

We call a game \emph{extremal} if $P>0$ and $V=cP$.

\subsection{Continuation values and approximation by individual offers}\label{at:slots}

To pass the finite guarantee $V\ge cP$ to an enlarged game we must
now go in the opposite direction. Replacing a stream by individual
offers can reveal failures to the player. Even if the maxima agree,
an advantage from this information could disappear in the limit
along with the guarantee. We shall compare what the player can earn
from each possible set of remaining offers. Truncation reduces this
comparison to finite rates and finitely many labels, where the
continuation values satisfy a differential equation.

Let $B$ bound the regular amounts. Discard zero stream marks, an
independent process the player can simulate. A zero on a label can
still affect the very next decision.

We will need to count positive offers, whatever their source.
With $\mathcal L(X_i)$ denoting the law of $X_i$, the expected
counting measure and its tail are
\[
  \mu=\nu+\sum_i \mathcal L(X_i)|_{(0,\infty)},\qquad
  \bar\mu(x)=\mu((x,\infty)).
\]
We require only that $\bar\mu(x)<\infty$ for every $x>0$.
This suffices for any positive supremum to be attained,
since almost surely there are only finitely many offers
above each positive rational cutoff. Recall that
$P=J+\E M$ and that the player maximizes $\E(Y+J\tau)$,
with $(\tau,Y)=(1,0)$ at expiry.

\emph{Truncation.}
For $x>0$, round all label amounts at most $x$ to zero,
remove stream marks at most $x$, and retain only the first $k$ labels.
Write $V_{k,x},P_{k,x}$ for the resulting value and benchmark.
With $R_k=\sup_{i>k} X_i$ (zero for an empty tail), we have
\begin{equation}\label{at:cut}
  0\le V-V_{k,x}\le x+\E R_k,\qquad 0\le P-P_{k,x}\le x+\E R_k .
\end{equation}
The maximum drops by at most $x+R_k$. The player in the original
game can follow any rule for the truncation by rounding observations
and ignoring the omitted offers.

Conversely, we reconstruct the history for a rule in the original
game. Keep positive amounts unchanged. When a retained label $i$
reports zero, show the rule an independent draw from the law of
$X_i$ given $X_i\le x$. Simulate the omitted labels, their clocks
and the removed stream independently. Even if $\nu((0,x])$ is
infinite, we can simulate the removed stream separately on the
intersections of $(0,x]$ with the finite-measure bands
$(1,\infty)$ and $(1/(j+2),1/(j+1)]$, $j\ge0$.

If the rule selects a reconstructed or simulated offer, wait to
expiry, losing at most $x+R_k$ on that path. Otherwise take its
selection. We can make all auxiliary draws in advance. For fixed
draws the rule uses only observations to date, so averaging
proves \eqref{at:cut}.

Almost surely $R_k\to0$, since only finitely many labels exceed
each positive rational cutoff. As $R_k\le B$, dominated convergence
gives $\E R_k\to0$. The bound holds uniformly over pending sets
and horizons of length at most one, since restricting the set of
labels can only decrease $R_k$. In particular, we can take
$x=1/(k+1)$ as $k\to\infty$.

\emph{Changing the stream rate.}
When comparing two horizons on a common time interval we must
change the stream rate. Add an independent stream with expected
count $a$ over the whole
interval. If payoffs in both games lie in $[0,K]$, the online
value changes by at most $K(1-e^{-a})\le Ka$. To see this, use the
same rule in both games, treating all stream points alike.
To use a rule on histories it may never encounter in its own game,
accept an offer only if the rule calls for acceptance there and
at no earlier offer. This test uses only the history to date.
If the acceptable times have no least element, the test rejects
every offer and the player expires.

Write $b$ and $b'$ for the rule's expected payoffs before and
after adding the stream. With probability $e^{-a}$ the added
stream is empty and the observations have their original law.
Thus $e^{-a}b\le b'\le e^{-a}b+(1-e^{-a})K$. Taking suprema
gives the claimed bound.

\paragraph{The equation for the continuation value.}
With $s>0$ units left and a finite set $S$ of pending labels,
let $v_S(s)$ be the optimal expected reward from now on. The
remaining arrival times of the labels are independent and uniform
on this interval. Here the running reward rate is $r>0$ and the
stream has finite mark measure $\lambda$ on positive amounts. For a finite
measure $\rho$ on bounded amounts put
\[
  g_\rho(z)=\int\pos{x-z}\,\rho(dx),\qquad
  h_i(z)=\E\max(X_i,z)=z+g_{\mathcal L(X_i)}(z).
\]
For a stream offer, rejection leaves the player in exactly
the same position, so the gain from having the option to
accept is $g_\lambda(v_S(s))$ per unit time.

For a label $i$, even a zero leaves only $S-i=S\setminus\{i\}$
pending. We must therefore replace $v_S(s)$ by
$h_i(v_{S-i}(s))$ at this arrival. Each pending label has
conditional arrival rate $1/s$, giving
\begin{equation}\label{at:flow}
 v'_S(s)=r+g_\lambda(v_S(s))
     +\frac1s\sum_{i\in S}\bigl[h_i(v_{S-i}(s))-v_S(s)\bigr].
\end{equation}

We first check continuity in $s$. Rescale the clocks to a common
unit interval and put $a=\lambda((0,\infty))$. For two horizons
in $(0,1]$ differing by $h$, changing the running reward costs at
most $rh$. The larger stream is the smaller plus an independent
stream of expected count $ah$. By the preceding comparison the
values differ by at most $(r+(B+r)a)h$. Thus each $v_S$ extends
continuously to zero. For $S=\varnothing$ the limit is zero.

At the first observation, the better of the amount offered and
the continuation value after rejection bounds the expected reward
from then on. Taking the first offer strictly above its continuation
value attains the resulting bound. Indeed, iterate the bound along
this rule for $n$ observations. Any loss from using the rule
thereafter is at most $(B+rs)$ times the probability of more than
$n$ observations, which tends to zero.

Subtract the payoff $rs$ for waiting to expiry, so the case of no
observation contributes zero. The probability of no arrival before
the remaining time reaches $u$ is $(u/s)^{|S|}e^{-a(s-u)}$.
At that time the arrival rate is $1/u$ for each pending label and
$a$ for the stream. Multiplying the first-observation identity by
$s^{|S|}e^{as}$ therefore gives
\[
\begin{aligned}
 s^{|S|}e^{as}(v_S(s)-rs)
  &=\int_0^s u^{|S|}e^{au}\bigl[g_\lambda(v_S(u))+a(v_S(u)-ru)\bigr]\,du\\
  &\quad+\sum_{i\in S}\int_0^s u^{|S|-1}e^{au}
    \bigl[h_i(v_{S-i}(u))-ru\bigr]\,du .
\end{aligned}
\]
Differentiating gives \eqref{at:flow} for $0<s<1$.

\paragraph{The error in replacing a stream by individual offers.}
Split the stream into $m$ independent streams with mark measure
$\nu/m$. Replace each by a single offer, its maximum, presented
at an independent uniform time. We call these offers \emph{slots}.
The overall maximum is unchanged, but even an empty stream now
produces an observation. A zero tells the player that one fewer
slot remains.

The number of pending slots determines the rate at which we can
expect positive offers. Sample all arrival times in advance and
count a slot as pending until its arrival, even after a stop.
We shall need the comparison with only $N$ of the $m$ slots left,
since we will approximate the game at the time of a decision as
well as at the outset (Sections~\ref{ran:setting} and~\ref{sec:fixed}).

\begin{lemma}[Approximation by slots]\label{lem:slots}
Let $\gamma=\nu((0,\infty))<\infty$, and fix integers $m\ge1$ and
$0\le N\le m$. On an interval of length $s\in(0,1]$, fix a background
game with a specified set of pending labels on independent uniform
clocks over this interval, possibly a separate stream, and running reward
rate $J$. Keep the same observable background in both games. Add
one of the following, independently of the background.
\begin{itemize}
\item A homogeneous stream of intensity $dt\,N\nu(dx)/(ms)$. Thus
the mark measure integrated over the interval is $(N/m)\nu$.
\item $N$ slots on independent uniform clocks over this interval,
each paying the maximum of an independent Poisson sample with
intensity measure $\nu/m$.
\end{itemize}
The maxima of the added offers have the same law. The online values
$V_{\rm stream}$ and $V_{\rm slots}$ differ by at most
\begin{equation}\label{at:sloterror}
 (B+J)\left(\frac{\pi\gamma}{2\sqrt m}+\frac{\gamma^2}{2m}\right),
\end{equation}
where $B$ bounds all regular amounts, including the background.

In particular, start with $m$ slots on the unit interval. At time
$1-s$, fix the same remaining background in both games and compare
the pending slots with the original stream of intensity $dt\,\nu(dx)$
over the remaining time $s>0$. As $m\to\infty$, the continuation
value with slots converges in mean to that with the stream. The
probability of no further slot success, conditional on the pending
set, also converges in mean to the probability of no further stream
point. Both averages are over the pending set determined by the
clocks, regardless of stopping.
\end{lemma}

\begin{proof}
Set $\theta=\gamma/m$ and denote the bound in \eqref{at:sloterror}
by $E$. Measure time by the fraction $u\in[0,1]$
of the interval elapsed. The running reward up to $u$ is $Jsu$,
so the payoff is at most $B+Js\le B+J$.
The player observes the union of the background and added
streams. On each finite-rate band the probability that their
union misses a given measurable set is the product of the two
avoidance probabilities. These are exactly the avoidance
probabilities for a stream with the sum of the two measures.
They determine the law of the observed points, and the bands
are independent.

For $x\ge0$, the probability that all $N$ slots pay at most $x$ is
$\bigl(e^{-\nu((x,\infty))/m}\bigr)^N$, the probability of no
added stream mark above $x$. Independence gives equality in law
also for the maxima including the background.
We may always reject zeros, since waiting until expiry is at least
as good as taking zero.
If $N=0$ the two games coincide. Suppose $N>0$.

\emph{Using a stream rule in the slot game.}
Split the added stream into $N$ independent streams of mean count
$\theta$. For each stream sample the count, then independently
sample the marks and their uniform times. Present the maximum at
the time of the first entry in the \emph{unsorted} sample, using a
fresh uniform time if the sample is empty. Even given the marks and
count this time is uniform, whereas the earliest of several times
would be biased.

Replace the streams one at a time. The player ignores zeros and
treats each positive slot offer as a stream point. A discrepancy
requires at least two points in the stream being replaced. Its
probability is at most the expected number of pairs, $\theta^2/2$.
Each replacement therefore costs at most $(B+J)\theta^2/2$,
giving $V_{\rm slots}\ge V_{\rm stream}-E$ since $N\le m$.

\emph{Bounding the advantage of observing failures.}
First suppose $J>0$ and the background has finitely many labels
and finite stream rate. With the whole interval as unit, the running
reward rate is $Js$ and the added stream has rate $N\theta$.
Let $A$ consist of the background labels and the $N$ slots.
Here $t=1-u$ denotes the fraction \emph{left}. For $S\subseteq A$ pending,
let $L_S(t)$ be the slot value and $W_S(t)$ the stream value, where
$W_S$ uses only the background labels in $S$. Write
$D_S(t)=\pos{L_S(t)-W_S(t)}$.

The stream always has rate $N\theta$. In the slot game,
past failures reveal how many of the original $N$ chances
remain. If $k$ remain with a fraction $t$ of the horizon
left, their arrival rate is $k/t$. Thus even an excellent
approximation for a single slot cannot give a small error
uniformly over all histories. The favorable histories for
the player have unusually large $k$. Their effect will be
controlled by the fluctuations of a binomial variable.

First hold the pending set fixed. Write $\sigma$ for the
law of a slot and $\beta=1-e^{-\theta}$
for its probability of success. At a price $z\ge0$, samples
with exactly one mark contribute $e^{-\theta}g_\nu(z)/m$ to
$g_\sigma(z)$. Two or more marks contribute at most $B\theta^2/2$.
After subtracting the stream gain, the coefficient of $g_\nu(z)$
from the single marks is $(ke^{-\theta}/t-N)/m$. We may drop
this term if its coefficient is negative. Otherwise use
$g_\nu(z)\le B\gamma$ and $\theta e^{-\theta}\le\beta$. Thus
\[
 \frac{k}{t}g_\sigma(z)-\frac{N}{m}g_\nu(z)
 \le B\left(\left(\frac{\beta k}{t}-N\theta\right)_+
                   +\frac{k\theta^2}{2t}\right).
\]
Enlarging $B$ to the payoff bound $B+Js$, we obtain the
following bound on the right derivative of $D_S$.
\[
 D'_{S,+}(t)\le\sum_{i\in S}\frac{D_{S-i}(t)-D_S(t)}t
      +(B+Js)\left(\left(\frac{\beta k}{t}-N\theta\right)_+
                   +\frac{k\theta^2}{2t}\right).
\]
Indeed, when $L_S\ge W_S$, subtract \eqref{at:flow} for the two games.
The background stream contributes a nonpositive difference, since
its gain decreases with the continuation value. For each background
label use $h_i(v)-h_i(w)\le\pos{v-w}$. For a slot $i$ use the same
inequality with $w=W_{S-i}=W_S$, leaving the extra gain
$h_i(w)-w=g_\sigma(w)$. The preceding estimate compares all these
extra gains to the added stream. At equality the right derivative
of the positive part is the positive part of the derivative, and
the upper bound is nonnegative. When $L_S<W_S$ the left side is
zero and the bound is again nonnegative.

We now have to average over pending sets. It would be a
mistake to condition on still playing, since the two rules
need not reach the same histories. Instead, evaluate both
continuation values on \emph{every} schedule, even after
the rule has stopped.

Each label is then pending independently with probability
$t$. Thus as we differentiate the average, the change of
law of $S$ contributes, for each $i$, the difference between
having $i$ pending and having seen it already. Equivalently,
we can sum only over pending labels if we divide by $t$.
The entire contribution is
\[
 \E\sum_{i\in S}\frac{D_S(t)-D_{S-i}(t)}t .
\]
This cancels the first term of the derivative bound in
expectation. Thus no separate estimate of the value of a
pending label is needed.

Only the excess arrival rate and the possibility of multiple
points remain. Since $k\sim\operatorname{Binomial}(N,t)$
and $\beta\le\theta$,
\[
 \E\left(\frac{\beta k}{t}-N\theta\right)_+
 \le\beta\,\E\left|\frac{k}{t}-N\right|
 \le\beta\sqrt{\frac{N(1-t)}{t}},\qquad \E\frac{k}{t}=N .
\]
As $t\downarrow0$, $\E D_S(t)$ tends to zero. With probability
tending to one no labels remain, and the two values then tend
to zero. At $t=1$ the average is $D_A(1)$. Subtract from the
average the integral from zero to $t$ of our upper bound on
its right derivative. The difference is continuous and has
nonpositive right derivative on $(0,1)$. Its value at one is
therefore at most its value at any $a\in(0,1)$. Letting
$a\downarrow0$ gives
\[
 D_A(1)\le (B+Js)\left(\beta\sqrt N\int_0^1\sqrt{\frac{1-t}{t}}\,dt
                          +\frac{N\theta^2}{2}\right)\le E .
\]
Here $1-t=\sin^2 z$ gives the integral $\pi/2$, and $\beta\le\gamma/m$.
For general backgrounds apply \eqref{at:cut} in both games,
retaining all slots. Rounding a slot maximum is the same as first
discarding marks at most $x$, so the finite comparison applies
with stream mass at most $\gamma$. Passing to the limit proves
$V_{\rm stream}\ge V_{\rm slots}-E$ for $J>0$. This extends to
$J=0$ by continuity, since changing the rate by $\epsilon$ changes
each rule's expected reward by at most $s\epsilon$.

For the continuation values, let $N_s$ count the slots pending
at time $1-s$. Given their identities, their clocks are independent
uniforms on the remaining interval. Their amounts still have the
same independent laws, so we may renumber these slots from $1$
to $N_s$. Applying the estimate with
$N=N_s$ compares these slots with a stream of total measure
$(N_s/m)\nu$, uniformly in $N_s$ and the background state.

The original stream has remaining measure $s\nu$. The larger
stream is the smaller plus an independent stream of mean count
$\gamma|N_s/m-s|$. By the rate comparison, the two stream values
differ by at most $(B+J)\gamma|N_s/m-s|$. Since
$N_s\sim\operatorname{Binomial}(m,s)$ and $\Var(N_s/m)=s(1-s)/m$,
we have $\E|N_s/m-s|\le1/\sqrt m$. Together with $E\to0$, this
proves mean convergence of the values.
The probabilities $e^{-N_s\gamma/m}$ and $e^{-s\gamma}$ of no success
differ by at most $\gamma|N_s/m-s|$.
\end{proof}

\begin{proposition}[Universal comparison]\label{at:universal}
Every game in the enlarged class satisfies $V\ge cP$.
\end{proposition}

\begin{proof}
Suppose first that there are finitely many labels, the stream has
finite rate and $J=0$. Replace the stream by $m$ slots as in
Lemma~\ref{lem:slots} with $N=m$. The resulting games have benchmark
$P$ and online values tending to $V$. Each is a finite instance
of the original problem, since the player can simulate uniform
arrival times from the order. Thus each online value is at least
$cP$, and so is the limit. When $P=0$ the inequality follows
directly by waiting.

To include the running reward, replace it with an independent stream of
rate $J/H_{\rm prize}$ paying $H_{\rm prize}>B$. The game still
has finite stream rate. By \eqref{eq:prizebounds},
\[
 c e^{-J/H_{\rm prize}}P\le cP_{\rm prize}\le V_{\rm prize}\le V .
\]
Let $H_{\rm prize}\to\infty$.

For a general game, take $x=1/(k+1)$ in \eqref{at:cut}.
The finite case gives $cP_{k,x}\le V_{k,x}\le V$. Every
positive offer is eventually retained, and the truncated
maxima never exceed $M$. Thus they converge almost surely
to $M$, giving $P_{k,x}\to P$ by bounded convergence.
\end{proof}

\subsection{The restricted comparison}

If the only individual offer is a constant, the slots replacing
the stream constitute the entire set of rivals. Since the slots
are IID, we can use $C$ in place of $c$. A \emph{restricted stream
game} has one constant $d\ge0$ arriving at a uniform time, an
independent stream of bounded amounts and finite rate (possibly
zero), and running reward at rate $J\ge0$.

\begin{proposition}[Comparison with the restricted problem]\label{thm:restricted}
We have $C<0.72263539$. In every restricted stream game with $P>0$, the online value satisfies $V\ge CP$. For $P=0$ the same inequality is immediate.
\end{proposition}
\begin{proof}
For the upper bound, Appendix~\ref{app:witness} gives a finite
example with $d=0.822$. Two scalar recursions bound the stopping
value, one before the constant arrives and one after rejection.

For $J=0$, discard zero marks and replace the stream by $m$
slots. They preserve the maximum, so the player earns at least
$CP$ in each finite game. A failure eliminates only $1/m$ of
the initial intensity. Indeed, for stream rate $\gamma$ and bound
$B$ on all offers, Lemma~\ref{lem:slots} bounds the difference
in stopping values by $B(\pi\gamma/(2\sqrt m)+\gamma^2/(2m))$.
Let $m$ tend to infinity.

For $J>0$, replace the running reward by the prize stream
in~\eqref{eq:jackpot}. For fixed $H_{\rm prize}$, the union of the
streams has bounded amounts and finite rate. We may therefore apply
the case $J=0$. By \eqref{eq:prizebounds},
\[
 C e^{-J/H_{\rm prize}}P\le CP_{\rm prize}\le V_{\rm prize}\le V .
\]
Let $H_{\rm prize}$ tend to infinity. Thus even with a reward
proportional to the time spent waiting, one constant and a stream
give the player at least the restricted guarantee $CP$.
\end{proof}

In the sharper example of Appendix~\ref{sec:upper}, intermediate
rewards range over an interval and the largest prize has rate
$1/H_{\rm prize}$, giving $J=1$ in the limit.

Proposition~\ref{at:universal} extends $V\ge cP$ to the enlarged
class, so an extremal game minimizes the ratio. In particular we
can test optimality by varying one law within this class. To do
so it matters that $c$ is bounded away from both zero and one.
\begin{lemma}[A first bound]\label{lem:half}
We have $1/2\le c\le C<0.723$.
\end{lemma}
\begin{proof}
For the first inequality fix the order and take the first
offer exceeding $z=P_n/2$. If $\rho$ is the probability that
none does, each label $i$ is reached with probability at least
$\rho$, independently of $X_i$. Counting separately the threshold
and the excess above it, with $u_+=\max(u,0)$, gives
\[
 \begin{aligned}
 Y&=z\ind_{\{\text{selection}\}}+\sum_i\ind_{\{\text{reach }i\}}(X_i-z)_+,\\
 \E Y&=z(1-\rho)+\sum_i\PP(\text{reach }i)\E(X_i-z)_+\\
     &\ge z(1-\rho)+\rho(P_n-z)=P_n/2 ,
 \end{aligned}
\]
where the last inequality uses $\sum_i(X_i-z)_+\ge\max_i X_i-z$.
Average over the order and take the infimum over games with $P_n>0$.
The other bounds follow by restriction and Proposition~\ref{thm:restricted}.
\end{proof}

\section{Attaining the infimum in a larger class}\label{at:compact}

We now show that the infimum is attained in the enlarged
class of Section~\ref{sec:model}. At this point
there is no distinguished offer, the stream may have infinite
rate, and even the presence of a running reward has to be
justified.

Take finite games with expected maximum one and stopping
values tending to $c$. Passing to the limit in the
individual laws can lose part of the expected maximum in two
ways. A single offer may pay $n$ with probability $1/n$ and zero
otherwise. Or there may be $n$ offers, each paying one with
probability $1/n$ and zero otherwise. In the latter case every
law still converges to a point mass at zero, although the chance
of seeing a one tends to $1-e^{-1}$. In the limit we shall
account for the rare large prizes by a running reward and the
many small probabilities by a Poisson stream.

Proposition~\ref{at:universal} gives $V\ge cP$ throughout
the enlarged class. We can therefore afford a one-sided
estimate in passing to the limit. A limiting game with
$P\ge1$ and $V\le c$ will necessarily have $P=1$ and $V=c$,
since $c>0$.

As in Section~\ref{at:slots}, $B$ bounds the regular amounts
in the game under consideration and $\bar\mu(x)$ is the
expected number of regular offers above $x$.

\subsection{Clipping the offers}

We can now start with a minimizing sequence. Even after
normalization, an offer in the sequence may have arbitrarily
large values. The part we can safely remove is the excess
above the highest price the player could ever face for that
offer. We shall see that its expectation can be paid as
running reward while preserving the two inequalities we want.

In a finite game without running reward, the remaining labels
always come in uniform order. The value $v(S)$ with labels $S$
left is therefore independent of the time, and $v(\varnothing)=0$.
The player can ignore extra labels, so the most one can hope
to earn after rejecting $i$ is
\[
         b_i=v(\mathcal I\setminus\{i\}),
\]
where $\mathcal I$ is the full set of labels. This value is
attained when $i$ comes first.

Whenever the player reaches $i$, the entire excess of $X_i$
over $b_i$ thus goes to the player under optimal play. We clip
the offers at these levels and transfer the expected excess to
the running reward,
\[
 X'_i=\min(X_i,b_i),\qquad j_i=\E\pos{X_i-b_i},\qquad
 J=\sum_{i\in \mathcal I}j_i.
\]

\begin{lemma}[Transferring the excess to the running reward]\label{at:clip}
The game with offers $X'_i$ and running reward rate $J$ satisfies
\[
        cP\le V\le v(\mathcal I),\qquad
        P\ge\E\max_{i\in \mathcal I}X_i,\qquad J\le V .
\]
\end{lemma}

\begin{proof}
First pay the expected excess $j_i$ as soon as the player reaches
label $i$, whether or not the player accepts the clipped offer.
With these payments and no running reward, the value on each
subset $S$ is exactly $v(S)$. We prove this by induction on $|S|$.
For $S=\varnothing$ both values are zero. If $i$ arrives next,
the induction hypothesis gives the continuation value
$w=v(S\setminus\{i\})\le b_i$, and
\[
           \E\max(X_i,w)=j_i+\E\max(X'_i,w).
\]
Averaging over the identity of the next label proves the induction.
The same bound applies to rules using the clocks, since the player
can simulate the ordered arrival times as in Section~\ref{sec:model}.

The two forms of payment differ in when the player collects
them. Under a rule with stopping time $\tau$, a running reward
at rate $j_i$ pays $j_i\E\tau$ in expectation, whereas the
payment on arrival gives $j_i$ times the probability of reaching
$i$. It suffices to show that the latter probability is at least
$\E\tau$ for the optimal rule in the running reward game.
Assume $J>0$, the other case being immediate, and use the rule
that takes the first offer strictly above its rejection price.

An independent uniform observation time $U$ would give
exactly $\PP(U\le\tau)=\E\tau$. The actual arrival of $i$
can affect $\tau$. So give $i$ this new time
$U$ and a fresh clipped amount, both independent of the
original run. If $\tau\ge U$, the new run also lasts until
$U$. Indeed, each offer before $U$ in the new run occurs
in the original run as well. In the original run $i$ may
already have arrived, whereas in the new run it is still
pending. The new rejection price is therefore at least as
high, since one can always ignore an extra label. Thus a
rejection in the original run remains a rejection. The two
runs have the same law and $U$ is independent of $\tau$, so
\[
 \PP(i\text{ is reached})\ge\PP(U\le\tau)=\E\tau .
\]
Copying the rule into the auxiliary game therefore earns
at least $\E Y+\sum_i j_i\E\tau=V$.

The lower bound follows from Proposition~\ref{at:universal}. For the
benchmark, the clipped maximum plus the sum of the realized excesses
dominates the original maximum. Waiting to expiry gives $J\le V$.
\end{proof}

\subsection{Bounding the number of offers above a fixed level}

In a minimizing sequence of finite games, normalize the
expected maximum in each game to one. We refer to game
$n$ as a \emph{row}, and write $N_n$ for its number of labels
and $v_n$ for its online value, so $v_n\to c$.

Clip the offers as in Lemma~\ref{at:clip}. If $X'_{ni}$ are
the clipped offers and $J_n$ the resulting running reward
rate, the new benchmark $\widehat P_n$ and value $\widehat V_n$
satisfy
\[
 c\le c\widehat P_n\le\widehat V_n\le v_n\to c,
 \qquad X'_{ni}\le v_n\le1 .
\]
In particular $\widehat P_n\to1$ and $\widehat V_n\to c$.

Clipping also ensures that the limiting running reward is
\emph{positive}. Indeed, the clipped maximum is at most $v_n$,
so at least $1-v_n$ of the benchmark must come from $J_n$.
On the other hand the player can earn $J_n$ just by waiting.
Thus $1-v_n\le J_n\le\widehat V_n\le v_n$, and any
subsequential limit belongs to $[1-c,c]$.

What could still prevent these bounded offers from having
a limit in our class is an unbounded number of chances to
obtain some fixed $x>0$. Write
$\bar\mu_n(x)=\sum_{i=1}^{N_n}\PP(X'_{ni}>x)$ for the expected
number of clipped offers above $x$ in row $n$. If this number is
large, even a short final interval is likely to contain an offer
above $x$. We compare the gain from reserving that interval with
the cost of ending the earlier search sooner.

\begin{lemma}[Uniform bounds above each positive level]\label{at:counts}
For every $x>0$, $\sup_n \bar\mu_n(x)<\infty$. Moreover,
\begin{equation}\label{at:logcount}
 \log\bigl(1+\limsup_n \bar\mu_n(x)\bigr)
   =O\bigl(1+\log^2(1/x)\bigr)\qquad(x\downarrow0).
\end{equation}
\end{lemma}

\begin{proof}
In one clipped row abbreviate $\widehat V_n,\widehat P_n,J_n,\bar\mu_n$
by $V,P,J,\bar\mu$, and take $B=1$. Since $V-cP$ tends to zero,
a rule with a substantial gain over $cP$ cannot work in late rows.
Suppose there are many offers above $x$. We could reserve a short
final interval of length $0<u<1$ for them and still be almost
sure to find one there. To control the cost of cutting the earlier
search short, let that search value only the excess over $y>x$.
Then only offers above $y$ can be lost to it.

Specifically, run a rule for the amounts $\pos{X'_i-y}$ with
the same $J$. If the rule takes a positive amount by time
$1-u$, take the full $X'_i$. Otherwise take the first offer
above $x$ in $(1-u,1]$, if any. We claim that for $0<x<y$,
\begin{equation}\label{at:wait}
 V\ge x(1-e^{-u \bar\mu(x)})+c(P-y)-u(J+B \bar\mu(y)).
\end{equation}

Let $E_z$ be the event of an offer above $z$ in the final interval.
Compared with the shifted rule, we gain at least
\[
             x\ind_{E_x}-uJ-B\ind_{E_y}
\]
on every path. Indeed, if we select early, we gain $y>x$.
Otherwise we receive at least $x$ on $E_x$ and lose at most $uJ$
in running reward. The shifted rule can then receive a positive
amount only on $E_y$, and that amount is at most $B$.

The shifted maximum is at least $\max_i X'_i-y$, so the supremum
of the shifted rule's expected reward is at least $c(P-y)$ by
Proposition~\ref{at:universal}. We have $\PP(E_y)\le u\bar\mu(y)$
by the expected count. The probability of $E_x^c$ is
$\prod_i(1-u\PP(X'_i>x))\le e^{-u \bar\mu(x)}$. This proves \eqref{at:wait}.

The quantity $V-cP$ tends to zero along the rows. Thus the
gain $x(1-e^{-u\bar\mu(x)})$ cannot exceed $cy$ by much if we
make $u$ small enough. For $0<x<1$ take $y=1.2x$, so that
$cy<x$, and put $u=0.05x/(1+\bar\mu(y))$. This limits the
cost $u(J+B\bar\mu(y))$ to $0.05x$. Rearranging \eqref{at:wait}
gives
\[
 e^{-u\bar\mu(x)}\ge 1-1.2c-0.05-(V-cP)/x .
\]
For each fixed $x$, we eventually have
$\widehat V_n-c\widehat P_n\le v_n-c\le0.01x$.
By Lemma~\ref{lem:half}, the right side then exceeds
$1-1.2(0.723)-0.05-0.01=0.0724>0.07$.
Since $e^3=(e^{1/6})^{18}\ge(7/6)^{18}>15$, we have
$u\bar\mu_n(x)\le3$. Substituting for $u$ and using $x<1$
gives, for all sufficiently large $n$,
\[
       1+\bar\mu_n(x)\le 61(1+\bar\mu_n(1.2x))/x .
\]
At level one the count is zero in every row. Starting from
$x\in(0,1)$ we reach that level or higher in
$\lceil\log(1/x)/\log 1.2\rceil$ steps. For all sufficiently
large $n$ the last inequality holds at every one of these
finitely many steps. The omitted rows have finite counts, so
this already gives uniform boundedness at $x$. For the growth
estimate, each step costs at most a factor $61/x$ in
$1+\bar\mu_n$, giving
\[
 \log\bigl(1+\limsup_n\bar\mu_n(x)\bigr)
 \le \left\lceil\frac{\log(1/x)}{\log 1.2}\right\rceil\log(61/x).
\]
For $x<1/61$ the right side is at most
$4\log^2(1/x)/\log 1.2$, proving \eqref{at:logcount}.
\end{proof}

\subsection{Passing to the limit}

In the example of $n$ offers paying one with probability
$1/n$, the count above $1/2$ has mean one in every row,
yet every fixed label disappears in the limit. We assign
the missing expected count at each level to the stream.
For the maximum this works only if the disappearing labels
are individually negligible. We shall order the labels so
that the end of a long list has this property simultaneously
at every fixed positive level.

There are two different Poisson comparisons here. Reproducing
the probability of at least one success on a label of success
probability $p$ takes Poisson mean $-\log(1-p)$. That was
the comparison in Example~\ref{ex:two}. Preserving the
expected count gives the stream only $p$, and it is this
smaller rate that lets us bound the limiting stopping value
from above. The difference is quadratic in small $p$, which
explains why the maximum can still have the right limit.

\begin{proposition}[Existence of an extremal game]\label{at:compactprop}
There is a game with $P=1$, $V=c$, $1-c\le J\le c$, and all regular
amounts at most $c$. Its count function satisfies
\begin{equation}\label{at:rough}
      \log(1+\bar\mu(x))=O(1+\log^2(1/x))\qquad(x\downarrow0).
\end{equation}
If a sequence of original finite games with at most $n_0$ offers
per game has ratios tending to $c$, the limit can be taken with
at most $n_0$ labels and no stream.
\end{proposition}

\begin{proof}
Keep the laws that survive individually and pool the remaining
expected counts in a stream. We need equality in the limit for
the expected maximum. For the player it suffices that each
truncation of this game be worth at most the limiting value of
the clipped rows. Pooling the tail of a row can only decrease its
value, yet supplies enough offers for this latter comparison.

\emph{Extracting the tails.}
Order the laws afresh in each row. A fixed index will refer to
a position in this ordering. Use the normalized rows above, starting with the given sequence
if the number of offers is bounded by $n_0$. Pass to a subsequence
on which $N_n$ is nondecreasing and
$v_n<1$, so $J_n\ge1-v_n>0$. For $x\ge0$ put
$p_{ni}(x)=\PP(X'_{ni}>x)$, taking $p_{ni}=0$ for $i>N_n$.
A label that often pays a substantial amount must occur near
the beginning of the row. To give this requirement a single
scale, ask how large $z$ can be if the probability of exceeding
$z$ must itself be at least $z$. Order the labels by decreasing
\[
      \sup\{z\ge0:p_{ni}(z)\ge z\}.
\]
Indeed, fix $x,\epsilon>0$ and take $\delta=\min(x,\epsilon)$.
If $p_{ni}(x)>\epsilon$, the supremum for label $i$ is at least
$\delta$. Thus for every preceding label $j$ some $z>\delta/2$
has $p_{nj}(z)\ge z$, so $p_{nj}(\delta/2)\ge\delta/2$.
Hence $(i-1)\delta/2\le\bar\mu_n(\delta/2)$. By Lemma~\ref{at:counts},
\begin{equation}\label{at:smalltail}
       \sup_n\sup_{i>k}p_{ni}(x)\longrightarrow0
       \qquad(k\to\infty,\ x>0).
\end{equation}

Take a common subsequence along which $J_n\to J$ and, for every $x>0$,
\[
   \bar\mu_n(x)\to f(x),\qquad p_{ni}(x)\to f_i(x)\quad(i\ge1).
\]
Indeed, the bounds of Lemma~\ref{at:counts} allow diagonal extraction
at all positive rational levels. For each of these decreasing
functions the rational limits squeeze the values at every other
level except where the left and right limits differ. There are only
countably many such levels across all the functions, so a second
diagonal extraction suffices.

The individual limits need not account for the full count $f$.
The difference
\[
                 q(x)=f(x)-\sum_i f_i(x)
\]
is itself nonnegative and decreasing. Indeed, for each $x>0$ the
sum over any finite set of labels is at most $f(x)$ by passage to
the limit in the rows. Applying the same argument to the counts
in $(x,y]$ gives
$\sum_i(f_i(x)-f_i(y))\le f(x)-f(y)$ for $0<x<y$.
All these functions vanish
for $x>c$ since $X'_{ni}\le v_n\to c$.

\emph{Constructing the game.}
A tail for strict exceedance must be right-continuous. To realize
the right limits of $q,f_1,f_2,\ldots$, define for each such $h$
\[
 D_h(u)=\sup\bigl(\{0\}\cup\{z\in(0,c]:u<h(z)\}\bigr).
\]
For $u,x>0$ we have $D_h(u)>x$ precisely when $u<h(x+)$.
Since $f_i\le1$, Lebesgue measure on $(0,1)$ suffices for
each label $i$ appearing in some row. We give it the law
of $D_{f_i}(U)$ for $U$ uniform on this interval. For the
stream we use the image under $D_q$ of Lebesgue measure on
the whole half-line $(0,\infty)$, restricted in the image
to positive marks.

With these sources independent and running reward rate $J$,
the expected count in our new game satisfies
\[
      \bar\mu(x)=q(x+)+\sum_i f_i(x+)\le f(x),
\]
with equality except at countably many levels. This proves
\eqref{at:rough} by \eqref{at:logcount}. When all rows have at
most $n_0$ labels, the sum defining $q$ is finite and $q=0$, so
there is no stream.

\emph{The maximum.}
At a common continuity point $x>0$ of $q$ and the $f_i$, the
limiting count above $x$ is $f(x)$. A stream with this count
would have no exceedance with probability $e^{-f(x)}$. Each
individual label of exceedance probability $p$ replaces a factor
$e^{-p}$ by $1-p$. Its correction factor
$b(p)=(1-p)e^p$ lies in $[0,1]$, and $1-b(p)\le p^2$, by
$e^{-p}\ge1-p$ and $e^p\ge1+p$, respectively. For the clipped
maximum $M_n$ independence gives
\[
  \PP(M_n\le x)=e^{-\bar\mu_n(x)}\prod_i b(p_{ni}(x)).
\]
Omitting the factors beyond $k$ changes the product by at most
\[
 \sum_{i>k}p_{ni}(x)^2
 \le \bar\mu_n(x)\sup_{i>k}p_{ni}(x),
\]
which tends to zero uniformly in $n$ by \eqref{at:smalltail}.
Taking limits first in each finite product and then in $k$ gives
\[
 \lim_n\PP(M_n\le x)
    =e^{-f(x)}\prod_i b(f_i(x))
    =e^{-q(x)}\prod_i(1-f_i(x))=\PP(M\le x).
\]
The exceptional levels form a countable set. Integrating the
complementary probabilities on $[0,1]$ gives $\E M_n\to\E M$
by dominated convergence. Since $J_n\to J$ and each clipped
benchmark is at least one, $P=\lim_n\widehat P_n\ge1$.

\emph{Replacing a label by a stream.}
Convergence of the maximum gives no control of the information
available to the player. For the upper bound $V\le c$ we
can, however, replace the offers in the tail of each row by a
stream of the same \emph{expected count}. Unlike the replacement
in Example~\ref{ex:two}, this can only decrease the online value.
We first compare games with finitely
many labels, finite stream rate and positive running reward, as
in the clipped rows and the truncations of the limit. Replace one
label $i$ by an independent stream with mark measure equal to the
law of $X_i$ restricted to positive amounts. Write $w_S(s)$ for
the new continuation value and $v_S(s)$ for the old one.

Comparing with $i$ always pending would give the original
player too many chances. Comparing after deleting it would
give too few. Average over its actual status at remaining
time $s$ \emph{without} conditioning on survival, as we did
for the slots. For $i\notin S$ set
\[
       a_S(s)=(1-s)v_S(s)+s v_{S\cup\{i\}}(s).
\]
We prove $w_S\le a_S$ by induction on $|S|$. At $s=1$, the average
reduces to $v_{S\cup\{i\}}(1)$, giving the desired comparison.

The reason for using the actual probabilities $s,1-s$ appears
when we differentiate $a_S$. The change of weights contributes
$v_{S\cup\{i\}}-v_S$, canceling precisely the opposite
difference for $i$ in \eqref{at:flow}. What remains of $i$ is
$g_{\mathcal L(X_i)}(v_S)$, at least the gain
$g_{\mathcal L(X_i)}(a_S)$ from the new stream, since the
player can always ignore $i$ and hence $v_S\le a_S$.

For the original stream and the other labels, Jensen's
inequality applies directly to the convex functions $g_\lambda$
and $h_j$. Thus, with $\lambda'$ the new total stream measure,
\[
 a'_S\ge r+g_{\lambda'}(a_S)
              +\frac1s\sum_{j\in S}\bigl[h_j(a_{S-j})-a_S\bigr].
\]
Where $d=w_S-a_S\ge0$, the stream gain at $w_S$ is no larger,
and $h_j(w_{S-j})\le h_j(a_{S-j})$ by induction. Hence
$d'\le-|S|d/s$. It follows that $s^{|S|}\pos{d(s)}$ is nonincreasing.
It tends to zero at zero by boundedness when $S\ne\varnothing$,
and when $S=\varnothing$ both values tend to zero. This proves
the induction.

\emph{Comparing online values.}
It remains to check that in making the preceding replacement
we have left enough value to play the limiting game.
Fix a truncation of the limit game as in \eqref{at:cut}, with
the first $k$ labels and cutoff $x>0$. In each row keep the
first $k$ labels and replace all later labels by streams as
above, without rounding the offers. Superposing these streams
gives a game worth at most $\widehat V_n$. It remains to bound
any advantage the truncated limit has over this pooled row.

For this comparison take two games on the same finite set of
labels, with finite stream rates, positive running reward rates
and values $v_S,w_S$. Suppose
the running reward rate of the first exceeds that of the second
by at most $\epsilon>0$, and likewise for the gain $g_\rho(z)$
of each source, uniformly in $z\ge0$. Each pending label can
cost us $\epsilon$ once. The stream and running reward can
each cost $\epsilon$ per unit time. In fact,
\[
            v_S(s)\le w_S(s)+(|S|+2s)\epsilon .
\]
Indeed, let $d$ be the left side minus the right side and induct on
$|S|$. Where $d\ge0$, we have $v_S\ge w_S$, so the running reward
and stream terms in the first game sum to at most their sum in
the second plus $2\epsilon$. For each label, the induction bound
on the value after rejection contributes at most
$(|S|-1+2s)\epsilon$ to the difference of the two expected maxima,
since $h_i$ is increasing and $1$-Lipschitz. The difference in label gains
adds at most another $\epsilon$. Substitution in \eqref{at:flow}
gives $d'\le-|S|d/s$, and the same argument at zero applies.

Apply this estimate with the truncation as the first game.
Since $N_n$ is nondecreasing, the label sets eventually agree.
At almost every level $y>0$
the pooled stream tail tends to
\[
       f(y)-\sum_{i\le k} f_i(y)\ge q(y),
\]
which dominates the truncated stream tail. Indeed, the pool
includes even the labels beyond $k$ that survive individually in
the limit. Each retained label's limiting tail $f_i(y)$ likewise
dominates its truncated tail.

For each such source write $\rho$ for its truncated measure and
$\rho_n$ for its counterpart in the row. For every $z\ge0$,
\[
 g_\rho(z)-g_{\rho_n}(z)
 \le\int_0^1\pos{\rho((y,1])-\rho_n((y,1])}\,dy .
\]
Indeed, the gain is the integral of the tail above $z$. Keeping
only the positive difference gives a bound independent of $z$.
The integrand tends to zero almost everywhere and is bounded by
the finite mass of $\rho$, so the bound tends to zero by dominated
convergence. There are only finitely many sources to compare, and
$J_n\to J$. Hence for any $\epsilon>0$ the comparison applies for
all sufficiently large $n$, giving
\[
       V_{k,x}\le\widehat V_n+(k+2)\epsilon\le v_n+(k+2)\epsilon .
\]
Let $n\to\infty$ and then $\epsilon\downarrow0$ to get $V_{k,x}\le c$.
Taking $x=1/(k+1)$ and sending $k\to\infty$ in \eqref{at:cut}
gives $V\le c$. Since $P\ge1$, the universal comparison yields
$c\le cP\le V\le c$. Thus $V=c$ and, since $c>0$, $P=1$.
For a bounded number of labels there is no residual tail once
$k\ge n_0$, hence no stream.
\end{proof}

\section{Selection in a worst game}\label{sec:route}

In the game of Proposition~\ref{at:compactprop}, $V-cP=0$.
Moving a little probability on one label from one amount to
another cannot decrease this difference. Thus each amount in
use should minimize the cost of assigning probability to it.
The slope of that cost will tell us how often the optimal
player takes the offer.

\subsection{The decision at an arrival}

To compare two possible amounts we must ask what the player
would do if offered either one at the same time, even if neither
occurs with positive probability. Call an offer proposed at time
$t$ a \emph{trial}. Its rejection price is the value of continuing
with the set $S$ of labels left after rejection. A label trial
removes the label, whereas a stream trial leaves $S$ unchanged.

For $J>0$ write this price as $v_S(1-t)$, excluding running
reward already earned. With $s=1-t$ left, the remaining times
are independent uniforms on that interval and the stream rate is
unchanged. Removing a label can only lower the value, since the
player could ignore it. More time lets the player stretch a rule
and earn extra running reward. To obtain a strict inequality for
the optimal values we must exclude nearly optimal rules that stop
almost immediately. Recall that $\mu$ counts positive regular
offers in expectation.
\begin{lemma}[Time dependence and the optimal stopping rule]\label{lem:slope}
For $0<s_0<1$, there is $\kappa>0$, uniform in $S$, such that
\begin{equation}\label{at:dilation}
      v_S(s')-v_S(s)\ge \kappa(s'-s)
         \qquad (s_0\le s<s'\le1).
\end{equation}
The continuation value is continuous in $s>0$. When
$\mu((0,\infty))<\infty$, one choice of $\kappa$ works for all $s>0$.
It is optimal to take the first offer above its rejection price.
Almost surely, no offer equals its price.
\end{lemma}
\begin{proof}[Proof of Lemma~\ref{lem:slope}]
\emph{Dilation of time.}
To play a rule for horizon $s$ over the longer interval $[0,s']$,
retain each stream point independently with probability $s/s'$. At infinite
rate use separate independent coin flips on each of
countably many disjoint bands of finite measure. Show the
shorter rule each retained point and each label at time
$ts/s'$ if it arrives at time $t$. This
restores the original stream rate on $[0,s]$ and preserves the
relative arrival times of the labels. Write $T\in[0,1]$ for the
fraction of the shorter horizon used, with $T=1$ on expiry.
A stop at $sT$ now occurs at $s'T$, gaining $J(s'-s)\E T$ in
expected running reward.

The only difficulty is to rule out nearly optimal play
with arbitrarily small $\E T$, for which even a positive
running reward would give little advantage on stretching
time. Such a rule, however, would rarely find a large offer.

Indeed, for $h>0$ and $0<\delta<1$, the probability of seeing
an offer above $h$ in the first fraction $\delta$ of the game
is at most the expected number of such offers, at most
$\delta\bar\mu(h)$. If $T\le\delta$, then $Y$ is at most $h$
plus $B$ times the indicator of this event. If $T>\delta$,
then $Y\le B\le BT/\delta$. Taking expectations and using
$s\le1$ gives
\[
 \E(Y+JsT)\le h+B\delta \bar\mu(h)+(B/\delta+J)\E T .
\]
Take $h=Js_0/8$ and choose $\delta$ so that $B\delta\bar\mu(h)\le h$.
Since waiting earns at least $Js_0$, we may restrict the supremum
to rules earning at least $Js_0/2$. For all these rules
\[
 \E T\ge\frac{Js_0}{4(B/\delta+J)}.
\]
Letting the rule's expected reward approach the online value proves
\eqref{at:dilation} with $\kappa=J^2s_0/[4(B/\delta+J)]$.

We may also require the rule to reject zeros, since it can wait
to expiry whenever it would take zero. If $\mu((0,\infty))<\infty$,
the first fraction $\delta$ contains
at most $\delta\mu((0,\infty))$ positive offers in expectation.
A rule rejecting zeros therefore has
$\E T\ge\delta(1-\delta\mu((0,\infty)))$.
Choosing $\delta$ small gives a positive slope independent of $s_0$.

Continuity follows from the finite case proved at \eqref{at:flow}
and the uniform estimate \eqref{at:cut}. The same approximation
gives measurability in $S$ and $s$, since the approximating values
are continuous in time and depend on only finitely many pending
indicators.

\emph{Absence of ties.}
For a fixed trial amount we may now vary just its arrival
time. Sample the other label times in advance (all label
times for a stream trial). As the proposed time $t$ increases,
the set $S$ left after rejection shrinks. The price
$v_S(1-t)$ falls even with $S$ fixed. Hence the fall is
at least $\kappa$ times the change in $t$ on each interval
$[0,t_0]$, $0<t_0<1$, using $s_0=1-t_0$. For fixed $x$, at most
one trial time can give a tie. A label's independent uniform clock
hits that time with probability zero, even conditional on its amount.

In each band of finite positive measure, sample the Poisson count
and then a list of independent points with the normalized law
on the band. Given the count and the marks, each point has a uniform
clock independent of the label clocks. The same argument applies
because the price depends only on the label clocks and the trial
time. Taking a countable union over bands, points and labels
excludes all ties almost surely.

\emph{Constructing the rule by finite approximation.}
It still takes some care to say what the \emph{first}
qualifying offer means. There need be no first arrival.
Nevertheless, before any fixed $t_0<1$, waiting earns at
least $J(1-t_0)$. We need to order only the offers above
$J(1-t_0)/2$. Almost surely this list of candidates is finite.
We keep the information in all the other observations, even
zeros, through the set pending at each candidate.

Take a countable sequence $t_0\uparrow1$. Extending the interval
lowers the cutoff for candidacy, but every newly included candidate
in the old interval has amount at most $J(1-t_0)/2$ and price at
least $J(1-t_0)$. The decisions therefore agree on overlaps and
define a rule up to expiry. Each comparison is measurable by the
joint measurability of $v_S(s)$. Almost surely every arrival
precedes expiry, so if any offer qualifies, some interval in the
sequence contains a qualifying offer and hence the first one.

To prove optimality, couple the finite truncations in \eqref{at:cut}
to the game using the same clocks and points. Let the cutoff tend
to zero and retain enough labels that the uniform error tends to
zero. In each truncation the rule is optimal by the first-arrival
argument for \eqref{at:flow}. On a fixed $[0,t_0]$ the truncations
eventually retain every candidate almost surely. If there are any,
the smallest absolute gap between a candidate and its price is
positive by absence of ties. Once the error is smaller than this
gap, the decisions agree up to the first stop.

For a path still active after $t_0$, replace its final payoff by $J$.
The modified expected payoffs converge by bounded convergence.
In every game under comparison the expected absolute change is
at most $B(1-t_0)\bar\mu(h)+h+J(1-t_0)$. Indeed,
the chance of any later offer above $h>0$ is at most
$(1-t_0)\bar\mu(h)$, and the remaining running reward is at most
$J(1-t_0)$. Letting $t_0\uparrow1$ and then $h\downarrow0$ shows
that the expected payoff of the rule is the limit of the truncated
values, hence $V$ by \eqref{at:cut}.
\end{proof}

\subsection{Gain and probability of selection}

To test $x$ at time $t$ on label $i$, \emph{withhold} $i$ until
$t$. The player still regards $i$ as pending and has no advance
knowledge of $t$. Let $H_i(t)$ indicate survival to the trial.
For the rejection price $W_i(t)$ we must instead \emph{omit} $i$,
since rejection leaves only the other pending labels. Define
$W_i(t)$ even on paths where the player has already stopped.
Let $M_{-i}$ be the maximum of all regular offers except $i$.

Use index $0$ for a trial inserted in the stream. Then $H_0(t)$
indicates survival to $t$ in the original game, $W_0(t)$ uses all
pending labels, and $M_{-0}=M$. In either case, the rule before $t$
uses the original law, so neither $H_i(t)$ nor $W_i(t)$ depends on $x$.

On a path that reaches the trial, the option of taking $x$ is
worth $(x-W_i(t))_+$ to the player. It is worth $(x-M_{-i})_+$
to the prophet, who always sees it. We want to compare both the
gains and the frequencies with which they are positive. Write
\begin{align}
 A_i(x)&=\E\int_0^1 H_i(t)\pos{x-W_i(t)}\,dt,\label{at:A}\\
 R_i(x)&=\E\int_0^1 H_i(t)\ind_{\{W_i(t)<x\}}\,dt,\label{at:R}\\
 G_i(x)&=A_i(x)-c\,\E\pos{x-M_{-i}} .\label{at:G}
\end{align}
Thus $R_i(x)$ is the unconditional probability of taking the
proposed amount. In particular, it includes the chance of reaching
the offer.

For fixed $x$ and other clocks, $W_i(t)=x$ at most once in
$(0,1)$ by Lemma~\ref{lem:slope}. Off this null set of times
the difference quotients of $\pos{x-W_i(t)}$ converge to
$\ind_{\{W_i(t)<x\}}$ and have absolute value at most one.
Bounded convergence gives $A_i'=R_i$ for $x>0$ and the same
right derivative at zero. It also gives continuity of $R_i$,
since the indicators converge off the same null set.

Withholding $i$ keeps it pending at every earlier offer, so
the price there can only increase. At the trial itself, omitting
$i$ can only lower the price. Thus $H_i\ge H_0$ and $W_i\le W_0$
on common paths, giving $R_i\ge R_0$. By the mean value theorem
$A_i-A_0$ is nondecreasing and hence nonnegative, since it
vanishes at zero.

Write $\mathcal P_i$ for the law of $X_i$, $\supp$ for closed
support and $\eta=1-c$. Each label and the stream count as
separate \emph{sources}.

\subsection{Varying a label law or the stream intensity}

If we move probability on label $i$ from one amount to another
and keep the old decisions up to the trial, the change in $V-cP$
per unit moved would be the difference of the two values of $G_i$.
The new law can affect every earlier decision. To use the old
survival indicator in \eqref{at:A} for the derivative, we need
to control the probability of any such change. By
Lemma~\ref{lem:slope} each earlier offer almost surely differs
from its rejection price. There may, however, be infinitely
many earlier offers.

\begin{lemma}[First variations]\label{at:variation}
In a game of the enlarged class with $J>0$, replace a label law
$\mathcal P_i$ by $(1-\epsilon)\mathcal P_i+\epsilon\mathcal P'$
for any bounded nonnegative offer
law $\mathcal P'$. The right derivative of $V$ at zero is
$\int A_i\,d(\mathcal P'-\mathcal P_i)$. Adding $\epsilon\sigma$ to the stream
measure for a finite positive measure $\sigma$ of bounded marks
has derivative $\int A_0\,d\sigma$. Removing $\epsilon\sigma$ when
$\sigma\le\nu$ gives the negative of this derivative.
For the benchmark, the same formulas hold with $A_i(x)$ replaced by
$\E\pos{x-M_{-i}}$.
\end{lemma}

\begin{proof}
Write the change at source $i$ as $\epsilon\Delta$, where
$\Delta=\mathcal P'-\mathcal P_i$ for a label and $\Delta=\sigma$
or $-\sigma$ for the stream. Let $\rho$ be $\mathcal P'+\mathcal P_i$
in the label case and $\sigma$ in the stream case. Put
\[
 g_\Delta(w)=\int\pos{x-w}\,\Delta(dx),\qquad
 C_\rho=\int x\,\rho(dx).
\]
For $w\ge0$ we have $|g_\Delta(w)|\le C_\rho$.

For a single label, imagine letting the old rule decide
whether to reach the trial, and then optimizing from the
trial on. This gives a lower bound in the new game. If
instead we use the new rule up to the trial in both games,
the old game may do worse than its optimum, giving the
opposite bound on the change. Rejection removes the label
in either case.

A stream change is more involved, since the new intensity
still applies after a rejection. We can nevertheless obtain
the same two bounds if we use the \emph{new} continuation
price in computing the gain and the \emph{original} observations
to determine which trials are reached. Use tildes for the new
prices, so that $\widetilde H_i(t)$ applies them to exactly
the observations used for $H_i(t)$. For $0<\epsilon\le1$ we claim
\begin{equation}\label{at:trialbounds}
 \E\int_0^1 H_i(t)g_\Delta(\widetilde W_i(t))\,dt
 \le \frac{\widetilde V-V}{\epsilon}
 \le \E\int_0^1 \widetilde H_i(t)g_\Delta(\widetilde W_i(t))\,dt .
\end{equation}
For a label, $\widetilde W_i=W_i$ exactly. In both bounds we
accumulate the same change of gain until acceptance. Only the
prices deciding whether to continue differ. This is why we
need to propagate a change in value only on rejection.

\emph{Finite comparison.}
First take finitely many labels and finite stream rate $\gamma$.
Let $S$ be the set of pending labels other than the withheld label.
For a label trial put $S^+=S\cup\{i\}$ and $a(s)=s$.
For a stream trial put $S^+=S$ and $a(s)=1$. Write
\[
 D_S(s)=a(s)\frac{\widetilde v_{S^+}(s)-v_{S^+}(s)}{\epsilon},
 \qquad f_S(s)=g_\Delta(\widetilde v_S(s)).
\]
The factor $s$ for a label accounts for the probability that
its clock is still pending. Indeed, the term for $i$ in the
difference of the two equations \eqref{at:flow} is
\[
 \frac{\epsilon f_S(s)-(\widetilde v_{S^+}(s)-v_{S^+}(s))}{s}.
\]
Multiplying by $s$ and differentiating the product cancels the
second term. For a stream change, splitting the new stream integral
into the original integral and $\epsilon f_S(s)$ gives the same
contribution $f_S(s)$ to $D_S'(s)$.

Write $p_S=v_{S^+}$ and $\widetilde p_S=\widetilde v_{S^+}$ for
the prices before the trial. For a family of prices $p$, put
\[
 (L_p D)_S(s)=\nu((0,p_S(s)])D_S(s)
 +\frac1s\sum_{k\in S}\PP(X_k\le p_{S-k}(s))D_{S-k}(s).
\]
The operator $L_p$ counts continuations after rejection under
prices $p$. A stream rejection leaves $S$ unchanged, while rejection
of label $k$ takes us to $S-k$. We can bound the change in the
maximum at each decision using the two rejection indicators.
For rejection values $u,w$,
\[
 \ind_{\{x\le w\}}(u-w)
 \le \max(x,u)-\max(x,w)
 \le \ind_{\{x\le u\}}(u-w).
\]
Apply these inequalities to the remaining terms of \eqref{at:flow},
writing $\pos{x-w}=\max(x,w)-w$ for the stream. This gives
\[
 f_S+(L_pD)_S
 \le D_S'+(\gamma+|S|/s)D_S
 \le f_S+(L_{\widetilde p}D)_S .
\]

The lower differential inequality says that the change $f$
can be integrated until the old rule stops. To see this
probabilistically, start with time $s$ left and labels $S$
pending, and use the original stream and prices $p$. Denote
by $Q_S(s)$ the expected integral up to stopping of $f_T(u)$,
where $T$ is the subset of $S$ still pending at remaining
time $u$. With probability
$k_S(s,u)=(u/s)^{|S|}e^{-\gamma(s-u)}$ there is no arrival
in the first $s-u$ units of time. Hence, by conditioning on
the first arrival,
\[
 Q_S(s)=\int_0^s k_S(s,u)\bigl[f_S(u)+(L_pQ)_S(u)\bigr]\,du .
\]
The first term integrates up to that arrival. The second continues
only on rejection, with arrival rates $\gamma$ for the stream and
$1/u$ for each label. Since $\partial_u k_S=(\gamma+|S|/u)k_S$,
the lower differential inequality bounds the derivative of
$k_S(s,u)D_S(u)$ from below. For fixed $\epsilon>0$, $D$ is
bounded. The factor $u^{|S|}$ cancels the possible singularity
of each label term and makes the boundary term at zero vanish
when $S\ne\varnothing$. For $S=\varnothing$, either $a(u)=u$ or
both values with no labels are $O(u)$. Integration thus gives
\[
 D_S(s)\ge\int_0^s k_S(s,u)\bigl[f_S(u)+(L_pD)_S(u)\bigr]\,du .
\]

We show $Q_S\le D_S$ by induction on $|S|$. In the difference of
the integral bounds the label terms are nonpositive by induction.
The remaining term involves $Q_S-D_S$ itself, since a stream
rejection leaves $S$ unchanged. Its coefficient has integral
strictly below one. Indeed, $M_S=\sup_{0<s\le1}\pos{Q_S(s)-D_S(s)}$
satisfies
\[
 M_S\le M_S\sup_{0<s\le1}\int_0^s e^{-\gamma(s-u)}\gamma\,du
      =(1-e^{-\gamma})M_S .
\]
Hence $M_S=0$. The upper inequality similarly gives $D_S\le
\widetilde Q_S$, where $\widetilde Q$ uses $\widetilde p$ with
the same $f$ and sampling law. At $s=1$ with all other labels
pending these are exactly \eqref{at:trialbounds}.

\emph{Passing to the limit.}
Truncate both games as in \eqref{at:cut}, retaining the tested label
if there is one. Both sets of prices converge uniformly. At any
sequence of nonnegative prices converging to $w$, the truncated
gains converge to $g_\Delta(w)$ by dominated convergence, since
the rounded positive parts are bounded by $x$ and $\rho$ has
finite first moment.

We also need convergence of the two survival indicators on the
original observations. On each $[0,t]$, $t<1$, only finitely many
offers can beat $J(1-t)$, and almost surely all are eventually
retained. None ties either price. Indeed, strict decrease of a
price with the trial time uses only the game setting that price,
while independence of the trial clock uses only the sampling law.
The argument holds with a label withheld, since we simply keep
that label pending at every earlier offer. Thus the decisions on
these finitely many offers eventually agree with the corresponding
untruncated decisions. The bound $C_\rho$ on both integrands now
gives \eqref{at:trialbounds} by bounded convergence.

In particular $|\widetilde V-V|\le\epsilon C_\rho$. Applying this
comparison to every continuation game gives the same bound on
the change of any price. A label change has no effect after its
clock, and on a horizon of length $s$ a stream change has measure
$s\epsilon\Delta$ in relative time. As $\epsilon\downarrow0$ the
finite-candidate argument just given therefore yields
$\widetilde H_i(t)\to H_i(t)$ almost surely for each $t<1$.
By bounded convergence both bounds tend to
$\E\int_0^1 H_i(t)g_\Delta(W_i(t))\,dt=\int A_i\,d\Delta$.

\emph{Benchmark.}
Conditioning on the rivals of a label gives the exact difference
$\epsilon\int\E\pos{x-M_{-i}}\,\Delta(dx)$. For the stream, write
$F(z)=\PP(M\le z)$ and take $B$ large enough to bound both games.
The Poisson void probability gives
$\widetilde F(z)=F(z)\exp(-\epsilon\Delta((z,\infty)))$ for $z>0$.
Writing $m=\sigma((0,\infty))$, we have
$|\partial_\epsilon\widetilde F(z)|\le m e^m$ for
$0\le\epsilon\le1$. We may therefore differentiate
$J+\int_0^B(1-\widetilde F(z))\,dz$ at zero, obtaining
\[
 \int_0^B F(z)\Delta((z,\infty))\,dz
   =\int \E\pos{x-M}\,\Delta(dx).
\]
The equality follows by integrating $\ind_{\{M\le z<x\}}$
first in $z$.
\end{proof}

In the extremal game, Lemma~\ref{at:variation} now lets us minimize
$G_i$ using the original prices. At a positive support point, comparison
of the one-sided slopes gives the selection identity we call
\emph{calibration}.

\begin{lemma}[Minimization over offer laws and calibration]\label{lem:cal}
In an extremal game with $J>0$, for each label $i$ and all $x\ge0$,
\begin{equation}\label{at:priors}
 G_i(x)\ge g_i^{\min}=\int G_i\,d\mathcal P_i,\qquad
 G_i(x)=g_i^{\min}\quad (x\in\supp\mathcal P_i).
\end{equation}
The minimum $g_i^{\min}$ is nonpositive, with equality if
$0\in\supp\mathcal P_i$.
For the stream, $G_0\ge0$ with equality on the positive support of
$\nu$. At every positive support point $x$ of the indicated source,
\begin{equation}\label{at:cal}
       R_i(x)=c\,\PP(M_{-i}<x)=c\,\PP(M_{-i}\le x).
\end{equation}
The maximum is positive and unique almost surely. For each source
and each measurable set of amounts, the probability of selecting
an offer from that source in the set is $c$ times the probability
that the winning offer comes from that source and lies in the set.
In particular,
\begin{equation}\label{at:expiry}
                   \PP(\text{expiry})=\eta,\qquad \E\tau=c .
\end{equation}
\end{lemma}

For the stream we must distinguish the probability of taking
an inserted offer from the probability of taking an actual
stream point. We shall pass from one to the other by Poisson
insertion.
\begin{proof}[Proof of Lemma~\ref{lem:cal}]
Each variation in Lemma~\ref{at:variation} preserves boundedness
and finite expected counts above every positive cutoff. Thus
Proposition~\ref{at:universal} keeps $V-cP$ nonnegative, starting
from zero. For a label, testing with $\mathcal P'=\delta_x$ gives
$G_i(x)-\int G_i\,d\mathcal P_i\ge0$. This difference integrates
to zero against $\mathcal P_i$, hence vanishes on the support by
continuity. Since $G_i(0)=0$, this proves \eqref{at:priors} and
the assertions about $g_i^{\min}$.

Adding a point mass at any positive mark gives $G_0\ge0$, with
$G_0(0)=0$ directly. For a positive support point $x$ of $\nu$,
remove a fraction of the finite measure $\nu|_{(x/2,\infty)}$.
This gives $\int_{(x/2,\infty)} G_0\,d\nu\le0$, so $G_0$ vanishes
almost everywhere there and hence at $x$ by continuity.

\emph{Varying the amount.}
At a positive minimizer $x$ of $G_i$, the player's gain
has derivative $R_i(x)$. The prophet's gain might have
a corner here if the rival maximum has an atom at $x$.
But such a corner would point the wrong way for a minimum
of the \emph{difference}.

Indeed, the prophet's right and left difference quotients
before taking expectations are bounded by one and tend to
$\ind_{\{M_{-i}\le x\}}$ and $\ind_{\{M_{-i}<x\}}$,
respectively. Since the right derivative of $G_i$ is
nonnegative and the left derivative nonpositive,
\[
    c\,\PP(M_{-i}\le x)\le R_i(x)\le c\,\PP(M_{-i}<x).
\]
The outer probabilities are ordered the other way, so we
have equality throughout. Thus the player takes each positive
offer a fixed fraction $c$ as often as it wins, as claimed in
\eqref{at:cal}. The rival maximum has no atom at $x$, even when
the source itself has no atom there.

For labels we may now condition on each realized amount. For
the stream we use the Poisson insertion identity (the Mecke
formula, also used in Lemma~\ref{lem:insert}). Sum a nonnegative
measurable function of a point and the configuration left after
its removal over all stream points. The expected sum equals the
integral against $dt\,\nu(dx)$ of the expected function for a
trial $(t,x)$ and the unchanged configuration. Indeed, restrict
the sum to a band $E$ of finite measure. Condition on the
independent configuration outside $E$ and on the Poisson count
$N_E$ inside. Given the count, the points are independent and
identically distributed. For $k\ge1$ the $k$ choices of a
point give $k\PP(N_E=k)=\nu(E)\PP(N_E=k-1)$. Sum over disjoint
bands covering the positive amounts. Applying the identity to
ties and using the same conditioning for labels excludes all
positive ties at the maximum.

At zero, $G_0$ also has a minimum. Since $W_0(t)\ge J(1-t)>0$
for $t<1$, bounded convergence in \eqref{at:A} gives $A_0'(0+)=0$.
Thus $0\le G_0'(0+)=-c\,\PP(M=0)$, so $M>0$ almost surely.

\emph{From trials to the stopping rule.}
Integrate \eqref{at:cal} over any measurable set of positive
amounts against the law or intensity of the source. By independence
of the arrival times and the insertion identity, the two sides now
refer to actual offers. The probability of selecting an offer in
the set from that source is $c$ times the probability that the
winner belongs to the same set and source. The identity extends
to zero since the maximum is positive and the rejection price is
at least $Js>0$ with $s>0$ left.

There is exactly one winner almost surely. Summing over the sources
therefore gives selection probability $c$, hence expiry probability
$\eta$. Weighting by the amount gives $\E Y=c\,\E M$. Substituting
into $\E Y+J\E\tau=c(\E M+J)$ yields $\E\tau=c$ because $J>0$.
\end{proof}

Writing $f_i(x)=\PP(M_{-i}<x)$ for the strict winning
probability, we have at each positive support point
\begin{equation}\label{eq:cal-intro}
                 R_i(x)=c f_i(x).
\end{equation}
Conditional on selection the amount and its source therefore have
the joint law of the maximum and its source. The player also earns
on average the fraction $c$ of the running reward.

For a stream prize, or a prize on a label whose support contains
zero, the minimum in the gain comparison is zero. At a positive
support point $x$ with $f_i(x)>0$ we may then divide the expected
gain by the probability of selection. Both are $c$ times the
prophet's, so the player's mean gain on accepting $x$ equals the
prophet's mean margin when $x$ wins.

\begin{remark}\label{rem:moveamount}
We will also use \eqref{at:trialbounds} for finite changes.
Replacing the entire law of one label gives
\[
        \widetilde V-V\ge\int A_i\,d(\mathcal P'-\mathcal P_i),
\]
since $\widetilde W_i=W_i$ and we may take $\epsilon=1$.
For a stream addition $\epsilon\sigma$, the same comparison gives
$0\le\widetilde V-V\le\epsilon\int x\,\sigma(dx)$. Thus the value
is Lipschitz along an interpolation of the stream intensity.
\end{remark}

\section{A distinguished offer with a separated minimum}\label{at:structure}

A label bounded away from zero would give us a way to separate
the prizes in the game of Proposition~\ref{at:compactprop}. Any
smaller prize could benefit the player near expiry but could
never win. Equality of gains would then exclude it from a rival
that can pay zero. To find such a label it suffices to bound the
maximum away from zero, by independence and finiteness of the
expected count above each positive level.

Small offers give a way of testing this possibility. The
prophet values one whenever all its rivals are smaller.
The player can take it only very near expiry, since earlier
even the running reward for waiting is worth more.
Lemma~\ref{lem:cal} compares these probabilities even in a
game with infinitely many offers in every time interval.

\subsection{Selection near expiry and summability}

Positive maximum almost surely is still short of a uniform
lower bound. To understand small offers we shall need to
discard all but finitely many labels with a small error in
the \emph{sum} of the remaining means. The count estimate
\eqref{at:rough} controls only the logarithm of the count
and does not by itself imply this. Calibration improves it.

A small offer $x$ can be taken only near expiry, since waiting
earns $Js$ with $s$ units left. Paths that expire give a lower
bound on the probability that the player is still active when
the price falls below $x$. By calibration, at a support point this
also bounds from below the chance that \emph{all} rivals fall
below $x$. Independence will then give an upper bound on the
expected number of large rivals.

\begin{lemma}[Selection probabilities and the sum of the means]\label{at:delete}
In an extremal game with $J>0$, we have $R_i(x)\ge R_0(x)>0$
for all $x>0$. For every label with $\PP(X_i>0)>0$,
\begin{equation}\label{at:strict}
          \operatorname{ess\,sup}X_i<v_{-i}(1),
\end{equation}
where $v_{-i}(s)$ is the continuation value with all labels
except $i$ pending and $s$ units of time left.
For the extremal game of Proposition~\ref{at:compactprop}, in addition,
\begin{equation}\label{at:summable}
       \sum_i\E X_i+\int x\,\nu(dx)=\int_0^B \bar\mu(x)\,dx<\infty .
\end{equation}
\end{lemma}

\begin{proof}
Without conditioning on survival, the expected number of offers
above $z$ after time $1-s$ is $s\bar\mu(z)$. Bounding the future
maximum by $z$ plus $B$ times this count gives
\[
              \E W_0(1-s)\le Js+z+B s \bar\mu(z)
\]
for each $z>0$. Every path that expires reaches the trial.
On such a path the player either takes $x$ or has rejection
price at least $x$. Since expiry has probability $\eta$ by
\eqref{at:expiry}, we obtain
\[
 x\eta\le x\PP(\text{take the stream trial at }1-s)+\E W_0(1-s).
\]
With $z=\eta x/4$ and $s<\eta x/[4(J+B \bar\mu(z))]$, the
last term is at most $x\eta/2$, so the player takes the
trial with probability at least $\eta/2$.
Integrating over these times gives
\begin{equation}\label{at:eligible}
 R_i(x)\ge R_0(x)\ge\frac{\eta}{2}
     \min\left(1,\frac{\eta x}{4(J+B \bar\mu(\eta x/4))}\right)>0 .
\end{equation}
Since $A_0(0)=0$ and $A_0'=R_0$ on $(0,\infty)$, the mean value
theorem gives $A_0(x)>0$ for $x>0$.

Each label $i$ with a positive chance of success therefore has
positive probability of selection. Withholding such a label
strictly increases the mean time spent playing. Indeed, write
$U_i$ for its clock and $\tau_i$ for the stopping time when it
is withheld, with $\tau_i=1$ on expiry. Thus
$H_i(t)=\ind_{\{\tau_i\ge t\}}$. Withholding $i$ can only enlarge
the pending set at each common offer, so $\tau_i\ge\tau$.

On paths where $i$ is selected, the rule with $i$ withheld is
still active at $U_i$, and almost surely no other clock rings
there. Until $(1+U_i)/2$ only finitely many offers can beat the
running reward for waiting to expiry. Thus $\tau_i>U_i$ on
these paths almost surely, giving $\E\tau_i>\E\tau=c$.

For $0<t<1$, the pending set $S$ after a trial of $i$ excludes
$i$. Adding the other labels back and then increasing the remaining
time gives
\[
 W_i(t)=v_S(1-t)\le v_{-i}(1-t)<v_{-i}(1),
\]
where the strict inequality is Lemma~\ref{lem:slope}. Thus, for
$x\ge v_{-i}(1)$,
$R_i(x)=\E\int_0^1 H_i(t)\,dt=\E\tau_i>c$.
This contradicts calibration at any positive support point in this
range. The upper support endpoint is itself such a point if it lies
in the range, proving \eqref{at:strict}.

To prove summability in the game of Proposition~\ref{at:compactprop},
we convert the lower bound on $R_0(x)$ into an upper bound on
$\bar\mu(x)$. The level $x$ need not be a support point. Instead
take any support point $y>x$ of any source $i$. Monotonicity and
calibration give
\[
 R_0(x)\le R_i(y)=c\,\PP(M_{-i}<y)
          \le c\exp\bigl(1-\mu([y,\infty))\bigr).
\]
Indeed, every rival must be strictly below $y$. For the stream use
the Poisson void probability on $[y,\infty)$, and for a rival label
use $1-u\le e^{-u}$ with $u=\PP(X_k\ge y)$. Omitting one label
reduces the expected count by at most one.

The union of the positive supports of the sources carries all of
$\mu$. If there are supported levels above $x$, take the least one
or a sequence decreasing to their infimum if there is no least one.
The closed tails at these levels exhaust $(x,\infty)$ up to a
$\mu$-null set. For $0<x\le1$, using $J\le c$, $B=c$ and $c<1$
in \eqref{at:eligible} gives
\[
 R_0(x)\ge\frac{\eta^2 x}{8(1+\bar\mu(\eta x/4))}.
\]
Taking logarithms in the closed-tail bound and passing to the
limit therefore gives
\[
 \bar\mu(x)\le 1+\log(8/\eta^2)+\log(1/x)+\log(1+\bar\mu(\eta x/4)).
\]
For an empty tail the inequality is automatic. Now even
the rough estimate \eqref{at:rough} suffices \emph{inside}
the logarithm. It gives
$\bar\mu(x)=O(1+\log^2(1/x))$, integrable at zero.
Hence \eqref{at:summable} follows by Tonelli's theorem,
with the same integral for any larger choice of $B$.
\end{proof}

\subsection{The cost of small offers}

In the game of Proposition~\ref{at:compactprop}, suppose the
maximum takes arbitrarily small values. Consider
turning every offer at most $b$ into zero, for some small $b$,
then paying $b$ instead on the low outcomes of just one label.
This guarantees the prophet at least $b$ without changing
any larger maximum. To test whether the resulting ratio
would be smaller, we must compare the cost to the player
of removing many small offers with the benefit of introducing
that single alternative. Both quantities tend to zero, so
we need their leading terms.

An offer $y$ can be accepted only in the last $y/J$ units
of time, since the player can always wait. At first sight
the contributions of the stream and the individual labels
to the price on this interval should be comparable. Both
have expected remaining totals proportional to the time
left. But the player knows \emph{which} labels remain.
Any fixed few are usually gone, and the rest together
have small expected total by \eqref{at:summable}. The
stream is still to come at its original rate. This explains
why the coefficient of remaining time in the typical price is
\[
 K_0=J+\int x\,\nu(dx)>0 .
\]
We shall prove that the price with $s$ units left is
$sK_0+o(s)$ in probability, uniformly for the trials below.

At price $sK_0$ the acceptance interval has length $y/K_0$,
and the integral of $(y-sK_0)_+$ over it is $y^2/(2K_0)$.
To first order we should multiply both by the probability of
reaching expiry with $i$ withheld, $\alpha_i=\E H_i(1)$.
Here $\alpha_i\ge\eta$ and $\alpha_0=\eta$. When restoring small
offers one source at a time by Remark~\ref{rem:moveamount}
and Lemma~\ref{at:variation}, we need these estimates to hold
throughout with the original $K_0$ and $\alpha_i$.

\begin{lemma}[Uniform estimate at small amounts]\label{at:small}
Let $b\downarrow0$. Keep the restriction of each label's law to
$(b,\infty)$ fixed and allow its remaining mass to be distributed
arbitrarily on $[0,b]$.
Assume that a single function $\omega(b)\to0$ bounds
$\sum_i \E[X_i^{\rm new}\ind_{\{X_i^{\rm new}\le b\}}]$ for
every allowed change. The stream at or below $b$ may
also be thinned by any mark-dependent factor. Uniformly over these
changes, all sources $i$, and $0<y\le b$,
\begin{equation}\label{at:smallA}
 R_i^{\rm new}(y)=\left(\frac{\alpha_i}{K_0}+o(1)\right)y,\qquad
 A_i^{\rm new}(y)=\left(\frac{\alpha_i}{2K_0}+o(1)\right)y^2 .
\end{equation}
The constants $\alpha_i$ and $K_0$ are from the unchanged game.
\end{lemma}

\begin{proof}
We first estimate the price without conditioning on survival.
For each fixed $\epsilon>0$ we show
\begin{equation}\label{at:localvalue}
 \sup_{\rm changes}\ \sup_i\ \sup_{0<s\le b/J}
 \PP\!\left(\left|W_i^{\rm new}(1-s)/s-K_0\right|>\epsilon\right)
 \longrightarrow0 .
\end{equation}
For a lower bound the player can ignore all labels and use just
the stream above a fixed $h>0$. Write $q(s)$ for the value with
this stream and no labels. The running reward plus the expected
sum of all future marks gives $0\le q(s)\le sK_0$. By \eqref{at:flow},
\[
 q'(s)=J+\int_{(h,\infty)}\pos{x-q(s)}\,\nu(dx)
      \longrightarrow J+\int_{(h,\infty)}x\,\nu(dx)
      \qquad(s\downarrow0).
\]
By the mean value theorem $q(s)/s$ has the same limit. Choose $h$
so that the omitted stream mean is below $\epsilon/4$, using
\eqref{at:summable}. For sufficiently small $b<h$, every changed
game retains this stream, so $W_i^{\rm new}(1-s)\ge q(s)\ge
s(K_0-\epsilon/2)$ throughout $0<s\le b/J$.

For the upper bound we may add all pending label means to $sK_0$.
Their sum need not be small compared with $s$ in expectation.
Instead, fix $\delta>0$ and choose $k$ so large that
\[
 \sum_{j\le k}\E\min(X_j,1/(k+1))+\sum_{j>k}\E X_j\le\delta,
\]
which is possible by \eqref{at:summable} and dominated convergence.
The changes increase this sum by at most $\omega(b)$. Give each
label its summand under the changed law as weight and add
$s\epsilon/2$ to the weight of each of the first $k$ labels.
If one of these labels is pending, the total pending weight is
already at least $s\epsilon/2$. Otherwise the weight covers all
pending means. Thus the upper deviation in \eqref{at:localvalue}
requires pending weight at least $s\epsilon/2$. Each label is
pending with probability $s$ before we omit the trial label,
so Markov's inequality bounds the probability by
\[
 sk+\frac{2(\delta+\omega(b))}{\epsilon}
 \ \le\ bk/J+\frac{2(\delta+\omega(b))}{\epsilon}.
\]
Omitting any one label can only decrease these bounds. With
$\epsilon$ fixed, first send $b\downarrow0$, then $\delta\downarrow0$.

Next, we show in the same range that
\begin{equation}\label{at:localsurv}
                    \E H_i^{\rm new}(1-s)=\alpha_i+o(1).
\end{equation}
To prove uniformity, consider any sequence $b\downarrow0$ and
allow the changes, the withheld source $i$ and $s\in(0,b/J]$ to
vary along it. Fix $k$ and put $h=1/(k+1)$. Once $b<h$, truncating both
games at $h$ and the first $k$ labels gives identical laws.
By \eqref{at:cut} the error in either continuation value is at most
\[
             h+\sum_{j\le k}\E\min(X_j,h)+\sum_{j>k}\E X_j+\omega(b).
\]
Here we allow for small outcomes on the retained labels as well
as for the omitted labels. The last term covers all increases
in low label means. By dominated convergence and \eqref{at:summable}
we can make the bound arbitrarily small, uniformly over pending
sets and remaining times.

Uniform convergence of prices alone need not control decisions
all the way to expiry, where the lower bound $J(1-t)$ vanishes.
To compare survival, use the same truncated observations in both
games, with the full prices of each. Keep every label clock,
setting omitted label amounts to zero. This preserves the pending
sets at the retained offers. An omitted amount $x$ can affect
survival only at times $t$ with $x>J(1-t)$, an interval of length
at most $x/J$. For the first $k$ labels and the stream we omit
only $x\le h$, so $\min(x,h)/J$ bounds this length for each
omitted offer. Summing over labels and bounding the probability of
a stream point in this region by its expected count gives, in each
game, an error in survival probability at most
\[
   \frac1J\left(\sum_{j>k}\E X_j+
     \sum_{j\le k}\E\min(X_j,h)+\int\min(x,h)\,\nu(dx)+\omega(b)\right).
\]
This bound holds for every withheld source. The first three
terms use the original laws, since all increases in low label
means together cost at most $\omega(b)$ and the stream only thins.

For fixed $k,h$ the common observations contain only finitely
many positive offers almost surely. Fix one such offer. Its gap
from the original price is nonzero almost surely for every choice
of withheld source leaving it present, by countability and absence
of ties. We need the absolute gaps to be bounded away from zero
even when the withheld label varies. As its index tends to infinity,
the price tends to that with no label withheld. Indeed, withholding
a label beyond a finite truncation has no effect on the truncated
value, and \eqref{at:cut} is uniform. The limiting gap is also
nonzero, giving the required positive lower bound.

Consequently, along our sequence, almost surely all retained
decisions eventually agree for every withheld source. All retained
positive offers also precede $1-b/J$ eventually. On these
observations survival to $1-s$ in the changed game then agrees
with expiry in the original game. Bounded convergence gives a
vanishing difference of probabilities. In the bound for omitted
offers the remaining terms vanish as $k\to\infty$ and $h\downarrow0$
by dominated convergence and \eqref{at:summable}. This proves
\eqref{at:localsurv} uniformly, since any failure of uniformity
would give a sequence with the difference bounded away from zero.

For $0<y\le b$, the integrand in \eqref{at:R} vanishes unless $s\le y/J$.
Fix $0<\epsilon<K_0$. By \eqref{at:localvalue}, for each $s$ in
this interval, outside an event of uniformly vanishing probability,
\[
 \ind_{\{s<y/(K_0+\epsilon)\}}
 \le \ind_{\{W_i^{\rm new}(1-s)<y\}}
 \le \ind_{\{s<y/(K_0-\epsilon)\}} .
\]
Multiply by $H_i^{\rm new}(1-s)$ and integrate in expectation.
The exceptional events cost only $o(y)$, since the interval has
length $y/J$ and survival is an indicator. This avoids any
independence assumption between survival and the price. The
lower interval has length $y/(K_0+\epsilon)$ since $K_0\ge J$.
For the upper bound we may use the full length $y/(K_0-\epsilon)$
even if it exceeds $y/J$. Thus \eqref{at:localsurv} gives
\[
 \frac{\alpha_i}{K_0+\epsilon}-o(1)
 \le \frac{R_i^{\rm new}(y)}{y}
 \le \frac{\alpha_i}{K_0-\epsilon}+o(1).
\]
Let $\epsilon\downarrow0$ to obtain the first estimate in
\eqref{at:smallA}. By Cauchy's mean value theorem applied to
$A_i^{\rm new}(x)$ and $x^2$ on $[0,y]$, for some $0<z<y$,
\[
        \frac{A_i^{\rm new}(y)}{y^2}=\frac{R_i^{\rm new}(z)}{2z}.
\]
Uniformity of the first estimate gives the second.
\end{proof}

\subsection{Why the maximum has a positive floor}

Suppose the maximum can be arbitrarily small. Then every label
has zero in its support. At small positive support points $b$,
the last lemma gives $A_i(b)\sim bR_i(b)/2$. The prophet too
must gain about $b/2$ when the trial wins. This locates a lower
rival prize at which we can apply calibration again, this time
to learn how often the \emph{whole} maximum is small.

\begin{proposition}[A positive lower bound for the maximum]\label{at:floor}
The game of Proposition~\ref{at:compactprop} satisfies
$\operatorname{ess\,inf}M>0$.
\end{proposition}

\begin{proof}
Suppose $\operatorname{ess\,inf}M=0$. Write
\[
  p(x)=\PP(M\le x),\qquad m(x)=\E[M\ind_{\{M\le x\}}].
\]
Thus $p(x)>0$ for every $x>0$. We shall obtain incompatible
estimates on the law of $M$ conditional on $M\le b$. At sufficiently
small positive support levels $b$ they will give
\[
 \E[M\mid M\le b]>0.9998\,b,\qquad
 \PP(M\le 3b/4\mid M\le b)>0.006 .
\]
Indeed, the second inequality would put the conditional mean
more than $0.0015\,b$ below $b$.

To see why the conditional mean should be close to $b$,
remove all offers of at most $b$. There are two ways to
restore the prophet's earnings on $\{M\le b\}$. Putting
back the original offers should increase the player's
value by about $c\,m(b)/2$, by the small-offer estimate
and calibration. Paying $b$ instead on the low outcomes
of one suitably chosen label should give about $c\,bp(b)/2$.
The difference covers only half of the required increase
$c[bp(b)-m(b)]$. Thus $bp(b)-m(b)$ must be small on the
scale of $bp(b)$. To obtain the opposite estimate, we will
use the best rival of a winning offer of $b$.

For a label $i$, put $F_i(x)=\PP(X_i\le x)$, and put $F_0(x)=1$
for the stream. For each source $i$ define
\[
 L_i(x)=\PP(M_{-i}\le x),\qquad w_i(x)=\alpha_i F_i(x).
\]
Independence gives $p(x)=F_i(x)L_i(x)$. Since $X_i\le M$, every
label must have zero in its support. Thus $G_i$ has minimum zero
for every source, and Lemma~\ref{lem:cal} gives
\[
 A_i(x)\ge c\,\E\pos{x-M_{-i}}
\]
for every source and $x>0$, with equality on its positive support.

The source we test may be the stream. To reproduce its expiry
factor $\eta$ on a label we need $k$ with $\alpha_k\le1.00001\eta$.
If there are finitely many labels, append a label paying zero.
Its independent clock can be ignored or simulated, so $V$ and $P$
are unchanged. The same holds for all continuation values, so
withholding it gives $\alpha_k=\eta$. The extra label leaves
the count function and maximum unchanged. We use it only in
this proof.
For infinitely many labels, $\alpha_k\to\eta$ as $k\to\infty$.
Indeed, withholding a label preserves expiry on every path that
expires. On a path that stops, fix the accepted offer. For all
sufficiently large $k$ it is still present, and keeping $k$ pending
changes its price by a quantity tending to zero, by the uniform
truncation bound \eqref{at:cut}. The offer still strictly
beats its price, so the path cannot expire. Bounded convergence
proves the claim.

Only one label can acquire a larger low outcome than in the
original game. Thus the sum of the means of label outcomes
at most $b$ is bounded by $b+\sum_i\E[X_i\ind_{\{X_i\le b\}}]$,
which tends to zero by \eqref{at:summable}. Since $\alpha_i\ge\eta>0$,
Lemma~\ref{at:small} lets us take $b$ so small that throughout
these changes, including the original game,
\[
 \frac{K_0 R_i^{\rm new}(x)}{\alpha_i x},\quad
 \frac{2K_0 A_i^{\rm new}(x)}{\alpha_i x^2}
       \ \in [0.99999,1.00001]\qquad(0<x\le b).
\]
At a support point $x\in(0,b]$ of source $i$, multiplying
\eqref{at:cal} by $K_0 F_i(x)$ now gives
\begin{equation}\label{at:weight}
 0.99999\,w_i(x)x\le cK_0 p(x)\le 1.00001\,w_i(x)x .
\end{equation}

\emph{Restoring the low offers.}
Turn all label amounts at most $b$ into zeros and remove the stream
on $(0,b]$. Write $V_b$ for the resulting online value. We claim
\begin{equation}\label{at:restore}
             2(V-V_b)\ge 0.99997\,c\,m(b).
\end{equation}
The factor two comes from comparing the quadratic gain with
the linear selection probability. The preceding bounds give
\[
       2A_i^{\rm new}(x)\ge 0.99997\,x R_i(x)
                  \qquad(0\le x\le b),
\]
where $R_i$ is always from the original game, even during
restoration. This lets us add the contributions of different
sources using a single selection rule.

First restore the stream on a band $(h,b]$ of finite measure,
$0<h<b$, multiplying its intensity there by $t$ as $t$ increases
from zero to one. By \eqref{at:trialbounds} the value is Lipschitz
in $t$ with constant $\int_{(h,b]}x\,\nu(dx)$. Lemma~\ref{at:variation}
gives, for $t<1$, twice its right derivative as
\[
 2\int_{(h,b]} A_0^{\rm new}(x)\,\nu(dx)
 \ge 0.99997\int_{(h,b]}xR_0(x)\,\nu(dx).
\]
This constant lower bound also holds for twice the total increase,
by the mean value inequality for right derivatives.

Next restore the labels one by one. Changing a label law does not
affect the rejection price after that label arrives. Apply the
lower bound in \eqref{at:trialbounds} with $\epsilon=1$.
Since $A_i^{\rm new}(0)=0$, twice the increase on
restoring label $i$ is at least
\[
  2\int_{[0,b]} A_i^{\rm new}(x)\,\mathcal P_i(dx)
  \ge 0.99997\int_{[0,b]} xR_i(x)\,\mathcal P_i(dx),
\]
with $A_i^{\rm new}$ evaluated just before this restoration.
Restore the first $n$ labels (all of them if fewer) and take
$h=1/(n+1)$ as $n\to\infty$. The restored and original games
agree on the truncation with cutoff $h$ and the first $n$ labels.
By \eqref{at:cut} the error in either value is at most
$h+\sum_{i\le n}\E\min(X_i,h)+\sum_{i>n}\E X_i$, which tends
to zero by dominated convergence and \eqref{at:summable}.
On the right, monotone convergence gives the sum of the integrals
of $xR_i(x)$ up to $b$ against the original laws and intensity,
times $0.99997$. As in Lemma~\ref{lem:cal}, the sum before this
factor is $\E[Y\ind_{\{Y\le b\}}]=c\,m(b)$, proving \eqref{at:restore}.

\emph{Paying $b$ on one label.}
Start instead from the game of value $V_b$ and pay $b$ on
label $k$ whenever its original amount was at most $b$. The
maximum is now $\max(M,b)$, so the benchmark exceeds the original
$P$ by $bp(b)-m(b)$. Write $V_k$ for the new value. We need an
upper bound on the increase from $V_b$. Apply the lower bound in
\eqref{at:trialbounds} in reverse, moving the mass $F_k(b)$ back
from $b$ to zero. With $A_k^{\rm new}$ from the game of value
$V_k$, this gives
\[
  2K_0(V_k-V_b)\le 2K_0 F_k(b)A_k^{\rm new}(b)
                    \le 1.00001\,w_k(b)b^2 .
\]
By Proposition~\ref{at:universal} and extremality,
$V_k\ge V+c(bp(b)-m(b))$. Thus $V_k-V_b$ must cover both the
cost $V-V_b$ of restoration and $c$ times the prophet's additional
gain. For any source $i$ we can arrange $w_k(b)\le1.00001\,w_i(b)$.
Take $k=i$ for a label. For the stream, $w_0(b)=\eta$ and we
use the label found above. Combining with \eqref{at:restore}
gives, for every $i$,
\begin{equation}\label{at:comparelow}
  2cK_0 bp(b)\le 1.00003\bigl(cK_0 m(b)+w_i(b)b^2\bigr).
\end{equation}
Since $m(b)\le bp(b)$, this forces
$w_i(b)b^2\ge0.9999\,cK_0 bp(b)$ even for sources that do not
have $b$ in their support.

Now choose $b$ in the positive support of some source $j$.
Such levels are arbitrarily small since $M>0$ almost surely,
$p(x)>0$ for $x>0$, and the maximum is attained almost surely
at a support point. With $i=j$, \eqref{at:weight} bounds
$w_j(b)b$ above by $cK_0p(b)/0.99999$. Thus \eqref{at:comparelow}
implies
\begin{equation}\label{at:gap}
 m(b)\ge (2/1.00003-1/0.99999)\,bp(b)>0.9998\,bp(b).
\end{equation}

\emph{A rival at a lower level.}
To contradict \eqref{at:gap} we need a lower bound on $p(y)$
for some $y\le3b/4$. We first locate a rival support point there
using the gains of source $j$. Put $T=M_{-j}$ and $L=L_j$. At $b$
we have $A_j(b)=c\,\E\pos{b-T}$ and $R_j(b)=cL(b)$.
At $b/4$ we still have $A_j(b/4)\ge c\,\E\pos{b/4-T}$.
Dividing the small-offer bounds for these two gains by the bound
for $R_j(b)$ gives
\[
 \E\pos{b-T}\ge0.49\,bL(b),\qquad
 \E\pos{b/4-T}\le0.033\,bL(b).
\]
The first expectation is at most
$(b/4)L(b)+(3b/4)L(3b/4)$, and the second is at least
$(b/8)L(b/8)$. Hence
\[
 L(b/8)\le0.3L(b)<L(3b/4).
\]
In fact, we can choose a rival support point $y\in[b/8,3b/4]$
with $L(y)\ge0.05L(b)$. To see this, recall that for any
distribution function $L$ and $T$ of law $L$,
$\PP(L(T)\le r)\le r$ for $r\ge0$, even in the presence of atoms.
Indeed, the set of $t$ with $L(t)\le r$ is an initial
interval and, if nonempty, an increasing union of intervals
$(-\infty,t]$ of probability at most $r$.

Apply this with $r=0.3L(b)$. Since $L(3b/4)>r$, there is
positive probability that $T\le3b/4$ and $L(T)>r$. Any
such $T$ exceeds $b/8$ by the first inequality, and almost
surely is attained at a rival support point by local
finiteness. Fix such a $y$ and a rival source $i$ supporting it.

If $i$ is a label, independence factors $L$ as $F_i$ times the
distribution function of the remaining rivals. This second factor
is nondecreasing, so $F_i(y)\ge0.05F_i(b)$. This also holds for
the stream since $F_0=1$. Applying \eqref{at:weight} at $y$ and
the lower bound following \eqref{at:comparelow} at $b$, we obtain
\[
 cK_0 p(y)\ge0.99999\,w_i(y)y
 \ge 0.99999\cdot0.05\,w_i(b)b/8
 >0.006\,cK_0p(b).
\]
Since $y\le3b/4$, this is the promised lower tail estimate.
Indeed $bp(b)-m(b)\ge(b-y)p(y)>0.0015\,bp(b)$, contrary to
\eqref{at:gap}.
\end{proof}

\subsection{The distinguished label}

In a finite game a positive maximum almost surely requires at
least one offer that is positive almost surely. In the enlarged
class this inference could fail because of infinitely many small
offers. Proposition~\ref{at:floor} gives more. We can arrange that
the maximum is bounded away from zero, so some label must itself
be bounded away from zero. We must still separate that label
from all the other offers and ensure that its minimum occurs
with positive probability.

Call this label $D$. Its presence makes it costly for another
source to offer a small positive amount. The player can gain
something from that amount near expiry, whereas the prophet gets
nothing if the amount is below the minimum of $D$. The condition
on $G_i$ rules this out and even leaves a gap between that minimum
and the lowest positive amount of the other sources. Within this
gap we can replace the low values of $D$ by their conditional
mean. They win on precisely the same event. The player could
always have ignored the differences among
amounts in that interval, earning their conditional mean
on acceptance.

Choose the unit of reward so that $J=1$. This rescaling preserves
\eqref{at:strict} of Lemma~\ref{at:delete}. For each label that
can pay a positive amount the initial value without it exceeds
its essential supremum. Even its largest offer need not be taken
at the outset.

\filbreak
\begin{theorem}[Normalized extremal game]\label{thm:attain}
There exists a game with unit running reward rate, a finite expected
number $\mu((0,\infty))$ of positive offers, and all regular amounts
bounded by $V$, satisfying
\[
       V=cP,\qquad P=1+\E M,\qquad
       \E\tau=c,\qquad \PP(\text{expiry})=1-c .
\]
Exactly one label has an almost surely positive amount, which we
denote by $D$. Call the other labels and the stream \emph{ordinary},
and write $O$ for their maximum, zero in their absence.
There are numbers $0<d<a$ such that
\[
 \begin{gathered}
    q=\PP(O=0)\in(0,1),\qquad
    a=\inf\{\text{positive ordinary support levels}\},\\
    p=\PP(D=d)>0,\qquad
    \PP\bigl(D\in\{d\}\cup(a,V]\bigr)=1 .
 \end{gathered}
\]
We also use $D$ as the index of the distinguished offer, as in
$A_D$. The maximum is unique almost surely, the minimization and
selection identities of Lemma~\ref{lem:cal} hold, and every label
with positive success probability satisfies \eqref{at:strict}.
The minimum of $G_i$ is zero for every ordinary source. If finite
games with at most $n_0$ offers have ratios approaching the original
infimum, this extremal game can be chosen with at most $n_0$ labels
and no stream.
\end{theorem}

\begin{proof}[Proof of Theorem~\ref{thm:attain}]
Write $d_0=\operatorname{ess\,inf}M>0$ as in
Proposition~\ref{at:floor}. For each $0<x<d_0$, some individual
label must exceed $x$ almost surely. Indeed, for any $x>0$ the
stream has positive probability of no amount above $x$, and the
probabilities $r_i=\PP(X_i>x)$ have finite sum. If every $r_i<1$,
then $\prod_i(1-r_i)>0$, since $-\log(1-r_i)\le2r_i$ for
$r_i\le1/2$ and only finitely many $r_i$ exceed $1/2$. Independence
would then give $\PP(M\le x)>0$.

There are only finitely many $i$ with $\PP(X_i>d_0/2)=1$.
Among these choose $D$ with largest essential infimum. For any
$x>\operatorname{ess\,inf}D$, every label has positive probability
of paying at most $x$. The same product argument gives
$\PP(M\le x)>0$. Hence $d_0\le\operatorname{ess\,inf}D$, and
the reverse inequality follows from $D\le M$.

The other sources must pay strictly more than $d_0$ whenever
they succeed. Indeed, at a positive support point $x$ of any
such source, the rival maximum includes $D$. Lemma~\ref{lem:cal}
gives $G_i(x)=g_i^{\min}\le0$ for a label and $G_0(x)=0$ for the
stream. Combining with \eqref{at:eligible} gives
\[
            0<A_0(x)\le A_i(x)\le c\pos{x-d_0}.
\]
Thus $x>d_0$, and monotonicity of $A_0$ gives the uniform bound
$x\ge d_0+A_0(d_0)/c>d_0$. A second always-positive label would
force the same lower bound on $M$, contradicting the definition
of $d_0$.

The expected number of positive ordinary offers is therefore at
most $\bar\mu(d_0)<\infty$, and $D$ adds just one. The ordinary
labels' success probabilities are all below one and have finite
sum. As above, their failure probabilities have positive product.
The stream also has positive probability of no arrivals, so
independence gives $q>0$.

By Proposition~\ref{at:compactprop}, $J\ge1-c>0$. Scale all amounts
and the running reward rate by $1/J$. The benchmark scales by
the same factor. For the online value, first keep finitely many
labels and the full stream, which now has finite rate. Dividing
the rewards and continuation values by $J$ divides every term
of \eqref{at:flow} by $J$. Relabeling only permutes the pending
sets.

To see that the scaled functions are the new values, compare
the two solutions by induction on $|S|$. Once they agree on all
smaller sets, their difference $e_S$ satisfies
\[
 (s^{|S|}e_S(s))'=s^{|S|}Q_S(s),
\]
where $Q_S$ is the difference of the stream gains at the two
values. Since the gain is nonincreasing in the price, $e_S Q_S\le0$.
Thus $(s^{|S|}e_S(s))^2$ is nonincreasing. It tends to zero at
zero by boundedness for nonempty $S$, and for $S=\varnothing$
both solutions tend to zero. This proves equality. Letting the
finite lists increase to all labels gives the scaling of $V$ by
\eqref{at:cut}, since the error from omitted labels tends to zero.
Thus the game remains extremal, with unit rate and all amounts
bounded by the new online value $V$.

If $q=1$, only $D$ can pay a positive amount. Accept $D$ if its
clock rings after time $0.27$, and otherwise wait to expiry. In
the latter case the running reward is one. Averaging over the
clock gives
\[
 V\ge 0.27+\int_{0.27}^1(t+\E D)\,dt
   =0.73355+0.73\,\E D>0.723(1+\E D)=0.723P,
\]
contradicting Lemma~\ref{lem:half}. Thus without positive rivals
a single time cutoff would beat even the finite example of
Appendix~\ref{app:witness}. Hence $q<1$ and $a$ is defined.

\emph{Making the lower part of $D$ a single atom.}
In the scaled game the essential infimum of $D$ is $d_0/J$.
Applying the separation estimate again, now with $A_0$ in the
new units, gives
\[
 \operatorname{ess\,inf}D=\frac{d_0}{J}
 <\frac{d_0}{J}+\frac{A_0(d_0/J)}{c}\le a .
\]
Thus $\PP(D<a)>0$. Replace $D$ on $\{D\le a\}$ by the conditional
mean $d=\E[D\mid D\le a]$. We have $0<d<a$, and the new amount has
an atom of mass $\PP(D\le a)>0$ at $d$.

The prophet's gain $\E\pos{x-O}=qx$ is linear on $[0,a]$, since
$O$ is zero or at least $a$. Thus replacing the low amounts by
their mean leaves the benchmark unchanged. The player's gain at
a fixed price $w$ is convex in the amount. Jensen's inequality gives
\[
 \PP(D\le a)\pos{d-w}
    \le \E[\pos{D-w}\ind_{\{D\le a\}}].
\]
Hence the lower bound in \eqref{at:trialbounds} with $\epsilon=1$,
applied from the modified law back to the original, is nonnegative.
The replacement cannot raise $V$, so Proposition~\ref{at:universal}
forces equality. The distinguished offer now pays either its
minimum $d$, below the lowest positive rival $a$, or more than
$a$, almost surely.

Lemmas~\ref{lem:cal} and~\ref{at:delete} now apply
to the modified game. Each ordinary label has $\PP(X_i=0)\ge q>0$,
so \eqref{at:priors} gives $g_i^{\min}=G_i(0)=0$. For the stream,
$G_0\ge0$ and $G_0(0)=0$. It also vanishes on the positive
support of $\nu$, so its integral against $\nu$ is zero.
If the approximating games have at most
$n_0$ offers each, start with the corresponding game of
Proposition~\ref{at:compactprop}. The scaling, relabeling and
replacement preserve its bound of $n_0$ labels and its zero
stream measure.
\end{proof}

We must still show that the distinguished offer is constant
and that all positive rivals come from the stream. Only then
can we apply Proposition~\ref{thm:restricted} to the game itself.
Both questions are easier when $D$ often wins even at its minimum.
Its winning probability
there and the equivalent Poisson rate are
\begin{equation}\label{eq:q-intro}
 q=\PP(O=0),\qquad \lambda=-\log q,\qquad 0<q<1 .
\end{equation}

For an ordinary label $i$, write $p_i=\PP(X_i>0)$ for its success
probability, distinct from the mass $p$ at the distinguished minimum.
Independence gives
\[
       \lambda=\gamma+\sum_{i\ {\rm ordinary}} k_i,\qquad
       \gamma=\nu((0,\infty)),\quad k_i=-\log(1-p_i).
\]
We call $\lambda$ the \emph{ordinary log rate}. A Poisson stream
of positive marks at rate $\lambda$ has the same probability $q$ of no positive offer.
An individual label contributes $k_i\ge p_i$ to $\lambda$, with
strict inequality whenever $p_i>0$.

When $q$ is small, at least one ordinary offer is likely to
be positive. Then $D=d$ seldom wins. A rule trying to match
the prophet's choices can afford to accept $d$ only very
near the end. If this leaves enough time to obtain more
than $C$ of the benchmark, we can rule out such a small $q$.

\section{Winning probability and the percentile of an offer}
\label{sec:rank}

In Section~\ref{win:sec} we allow a longer interval for accepting
an amount more likely to win. A label could require too much
time if even its low percentiles often won. We therefore need
to limit the fraction of its law with high winning probability.

In the normalized extremal game of Theorem~\ref{thm:attain},
fix a positive support point $y$ of $X_i$. Its chance of beating
all rivals and its percentile in its own law are, respectively,
\[
           f=f_i(y)=\PP(M_{-i}<y), \qquad r=\PP(X_i<y).
\]
For arbitrary laws even the smallest value on a label can beat
almost every rival. In the extremal game there is just one
exception to the following restriction.

\begin{lemma}[Percentile bound]\label{lem:rank}
For each individual label $i$ and each positive support point $y$
of $X_i$, except for $y=d$ on the distinguished label,
\begin{equation}\label{lift:target}
       r\ \ge\ h(f),\qquad
       h(f)=f\max\left\{0.150,\frac{0.277}{1+1.085 f}\right\}.
\end{equation}
\end{lemma}

At $D=d$ we have $r=0$ and $f=q>0$, since the minimum wins
precisely when all ordinary sources fail. For the other amounts
we exploit the presence of a smaller positive rival. We defer the
possible limit point $y=a$ on the distinguished label to the end
of the proof.

Suppose $f>0$. We can concentrate all the small offers
on label $i$ without changing the law of the maximum.
Erase the rival offers in $(0,y)$. This matters to the
prophet only when $M_{-i}<y$, an event of probability $f$.
On that event the missing amount is the largest erased
offer. Giving $i$ that very amount would destroy independence.
Instead, let $i$ pay $\max(X_i,Z)$, where $Z$ is an independent
draw from the conditional law of $M_{-i}$ given $M_{-i}<y$.
When all rivals fall below $y$, this restores the conditional
law of the maximum. When some rival pays at least $y$, it
leaves the maximum unchanged.

For the player the two arrangements are quite different.
The erased offers were available at their own arrival
times. Their replacement is available only at the arrival
of $i$, and even then it helps only if $X_i<y$. This event
has probability $r$. Since the prophet's reward is unchanged,
extremality requires the replacement to be worth at least
what was lost. To make this a comparison of $r$ with $f$, keep
the raised label in place and restore the erased offers as well.
We have then improved on the original game in just one place,
on label $i$. Equivalently we have improved on a game with
the original benchmark by restoring all the small offers.
We shall bound the first improvement from above and the
second from below.

\subsection{Reaching an offer given what is still to come}

A trial is worth more when few valuable offers remain. But if
many offers have already passed, the player may well have taken
one of them. Thus we cannot multiply the mean gain at a trial
by the unconditional chance of reaching it. We will bound the
latter probability from below even after conditioning on the
entire set of pending labels.

Recall the experiment defining $H_i(t)$ in~\eqref{at:R}. We
withhold the arrival of $i$ while the rule treats $i$ as pending.
For $i=0$, we simply run the game. The rule \emph{reaches} the
trial at time $t$ if it has not stopped before $t$. By
Lemma~\ref{lem:cal} the actual game expires with probability
$\eta=1-c$.

\begin{lemma}[Conditional survival]\label{lem:survival}
Recall that $\alpha_i=\E H_i(1)$ is the expiry probability in
this experiment. Let $\mathcal S_{-i}(t)$ be the set of other labels
whose scheduled arrivals are after $t$, even if the game has already
stopped. For $i=0$, use all labels in forming this set.
At each fixed time $t$,
\[
 \PP(H_i(t)=1\mid \mathcal S_{-i}(t))
 \ \ge\ \alpha_i\ \ge\ \PP(\text{expiry in the actual game}).
\]
The last probability equals $\eta$ in the extremal game.
Both inequalities also hold in any bounded game with a finite
expected number of positive offers, unit running reward rate, and a fixed
nonnegative payment on expiry.
\end{lemma}
\begin{proof}
Allow a fixed payment $z\ge0$ on expiry throughout. Since the
player can always wait for this payment, only positive offers
can exceed the rejection price. Almost surely there are only
finitely many such offers, so if any qualifies there is a first one.

For $z=0$ the rejection price of Lemma~\ref{lem:slope} is
measurable in the pending indicators and time. To see this also
for $z>0$, subtract $z$ from every terminal payoff. Expiry now
pays zero and acceptance of $x$ pays $x-z$, in addition to the
accrued running reward. Before the deadline, waiting to expiry
strictly improves on taking a nonpositive amount. We can therefore
use $(x-z)_+$, keeping every label and its clock. If a rule used
the original amount at a transformed zero, the player could draw
it from that label's law conditional on $x\le z$. Discarded stream
points with $x\le z$ form an independent Poisson process and can
likewise be simulated. Conversely, the player can apply the
transformed rule to the original observations. Thus for every
pending set and remaining time the original rejection price is
$z$ plus the transformed price. The event of reaching a fixed
time is therefore measurable also in the withholding experiment.

Withholding a label can only postpone the stop. The rules agree
until its arrival. If the player rejects the label, it is
still pending in the withholding experiment, so the thresholds
there remain at least as high. This proves the second inequality.

For the first inequality fix $0<t<1$. Conditioning on the set
still to come tells us exactly which labels have already
appeared. The times of those earlier labels are independent
uniforms on $[0,t]$. We can therefore produce their entire
history by deleting some labels from a full run and compressing
the times of the rest by a factor $t$. We choose the deletions
independently of that run.

In detail, start with a complete run of the withholding
experiment. For each other label with arrival time $T$, draw
a fresh independent uniform $T'$ and give it the new time
\[
             \widehat T=\begin{cases}
                  tT,& T'\le t,\\
                  T',& T'>t .
             \end{cases}
\]
These times are again independent uniforms. The second copy alone
determines which labels are pending at $t$. Keep the amounts of
the first copy. Compress its stream times by the factor $t$ and
retain each point independently with probability $t$ to recover
the correct intensity up to $t$. Withhold $i$ as before.

On expiry in the first run every offer in it was rejected.
Every offer before $t$ in the new run is one of these, presented
with at least as much time left and with every originally pending
label still pending. With extra time we can dilate the old rule,
thinning the stream to its old expected count. This preserves
the expiry payment and can only increase the running reward.
Extra labels can be ignored. Hence the rejection price can only
have increased, and expiry in the first run implies survival to $t$ in the new
one. Since the first run is independent of any event $A$ determined
by the new pending set, we have
\[
 \PP(A\cap\{H_i(t)=1\})\ge \PP(A)\,\alpha_i .
\]
This proves the conditional bound even when individual pending
sets have probability zero. At $t=0$ survival is certain.
At $t=1$ the other labels have almost surely all arrived, so the
first inequality is an equality.
\end{proof}

At fixed $t$, the pending set determines $W_i(t)$. Multiplying
the conditional bound by the indicator of eligibility
$\ind_{\{W_i(t)<x\}}$ and integrating gives
\begin{equation}\label{lift:survival}
 R_i(x)\ge \alpha_i\int_0^1\PP(W_i(t)<x)\,dt .
\end{equation}
The same argument works for any nonnegative weight determined by
the pending set and $t$.

\subsection{A comparison that pays for erased offers}

To bound the cost of erasing many offers at once, reverse the
operation. Start with an \emph{old game}. To form the \emph{restored
game}, turn some zero outcomes on individual labels into positive
amounts, independently across labels. Keep every label clock and
every previously positive amount unchanged. We may also add an
independent stream. Both games have unit running reward rate, bounded
amounts, and a finite expected number of positive offers. We omit
zero stream marks, which can be simulated independently.

Let $\sigma_j$ be the measure of the restored amounts on label $j$,
so its total mass is the probability of a change on that label.
Use $j=0$ for the added stream, with $\sigma_0$ its mark measure.
Write $W_j^{\rm restored}(t)$ for the rejection price at a trial
from source $j$ at time $t$ in the restored game. A label trial
removes label $j$, and a stream trial leaves all pending labels in
place. Evaluate the price on the given schedule of clocks even
after play has stopped. Define
\[
 T_{\rm add}=\sum_j\int \sigma_j(dx)\int_0^1
                  \E\pos{x-W_j^{\rm restored}(t)}\,dt .
\]
Thus $T_{\rm add}$ sums the expected gains from all restored offers,
\emph{without} requiring the player to reach them. In the next
lemma we recover a fraction of that sum by using the gain
$(x-W_j^{\rm restored}(t))_+$ as the weight.

\begin{lemma}[Restoring offers]\label{lift:restore}
Let $M_{\rm old}$ be the regular maximum in the old game and
$V_{\rm restored}$ the online value in the restored game. Then
\[
                V_{\rm restored}\ge c(1+\E M_{\rm old})+\eta T_{\rm add} .
\]
\end{lemma}
\begin{proof}
First suppose there are finitely many labels. To use
Lemma~\ref{lem:survival} we would like the old game to
expire with probability at least $\eta$. There is no reason
for this to be so. Give the player $z$ on expiry instead,
and denote the new expiry probability by $\alpha$. Restoring
the offers then earns at least $\alpha T_{\rm add}$, while
withdrawing the expiry payment costs $\alpha z$ along the
same rule. Taking $z=T_{\rm add}$ eliminates the unknown
probability, whatever effect the payment has on behavior.

To evaluate the game with this payment, subtract $z\ge0$ from
the terminal payoff. As in Lemma~\ref{lem:survival}, this replaces
each old amount $x$ by $(x-z)_+$, with the same running reward
and zero payment on expiry. Let $U$ be the shifted value and use
the optimal threshold rule in defining $\alpha$. The shifted
maximum is $(M_{\rm old}-z)_+$, so Proposition~\ref{at:universal}
gives, with $\eta=1-c$,
\begin{equation}\label{lift:paid}
 U+z\ge z+c\bigl(1+\E\pos{M_{\rm old}-z}\bigr)
           \ge c(1+\E M_{\rm old})+\eta z .
\end{equation}

We compare the restored game with the game paying $z$ on
expiry, following the latter's rule up to its stopping time.
On this part of the path the restored game has the benefit
of each additional offer. Against their gains we must count
the payment $z$ if the path runs to expiry.

For the comparison by continuation equations, approximate
the payment by a running reward concentrated near expiry. With $s$ units
left and labels $S$ pending, write $u_S(s)$ and $v_S(s)$ for
the shifted and restored values, respectively. Put
\[
 b_n(s)=z\bigl(1-(1-s)^{n+1}\bigr),\qquad
 L_S(s)=u_S(s)+b_n(s)-v_S(s).
\]
Thus $L_S(1)$ at the initial state equals
$U+z-V_{\rm restored}$, and $L_\varnothing(0)=0$.
In elapsed time $t=1-s$ the rate $b_n'(s)=z(n+1)t^n$
integrates to $z$ over the full horizon and to a vanishing
amount up to any fixed earlier stop.

Compare the gains in~\eqref{at:flow} at a single source $j$.
Let $\mu_j,\mu'_j,\mu''_j$ be its label law or stream measure
in the old, shifted and restored games, respectively. For $w\ge0$,
\[
 g_{\mu'_j}(w)=g_{\mu_j}(w+z),\qquad
 g_{\mu''_j}(w)=g_{\mu_j}(w)+g_{\sigma_j}(w).
\]
Indeed, zero amounts contribute nothing to the gain. At a trial
from $j$ let $T$ be the set left after rejection, $S-j$ for
a label and $S$ for the stream. Write $u=u_T(s)$ and $v=v_T(s)$,
and suppress the index $j$ on the measures.

We want the comparison to depend on the decision of the
\emph{shifted} rule. The tangent inequality
\[
 g_\rho(a)-g_\rho(b)\le \rho((a,\infty))(b-a)
\]
does just this, since its coefficient counts the amounts
accepted at price $a$. It follows by integrating the difference
of the two positive parts separately above and below $a$.
For $v\ge z$, apply it to $\mu'$ at $u$ and $v-z$ to obtain
\[
 g_{\mu'}(u)-g_\mu(v)\le \mu'((u,\infty))(v-u-z).
\]
For $v<z$ we must compare through the price $z$. Applying the
tangent inequality at the two ends of the price interval gives
\[
 u\mu'((u,\infty))\le g_\mu(z)-g_\mu(u+z)
                         \le u\mu((z,\infty)).
\]
Since $u\ge s>0$, we have $\mu'((u,\infty))\le\mu((z,\infty))$.
Adding $g_\mu(z)-g_\mu(v)\le\mu((z,\infty))(v-z)$ to the bound
on $g_{\mu'}(u)-g_\mu(z)$ gives the same comparison as before.

Now $v-u-z\le-L_T(s)$ since $b_n(s)\le z$. Thus
\[
 g_{\mu'}(u)-g_{\mu''}(v)+\mu'([0,\infty))L_T(s)
 \le \mu'([0,u])L_T(s)-g_{\sigma_j}(v).
\]
Only the rejected amounts carry the difference $L_T$ forward.
Write $\gamma$ for the shifted stream rate, $r_0=1$ and
$r_j=1/s$ for $j\in S$. Subtracting the two equations
\eqref{at:flow} and using this inequality at each source yields
\[
 L'_S(s)+(\gamma+|S|/s)L_S(s)
 \le b_n'(s)+\sum_{j\in S\cup\{0\}}r_j
 \left[\mu'_j([0,u_T(s)])L_T(s)-g_{\sigma_j}(v_T(s))\right].
\]
Starting with $s_0$ time left, the probability of no arrival before
remaining time $s$ is $e^{-\gamma(s_0-s)}(s/s_0)^{|S|}$. This is
also the integrating factor on the left. Multiply by it and
integrate from $0$ to $s_0$. The left side gives $L_S(s_0)$,
since the factor vanishes at zero unless $S=\varnothing$, when
$L_\varnothing(0)=0$. On the right the factor turns the arrival
rates into first-arrival densities.

To cancel the negative terms, add to $L_S(s)$ the expected gains
from the restored sources up to the shifted rule's stop. For the
stream this means integrating $g_{\sigma_0}$ at the current
restored price until the rule stops. For a pending label $j$,
withhold it as in Lemma~\ref{lem:survival}, integrate
$g_{\sigma_j}$ at the restored price after removal of $j$ until
the rule stops, and divide by $s$, the length of the interval
on which its arrival is uniform. Denote the resulting sum,
including $L_S(s)$, by $D_S(s)$.

Condition these added terms on the first shifted arrival.
For a label withheld from a run starting with $s_0$ units left,
the no-arrival probability lacks one factor $s/s_0$. Dividing
by $s_0$ therefore gives exactly the full no-arrival probability
times $1/s$. Thus the added terms cancel the integrals of
$r_j g_{\sigma_j}(v_T(s))$. After a rejection they continue in
state $T$, with the term for a departing label gone.
Consequently $D_S$ satisfies the first-arrival inequality with
only $b_n'$ as running reward and $D_T$ after a rejection.

Let $C_S(s)$ be the expected integral of $b_n'$ up to the shifted
rule's stop. It satisfies the same relation with equality. To
show that $D_S\le C_S$, we induct on $|S|$.
A label arrival leaves a smaller set, so by
induction it contributes no positive difference. Only a stream
arrival can leave $S$ unchanged. Its probability of occurring
first is at most $1-e^{-\gamma}$, uniformly in $s\le1$. Thus
the finite supremum $m_S=\sup_{0<s\le1}(D_S(s)-C_S(s))_+$
satisfies $m_S\le(1-e^{-\gamma})m_S$. This also covers
$S=\varnothing$, and proves the claim.

At the initial state, let $\tau$ be the elapsed time when the
shifted rule stops. The integrated payment is
$\int_0^\tau z(n+1)t^n\,dt=z\tau^{n+1}$. Thus $D_S(1)\le C_S(1)$
reads
\[
 U+z-V_{\rm restored}+
    \sum_j\int_0^1\E\!\left[H_j^{\rm shifted}(t)
       g_{\sigma_j}(W_j^{\rm restored}(t))\right]dt
 \le z\,\E\tau^{n+1}.
\]
Here we evaluate both quantities on the shifted game's clocks.
The restored price depends only on the other pending labels
and the time, so it has the same law as in the restored game.
We may therefore use its gain as a nonnegative weight in
Lemma~\ref{lem:survival}. The shifted rule reaches each trial
with conditional probability at least $\alpha$, so the sum is
at least $\alpha T_{\rm add}$. On the right, $\tau=1$ precisely
on expiry up to a null event. Dominated convergence now gives
\[
                         V_{\rm restored}\ge U+z+\alpha(T_{\rm add}-z).
\]
Now $T_{\rm add}$ depends on the restored prices alone.
We can therefore choose $z=T_{\rm add}$ and eliminate
$\alpha$ altogether. The remaining $\eta T_{\rm add}$ comes
from \eqref{lift:paid}.

For countably many labels, fix a finite set of sources in
$T_{\rm add}$. Truncate both games to the same increasing finite
lists of labels, keeping these sources and both streams. Removing
other labels can only lower the restored rejection prices, so the
truncated sum bounds the chosen partial sum from above. The
truncated restored value is at most $V_{\rm restored}$, and the
old maxima converge to $M_{\rm old}$ and are bounded by it.
The finite inequality and dominated convergence give the claim
for the chosen partial sum.
Take the supremum over finite sets of sources.
\end{proof}

\subsection{Moving smaller rivals onto one label}

Fix a positive support point $y$ on label $i$. If $i$ is
distinguished, take $y>a$ for now. Lemmas~\ref{lem:cal}
and~\ref{at:delete} give $f=R_i(y)/c>0$ and $\PP(M_{-i}=y)=0$.
Draw $Z$ independently of the game with law
\[
                       \mathcal L(Z)=\mathcal L(M_{-i}\mid M_{-i}<y).
\]
When no rival reaches $y$, $Z$ has exactly the law of the best
amount we would lose by erasing all smaller rivals. Raise $X_i$
to $\max(X_i,Z)$ in \emph{both} games of Lemma~\ref{lift:restore}.
In the old game erase all positive rival offers below $y$,
replacing them by zeros on labels and deleting them from the
stream. In the restored game leave all rivals unchanged. Thus
only the raised label distinguishes the restored game from the
original.

Write $F(x)=\PP(M_{-i}\le x)$. At $x\ge0$, the distribution
function of the rivals after erasure is $F(\max(x,y))$, since
$F(y)=f$. By the definition of $Z$,
\[
           \PP(Z\le x)F(\max(x,y))=F(x).
\]
Multiplying by $\PP(X_i\le x)$ shows that the old and original
maxima have the same law. Thus $c(1+\E M_{\rm old})=V$, so
Lemma~\ref{lift:restore} gives $V_{\rm restored}-V\ge\eta T_{\rm add}$.
For an upper bound on this same difference we can compare the
original and restored games directly, since only label $i$ changes.

We need both comparisons in terms of the \emph{same}
individual offers. Write $\sigma_j$ for the
original rival measures restricted to $(0,y)$, with the
same stream convention as above, and $\int\cdot\,d\sigma$
for their sum of integrals, retaining the source $j$.

For an erased offer $x$ from source $j$ we compare the gain
from taking it at its own arrival with the gain from taking it
at the arrival of $i$. To use a common rejection price $w_s$,
omit both labels (only $i$ if $j=0$) and compute the continuation
value with $s$ units left from the other arrival times. Denote
the expected gain by $g_x(s)$ and the probability of eligibility
by $e_x(s)$. The total gain $\mathcal G$ and the mean time
remaining $\bar s$ are calculated by integrating over trial times,
\[
 g_x(s)=\E\pos{x-w_s},\quad e_x(s)=\PP(w_s<x),\quad
 \mathcal G=\int_0^1g_x(s)\,ds,\quad
 \bar s=\frac{\int_0^1s g_x(s)\,ds}{\mathcal G}.
\]
These quantities depend on the trial $(j,x)$. We write
$\mathcal G_{j,x}$ and $\bar s_{j,x}$ when the indices matter.
The density $g_x(s)/\mathcal G$ defining $\bar s$ is well defined
for every $x>0$. Bounding the payoff by the remaining running
reward plus all future amounts gives $\E w_s\le s(1+\int z\,\mu(dz))$,
so $g_x(s)\ge x-\E w_s>0$ for small $s$ and $\mathcal G>0$.

At least one rival has positive mass in $(0,y)$. If $i$ is
ordinary, then $y\ge a>d$ and $\PP(D=d)>0$. If $i$ is distinguished,
then $y>a$, so some ordinary source has positive mass in $(0,y)$.
Thus $\int\mathcal G\,d\sigma>0$.

\begin{lemma}[Two bounds on the gain from raising one label]\label{lift:two}
With this notation,
\begin{equation}\label{lift:costs}
 \eta\int(1-\bar s_{j,x})\mathcal G_{j,x}\,d\sigma
 \ \le\ V_{\rm restored}-V\
 \le\ \frac{r}{f}\int \mathcal G_{j,x}\,d\sigma .
\end{equation}
\end{lemma}
\begin{proof}
In the restoration bound, keep only trials where $i$ has already
arrived. At remaining time $s$, this has probability $1-s$, independently
of $w_s$, and the continuation value $W_j^{\rm restored}(1-s)$ is then $w_s$.
Integrating $(1-s)g_x(s)$ gives $(1-\bar s)\mathcal G$.

For the upper bound, a player in the original game can act
as if $i$ had been raised, right up to its arrival. After
rejecting $i$ the games are identical, so the only possible
loss is the smaller option at that arrival. In terms of the
trial gain $A_i^{\rm restored}$ this gives (equivalently, use
the lower bound in \eqref{at:trialbounds} in reverse with
$\epsilon=1$)
\[
 V_{\rm restored}-V
 \le \E\big[A_i^{\rm restored}(\max(X_i,Z))-A_i^{\rm restored}(X_i)\big]
 \le r\,\E A_i^{\rm restored}(Z).
\]
For the second inequality, the increase is bounded by
$A_i^{\rm restored}(Z)$ and vanishes unless $X_i<Z<y$. The event
$X_i<y$ has probability $r$ independently of $Z$.

Multiplication by $f$ removes the conditioning in the law of $Z$.
If $M_{-i}$ lies in a measurable subset of $(0,y)$, some erased
rival lies in that set. The probability is at most the sum of
the corresponding label probabilities and the expected number
of stream points in the set, by Poisson insertion. Integrating
the gain against this measure inequality and using
$A_i^{\rm restored}(0)=0$ gives
\[
 f\,\E A_i^{\rm restored}(Z)\le
              \int A_i^{\rm restored}(x)\,d\sigma .
\]
Dropping the requirement of reaching the trial can only increase
the gain. Omitting $j$ if present gives a price $w_s$ no larger
than the trial price, so
$A_i^{\rm restored}(x)\le\mathcal G_{j,x}$. This proves the upper bound.
\end{proof}

\subsection{Two estimates for the time of a trial}

After division by $\int\mathcal G\,d\sigma$, \eqref{lift:costs}
bounds $r/f$ from below by $\eta$ times a weighted average of
$1-\bar s$. Late trials carry particular weight in this bound
because $i$ is then likely to have arrived. The option of waiting
alone will give $r/f\ge0.150$. For small $f$ we improve the bound
by applying calibration to the erased rivals.
\begin{proof}[Proof of Lemma~\ref{lem:rank}]
\emph{The estimate from waiting.}
If the only alternative to accepting $x$ were to wait until
expiry, the gain would be $(x-s)_+$. Competition from the other
offers reduces it. Were this reduction concentrated near expiry
(small $s$), the mean remaining time $\bar s$ could increase.
In fact the reduction is proportionately greatest when there
is still a long time to play.

More precisely,
$g_x(s)/(x-s)$ is nonincreasing for $0<s<x$ within the
horizon. To see this, retain finitely many labels and let
$w_S(s)$ be the value with $S$ pending. If
$b_S(s)=(x-w_S(s))_+$ and $S_s$ is the random pending set,
then for $0<s<1$,
\[
 g_x'(s)=\E\left[b'_{S_s}(s)+
       \sum_{\ell\in S_s}\frac{b_{S_s}(s)-b_{S_s\setminus\{\ell\}}(s)}s
             \right].
\]
Indeed, each label is pending independently with probability $s$.
Differentiating its factor gives the difference between including
and omitting it, averaged over the other labels. The factor $1/s$
compensates for summing only over pending labels. We use right
derivatives at a crossing of $x$.
If $w_S(s)\ge x$, the expression in brackets for $S_s=S$ is
nonpositive and $b_S(s)=0$. Otherwise $b'_S=-w'_S$, and
\[
 b_S-b_{S\setminus\{\ell\}}\le w_{S\setminus\{\ell\}}-w_S .
\]
In \eqref{at:flow}, the contribution of label $\ell$ to $w'_S$
is at least $(w_{S\setminus\{\ell\}}-w_S)/s$ because the player
may reject $\ell$. Thus the sum of its contribution to $-w'_S$
and the term from differentiating its pending probability is
nonpositive. The stream gain is nonnegative, so the unit running
reward leaves the bracket at most $-1$. Since $b_S(s)\le x-s$
for $s<x$, both cases give $(x-s)g'_x(s)+g_x(s)\le0$. The ratio is therefore
nonincreasing for finitely many labels, and \eqref{at:cut} passes
this property to the limit. Also $g_x$ vanishes for $s\ge x$.
Reweighting the density proportional to $(x-s)_+$ by a
nonincreasing function can only decrease the mean, so
\[
 \bar s\le\frac{\int_0^1s(x-s)_+\,ds}{\int_0^1(x-s)_+\,ds}
 =\begin{cases}
     x/3,&x\le1,\\
     (3x-2)/(6x-3),&x>1 .
   \end{cases}
\]

For $x>1$ the improvement over $\bar s\le1/2$ depends on $x$.
To make it uniform over $x<y$, we bound $y$ in terms of $r$.
Since $M\le V=c(1+\E M)$ and
$c<0.723$ by Lemma~\ref{lem:half}, we have
$V\le c/(1-c)<0.723/0.277<2.611$.
For $y>1$, wait for $i$ and take it if its
amount is at least $y$, waiting to expiry otherwise. The clock
has mean $1/2$ independently of the amount. The expected reward
is at least $1+(1-r)(y-1/2)$, so $(1-r)(y-1/2)\le V-1$.
When $x>1$, this gives
\[
 1-\bar s\ge\frac12+\frac1{12x-6}
           \ge\frac12+\frac{1-r}{19.332},
\]
since $x<y$ and $12(V-1)<19.332$. For $x\le1$, we have
$1-\bar s\ge2/3\ge 1/2+(1-r)/19.332$ directly. Substitute
in~\eqref{lift:costs} and cancel $\int\mathcal G\,d\sigma>0$. Then
\[
 \frac rf\ge\eta\left(\frac12+\frac{1-r}{19.332}\right).
\]
Since the factor in parentheses is positive, we may use
$\eta=1-c>0.277$ before collecting the terms in $r$. This gives
\[
 \frac rf\ge\frac{0.277(1/2+1/19.332)}{1+0.277 f/19.332}
       \ge\frac{0.277(1/2+1/19.332)}{1+0.277/19.332}>0.150 ,
\]
where the second inequality uses $f\le1$.

\emph{The estimate from calibration.}
When $f$ is small we would like a coefficient close to $\eta$
in place of $0.150$. In \eqref{lift:costs} this amounts to
showing that the erased offers derive almost all their value
from trials near expiry. We need this only when $r$ too is small.
A rival amount $x<y$ can win only if $X_i<x$. At a support
point, calibration bounds its selection probability by $cr$.
By Lemma~\ref{lem:survival} small $r$ leaves only a short interval
of eligibility. To use this in the gain-weighted average $\bar s$,
we put the eligibility test and the gain estimate on independent
schedules. With $s+u$ units left, eligibility requires eligibility
with just $u$ left, whereas the gain is at most that with just
$s$ left. The coupling below makes these two bounds independent.

We use the two independent schedules of
Lemma~\ref{lem:survival} once more, this time with $t=1-u$,
where $s,u>0$ and $s+u\le1$. At remaining time $s+u$ the
combined schedule retains every label pending in the second
schedule at time remaining $u$. It also retains every label
pending in the first at time remaining $s$, since
$(1-u)(1-s)\ge1-s-u$.

Thus $w_{s+u}$ dominates two independent values $w_u$ and
$\widetilde w_s$, by monotonicity in the pending set and in
time left. One can use the first to rule out any gain at all,
and the second to bound its size when positive,
\[
 (x-w_{s+u})_+\le \ind_{\{w_u<x\}}(x-\widetilde w_s)_+ .
\]
The two factors on the right are independent. Taking expectations,
and using $w_0=0$ almost surely at the endpoints, gives
\[
         g_x(s+u)\le e_x(u) g_x(s) \qquad(s,u\ge0,\ s+u\le1).
\]
At remaining time $u$, the price $w_u$ applies to a trial on $j$
once $i$ has arrived. This has probability $1-u$, independently
of $w_u$. Multiply by $1-u$ and integrate over the triangle
$s,u\ge0$, $s+u\le1$. For fixed $v=s+u$, the factor on the
left integrates to $\int_0^v(1-u)\,du=v-v^2/2$. On the right,
extend the inner integral of $g_x$ to $[0,1]$ to bound it above
by $\mathcal G$. Thus
\[
 \int_0^1(1-u)e_x(u)\,du
 \ge \frac1{\mathcal G}\int_0^1(s-s^2/2)g_x(s)\,ds
 \ge \frac{2\bar s}{3}.
\]
The last step uses $\int s^2g_x(s)\,ds\le (2/3)\int s g_x(s)\,ds$.
The inequality $g_x(s+u)\le e_x(u)g_x(s)$ shows that $g_x$ is
nonincreasing, since $e_x(u)\le1$. Under the density $2s$ on $[0,1]$,
the mean of $s$ is $2/3$ and its covariance with $g_x(s)$ is nonpositive.

For $\sigma$-almost every $(j,x)$, the amount $x$ is a positive
support point of source $j$ in the original game. Calibration gives
$R_j(x)\le c\,\PP(X_i<x)\le cr$. In the other direction, apply
\eqref{lift:survival} to $j$ and retain only trials after the
arrival of $i$. This gives
$R_j(x)\ge\eta\int_0^1(1-s)e_x(s)\,ds\ge2\eta\bar s/3$.
Hence $\eta(1-\bar s)\ge\eta-3cr/2\ge0.277-1.085r$
for almost every trial in~\eqref{lift:costs}, since $c<0.723$.
Canceling the common positive integral gives
\[
 \frac rf\ge0.277-1.085r,\qquad
 r\ge\frac{0.277 f}{1+1.085 f}.
\]
This proves both parts of~\eqref{lift:target}
for the chosen $i,y$.

Finally, Theorem~\ref{thm:attain} gives $\PP(D=a)=0$. If $a$ is
nevertheless a support point of $D$, take $t_k$ decreasing
strictly to $a$ and choose a support point $y_k\in(a,t_k)$.
Both functions in the maximum defining
$h(f)=\max\{0.150f,0.277f/(1+1.085f)\}$ are increasing. Thus
$h(f_D(a))\le h(f_D(y_k))\le\PP(D<y_k)\le\PP(D<t_k)$.
The last probability tends to $\PP(D<a)$, as required.
\end{proof}

Thus on any one label the fraction of realizations with winning probability
above $t$ is at most $1-h(t)$, apart from the exception at $d$.

\section{Final acceptance windows}\label{win:sec}

An optimal rule in a normalized game selects each possible
winner with probability $c$ times its chance of winning and
plays for time $c$ on average. We can test whether a proposed
value of $c$ is too small by trying to meet both requirements
with a larger fraction $g$. A useful freedom here is that we
need only match the probabilities, whatever decisions the
optimal rule makes on particular histories.

Give each possible realization a final interval of time, its
\emph{window}, and take the first offer to arrive in its window.
If the distinguished minimum occurs often, many realizations of
$D$ will need only the window for winning probability $q$.
The other realizations of $D$ might need much longer windows.
How often this happens matters when we try to beat $C$.

For now we know only that the minimum has positive mass.
Even with no estimate of that mass we can get $0.72$.
This first guarantee will restrict how early an optimal
player can afford to stop, and hence how little mass the
minimum can have. The second guarantee states just how
much mass suffices to exclude the game. We choose its
target just above $C$, using Proposition~\ref{thm:restricted}.
The cutoffs for $q$ and $p$ below are sufficient for the
estimates. In particular, $0.52205$ is where we pass
from a bound on the value of a window rule to restrictions
on the decisions of the optimal player.
\begin{theorem}[Two guarantees from final windows]\label{thm:windows}
We have $c\ge 0.72$. In the normalized extremal game, suppose
$0<q\le 0.52205$, with the additional condition $p=\PP(D=d)\ge 0.45q$
when $q\ge 0.25$. Then
\[
                        V\ge 0.72263539\,P .
\]
\end{theorem}

We first construct windows for finitely many labels with unit
running reward and no stream. We can then apply the construction
to approximations that preserve the restrictions on winning
probabilities. Break ties for the maximum by fixed priority.
The \emph{score} $Q_i$ of label $i$ is its conditional probability
of winning given its amount. We count one winner even if all amounts
are zero, so $\sum_i\E Q_i=1$. In principle a zero could then have
positive score and be selected. In our applications one offer is
always positive.

For this rule only the score matters. Offers with the same
score on the same label face the same rivals and require the
same selection probability $gQ_i$. Write $\rho_i(t)=\PP(Q_i>t)$,
using $t$ for a score level and $s$ for remaining time.

\begin{figure}[htbp]
\centering
\begin{tikzpicture}[x=8.5cm,y=.55cm,font=\small]
\draw[gray!65] (0,0)--(1,0) (0,1)--(1,1);
\draw[blueink,line width=3pt] (1/6,1)--(1,1);
\draw[tealink,line width=3pt] (.5,0)--(1,0);
\node[left] at (0,1) {offer of $2$};
\node[left] at (0,0) {offer of $1$};
\foreach \x/\lab in {0/0,0.16666667/{1/6},0.5/{1/2},1/1}
{\draw[densely dotted] (\x,1.27)--(\x,-.32) node[below]{$\lab$};}
\node[right] at (1.025,-.67) {elapsed time};
\end{tikzpicture}
\caption{The offer of $2$ is eligible from elapsed time $1/6$.
The constant offer of $1$ becomes eligible at $1/2$. Select the
first offer to arrive in its window.}
\label{fig:window-time}
\end{figure}
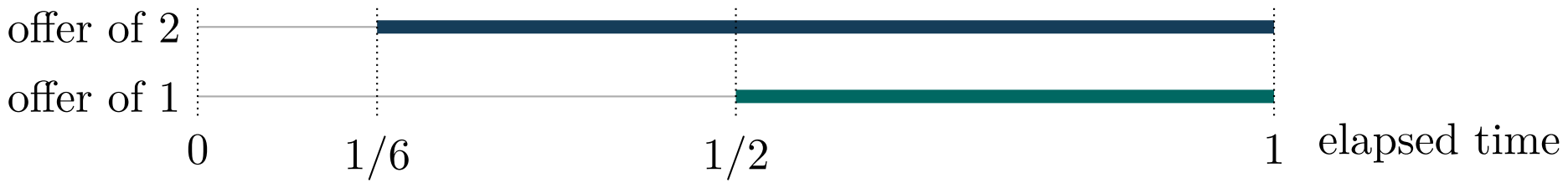

\begin{example}[Two windows]\label{ex:windows}
Return to Example~\ref{ex:two}. The constant offer of $1$ has score $1/2$.
The other label has score $1$ when it pays $2$ and score $0$ when
it fails. Take $g=17/24$. As in Figure~\ref{fig:window-time}, give
the $2$ the last $5/6$ of the time and the $1$ the last $1/2$.
Ignore failures.

If the $2$ arrives with $s$ time left in its window, the $1$ has
already been taken with probability $(1/2-s)_+$. Thus the conditional
chance of selecting the $2$, given that it occurs, is
\[
 \int_0^{5/6}\big[1-(1/2-s)_+\big]\,ds=5/6-1/8=17/24 .
\]
For the $1$, the competing window starts earlier, but the competing
offer succeeds only half the time. The chance of taking the $1$ is
\[
 \int_0^{1/2}\big[1-\tfrac12(5/6-s)\big]\,ds=17/48 .
\]
Thus the two selection probabilities are $g$ times their
respective scores.
\end{example}

In general, the length of each window affects the selection
probabilities on all other labels. We solve the equations for
the lengths simultaneously, at first allowing lengths greater
than one. A single bound will ensure that the windows fit and
that the game lasts long enough on average.

\subsection{Solving for the windows}\label{win:solve}

Write $d_i(x)$ for the length of the window for an offer of
score $x$ on label $i$. Suppose first that all windows fit in
$[0,1]$. With $s$ units of time remaining, the elapsed part of
the window for $i$ has length $\pos{d_i(Q_i)-s}$. Thus $B_i(s)$
below is the probability that $i$ has yet to arrive in its
window, including the possibility that it never does. By
independence, the probabilities of no such arrival among all
labels and among the rivals of $i$ are $S(s)$ and $S_{-i}(s)$,
respectively, where
\[
 B_i(s)=1-\E\pos{d_i(Q_i)-s},\qquad
 S(s)=\prod_i B_i(s),\qquad S_{-i}(s)=\prod_{j\ne i} B_j(s).
\]

Given score $x$ on label $i$, we select this offer if it arrives
in its window and no rival has arrived in its own window earlier.
Integrating $S_{-i}$ over the window should therefore give $gx$.
For now we extend the formulas to all $s\ge0$ and solve these
equations without restricting the window lengths.
\begin{lemma}[Simultaneous choice of window lengths]\label{win:exist}
For $0<g<1$, there are continuous increasing functions $d_i$ on $[0,1]$
such that
\begin{equation}\label{win:dur}
 \int_0^{d_i(x)} S_{-i}(s)\,ds=gx,\qquad
 B_i(0)>0,\qquad S(0)=1-g .
\end{equation}
\end{lemma}

\begin{proof}
Start with windows of length zero. For each new $d_i(x)$ solve
the integral equation in \eqref{win:dur} using the previous rival
product $S_{-i}$. Lengthening the rivals' windows decreases this
product and hence increases the required length. Thus the iteration
is monotone as long as the integrands stay positive.

We show inductively that all factors are positive and
$S_{\rm old}(0)\ge1-g$. This holds at the start. Since the
factors are nondecreasing and at most one, each old rival product
is at least $1-g$. The new lengths are therefore uniquely defined
and at most $g/(1-g)$.

To bound the new product, start at large $s$, where all the
factors are one, and integrate back as far as they remain
nonnegative. Each new factor is Lipschitz with derivative
$\PP(d_{i,\rm new}(Q_i)>v)$ almost everywhere at $v$. In the
product derivative the other factors are bounded above by their
old values. This puts exactly the integrand used to choose the
new length back into the calculation,
\[
 \begin{aligned}
 1-S_{\rm new}(s)
 &=\sum_i\int_s^\infty \PP(d_{i,\rm new}(Q_i)>v)S_{-i,\rm new}(v)\,dv\\
 &\le\sum_i \E\int_0^{d_{i,\rm new}(Q_i)} S_{-i,\rm old}(v)\,dv
 =g .
 \end{aligned}
\]
If any new factor were nonpositive at zero, the minimum of the
new factors would vanish somewhere between zero and $g/(1-g)$,
by continuity and the bound on the new lengths. There all factors
would be nonnegative and their product zero, contradicting
$1-S_{\rm new}(s)\le g<1$. We may therefore take $s=0$, completing
the induction.

The lengths have pointwise limits and a common finite bound. Bounded
convergence first gives convergence of the factors and then passes
the integral equations to the limit. The limiting integrands are
continuous and at least $1-g$, so the limiting lengths are continuous
and strictly increasing in the score. With old and new factors now
equal, the product calculation at $s=0$ gives $1-S(0)=g$.
\end{proof}

\paragraph{A common bound on the window lengths.}
To bound all the lengths at once, consider a \emph{fictitious
trial} competing against every label, with the windows held
fixed. A window of length $s$ gives this trial selection
integral $\int_0^s S(v)\,dv$. Since $S\le S_{-i}$, it needs
at least as long a window as any actual offer of the same
score. Moreover, at $s=1$ its integral gives precisely the
expected duration of play if all the windows fit.

For a window of length $s$ denote the score of the fictitious
trial by $y(s)$, the \emph{common score}. The score on label
$i$ with that window length is $x_i(y(s))$, where
\[
 y(s)=g^{-1}\int_0^s S(v)\,dv,\qquad
 x_i(y(s))=g^{-1}\int_0^s S_{-i}(v)\,dv.
\]
Since both integrands are at least $1-g$, each score increases
strictly to infinity. Denote the inverse of $y(s)$ by $s(y)$
and the common score corresponding to an individual score $x$
by $y_i(x)$, so that $x_i(y_i(x))=x$.

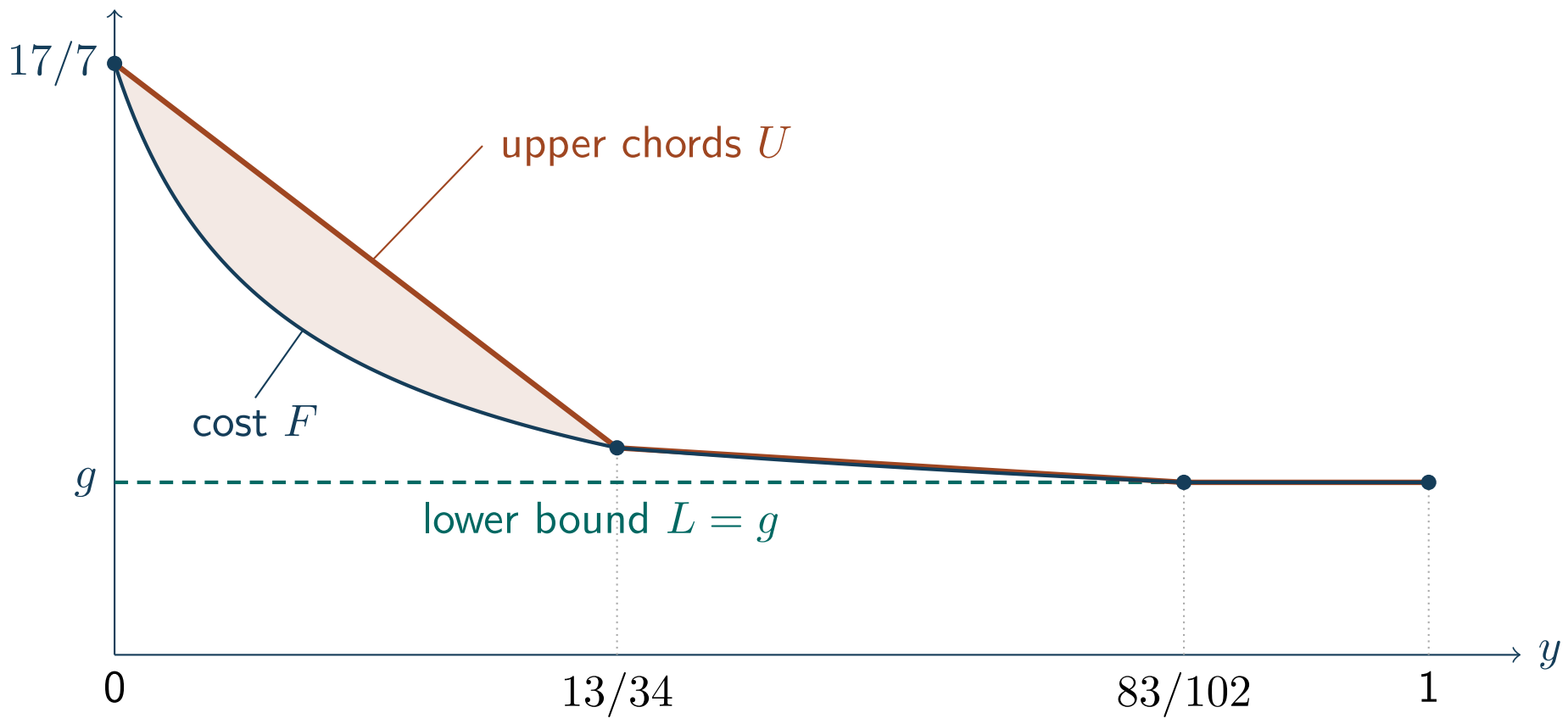
\begin{figure}[!htbp]
\centering
\begin{tikzpicture}[x=10.25cm,y=1.90cm,font=\small\sffamily]
 \draw[navy,->] (0,0)--(1.07,0) node[right] {\(y\)};
 \draw[navy,->] (0,0)--(0,2.65);
 \path[fill=rust!12] (0,2.428571)--(.382353,.85)--(.813725,.708333) --(1,.708333) -- plot coordinates {(0.813725,0.708333) (0.803939,0.710801) (0.794186,0.713287) (0.784467,0.715789) (0.774782,0.718310) (0.765131,0.720848) (0.755515,0.723404) (0.745932,0.725979) (0.736383,0.728571) (0.726869,0.731183) (0.717388,0.733813) (0.707942,0.736462) (0.698529,0.739130) (0.689151,0.741818) (0.679807,0.744526) (0.670496,0.747253) (0.661220,0.750000) (0.651978,0.752768) (0.642770,0.755556) (0.633595,0.758364) (0.624455,0.761194) (0.615349,0.764045) (0.606277,0.766917) (0.597239,0.769811) (0.588235,0.772727) (0.579265,0.775665) (0.570330,0.778626) (0.561428,0.781609) (0.552560,0.784615) (0.543726,0.787645) (0.534926,0.790698) (0.526161,0.793774) (0.517429,0.796875) (0.508732,0.800000) (0.500068,0.803150) (0.491439,0.806324) (0.482843,0.809524) (0.474282,0.812749) (0.465754,0.816000) (0.457261,0.819277) (0.448802,0.822581) (0.440376,0.825911) (0.431985,0.829268) (0.423628,0.832653) (0.415305,0.836066) (0.407016,0.839506) (0.398761,0.842975) (0.390540,0.846473) (0.382353,0.850000) (0.374228,0.859525) (0.366194,0.869215) (0.358250,0.879074) (0.350394,0.889104) (0.342628,0.899311) (0.334950,0.909699) (0.327360,0.920272) (0.319858,0.931034) (0.312443,0.941991) (0.305114,0.953147) (0.297871,0.964507) (0.290714,0.976077) (0.283641,0.987860) (0.276654,0.999864) (0.269750,1.012093) (0.262931,1.024554) (0.256194,1.037252) (0.249540,1.050193) (0.242969,1.063385) (0.236479,1.076833) (0.230071,1.090545) (0.223743,1.104527) (0.217496,1.118787) (0.211329,1.133333) (0.205241,1.148173) (0.199232,1.163314) (0.193302,1.178765) (0.187450,1.194535) (0.181675,1.210633) (0.175977,1.227068) (0.170356,1.243850) (0.164811,1.260989) (0.159341,1.278496) (0.153947,1.296381) (0.148628,1.314657) (0.143382,1.333333) (0.138211,1.352424) (0.133113,1.371941) (0.128087,1.391898) (0.123134,1.412308) (0.118253,1.433185) (0.113443,1.454545) (0.108704,1.476403) (0.104036,1.498776) (0.099437,1.521678) (0.094908,1.545129) (0.090448,1.569147) (0.086057,1.593750) (0.081733,1.618958) (0.077478,1.644793) (0.073289,1.671275) (0.069167,1.698427) (0.065111,1.726274) (0.061121,1.754839) (0.057197,1.784148) (0.053337,1.814229) (0.049541,1.845110) (0.045809,1.876821) (0.042140,1.909392) (0.038535,1.942857) (0.034992,1.977250) (0.031510,2.012606) (0.028091,2.048964) (0.024732,2.086364) (0.021433,2.124846) (0.018195,2.164456) (0.015016,2.205240) (0.011897,2.247246) (0.008836,2.290526) (0.005833,2.335135) (0.002888,2.381130) (0.000000,2.428571)} --cycle;
 \draw[gray!66,densely dotted] (.382353,0)--(.382353,.85) (.813725,0)--(.813725,.708333) (1,0)--(1,.708333);
 \draw[sea,densely dashed,thick] (0,.708333)--(1,.708333);
 \draw[rust,very thick] (0,2.428571)--(.382353,.85)--(.813725,.708333)--(1,.708333);
 \draw[navy,thick] plot coordinates {(0.000000,2.428571) (0.002888,2.381130) (0.005833,2.335135) (0.008836,2.290526) (0.011897,2.247246) (0.015016,2.205240) (0.018195,2.164456) (0.021433,2.124846) (0.024732,2.086364) (0.028091,2.048964) (0.031510,2.012606) (0.034992,1.977250) (0.038535,1.942857) (0.042140,1.909392) (0.045809,1.876821) (0.049541,1.845110) (0.053337,1.814229) (0.057197,1.784148) (0.061121,1.754839) (0.065111,1.726274) (0.069167,1.698427) (0.073289,1.671275) (0.077478,1.644793) (0.081733,1.618958) (0.086057,1.593750) (0.090448,1.569147) (0.094908,1.545129) (0.099437,1.521678) (0.104036,1.498776) (0.108704,1.476403) (0.113443,1.454545) (0.118253,1.433185) (0.123134,1.412308) (0.128087,1.391898) (0.133113,1.371941) (0.138211,1.352424) (0.143382,1.333333) (0.148628,1.314657) (0.153947,1.296381) (0.159341,1.278496) (0.164811,1.260989) (0.170356,1.243850) (0.175977,1.227068) (0.181675,1.210633) (0.187450,1.194535) (0.193302,1.178765) (0.199232,1.163314) (0.205241,1.148173) (0.211329,1.133333) (0.217496,1.118787) (0.223743,1.104527) (0.230071,1.090545) (0.236479,1.076833) (0.242969,1.063385) (0.249540,1.050193) (0.256194,1.037252) (0.262931,1.024554) (0.269750,1.012093) (0.276654,0.999864) (0.283641,0.987860) (0.290714,0.976077) (0.297871,0.964507) (0.305114,0.953147) (0.312443,0.941991) (0.319858,0.931034) (0.327360,0.920272) (0.334950,0.909699) (0.342628,0.899311) (0.350394,0.889104) (0.358250,0.879074) (0.366194,0.869215) (0.374228,0.859525) (0.382353,0.850000) (0.390540,0.846473) (0.398761,0.842975) (0.407016,0.839506) (0.415305,0.836066) (0.423628,0.832653) (0.431985,0.829268) (0.440376,0.825911) (0.448802,0.822581) (0.457261,0.819277) (0.465754,0.816000) (0.474282,0.812749) (0.482843,0.809524) (0.491439,0.806324) (0.500068,0.803150) (0.508732,0.800000) (0.517429,0.796875) (0.526161,0.793774) (0.534926,0.790698) (0.543726,0.787645) (0.552560,0.784615) (0.561428,0.781609) (0.570330,0.778626) (0.579265,0.775665) (0.588235,0.772727) (0.597239,0.769811) (0.606277,0.766917) (0.615349,0.764045) (0.624455,0.761194) (0.633595,0.758364) (0.642770,0.755556) (0.651978,0.752768) (0.661220,0.750000) (0.670496,0.747253) (0.679807,0.744526) (0.689151,0.741818) (0.698529,0.739130) (0.707942,0.736462) (0.717388,0.733813) (0.726869,0.731183) (0.736383,0.728571) (0.745932,0.725979) (0.755515,0.723404) (0.765131,0.720848) (0.774782,0.718310) (0.784467,0.715789) (0.794186,0.713287) (0.803939,0.710801) (0.813725,0.708333)} --(1,.708333);
 \fill[navy] (0,2.428571) circle (1.7pt) (.382353,.85) circle (1.7pt) (.813725,.708333) circle (1.7pt) (1,.708333) circle (1.7pt);
 \node[left,navy] at (0,2.428571) {\(17/7\)};
 \node[left,navy] at (0,.708333) {\(g\)};
 \node[below] at (0,0) {0};
 \node[below] at (.382353,0) {\(13/34\)};
 \node[below] at (.813725,0) {\(83/102\)};
 \node[below] at (1,0) {1};
 \draw[rust] (.196,1.619343)--(.28,2.09) node[right] {upper chords \(U\)};
 \draw[navy] (.143382,1.333333)--(.107,1.055) node[below,inner sep=1.4pt] {cost \(F\)};
 \node[sea,below] at (.37,.70) {lower bound \(L=g\)};
\end{tikzpicture}
\caption{The area under $F$ is $139/144$, less than the available
time of one. Replacing $F$ by its upper chords $U$ adds the shaded
area and raises the bound to $2759/2520>1$.}
\label{fig:window-area}
\end{figure}

The disadvantage of competing with every label gives
$x_i(y)\ge y$, or equivalently $y_i(x)\le x$. In the game of
Example~\ref{ex:windows}, Figure~\ref{fig:window-area} illustrates
the length $T=s(1)$ needed by the fictitious trial at score one.
In general \eqref{win:dur} gives
\[
 d_i(x)=s(y_i(x))\le s(x)\le T.
\]
Suppose now that $T\le1$. All the windows fit, so the
products really are survival probabilities. With probability
one there is no tie for the first arrival in a window.
Conditional on $X_i$, we can therefore integrate over its
arrival time to obtain
\[
 \E Y\ge\sum_i\E\left[X_i\int_0^{d_i(Q_i)}S_{-i}(s)\,ds\right]
 =g\sum_i\E[X_iQ_i]=g\E M .
\]
Here we used \eqref{win:dur} and then the uniqueness of the
winner under our tie rule.

There is a second benefit to having allowed for a fictitious
trial. Its survival probability bounds how long we play,
since $\tau\ge1-s$ whenever no label has arrived in its
window before elapsed time $1-s$. Thus
\[
 \E\tau=\int_0^1\PP(\tau\ge1-s)\,ds
 \ge\int_0^1 S(s)\,ds\ge\int_0^T S(s)\,ds=g .
\]
At unit running reward rate the two bounds give
$V\ge g(1+\E M)=gP$.
\paragraph{Time per unit of score.}
It now suffices to prove $T\le1$. To see where the
time goes, write this length as the area under the
\emph{profile} $F(y)=s'(y)$, the time required per unit
increase of the common score.

The first increment is expensive for a simple reason.
A trial with a very short window has to wait almost to
expiry, by which time every label with a longer window
has had a chance to stop us.

Consider, for instance, an offer on label $i$ of score
$Q_i>x_i(y)$. Of its total selection integral $gQ_i$,
exactly $g x_i(y)$ comes from the last $s(y)$ units of
time. The remainder,
\[
 \int_{s(y)}^{d_i(Q_i)}S_{-i}(v)\,dv=g[Q_i-x_i(y)],
\]
accounts for earlier stops at this offer. A shorter window
contributes nothing. Write
\[
 \Phi_i(x)=\E\pos{Q_i-x},\qquad
 \Delta(y)=\sum_i\Phi_i(x_i(y)).
\]
Then $1-S(s(y))=g\Delta(y)$. This calculation is valid
even before we know that the windows fit. Indeed, integrating
the product derivative in Lemma~\ref{win:exist} from $s(y)$
to infinity gives exactly the sum of these contributions.
Since $s'(y)=g/S(s(y))$, we obtain
\begin{equation}\label{win:profile}
 F=\frac{g}{1-g\Delta},\qquad T=\int_0^1 F(y)\,dy,\qquad
 g\le F(y)\le\frac{g}{1-g(1-y)} .
\end{equation}
Differentiating the two score integrals gives
$x_i'(y)=1/B_i(s(y))$. This derivative is nonincreasing, so $x_i$
is concave. Composing with the convex nonincreasing function
$\Phi_i$ and summing shows that $\Delta$ is convex and nonincreasing.
By \eqref{win:profile} the same holds for $F$, and $1/F$ is concave.
Since all windows have length at most $T$, we have $S(T)=1$.
Together with $S(0)=1-g$ this gives the endpoint values
$(1-g)/g$ and $1/g$ for $1/F$. The chord joining them lies
below $1/F$, giving the upper bound in \eqref{win:profile}.
The bounds $B_i\ge1-g$ and $1-g\Delta\ge1-g$ also show that
$\Delta$ and $F$ are Lipschitz.

The distribution we know is that of the individual score
$Q_i$. To express the cost of a window in terms of that
score we need the inverse $y_i(x)$ and its derivative
$w_i(x)=B_i(s(y_i(x)))$. They satisfy
\begin{equation}\label{win:inverse}
 y_i'=w_i,\qquad (\log w_i)'=\rho_i(x)F(y_i(x))\quad\text{a.e.},\qquad
 y_i(0)=0,\quad w_i(1)=1,\quad 1-g\le w_i\le1 .
\end{equation}
Indeed $B_i'(s)=\PP(d_i(Q_i)>s)$ almost everywhere. At
$s=s(y_i(x))=d_i(x)$ the event in this probability is $Q_i>x$.
The chain rule gives $w_i'(x)=\rho_i(x)F(y_i(x))w_i(x)$, and
$w_i(1)=1$ since $d_i(1)$ is the longest possible window on label $i$.

Integrating the crude upper bound in \eqref{win:profile} gives
$T\le-\log(1-g)$, about $1.273$ at the first target and $1.282$
at the second. So far we have used only
the total winning probability. We have ignored both the
competition between likely winners at a given score level
and the restrictions on how the same label can contribute
at different levels.

\paragraph{Why even accurate pointwise bounds can lose too much.}
One might try to find the largest possible $F(y)$ separately
at a few scores and join the answers by chords. Convexity
makes this a valid upper bound. Even in our two-offer example,
using the \emph{true} heights at every change of eligibility
would give a window longer than one. The real window fits.

Indeed, at \(g=17/24\) the windows in Figure~\ref{fig:window-time}
have lengths \(1/2\) and \(5/6\). With \(s\)
units of time left, the probability that the rule is still active is
\[
 S(s)=[1-(1/2-s)_+]\,[1-\tfrac12(5/6-s)_+].
\]
With \(y(s)=g^{-1}\int_0^s S(v)\,{\rm d}v\), we have
\(F(y(s))=g/S(s)\). The two corners occur at
\(y(1/2)=13/34\) and \(y(5/6)=83/102\). After the second corner,
\(S=1\), so the total time required by the fictitious trial is
\[
 T=\frac56+g\left(1-\frac{83}{102}\right)
 =\frac{139}{144}<1 .
\]

Figure~\ref{fig:window-area} shows the area we lose in this way.
Here $L=g$ is the lower bound in \eqref{win:profile}, and $U$
is the upper bound obtained by joining the marked points.
Convexity gives \(F\le U\). The three trapezoids under \(U\) have total area
\[
 \int_0^1U(y)\,{\rm d} y
 =\frac{13}{34}\frac{17/7+17/20}{2}
  +\left(\frac{83}{102}-\frac{13}{34}\right)\frac{17/20+17/24}{2}
  +\frac{19}{102}\frac{17}{24}
 =\frac{2759}{2520}>1 .
\]
Even with exact values at both corners and both endpoints, the
chord bound loses more than the time we have to spare. We will
need a lower bound on the area between $U$ and $F$.

\subsection{A bound from ordering the winning masses}\label{win:ordersec}

Two offers that are both very likely to win cannot both occur
very often. The crude estimate $\Delta(y)\le1-y$ misses this
restriction entirely. We exploit it first at a single score
$y$, by keeping track of how much of the chance of winning
is left for each successive label.

Suppose henceforth, towards a contradiction, that $T=\int_0^1 F>1$.
Window lengths now refer to the integral equations. Such a schedule
need not fit the horizon. Even an upper bound $U$ of area greater
than one forces a minimum area on any interval $I$ whose complement
cannot account for one unit of time,
\[
        \int_I F>1-\int_{[0,1]\setminus I}U .
\]
The more time a rival spends eligible, the smaller the chance of
reaching a given offer. This link lets us improve the initial
estimate repeatedly.

Take $U$ continuous and nonincreasing. Initially we join the upper
estimates in \eqref{win:profile} at consecutive grid points by
chords. Given $U$, we will bound $\Delta$ at the nodes and hence
$F$ by \eqref{win:profile}. Joining the improved estimates by
chords gives another upper bound by convexity of $F$, so we can
repeat the calculation. Appendix~\ref{win:initial} gives the details.

Fix a common score $0<y<1$. In Example~\ref{ex:windows}
both labels win with probability $1/2$, but one always
has score $1/2$ and the other has score $1$ or $0$
with equal probabilities. In general, let $x=x_i(y)$ and distinguish the
probability $\pi$ that $i$ has a longer window from the
probability $z$ that it has a longer window \emph{and wins}.
The contribution $v$ of this label to $\Delta(y)$ is
\[
 \pi=\PP(Q_i>x),\qquad z=\E[Q_i\ind_{\{Q_i>x\}}],\qquad
 v=z-\pi x.
\]
Take $\rho_i(x)=0$ for $x\ge1$. Labels with $z=0$ make no
contribution. For the others, $0<z\le\pi$ and $x<1$.

Even $x\ge y$ gives $v\le z-\pi y$. But a label which is
often eligible makes the fictitious trial wait longer for
each increment of score, whereas it never competes with
itself. Thus $x$ can be appreciably larger than $y$. To
measure this difference, recall
\[
 x=\int_0^y\frac{dt}{B_i(s(t))}.
\]
To bound $B_i(s(t))$ from above, consider the length
$(d_i(Q_i)-s(t))_+$ subtracted in expectation from one.
For $t\le y$ and $Q_i>x$ it splits into
\[
   [d_i(Q_i)-s(y)]+[s(y)-s(t)] .
\]
Beyond $s(y)$ the earlier stops counted by $v$ constrain
$B_i(s(y))$. Between $s(t)$ and $s(y)$ every long window
contributes the whole difference, with probability $\pi$.

\paragraph{Time on either side of $y$.}
We shall need a lower bound $E_y(t)$ on $s(y)-s(t)$ and
a lower bound $b_y$ on $(T-s(y))/(1-y)$. With
$\epsilon=\int_0^1 U-1$, the assumption $T>1$ allows a loss
of at most $\epsilon$ on any interval when we replace $U$ by
$F$. We can always use $F\ge g$ as well.

For the first estimate we also need a bound $m_0$ on the magnitude
of the slopes of the resulting function $E_y$, with $m_0-1<2g$
for the convexity argument in Lemma~\ref{win:order}. Take $m_0=2.4$,
which works at both targets. We cap the node values of $U$ at $m_0$
and interpolate linearly to obtain $U_c$. Any nonincreasing
$g\le U_c\le\min(U,m_0)$ will do. Define
\[
 E_y(t)=\max\left\{g(y-t),\ \int_t^y U_c(v)\,dv-\epsilon\right\},
 \qquad
 b_y=\max\left\{g,\frac{1-\int_0^y U}{1-y}\right\}.
\]
Then $E_y(t)\le\int_t^y F$ for $0\le t\le y$. Both functions
in the maximum are convex and nonincreasing with slopes of
magnitude at most $m_0$, so $E_y$ has these properties too.
It vanishes at $y$, giving $E_y(0)\le m_0y$, and $E_y(0)\le1$
since $\int_0^y U_c-\epsilon\le1$. On the other side of $y$,
$\int_y^1 F>1-\int_0^y U$ gives the lower bound $b_y$ on the mean.
Also $b_y\le1$, since $U$ is nonincreasing with mean greater than
one and hence $\int_0^y U\ge y$.

\paragraph{The contribution of a label.}
Start at $s(y)$, where $B_i(s(y))=w_i(x)$. On the interval
$[s(y),T]$ put $a_i(u)=\PP(d_i(Q_i)>u)/B_i(u)$. This is
the rate of change of $\log B_i$ almost everywhere. Its
integral is $-\log w_i(x)$, while its integral weighted by
$S$ is precisely the mass $gv$ of earlier stops at $i$.
Indeed the product $S a_i$
is label $i$'s term in $S'$, as in \eqref{win:profile}.
Now $a_i$ decreases and $S$ increases (both weakly), so their
covariance under uniform measure on this interval is nonpositive.
Hence
\[
 (T-s(y))gv\le
 \left(\int_{s(y)}^T S\right)\left(\int_{s(y)}^T a_i\right)
 =g(1-y)(-\log w_i(x)).
\]
Now $T-s(y)\ge b_y(1-y)$, so $w_i(x)\le e^{-b_y v}$.
To pass from $s(y)$ to $s(t)$, note that $B_i'$ is at least
$\pi$ almost everywhere between the two. Thus
\[
 B_i(s(t))\le w_i(x)-\pi[s(y)-s(t)]\le e^{-b_yv}-\pi E_y(t).
\]
Integrating the reciprocal gives our lower bound on $x$.
Substituting in $v+\pi x=z$, we obtain
\begin{equation}\label{win:live}
 v+\int_0^y\frac{\pi\,dt}{e^{-b_y v}-\pi E_y(t)}\le z
\end{equation}
with strictly positive denominators.

\paragraph{Fitting the winning masses together.}
For fixed winning mass $z$, \eqref{win:live} gives the largest
upper bound on $v$ when $\pi=z$. This means the label wins
whenever its window is long. Two labels cannot both have
this property, since their long-window events are independent
and may occur together.

A consistent alternative is to give priority to the first long
window in a list. If $r$ of the probability mass remains when
we reach a label of winning mass $z$, give it a long window
with probability $z/r$. Its chance of being first is then
exactly $z$. We use this list only to bound \eqref{win:live}
at the current score level. It has nothing to do with the
random arrival order in the stopping rule.

\begin{lemma}[An ordering bound for the contributions to $\Delta$]\label{win:order}
Fix $0<y<1$. The positive masses $z_i$ above can be ordered so that
$\Delta(y)\le\sum_i z_i\delta_i$. Here $r_i=1-\sum_{j\text{ before }i}z_j$
is the mass remaining before label $i$. Let $\delta_i$ be the
largest $\delta>0$ satisfying
\begin{equation}\label{win:edge}
 1-\delta\ \ge\
 \int_0^y\frac{dt}{r_i e^{-b_y z_i\delta}-z_i E_y(t)}
\end{equation}
with positive denominators. Set $\delta_i=0$ if no such $\delta$ exists.
\end{lemma}

\begin{proof}
For every subset $I$ the wins are disjoint and require at
least one of the independent long-window events. Hence
\[
 \sum_{i\in I}z_i\le 1-\prod_{i\in I}(1-\pi_i).
\]
A priority list with long-window probabilities $z_i/r_i$
gives equality on every initial segment. Some probabilities
may increase, lowering the corresponding bounds on $v$.
To compare these changes we take negative logarithms of the
failure probabilities. The product restriction then controls
partial sums. If the bound for a label is decreasing and
convex in this coordinate, its tangent bounds the change from
below. We can then put the steepest slopes first and use
summation by parts.

\emph{Verification of the one-label bound.}
Write $E=E_y$, $b=b_y$ and fix $0<z\le1$. In the integrand of
\eqref{win:live}, $\pi$ and $v$ occur only through
$\kappa=\pi e^{bv}$. Thus we may parametrize equality by
$0<\kappa<1/E(0)$ as follows.
\[
 J(\kappa)=\int_0^y\frac{\kappa\,dt}{1-\kappa E(t)},\qquad
 v=z-J(\kappa),\qquad e_v=e^{-bv},\qquad \pi=\kappa e_v .
\]
Indeed $\pi/(e_v-\pi E(t))=\kappa/(1-\kappa E(t))$.
Both $J$ and $\pi=\kappa e_v$ increase strictly and continuously
with $\kappa$. We need the full range $z\le\pi\le1$, including
the endpoint $\pi=1$. At $\kappa=z/2$ the integrand
is at most $z$ since $E\le1$, so $v\ge0$ and $\pi\le z$.
At $\kappa=1/(E(0)+\varepsilon)$ with $\varepsilon>0$, the slope bound gives
\[
 J(\kappa)\ge\int_0^y\frac{dt}{\varepsilon+m_0t}
 =\frac{1}{m_0}\log\left(1+\frac{m_0y}{\varepsilon}\right).
\]
Taking $\varepsilon=m_0y e^{-24}$ gives $J\ge10$ and $v\le-9$.
Thus $\pi\ge e^{9b}/(1+m_0)>1$ since $b\ge g>0.7$.
For fixed $\pi\in[z,1]$ the left side of
\eqref{win:live} increases strictly with $v$ as long as the
denominators are positive. Equality therefore gives the largest
permitted $v$, which we denote by $V_z(\pi)$. We allow negative
values so that the comparison remains defined at $z_i/r_i$.
We show that this bound is decreasing and convex
as a function of $\xi=-\log(1-\pi)$ for $\pi<1$.

For $z\le\pi<1$, put $D=J'(\kappa)$ and use primes for derivatives
in $\kappa$. Since $v'=-D$ and $\xi'=\pi'/(1-\pi)$, the slope of
$V_z(\pi)$ as a function of $\xi$ is
\[
 -\gamma=-\frac{(1-\pi)D}{\pi'},\qquad
 \pi'=e_v(1+\kappa bD)>0 .
\]
Differentiating once more, we need
\[
 \frac{(\pi')^2}{e_v}\gamma'
 =(1-\pi)D'-2bD^2-e_vD-\kappa b^2D^3\le0 .
\]
Only $D'$ can cause trouble. We shall bound it by $m_0 D^2$,
so the first two terms suffice when $m_0(1-\pi)\le2b$.
For smaller $\pi$ we retain $-e_vD$ as well. With
$I(t)=(1-\kappa E(t))^{-2}$ we have
\[
 D=\int_0^y I\le\frac{y}{1-\kappa E(0)},\qquad
 D'=2\int_0^y I(t)\frac{E(t)}{1-\kappa E(t)}\,dt\le m_0 D^2 .
\]
For the first inequality replace $E(t)$ by its upper chord
$E(0)(1-t/y)$ in $I(t)$ and integrate. For the second,
the line $E(t)-m_0(v-t)$ lies below $E(v)$ for $t\le v\le y$ and
reaches zero at $u=t+E(t)/m_0\le y$. Thus
\[
 m_0\int_t^y I(v)\,dv\ge
 m_0\int_t^u\frac{dv}{[1-\kappa E(t)+\kappa m_0(v-t)]^2}
 =\frac{E(t)}{1-\kappa E(t)} .
\]
Multiplying by $2I(t)$ and integrating over $t$ gives the bound
on $D'$ since, by symmetry,
$2\int_0^y I(t)\int_t^y I(v)\,dv\,dt=(\int_0^y I)^2$.

To control the $D'$ term in $\gamma'$ we also need a lower bound
on $e_v/D$. If $v\ge0$, then $\kappa\ge\pi$ and
$v\le z-\kappa y\le\pi(1-y)$. Thus $e_v\ge1-\pi(1-y)$ since
$b\le1$, and this also holds for $v<0$. Using $E(0)\le m_0y$ gives
\[
 \frac{e_v}{D}\ge\frac{e_v-\pi E(0)}{y}
 \ge\frac{1-\pi}{y}-(m_0-1)\pi
 \ge m_0(1-\pi)-2b .
\]
The last step uses $1/y\ge1$ and $2b>m_0-1$. This is the
reason for capping the slopes in $E_y$. Substitution in
the derivative above gives $\gamma'\le0$, as required.
Fix the slope
$-\gamma_0$ at any point in $z\le\pi<1$. The derivative of
$v+\gamma_0\xi$ in $\kappa$ is $(\gamma_0-\gamma)\xi'$. It is
nonpositive to the left of that point and nonnegative to the right,
so the tangent lies below the curve throughout this range.

\emph{Choosing the order.}
Give label $i$ weight $\gamma_i$ equal to the magnitude of
the slope at $\pi_i$ (zero if $\pi_i=1$), and order the
labels by nonincreasing weight. By the subset bound,
$z_i\le r_i\le1$, so $\pi_i^*=z_i/r_i\in[z_i,1]$. For every initial
segment ending at a positive weight,
\[
 \prod_{i=1}^k(1-\pi_i^*)
 =\prod_{i=1}^k\frac{r_i-z_i}{r_i}
 =1-\sum_{i=1}^k z_i\ge\prod_{i=1}^k(1-\pi_i)>0 .
\]
Thus every partial sum of $\xi_i^*-\xi_i$ up to the last
positive weight is nonpositive, by taking negative logarithms.
The same is true of the weighted sum by summation by parts,
since each partial sum gets the weight $\gamma_i-\gamma_{i+1}$
(with a final zero appended).

Now sum the tangent inequalities
\[
 V_{z_i}(\pi_i)\le V_{z_i}(\pi_i^*)+\gamma_i(\xi_i^*-\xi_i).
\]
The error terms have nonpositive sum by what we just proved.
For a zero weight the comparison holds directly, since
$\pi_i=1$ and $V_{z_i}$ is decreasing. Finally,
substituting $\pi=z_i/r_i$ and $v=z_i\delta$ in \eqref{win:live}
and dividing by $z_i$ gives \eqref{win:edge}, so
$z_i\delta_i=\max\{0,V_{z_i}(\pi_i^*)\}$. Summing the comparisons
gives $\Delta(y)\le\sum_i V_{z_i}(\pi_i)\le\sum_i z_i\delta_i$.
\end{proof}

Thus at one score level we have reduced all possible families
of labels to lists of positive numbers of sum at most one.
When a list uses mass $z$ out of the remaining $r$, the bound
on its contribution depends only on $(r,z)$. Appendix~\ref{win:initial}
constructs a nonnegative function of $r$ that drops by at least
this contribution on passing from $r$ to $r-z$. The drops
telescope, giving an upper bound on $\Delta(y)$ and thus on $F(y)$.

After six updates the upper polygons have area about $1.02030$
for $g=0.72$ and $1.02823$ for $g=0.72263539$. Both exceed one.
The argument allows a different list at every score level. A label of high
score, however, also occurs in every lower score tail. We
now exploit that dependence to recover the remaining area.

\subsection{Accounting for the rank of the winner}\label{win:weightsec}

\paragraph{The restrictions on scores.}
If almost every realization of one label had high score,
we would have to allow for that score at nearly every percentile,
even very low ones. This is where we need extremality. With
one exception, if a value beats its rivals often, an independent
draw from its own law must have an appreciable probability of
being \emph{smaller}. The bound proved in
Section~\ref{sec:rank} is expressed by the function
\[
 h(t)=\max\{0.150t,0.277t/(1+1.085t)\},\qquad 0\le t\le1 .
\]
The function $h$ is increasing. In the extremal game the maximum is
almost surely unique, so at almost every amount on a label the score
equals the strict winning probability $f$ of Section~\ref{sec:rank}.
Except at the distinguished minimum, Lemma~\ref{lem:rank} places
an offer of score $f>t$ at a percentile of at least $h(f)\ge h(t)$
on its label. Thus such offers can occupy at most a fraction
$1-h(t)$ of that label's distribution.

\paragraph{Finite game hypotheses.}\phantomsection\label{win:hyp}
Assume the labels are finite in number and independent, with bounded
amounts, independent uniform clocks, and fixed priority for ties.
There is no stream and the running reward rate is one. Suppose
$D\ge d>0$ and each ordinary amount is zero or strictly above $d$.
Write $q$ for the probability of no positive ordinary offer and assume
$0<q<1$. Every ordinary label fails with probability at least $q$,
and a failure has score zero. The distinguished offer wins whenever
all ordinary labels fail, and at $D=d$ only then. Thus $D$ has score
at least $q$, with equality at $d$.

Let $\beta q$ be a lower bound on the mass at $d$.
Combining these restrictions with the percentile bound, we require
for almost every $t\in[0,1]$
\begin{equation}\label{win:caps}
 \begin{aligned}
 \rho_i(t)&\le 1-\max\{q,h(t)\} &&(i\text{ ordinary}),\\
 \rho_D(t)&=1 &&(t<q),\\
 \rho_D(t)&\le 1-\max\{\beta q,h(t)\} &&(t>q).
 \end{aligned}
\end{equation}
For $g=0.72$ we take $\beta=0$ throughout $0<q<1$, so we need no
information about the mass at $d$. For $g=0.72263539$ we take
$\beta=0$ on $0<q<0.25$ and $\beta=0.45$ on $[0.25,0.52205]$.

We prove the bound $gP$ for every finite game satisfying these
hypotheses. In Section~\ref{win:return} we verify \eqref{win:caps}
for finite approximations of the extremal game and pass to the limit.

\paragraph{Integrating the excess area.}
Suppose we have continuous nonincreasing piecewise linear bounds
$g\le L\le F\le U$. Appendix~\ref{win:regions} improves on $L=g$
by testing proposed upper bounds on $F$ at individual points.
If such a bound forces $\int_0^1 F\le1$, our assumption $T>1$
rules it out.

We can afford to overestimate an individual height if the
same label then has to contribute less at other heights.
To make this trade we need to integrate \emph{before} maximizing
over labels' laws. The obstacle is that $\Delta$ is a sum over
labels but $F$ is not. Work with the area we have overestimated,
\[
          U-F=FU(1/F-1/U).
\]
The last factor is nonnegative. For the weight in the integral
we can use any nonnegative step function $W\le LU$ in place of
$FU$. This gives a lower bound in which the score tails enter
additively.

Under the \hyperref[win:hyp]{finite game hypotheses}, there
is one label on which we have even more information.
Every possible $D$ wins with probability at least $q$, so its
score tail is identically one below $q$. To use this exact
piece of the tail separately, reserve a fraction $\chi(y)$ of
$U(y)-F(y)$ for this purpose, $0\le\chi(y)\le1$, and require
$W\le(1-\chi)LU$. Then
\[
 F\le U-W(1/F-1/U)-\chi(U-F).
\]
With $1/F=1/g-\Delta$ and
$H(y)=\int_0^y W(v)\,dv$, the term due to label $i$
in the integral of $W\Delta$ is
\begin{equation}\label{win:contrib}
 \int_0^1 W(y)\Phi_i(x_i(y))\,dy
 =\int_0^1 \rho_i(x)H(y_i(x))\,dx=:\mathcal M_i .
\end{equation}
To see the equality, write $\Phi_i(x_i(y))$ as the integral
of $\rho_i(x)$ over $x_i(y)<x\le1$ (empty if $x_i(y)\ge1$).
For fixed $x$ the range of common scores is then simply
$0\le y<y_i(x)$.

We need something to compare with $\mathcal M_i$ that can
be summed without any error per label. A first possibility
is to charge a constant times the winning mass
$\int_0^1\rho_i(t)\,dt$. The sum of the masses is one, but
a unit of mass near the top of the score range can cost
much more than one near the bottom, since $H$ is increasing.
For instance, a constant charge per unit would have to accommodate
an offer that almost never occurs but wins whenever it does.
Instead, compare the winner with the winner of an independent
game. Its rank in this comparison is uniform, and a high rank
is possible only at a high score. Thus we can charge more at
high ranks and still know the total charge exactly.

Generate the amounts by independent uniform percentiles $u$,
in increasing order on each label. Conditional on an atom, $u$
is uniform on its percentile interval. Write $Q_i(u)$ for the
nondecreasing score. To compare winners of two independent games,
order the triples (amount, label priority, percentile)
lexicographically. The largest triple in a game is the
\emph{winning key}. The last coordinate breaks ties even between
two draws of the same atom on the same label, so independent
winning keys agree with probability zero.

Consider the product of the winner's percentile and its score.
In Example~\ref{ex:windows}, each label wins with probability $1/2$.
When the constant wins, its percentile remains uniform on $[0,1]$
and its score is $1/2$, so the product is uniform on $[0,1/2]$.
When the other label wins, it pays $2$. Its percentile is then
uniform on $[1/2,1]$, and its score is one. Mixing the two halves
gives the uniform law on $[0,1]$. The integral below uses a
uniform fraction of this product. Its density is logarithmic,
even though the product itself is uniform.

\begin{lemma}[The rank of the winning key]\label{win:rank}
Draw all the offers and let $i$ and $u$ denote the label and
percentile of the winner. With both $i$ and $u$ random, the product
$uQ_i(u)$ is uniform on $[0,1]$. In particular, for every bounded
measurable $Z$,
\begin{equation}\label{win:rankid}
 \sum_i\int_0^1\int_{1-\rho_i(t)}^1 Z(tu)\,du\,dt
       =\int_0^1(-\log r)Z(r)\,dr .
\end{equation}
\end{lemma}

\begin{proof}
For a fixed key on label $i$ at percentile $u$, define its rank as
the probability that the winning key in an independent game is at
most this large. In that game label $i$ must have percentile at most
$u$ and every rival must lose to the fixed key. These independent
events give rank $uQ_i(u)$.

The rank $R$ of the winning key has no atoms. Indeed label $i$ wins
with percentile in $du$ with probability $Q_i(u)\,du$, and
$uQ_i(u)$ is strictly increasing where $Q_i(u)>0$. Rank is
nondecreasing in the key by definition. Thus two independent winners
almost surely have distinct ranks in the same order as their keys.
Writing $C$ for the distribution function of $R$, we may therefore
compute the rank of the winning key by comparing ranks, which gives
$R=C(R)$ almost surely. For any $y$, the events $R\le y$ and
$R\le C(y)$ then agree up to a null set. Indeed, $R\le y$ implies
$R=C(R)\le C(y)$, while $y<R\le C(y)$ forces $R=C(y)$ by
monotonicity. Hence $C(C(y))=C(y)$. Since $C$ is continuous,
$C(0)=0$ and $C(1)=1$, every $r\in[0,1]$ is of the form $C(y)$.
Thus $C(r)=r$, proving uniformity.

Now, after drawing the winner, choose $t$ uniformly between
zero and its score $Q_i(u)$. The winner's density $Q_i(u)\,du$
cancels the denominator of this uniform density. The joint
law for label $i$ is therefore just $du\,dt$ on
$0<t<Q_i(u)$, or equivalently on $1-\rho_i(t)<u<1$ up to
endpoints. On the other hand, $tu$ is the uniform rank
multiplied by an independent uniform variable. Its density
at $r\in(0,1)$ is $\int_r^1 dv/v=-\log r$. Integrating
$Z(tu)$ in these two ways proves \eqref{win:rankid}.
\end{proof}

We can therefore charge any bounded measurable amount $Z(tu)$
at a point of this region and know the total charge exactly.
Write $J_i(Z)$ for the charge on label $i$, the double integral
in \eqref{win:rankid}. Subtracting it from $\mathcal M_i$ and
adding back the known sum gives
\[
 \begin{aligned}
 T\le{}&\int_0^1[U+W(1/U-1/g)-\chi(U-F)]\,dy\\
 &+\int_0^1(-\log r)Z(r)\,dr+\sum_i\big(\mathcal M_i-J_i(Z)\big).
 \end{aligned}
\]
For an ordinary label the aim is to cover $\mathcal M_i$
entirely, since even a small shortfall could be repeated on
arbitrarily many labels. For the one distinguished label we
can keep the actual bound on the difference.

To see what charge to try, consider the limit of a label
with $\sup_x\rho_i(x)$ tending to zero. By \eqref{win:inverse},
$|\log w_i|\le F(0)\sup_x\rho_i(x)$, so $y_i(x)$ approaches
$x$ uniformly. Also the percentiles $u$ in $J_i$ are all
near one. Thus $\mathcal M_i$ and $J_i(H)$ both agree with
$\int\rho_i(x)H(x)\,dx$ up to $o(\int\rho_i)$ by uniform
continuity. We take $Z=H+\ell$ and use a continuous piecewise
linear adjustment $\ell$ to cover the discrepancies at larger
tail probabilities.
For the $H$ term, reversing the order of integration gives
$\int_0^1(-\log r)H(r)\,dr=\int_0^1 W(y)\mathcal D(y)\,dy$,
where $\mathcal D(y)=\int_y^1(-\log r)\,dr=1-y+y\log y$ for $y>0$
and $\mathcal D(0)=1$. We require $Z$ to be nondecreasing.
For the remaining comparison the difficult labels are precisely
those on which the tail need not be small.

\subsection{How a new score level changes one label's contribution}

We now have a fixed total charge and a restriction on the
possible tails. It remains to compare the charge on a label
with what that label costs. Consider first the effect of
increasing a cap $t$ on its score.
On raising the cap, the charge increases at rate
$\int_{1-\rho(t)}^1 Z(tu)\,du$, where $\rho=\rho_i$ is the
original tail. The cost $\mathcal M_i$ changes at earlier
levels too, because a longer window on label $i$ reduces
the chance of survival for the fictitious trial.

We are estimating one term in the original integral, so we hold
the time profile $F$ fixed as we vary the tail.
The capped tail equals $\rho$ below $t$ and vanishes from $t$
onwards. For later use with the
distinguished label, allow the fixed profile to be any
member of the family
\[
 G=G_\theta=L+\theta(F-L),\qquad 0\le\theta\le1.
\]
Each $G$ is nonnegative, nonincreasing, and Lipschitz, with $L\le G\le F$.

Fix $\theta$. Above $t$ the truncated tail vanishes, so the slope
in \eqref{win:inverse} stays at its terminal value one. On $[0,t]$
write $Y_t(x)$ for the common score corresponding to $x$ with this
tail and profile $G$, and put $Y=Y_t(t)$. We seek absolutely
continuous $Y_t$ and $\log w_t$ satisfying the boundary conditions
below and the differential equations almost everywhere.
\begin{equation}\label{win:cut}
 Y_t'=w_t,\qquad (\log w_t)'=\rho(x)G(Y_t(x)),\qquad
 Y_t(0)=0,\qquad w_t(t)=1\quad(0\le x\le t).
\end{equation}
Set
\[
 \mathcal M_G(t)=\int_0^t \rho(x)H(Y_t(x))\,dx .
\]
At $t=1$ and $G=F$ this is $\mathcal M_i$. Raising $t$ adds
$\rho(t)H(Y)$ per unit increase at the upper limit. Moving
the terminal condition $w_t(t)=1$ to the right also lowers
the common score at earlier levels. We need to retain this
reduction in their contribution.

\begin{lemma}[Variation with the largest allowed score]\label{win:variation}
For each $0\le\theta\le1$, the solution of \eqref{win:cut} is unique and satisfies
\[
 1-g\le w_t(x)\le1,\qquad (1-g)x\le Y_t(x)\le x \qquad (0\le x\le t).
\]
In the coordinate $y=Y_t(x)$, put $\zeta(y)=w_t(x)$ and
$\widetilde\rho(y)=\rho(x)$. For almost every $t$,
\begin{equation}\label{win:der}
 \mathcal M_G'(t)=\rho(t)
 \left[H(Y)-G(Y)\int_0^t\rho(x)W(Y_t(x))\varphi_t(Y_t(x))\,dx\right],
\end{equation}
where, with derivatives taken in $y$, the function $\varphi_t$ satisfies
\[
 \varphi_t(0)=0,\qquad \varphi_t'(Y)=1,\qquad \varphi_t''=\widetilde\rho G' \varphi_t/\zeta\quad\text{a.e.}
\]
The function $\varphi_t$ is concave with $\varphi_t(y)\ge y$. The function $\mathcal M_G$ is
absolutely continuous.
\end{lemma}

\begin{proof}
\emph{Dependence on the terminal slope.}
Compare the solutions for caps $t$ and $b>t$. On the old
interval $[0,t]$ they obey exactly the same equations, except
that the new slope at $t$ may be smaller than one. We first
bound the resulting change everywhere on this interval in
terms of the change at its right endpoint.

Prescribe $w(t)=e^{-a}$ with $a\ge0$. Starting from $w=1$, iterate
\[
 w(x)\ \longmapsto\
 \exp\left(-a-\int_x^t \rho(v)G\left(\int_0^v w(u)\,du\right)dv\right).
\]
Since $G$ is nonincreasing, the map preserves order. Its first
iterate is at most one, so the iterates decrease to a solution by
bounded convergence. They dominate any function between zero and
one that the map sends to a larger or equal function. For $a=0$
this applies to $w_i$ from \eqref{win:inverse}, since $t\le1$ and
$G\le F$. Thus the solution $(Y_t,w_t)$ obtained at $a=0$ satisfies
the stated bounds.

Consider any solution $(\widehat Y,w)$ of terminal slope
$e^{-a}$. Since $w\le1$ and the map for $a=0$ sends $w$
to $e^a w$, we have $w\le w_t$ and $\widehat Y\le Y_t$.

Even for $a=0$ this only orders the two solutions. To
prove uniqueness, observe that the smaller slope can
increase no more in total than the larger one, although
at $a=0$ it must catch up by time $t$. Indeed, using
$\rho(x)=\PP(Q_i>x)$,
\[
 w(t)-w(0)=\int_0^t \rho(x)G(\widehat Y(x))w(x)\,dx
 =\E\int_0^{\widehat Y(\min(Q_i,t))}G(y)\,dy .
\]
The last integral can only increase if we replace $\widehat Y$ by
$Y_t$. Consequently
\[
 w(t)-w(0)\le w_t(t)-w_t(0),\qquad
 w_t(0)-w(0)\le1-e^{-a}\le a .
\]
The logarithmic difference is largest at zero, since its
derivative is $\rho(G(Y_t)-G(\widehat Y))\le0$. Using
$F(0)$ as a common upper bound on $G$, we have
$w(0)\ge e^{-2F(0)}$ whenever $0\le a\le F(0)$. Thus
\[
 0\le w_t(x)-w(x)\le\log w_t(x)-\log w(x)
 \le\frac{w_t(0)-w(0)}{w(0)}\le a e^{2F(0)}.
\]
Taking $a=0$ proves uniqueness. For $t<b\le1$ the solution at
$b$ restricted to $[0,t]$ has terminal slope $e^{-a}$ with
\[
 a=a_b=\int_t^b\rho(x)G(Y_b(x))\,dx\le (b-t)F(0).
\]
The comparison bounds $w_t-w_b$ and hence $Y_t-Y_b$ uniformly
on $[0,t]$ by a constant times $b-t$. Since $Y_b'\le1$, the
endpoint $Y_t(t)$ is Lipschitz in $t$. So is $\mathcal M_G(t)$,
by the Lipschitz bound on $H$.

\emph{The response at earlier scores.}
At a point $0<t<1$ of continuity of $\rho$ and differentiability
of $\mathcal M_G$, moving the endpoint to $b$ changes the log
slope at $t$ by $-a_b$. It is convenient to compute the
response of earlier scores per unit change in log slope
before multiplying by $a_b/(b-t)$.

There is a minor convention to make here. Ordinarily we
use $a=a_b$ and $(\widehat Y,w)=(Y_b,w_b)$ on $[0,t]$.
If $a_b=0$, however, uniqueness shows that nothing has
changed on this interval. As the final multiplier is then
zero, we can form the quotients using the solution obtained
by iteration with $a=(b-t)F(0)$ instead. In either case
$0<a\le(b-t)F(0)$. Let
\[
 D_a=\frac{Y_t-\widehat Y}{a},\qquad R_a=\frac{\log w_t-\log w}{a}.
\]
The bound on $(w_t-w)/a$ gives a uniform Lipschitz bound on $D_a$, which
vanishes at zero. By Arzelà--Ascoli we may pass to a subsequence
with $D_a\to D$ uniformly. Subtracting the two equations for the
logarithms gives
\[
 \begin{aligned}
 R_a(x)&=1-\int_x^t\rho(v)\frac{G(Y_t(v))-G(\widehat Y(v))}{a}\,dv\\
 &\longrightarrow 1-\int_x^t\rho(v)G'(Y_t(v))D(v)\,dv=:R(x).
 \end{aligned}
\]
Here $Y_t$ has a Lipschitz inverse, so $G$ is differentiable at
$Y_t(v)$ for almost every $v$. The Lipschitz bound on $G$ and
the uniform bound on $D_a$ justify dominated convergence. Likewise
$(w_t-w)/a\to w_t R$ by differentiation of the exponential, so
$D(x)=\int_0^x w_t R$.

An interval $dx$ of individual scores occupies $w_t(x)\,dx$
in the common score. Thus the last identity says that $R$
is the rate of change of $D$ in the common score. Write
$\varphi_t(Y_t(x))=D(x)$. Then
$\varphi_t'(Y_t(x))=R(x)$ and $R(t)=1$. Differentiating once more
gives the claimed equation almost everywhere. Since $D\ge0$ and
$G'\le0$, $R$ is nonincreasing. Thus $\varphi_t$ is concave with
slope at least one, and $\varphi_t(0)=0$ gives $\varphi_t(y)\ge y$.

In the difference quotient of $\mathcal M_G$, separate the new
interval $[t,b]$ from the change on $[0,t]$. This gives
\[
 \frac{1}{b-t}\int_t^b\rho(x)H(Y_b(x))\,dx
 -\frac{a_b}{b-t}\int_0^t\rho(x)\frac{H(Y_t(x))-H(\widehat Y(x))}{a}\,dx .
\]
When $a_b=0$ the second term vanishes because the earlier scores
are unchanged. Continuity at $t$ gives the limits $\rho(t)H(Y)$
for the first term and $\rho(t)G(Y)$ for $a_b/(b-t)$. Applying
the same dominated convergence argument to $H$ gives \eqref{win:der}
along the chosen subsequence, which suffices since the derivative
exists at $t$.
\end{proof}

The integral in \eqref{win:der} measures the reduction at earlier
levels. Estimating it by solving a different differential equation
for every possible tail would undo the advantage of working one level
at a time. We can avoid this because the whole tail to the
left of $t$ is at least as high as at $t$.

\paragraph{The case of a constant tail.}
Fix $\pi=\rho(t)$, the fraction of scores strictly above
$t$. First consider a tail of constant height $\pi$ on
$[0,t)$. This amounts to giving the capped score just two
possible values, $t$ with probability $\pi$ and zero
otherwise. In the common score coordinate $y$ the slope now satisfies
$\zeta_0'=\pi G$ and $\zeta_0(Y)=1$. We can vary the endpoint
$Y$ directly. The individual cap and its cost are
\[
  t=\int_0^Y\frac{dy}{\zeta_0(y)},\qquad
  \mathcal M_G(t)=\pi\int_0^Y\frac{H(y)}{\zeta_0(y)}\,dy .
\]
Differentiation in $Y$ gives the increase in cost per unit
increase in $t$. Both integrals gain an endpoint term, and
both gain weight at earlier scores because
$\partial_Y(1/\zeta_0)=\pi G(Y)/\zeta_0^2$. The ratio of
derivatives is $\pi K_G(\pi,Y)$, where
\begin{equation}\label{win:average}
 \begin{aligned}
 \zeta_0(y)&=1-\pi\int_y^Y G,\qquad
 A=\int_0^Y \zeta_0^{-2},\qquad A_H=\int_0^Y H \zeta_0^{-2},\\
 K_G(\pi,Y)&=\frac{H(Y)+\pi G(Y)A_H}{1+\pi G(Y)A}.
 \end{aligned}
\end{equation}
For the actual tail every earlier level has mass at least
$\pi$. Keep its endpoint $Y$ fixed in \eqref{win:average}.
Since $\zeta'=\widetilde\rho G$ and $\zeta(Y)=1$, we have
$\zeta_0\ge\zeta\ge1-g$. Thus $A,A_H$ are finite, but the
constant tail may reach the same $Y$ at a smaller individual
score,
\[
 \int_0^Y\frac{dy}{\zeta_0(y)}
 \le\int_0^Y\frac{dy}{\zeta(y)}=t .
\]
We shall show that the constant-tail calculation still
bounds the rate of increase from above. In fact the excess
$\rho(x)-\pi$ at earlier levels forces a further loss.
For that loss we want a bound in the original score $x$ that
does not depend on $Y_t$. Choose any nonnegative measurable
$\omega$ with $\omega(x)\le y W(y)$ for $(1-g)x\le y\le x$
away from step boundaries.

\begin{lemma}[Comparison with a constant score tail]\label{win:single}
For every fixed $G=G_\theta$ as above, $Y$ satisfies
\begin{equation}\label{win:feas}
 0\le Y\le t,\qquad \pi\int_0^Y L\le g,\qquad
 \int_0^Y\frac{dy}{1-\pi\int_y^Y L}\le t .
\end{equation}
For almost every $t$,
\begin{equation}\label{win:singleb}
 \mathcal M_G'(t)
 \le\pi K_L(\pi,Y)
    -\pi L(Y)\int_0^t\omega(x)(\rho(x)-\pi)\,dx .
\end{equation}
\end{lemma}

\begin{proof}
The bounds \eqref{win:feas} follow from $Y\le t$ and
$1-\pi\int_y^Y L\ge\zeta_0(y)\ge\zeta(y)\ge1-g$ by evaluating
at zero and integrating reciprocals. For \eqref{win:singleb}
we need a lower bound on the loss from the constant part of
$\rho$. In the individual score $x$ put
\[
 D(x)=\varphi_t(Y_t(x)),\qquad R(x)=\varphi_t'(Y_t(x)),\qquad
 B(x)=\zeta_0(Y_t(x)).
\]
To see which comparison to make, take the constant tail first.
Then $w_t=B$. As the endpoint $Y$ increases, the common
score corresponding to a fixed $x$ decreases. Indeed,
differentiating $x=\int_0^{Y_t(x)}1/\zeta_0$ at fixed $x$ gives
\[
 -\frac{1}{B(x)}\frac{dY_t(x)}{dY}
 =\pi G(Y)\int_0^{Y_t(x)}\zeta_0^{-2}.
\]
This suggests estimating $D/B$ also for the general tail.
We use the following identity, which covers $\pi=0$ as well.

By Lemma~\ref{win:variation}, $D'=w_t R$ and $R'=\rho G'(Y_t)D$
almost everywhere, with $R$ absolutely continuous. As
$B'=\pi G(Y_t)w_t$, the derivative of $D/B$ is $w_t P/B^2$,
where
\[
 P(x)=B(x)R(x)-\pi G(Y_t(x))D(x),\qquad
 P'=(B\rho-\pi w_t)G'(Y_t)D\le0 .
\]
The sign follows from $B\ge w_t$, $\rho\ge\pi$, $G'\le0$ and
$D\ge0$. With $a=w_t/B^2$ we have
\[
 (D/B)'=P a,\qquad \int_0^t a=A,\qquad
 P(t)+\pi G(Y)\int_0^t P a=1 ,
\]
where the last identity follows by integrating the first and using
$B(t)=R(t)=1$ and $D(0)=0$.

For a constant tail $P'=0$, so the terminal identity would give
$P=\alpha=(1+\pi G(Y)A)^{-1}$. For a general tail $P$ can fall
below $\alpha$ near $t$, but only after exceeding it earlier.
More precisely,
$\int_0^x(P-\alpha)a\ge0$ for every $x$. Indeed this is immediate
if $P(x)\ge\alpha$. Otherwise $P(t)<\alpha$, so subtracting the
terminal identities gives the inequality at $t$, and the integral
over $[x,t]$ is nonpositive. Hence
$D(x)=B(x)\int_0^x Pa\ge\alpha w_t(x)\int_0^x a$.

For the constant part of $\rho$ in \eqref{win:der}, this lower
bound supplies the factor $w_t$ needed to integrate by parts.
\[
 \int_0^t W(Y_t(x))D(x)\,dx
 \ge\alpha\int_0^t (H(Y_t(x)))'\int_0^x a(v)\,dv\,dx
 =\alpha\big[H(Y)A-A_H\big].
\]
Substituting $\alpha$ shows that
$H(Y)-\pi G(Y)\int_0^t W(Y_t(x))D(x)\,dx\le K_G(\pi,Y)$.
For the excess, $D(x)\ge Y_t(x)$ and $(1-g)x\le Y_t(x)\le x$
give $W(Y_t(x))D(x)\ge\omega(x)$ almost everywhere. Indeed,
$Y_t$ is strictly increasing, so only finitely many $x$ map to
step boundaries of $W$. Using
$G(Y)\ge L(Y)$ gives the subtraction in \eqref{win:singleb}.

It remains to show $K_G\le K_L$. Before normalization the weights
for $G$ consist of unit mass at $Y$ and density
$f_G=\pi G(Y)\zeta_0^{-2}$. Define $f_L$ analogously. The averages
agree when $\pi=0$. Otherwise the ratio
\[
 \frac{f_G(y)}{f_L(y)}=\frac{G(Y)}{L(Y)}
 \left(1+\frac{\pi\int_y^Y(G-L)}{1-\pi\int_y^Y G}\right)^2
\]
is nonincreasing and at least one. Choose $s$ with
$H(s)=k:=K_L(\pi,Y)$ and put $\lambda=f_G(s)/f_L(s)$.
Below $s$ the ratio is at least $\lambda$ and $H-k\le0$, while
above $s$ both inequalities reverse. Thus
$(H-k)f_G\le\lambda(H-k)f_L$ throughout. This comparison also
holds for the unit atom since $H(Y)\ge k$ and $\lambda\ge1$.
The right side sums to zero by definition of $k$, giving
$H(Y)-k+\int_0^Y(H-k)f_G\le0$ and hence $K_G\le K_L$.
\end{proof}

\subsection{The initial segment of the distinguished tail}\label{win:kernel-bound}

Every realization of $D$ wins at least when all ordinary offers
fail. Its score tail is therefore one below $q$. Choose any
$q_*\in[0,q]$ as the length of the initial segment on which to
use this fact. Appendix~\ref{win:num} takes the left endpoint of
the first interval in each row, even for a row with several intervals.

For $t<q_*$ the constant-tail calculation is exact, with $\pi=1$.
There is no excess $\rho(x)-\pi$ to deduct. Instead we can recover
part of the loss from replacing $F$ by $L$. We already reserved
$\chi(U-F)$ from the area estimate. Recovering $\chi(F-L)$ here
would give the known sum $\chi(U-L)$. For $q_*=0$ take $\chi=0$
and omit this step.

Keep $W$ fixed and vary $\theta$ from zero to one in
$G=G_\theta=L+\theta(F-L)$. In \eqref{win:cut} with constant
tail one, change variables to the common score. Its endpoint
$Y=Y(G)$ at individual score $q_*$ satisfies
\[
 q_*=\int_0^Y\frac{dy}{\zeta(y)},\qquad \zeta(y)=1-\int_y^Y G,\qquad
 \mathcal M_G(q_*)=\int_0^Y\frac{H(y)}{\zeta(y)}\,dy .
\]
The first integral increases strictly with $Y$ while $\zeta(0)>0$,
so the endpoint is unique. If $\zeta(0)$ tends to zero, the integral
diverges since $\zeta(y)\le\zeta(0)+y\|G\|_\infty$. Increasing
$G$ at fixed $Y$ decreases $\zeta$ weakly and thus increases the
integral weakly. To keep it equal to $q_*$, $Y$ can only decrease.

Increasing $G$ gives more weight to low common scores in
the integral for $\mathcal M_G$ but also removes some high
scores at the endpoint. Since the total weight is $q_*$,
we can measure the change by comparing the values of $H$
that receive and lose weight.

Write $Y_+,\zeta_+$ for the endpoint and slope at $\theta+h$,
$\dot G=F-L$, and $I_f(\theta)=\int_0^Y f/\zeta$ for $f=1,H$.
In the following identity only the first term comes from a
change of profile at fixed endpoint. The other two come from
moving $Y$, since
$\zeta(y)-\zeta_+(y)=h\int_y^{Y_+}\dot G+\int_Y^{Y_+}G$.
\[
 \begin{aligned}
 I_f(\theta+h)-I_f(\theta)
 &=h\int_0^{Y_+}\frac{f(y)}{\zeta(y)\zeta_+(y)}
                  \int_y^{Y_+}\dot G(v)\,dv\,dy\\
 &\quad+\left(\int_Y^{Y_+}G\right)
          \int_0^{Y_+}\frac{f(y)}{\zeta(y)\zeta_+(y)}\,dy
          +\int_Y^{Y_+}\frac{f(y)}{\zeta(y)}\,dy .
 \end{aligned}
\]
Both slope formulas extend beyond their respective endpoints.
Their minima occur at zero and are at least $e^{-F(0)}$ by
\eqref{win:cut}, since $G_\theta\le F(0)$ and $q_*\le1$.
For $f=1$ the left side vanishes. When $h>0$, $Y_+\le Y$,
so the last two terms are nonpositive and the last has magnitude
at least $Y-Y_+$ since $\zeta\le1$ there. The first term is
uniformly $O(h)$. Interchanging the two profiles when $h<0$
gives $|Y_+-Y|=O(|h|)$ throughout.

We can eliminate the moving endpoint without differentiating
it. Indeed, the last two terms have the form $(Y_+-Y)B_f(h)$,
where $B_f(h)$ uses interval averages (the point value on
a degenerate interval). By continuity,
\[
 B_f(h)\longrightarrow G(Y)\int_0^Y f/\zeta^2+f(Y).
\]
Subtract from the identity for $f=H$ the one for $f=1$
multiplied by $B_H(h)/B_1(h)$. The endpoint terms cancel
\emph{before} we divide by $h$, and the multiplier tends
to $K_G(1,Y)$ by \eqref{win:average}. We may now pass
to the limit in the difference quotient and interchange
the integrals to obtain
\[
 \dot{\mathcal M}_G(q_*)=-\int_0^Y k_G(v)\dot G(v)\,dv,\qquad
 k_G(v)=\int_0^v (K_G(1,Y)-H(y))\zeta(y)^{-2}\,dy .
\]
Although $K_G(1,Y)-H(y)$ can change sign, each of these initial
integrals is nonnegative. Substitute \eqref{win:average} and split
$A$ and $A_H$ at $v$. The products of integrals over $[0,v]$
cancel, leaving only differences of $H$ at ordered points.
\begin{equation}\label{win:kernel}
 \begin{aligned}
 (1+G(Y)A)k_G(v)
 &=\int_0^v (H(Y)-H(y))\zeta(y)^{-2}\,dy\\
 &\quad+G(Y)\int_0^v\int_v^Y
 (H(z)-H(y))\zeta(y)^{-2}\zeta(z)^{-2}\,dz\,dy\ \ge0 .
 \end{aligned}
\end{equation}
Extend $k_G$ by zero beyond $Y$ and choose a step function $\chi$
with $0\le\chi\le k_G$ almost everywhere for every $\theta$ and
$W\le(1-\chi)LU$. Since $\dot G=F-L\ge0$, replacing $k_G$ by
$\chi$ bounds the derivative from above independently of $\theta$.
The mean value theorem gives
\begin{equation}\label{win:deduct}
 \mathcal M_F(q_*)\le
 \mathcal M_L(q_*)-\int_0^1\chi(y)(F(y)-L(y))\,dy .
\end{equation}
For fixed $q_*$, Appendix~\ref{win:num} constructs such weights from $L,U$ alone.

\subsection{A finite bound for all decreasing tails}

We can now dispense with the individual windows. At each score
level the only information we retain about the label is the
height of its tail, a feasible endpoint $Y$ and the weighted
excess of the preceding tail over its present height. Integrate
\eqref{win:singleb} and subtract the charge $J_i(Z)$. For an
ordinary label the uncovered cost is at most the following
residual for a nonincreasing tail
$\rho$ and a measurable choice of $Y(t)$ satisfying \eqref{win:feas}
with $\pi=\rho(t)$.
\begin{equation}\label{win:res}
 \begin{aligned}
 \mathcal R(\rho,Y)=\int_0^1\bigg[&
 \pi K_L(\pi,Y(t))-\int_{1-\pi}^1 Z(tu)\,du\\
 &-\pi L(Y(t))\int_0^t\omega(x)(\rho(x)-\pi)\,dx\bigg]\,dt .
 \end{aligned}
\end{equation}
For the distinguished label, \eqref{win:deduct} already accounts for
$\mathcal M_F(q_*)$. Write $\mathcal R_D^*$ for \eqref{win:res}
with $\rho=\rho_D$, omitting only $\pi K_L$ for $t<q_*$.
We still subtract all of $J_D(Z)$. The inner integral in the
second line vanishes for $t<q_*$ since $\rho(x)=\pi=1$ there.
For $t\ge q_*$ it still includes every $0\le x\le t$.

Apply Lemma~\ref{win:single} with $G=F$ over the full interval
for each ordinary label and above $q_*$ for the distinguished
label. Take $Y_i(t)$ to be the corresponding endpoint $Y_t(t)$
from \eqref{win:cut}. The two terms involving $\chi$ now combine
to eliminate $F$, since $-\chi(U-F)-\chi(F-L)=-\chi(U-L)$.
Using \eqref{win:contrib} and \eqref{win:rankid} gives
\begin{equation}\label{win:sum}
 \begin{aligned}
 T&\le \mathcal B+\mathcal M_L(q_*)+
    \int_0^1(-\log r)\ell(r)\,dr+\mathcal R_D^*
    +\sum_{i\ne D}\mathcal R(\rho_i,Y_i),\\
 \mathcal B&=\int_0^1
 \left[U+W(1/U-1/g+\mathcal D(y))-\chi(U-L)\right]dy .
 \end{aligned}
\end{equation}
For fixed $L,W,q_*$ the constant-tail term $\mathcal M_L(q_*)$
is known. Only the residuals still depend on the laws. There
can be arbitrarily many ordinary labels, so we must bound a
single ordinary residual by zero uniformly over decreasing
tails and feasible endpoints. For $D$ only one residual enters,
and we can keep its actual upper bound.

We shall replace each of these maximizations by a maximum over
finite decreasing sequences. One grid records where to evaluate
the tail and another its height. Divide the \emph{score}
interval $[0,1]$ into $m$ equal cells, taking $\omega$
constant on each and choosing $q_*$ at a cell boundary, so
$m q_*\in\mathbb Z$. The \emph{probability} grid consists of
$u=j/n$ for $0\le j\le n$. For instance the row of
Appendix~\ref{win:num} for $0.47225\le q\le0.510$ uses
$q_*=0.47225$, on the score grid since $4000q_*=1889$ but
off the probability grid since $1000q_*=472.25$.

When we round $\pi$ up or down to a positive grid point $u=j/n$,
we know that $\pi\ge(j-1)/n$. For each score cell $I$ choose
$K_{I,j}$ and $l_{I,j}$ so that
\[
 K_L(\pi,Y)\le K_{I,j},\qquad 0\le l_{I,j}\le L(Y)
\]
whenever $t\in I$, $\pi\ge(j-1)/n$, and \eqref{win:feas} holds.
Write $t_I$ for the left endpoint of $I$ and set
\[
 \mathcal C_I(u)=u K_{I,j}-\int_{1-u}^1 Z(t_I v)\,dv,\qquad
 l_I(u)=l_{I,j}.
\]
For the distinguished label in cells ending at or before $q_*$,
omit $u K_{I,j}$ from $\mathcal C_I(u)$. Here the tail is one
almost everywhere, so we require $u=1$.
Put $\mathcal C_I(0)=l_I(0)=0$ and write $b_I=\int_I\omega$.

\paragraph{Allowed sequences.}
Fix the type of label and a test interval $[q_0,q_1]$ containing
$q$, with $q_*\le q_0$. Put $\mathcal U=\{0,1/n,\ldots,1\}$.
For a cell $I$ with left endpoint $t_I$, choose nonnegative lower
bounds $h_I\le h(t_I)$ and $p_{\min}\le\beta q_0$ valid throughout the
test interval. Write
\[
 \mathcal U(b)=\{u\in\mathcal U:u\le\lceil nb\rceil/n\}.
\]
For an ordinary label, set
$\mathcal A_I=\mathcal U(1-\max\{q_0,h_I\})$.
For the distinguished label, set
\[
 \mathcal A_I=
 \begin{cases}
   \{1\}, & t_I+1/m\le q_0,\\
   \mathcal U(1-\max\{p_{\min},h_I\}), & t_I\ge q_1,\\
   \mathcal U, & \text{otherwise}.
 \end{cases}
\]
An \emph{allowed sequence} is any nonincreasing sequence $(u_I)$ with
$u_I\in\mathcal A_I$ in each cell. Since $h$ is increasing and
$q_0\le q\le q_1$, rounding a tail value allowed by \eqref{win:caps}
at an interior point of $I$ either up or down to the grid gives
an element of $\mathcal A_I$. A cell that straddles $q$ imposes
no restriction on the distinguished choice.

\begin{lemma}[Rounding a decreasing tail]\label{win:grid}
For each tail satisfying \eqref{win:caps} and each measurable
choice of endpoints satisfying \eqref{win:feas}, the corresponding
residual $\mathcal R$ or $\mathcal R_D^*$ is at most the maximum
over allowed sequences of
\begin{equation}\label{win:disc}
 \frac1m\sum_I\left[\mathcal C_I(u_I)-
 l_I(u_I)u_I\sum_{J<I} b_J(u_J-u_I)\right].
\end{equation}
\end{lemma}

\begin{proof}
Sample positions independently across cells so that products
from different cells have the right means. We must round their
heights together to preserve the order. Simply rounding all
heights up could destroy the deduction for an earlier, higher tail.

Drop the deduction in \eqref{win:res} for pairs $x<t$ in
the same cell. This increases the bound weakly, since
$\rho(x)\ge\rho(t)$. Now sample one point independently and
uniformly in each cell. For different cells the two factors
in each product have independent samples, and $\omega$ is
constant on the earlier cell. Thus the expected sampled sum
equals the modified integral.
Write $\pi_I=\rho(s_I)$, $Y_I=Y(s_I)$, and
$J(s,u)=\int_{1-u}^1 Z(sv)\,dv$. We claim that we can choose the
scores so that the residual is at most
\[
 \frac1m\sum_I\left[
 \pi_I K_L(\pi_I,Y_I)-J(s_I,\pi_I)
 -\pi_I L(Y_I)\sum_{J<I}b_J(\pi_J-\pi_I)\right],
\]
with the same convention for omitting $K_L$ as in the residual.

For an explicit choice, fix the points from right to left,
each time keeping the conditional expectation at least as
large as before. Indeed, after multiplication by $m$, the
terms already fixed on the right involve the current cell
only through $-r b_I\rho(s_I)$ with $r=\sum_{J>I}\pi_J L(Y_J)$.
Averaging this and the current term over $s_I$ recovers their
previous expectation, with $\bar\pi_I=m\int_I\rho$ in the
later terms. An interior point satisfying \eqref{win:caps}
and attaining at least this average therefore exists.

To preserve the order of the $\pi_I$ we round them all with the
same shift $0<\theta<1$, taking $u=\lfloor n\pi+\theta\rfloor/n$
for $\pi=\pi_I$. This fixes zero and one and gives an allowed
sequence. Averaged over $\theta$, $u$ has mean $\pi$.
When $u=j/n>0$, we have $\pi\ge(j-1)/n$, so
$u K_{I,j}\ge u K_L(\pi,Y_I)$ for each retained term. For $u=0$
the contribution on both sides is zero. Since $Z$ is nondecreasing,
\[
 J(t_I,u)\le J(s_I,u)\le J(s_I,\pi)+(u-\pi)Z(s_I(1-\pi)).
\]
The second inequality bounds the integral on the added or removed
interval by using the value of the integrand at the old endpoint.

For the deduction, the risk is that rounding the current
probability up might also enlarge its distance from an earlier
probability. With a common shift the current value can move
up a grid step only if the earlier value moves up by at most
the same step, measured from their respective floors. In
detail, for $\pi'\ge\pi$ with rounded value $u'$, put
$a=\lfloor n\pi\rfloor/n$ and $a'=\lfloor n\pi'\rfloor/n$. Then
\[
 u(u'-u)\le \pi(u'-u)+(u-\pi)(a'-a).
\]
The left side minus the right is
$(u-\pi)[(u'-a')-(u-a)]$. If $u=a$ the first factor is nonpositive
and the second nonnegative. If $u=a+1/n$ both signs reverse.
Thus the product is nonpositive, and the right side has mean
$\pi(\pi'-\pi)$.

Since $u(u'-u)\ge0$, replacing $l_I(u)$ by the larger $L(Y_I)$
in the subtraction gives a lower bound on \eqref{win:disc}.
The preceding inequalities then bound \eqref{win:disc} from
below by an affine function of the rounded values. Its mean is the
sum in the claim, including the factor $1/m$. Some shift attains
at least this mean, proving the lemma.
\end{proof}

\paragraph{Backward recursion.}
Only two numbers from the earlier cells enter the optimization
at cell $I$. The last choice $v$ bounds the next choice $u$
by monotonicity. In \eqref{win:disc} the earlier choices enter
through $\sum_{J<I}b_J(u_J-u)$, so we need only their weighted
mean $r$, given by
\[
 \Omega_I=\sum_{J<I}b_J,\qquad
 r=\frac{\sum_{J<I}b_Ju_J}{\Omega_I}
 \quad\text{if }\Omega_I>0.
\]
Take $r=v$ if $\Omega_I=0$. In either case $v\le r\le1$. Choosing
$u\in\mathcal A_I$ with $u\le v$ gives the next state $(u,r')$, where
\[
 r'=u+(r-u)\frac{\Omega_I}{\Omega_I+b_I}
 \quad\text{if }\Omega_I+b_I>0,\qquad r'=u\quad\text{otherwise}.
\]
Omit the factor $1/m$ and let $\mathcal T_I(v,r)$ be the largest
remaining sum of brackets in \eqref{win:disc}. With $I^+$ denoting
the next cell and the value after the last cell set to zero,
\[
 \mathcal T_I(v,r)=\max_{\substack{u\in\mathcal A_I\\u\le v}}
 \left\{\mathcal C_I(u)-l_I(u)u\,\Omega_I(r-u)+\mathcal T_{I^+}(u,r')\right\}.
\]
Only states admitting a continuation are needed. In particular,
when the current choice must be one, the preceding value must be one.

Only the probability $v$ needs to lie on a grid. For the
mean $r$, which need not be a grid point even when every
tail probability is, we bound $\mathcal T_I(v,r)$ by a
line on $[v,1]$. We store its two endpoint values (equal
if $v=1$).

Indeed, start with zero after the last cell. Once we
substitute the next linear bound in the recursion, the
expression for each allowed $u\le v$ is affine in $r$,
since $r'$ is. Two endpoint tests therefore suffice for
the entire interval. This gives the bound back at the
first cell, where $v=r=1$, and division by $m$ restores
the factor in \eqref{win:disc}. Appendix~\ref{win:residuals}
uses comparisons across columns and polynomial interpolation
to check whole blocks of entries at once.

\begin{lemma}[Finite window inequalities]\label{win:finite}
Assume the \hyperref[win:hyp]{finite game hypotheses} of Section~\ref{win:sec}, including
\eqref{win:caps}, and suppose $T>1$. Consider either of the following
choices.
\begin{itemize}
 \item $g=0.72$, $0<q<1$, and $\beta=0$.
 \item $g=0.72263539$ and $0<q\le0.52205$, with $\beta=0$ for
       $q<0.25$ and $\beta=0.45$ for $q\ge0.25$.
\end{itemize}
For each target, the pairs $(q,F)$ arising from these games are
covered by finitely many tests. Each test specifies an interval
$[q_0,q_1]$, a cutoff $q_*\le q_0$, and a region of profiles with
common bounds $L\le F\le U$. For each test there are choices of
$W,\chi,\ell,\omega$ as above such that, with $m=4000$ and $n=1000$,
the recursion bounds \eqref{win:disc} by zero for every ordinary
label. If $d_*$ is the bound it gives for the distinguished label,
then $\mathcal R_D^*\le d_*$ and
\[
 \mathcal B+\mathcal M_L(q_*)+\int_0^1(-\log r)\ell(r)\,dr+d_*
 \ \le\
 \begin{cases}
 0.999598300 & (g=0.72),\\
 0.999999115 & (g=0.72263539).
 \end{cases}
\]
\end{lemma}

Appendix~\ref{win:num} verifies these inequalities. Starting
with the order bound near $1.02823$ at the larger target, the
rank comparison and the estimate on the initial distinguished
tail together bring the bound below one by $0.000000885$.
At the smaller target the margin is $0.000401700$. In both
cases Lemma~\ref{win:grid} allows us to discard all ordinary
residuals in \eqref{win:sum}. This contradicts $T>1$, so the
windows fit and give the required comparison under the finite
game hypotheses.

\subsection{Applying the windows to the extremal game}\label{win:return}

The extremal game may contain countably many labels and a Poisson
stream. We need finite approximations that preserve the restrictions
on scores as well as the benchmark.

\begin{proof}[Proof of Theorem~\ref{thm:windows}]
Consider the game of Theorem~\ref{thm:attain}. At almost every
positive amount on a label, except at $D=d$, Lemma~\ref{lem:rank}
gives probability at least $h(f)$ that an independent draw on the
same label is strictly lower. Here $f$ is the score. Since $h$
is increasing, scores above $t$ at such observations can occupy
only percentiles above $h(t)$. Each ordinary label fails with
probability at least $q$, and failures have score zero. The
distinguished score is always at least $q$ and equals $q$ at $d$,
so mass at least $\beta q$ there bounds the distinguished tail
above $q$ by $1-\beta q$. Together these give \eqref{win:caps}.

Retain finitely many labels, including the distinguished one,
and replace all omitted labels by one offer of their maximum.
Assign each stream point independently and uniformly to one of
$N$ groups. These groups are independent Poisson streams with
mark measure $\nu/N$. Each group gives one label paying its
largest amount, or zero if empty. Give each new label a fresh
independent uniform clock.

These replacements preserve the law of the ordinary maximum
and hence $q$ and $P$. They also preserve the law of the rival
maximum for each retained label $i$. Indeed, at a positive support
point $x$ with $\PP(X_i\le x)>0$, the probability that all rivals
are at most $x$ is $\PP(M\le x)/\PP(X_i\le x)$ in either game.
By \eqref{at:cal} this equals the original strict winning
probability. It bounds the new score from above, so the percentile
restriction still applies.

For the new labels it suffices to bound the chance of success.
The product of the failure probabilities of the retained ordinary
labels converges to the product over all ordinary labels, which
is positive since $q>0$. Dividing the full product by the retained
one shows that the omitted labels all fail with probability
tending to one. Each group
maximum is positive with probability $1-e^{-\gamma/N}$, where
$\gamma$ is the stream rate. Since $h(1)<1$, eventually every
new label fails with probability at least $h(1)$. Its failure
probability is also at least $q$, since the ordinary maximum
still vanishes with probability $q$. As failures have score zero,
this gives the ordinary bound in \eqref{win:caps} for every new
label.

We now have $V_{\rm finite}\ge gP$. To compare online values,
first replace the omitted maximum $X$ on its new label $i$ by
zero. By the lower bound in \eqref{at:trialbounds} with
$\epsilon=1$ this costs at most $\E A_i(X)\le\E X\le V\PP(X>0)$,
using \eqref{at:A} and the bound $V$ on regular amounts.
We may ignore the resulting zero label. Next restore the stream.
By Lemma~\ref{lem:slots} with $m=N$ on the whole interval, this
costs at most \eqref{at:sloterror} with $B=V$ and $J=1$.
The resulting game has value at most $V$, since it retains only
a subset of the original labels. Both errors vanish as the retained
sets exhaust the labels and $N\to\infty$, giving $V\ge gP$.

For $g=0.72$, there is no mass assumption, so $V=cP$ proves $c\ge0.72$.
The second choice of $g$ gives the conditional assertion.
\end{proof}

Since $c\le C<0.72263539$, the second guarantee excludes
$q<0.25$ outright. For $0.25\le q\le0.52205$ we still
need $p\ge0.45q$.

\section{The probability of an ordinary success}\label{cap:lower}

When all ordinary offers fail, the distinguished offer wins
even at its minimum $d$. To exclude the remaining games in
the range of the second window guarantee, we need to compare
the probability $q$ of this event with the mass at $d$ itself.
The required comparison is
\[
  p=\PP(D=d)\ge0.45q\qquad(0.25\le q\le0.52205).
\]

The selection frequency of $d$ itself tells us little about $p$.
Conditional on proposing $d$ the frequency is just $cq$, however
rare the proposal. Instead consider an ordinary trial at the
lower endpoint $a$ of the positive ordinary amounts.

Write $\Delta_a=a-d$. At the lower endpoint $a$, an ordinary offer
wins strictly if and only if $D=d$ and no other ordinary offer is
positive. In that case its winning margin is exactly $\Delta_a$.
For an atom at $a$ these two observations determine the selection
probability and the gain from a trial by Lemma~\ref{lem:cal}.
The same conclusion holds in the limit even if we have to use
different sources to approach $a$.

\begin{lemma}[Trials at the lower endpoint of ordinary amounts]\label{lem:contact}
If an ordinary source has an atom at $a$, use $y=a$ and keep that
source $i$ fixed. Otherwise, take positive support points $y$ decreasing
to $a$, allowing their ordinary sources $i$ to vary. Let $q_i$ denote
the probability of no ordinary success with label $i$ omitted.
Use $q_i=q$ for a stream trial, which leaves the original stream
present. Then
\[
 R_i(a)=cpq_i+o(1),\qquad A_i(a)=\Delta_a cpq_i+o(1),
 \qquad p=\PP(D=d).
\]
Both errors are zero for an atom at $a$. Conditional on reaching
and accepting the trial at $y$, the mean rejection price tends to $d$.
\end{lemma}
\begin{proof}
The difficulty is that $a$ need not belong to the support
of any one source. Calibration applies at the varying $y$,
whereas the later estimates use a common trial amount $a$.

At $y$ we know a set of wins of probability exactly $p q_i$.
On $\{D=d,\ \text{no other ordinary success}\}$ the trial
wins by $y-d$. Any other strict win requires a rival in
$(d,y)$. This is impossible at $y=a$, and when no source
has an atom at $a$ its probability tends to zero uniformly
in the source omitted. Indeed, the \emph{full} sample
almost surely has only finitely many positive offers, and
each one above $d$ strictly exceeds $a$. Eventually there
are none in $(d,y)$ even before we omit label $i$.
Bounded convergence therefore gives
\[
 \PP(M_{-i}<y)=p q_i+o(1).
\]
Lemma~\ref{lem:cal} gives $R_i(y)=c\PP(M_{-i}<y)$, and
$G_i(y)=0$ on the ordinary support by Theorem~\ref{thm:attain}.
Hence $A_i(y)=c\E(y-M_{-i})_+$ by \eqref{at:G}. The event of
probability $p q_i$ already gives a margin of at least $\Delta_a$,
and no win has margin greater than $y-d$. Consequently
\[
 cp q_i\le R_i(y),\qquad
 \Delta_a cp q_i\le A_i(y)\le(y-d)R_i(y).
\]
Together the bounds give, at the actual support points,
\[
 R_i(y)=cp q_i+o(1),\qquad A_i(y)=\Delta_a cp q_i+o(1).
\]
At $y=a$ both are exact. Conditional on selection, the mean
excess over the rejection price is $A_i(y)/R_i(y)$. Since
$p q_i\ge pq>0$, the mean price on these trials is therefore
$y-A_i(y)/R_i(y)=a-\Delta_a+o(1)=d+o(1)$.

It remains to lower the trial from $y$ to $a$.
The gain changes by at most $y-a$, since $A_i'=R_i\in[0,1]$.
For the probability of acceptance we must count times when
the rejection price lies between $a$ and $y$. If $t<t'$
are two such times, the pending set at $t'$ is a subset
of the one at $t$. Keeping just this smaller set at both
times gives $W_i(t)-W_i(t')\ge\kappa(t'-t)$ by
Lemma~\ref{lem:slope}. The same $\kappa$ works up to
expiry since $\mu((0,\infty))<\infty$ by
Theorem~\ref{thm:attain}.
Thus $R_i$ changes by at most $(y-a)/\kappa$, independently
of $i$.

\end{proof}

Thus a small $p$ makes acceptance rare and the mean gain per
\emph{trial} small. The gain per acceptance still tends to $a-d$.
After rejecting $D$, the player will normally welcome $a$ near
expiry. To make the resulting lower bound on the gain
effective, we must keep $a-d$ from being too large. This is
where the first window guarantee enters. Since the player
must take $d$ with probability $cq\ge0.72q$ when it is proposed,
$d$ must be large enough to compete with waiting over at least
that much time on average.

Throughout this section, $\eta=1-c$, $\bar d=\E D$, and $s=1-t$
is the time remaining at elapsed time $t$. We first bound all
amounts in terms of $q$. The rule that ignores every ordinary
offer and takes $D$ at its uniform arrival time $t_D$ earns
$t_D+D$, so $V\ge\bar d+1/2$.
On $\{O=0\}$, we have $M=D$. On the complementary event, $M\le V$
by Theorem~\ref{thm:attain}. Independence of $D$ and $O$ now
allows us to use $\bar d\le V-1/2$ in $V=c(1+\E M)$, giving
\begin{equation}\label{cap:wait}
 V\le c(1+q\bar d+(1-q)V)\le c(1+V-q/2)
 \quad\Longrightarrow\quad
 V\le \frac{c(2-q)}{2(1-c)} .
\end{equation}

\subsection{The decision at the distinguished minimum}

The benefit of waiting depends on precisely which labels have
already failed. Even with one ordinary label, the decision can
change abruptly while the player waits.

\begin{example}[A change in the decision at a failure]\label{ex:jump}
Take a constant $0.85$, unit running reward and a single
ordinary offer paying $1.4$ or $0$ with equal probabilities.
With $s$ time left when the constant arrives, its rejection
price is $s$ if the ordinary offer has already failed. If it
is still pending, a failure again leaves $s$ in running reward.
On success the player takes $1.4>s$, having earned the running
reward for a uniform time in $[0,s]$. The price is therefore
\[
 \tfrac12(1.4+s/2)+\tfrac12 s=0.7+0.75s.
\]
Thus the player takes $0.85$ for $s<0.85$ after a failure and for
$s<0.20$ while the other label is pending, with indifference at
each cutoff.
\end{example}

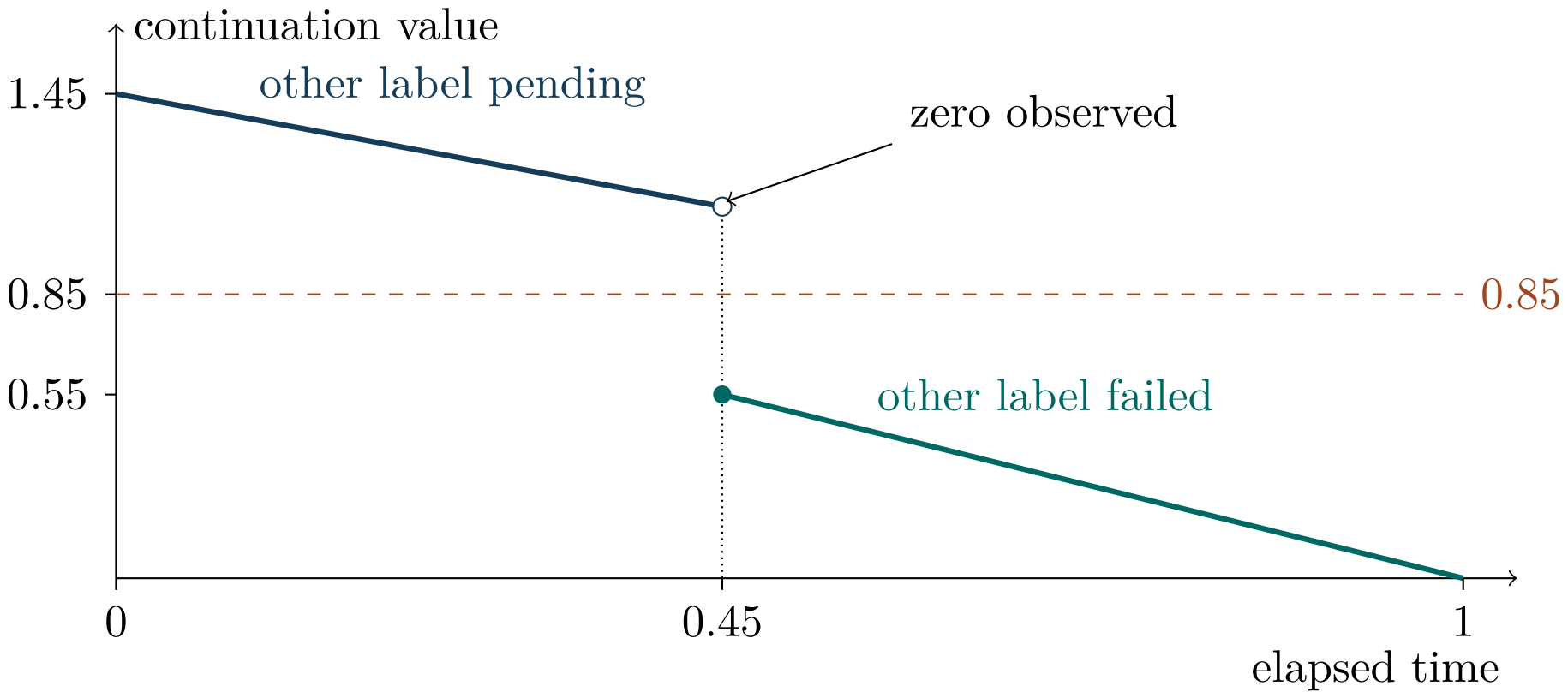
\begin{figure}[htbp]
\centering
\begin{tikzpicture}[x=10.4cm,y=2.58cm,font=\small]
\draw[->,thin] (0,0)--(1.04,0) node[below left,yshift=-12pt]{elapsed time};
\draw[->,thin] (0,0)--(0,1.66) node[right]{continuation value};
\draw[thin,dashed,rustink] (0,.85)--(1,.85) node[right]{$0.85$};
\draw[thin,densely dotted] (.45,0)--(.45,1.1125);
\draw[blueink,line width=1.2pt] (0,1.45)--(.45,1.1125);
\draw[tealink,line width=1.2pt] (.45,.55)--(1,0);
\draw[blueink,fill=white] (.45,1.1125) circle[radius=2pt];
\fill[tealink] (.45,.55) circle[radius=2pt];
\node[above,blueink] at (.25,1.36) {other label pending};
\node[right,tealink] at (.552,.55) {other label failed};
\draw[->,thin] (.576,1.30) node[above right]{zero observed} -- (.453,1.128);
\foreach \x/\lab in {0/0,.45/0.45,1/1}{\draw (\x,0)--(\x,-.035) node[below]{$\lab$};}
\foreach \y/\lab in {.55/0.55,.85/0.85,1.45/1.45}{\draw (0,\y)--(-.008,\y) node[left]{$\lab$};}
\end{tikzpicture}
\caption{The decision in Example~\ref{ex:jump}. The acceptance
cutoffs in elapsed time are $0.80$ while the ordinary label is
pending and $0.15$ after it has failed. Fix the failure at $0.45$
and vary the arrival time of the constant. The rejection price
jumps from $1.1125$ to $0.55$, skipping $0.85$.}\label{fig:jump}
\end{figure}

With many labels even the value of the ordinary game for a
single pending set can be hard to compute. Fortunately we need
its exact value only if it is below $d$. Compare $d$ with the
return from waiting for the first positive ordinary offer.
A return above $d$ justifies rejection. In the opposite case
the sign of the comparison persists as time and labels run out.
Every positive offer then pays at least as much as continuing
with this rule, making the rule itself optimal.

Omit identically zero labels. For each ordinary label $i$, write
$p_i=\PP(X_i>0)$ for its success probability and $k_i=-\log(1-p_i)$.
The odds of success $K_i$ and the conditional mean $m_i$ on success
are given by
\[
 K_i=e^{k_i}-1=\frac{p_i}{1-p_i},\qquad m_i=\E[X_i\mid X_i>0].
\]
For stream rate $\gamma=\nu((0,\infty))$, the probability of no
ordinary success is $q=e^{-\gamma}\prod_i(1-p_i)$, so
$\lambda=-\log q=\gamma+\sum_i k_i$.

Relative to taking $d$, the rule earns the running reward and
the excess of the first success over $d$, but loses $d$ if there
is no success. Divide by the probability of no success. The
expected loss becomes $d$ and the two gains sum to $B$ below.
The calculation applies to any nonnegative $d$ no larger than
the smallest possible positive ordinary offer.

{\displaywidowpenalty=10000 \begin{lemma}[The rule that takes the first positive offer]\label{lem:first}
Remove $D$. Let $S$ be the set of pending ordinary labels and $s>0$
the time left. Write $v_S(s)$ for the online value of this remaining game, and
$w_{\rm first}(S,s)$ for the value of taking its first positive offer.
Lemma~\ref{lem:slope} applies to this game as well.
To keep track of the probability of reaching each time, put
\[
 G_{S,s}(z)=e^{s\gamma z}\prod_{i\in S}(1+K_i z),\qquad
 q(S,s)=1/G_{S,s}(1).
\]
Here $q(S,s)$ is the probability of no further ordinary success
given $S$ and $s$. At a fixed remaining time, we abbreviate these
quantities by $G_S(z)$ and $q_S$. The set subscript distinguishes
this product from the trial objective $G_i$ in \eqref{at:G}.
Define the following function of the pending set and the time left.
\begin{align*}
 B(S,s)&=\left(1+\int (y-d)\nu(dy)\right)s\int_0^1G_S(z)\,dz\\
 &\qquad+\sum_{i\in S}K_i(m_i-d)\int_0^1G_{S\setminus\{i\}}(z)\,dz .
\end{align*}
Then
\[
 w_{\rm first}(S,s)-d=q_S(B(S,s)-d),\qquad
 (d-v_S(s))_+=(d-w_{\rm first}(S,s))_+ .
\]
\end{lemma}}

\begin{proof}
Let $z$ be the fraction of the remaining horizon still to run.
Label $i$ has given no success in the first fraction $1-z$ with
probability $1-p_i(1-z)=(1-p_i)(1+K_i z)$. Multiplying over $S$
and including the stream factor $e^{-s\gamma(1-z)}$ gives
$q_S G_S(z)$ for the probability of reaching this time without
a success.

The running reward and the excess over $d$ on stream
selections both follow from this survival probability.
We integrate it against $s\,dz$ for the former and against
$s\int(y-d)\nu(dy)\,dz$ for the latter.

For a label $i$, however, we have to reach its arrival with
$i$ itself omitted. Conditional on its arrival time, that
probability is $q_S G_{S\setminus\{i\}}(z)/(1-p_i)$.
Thus the coefficient of $G_{S\setminus\{i\}}(z)$ is
$q_S p_i(m_i-d)/(1-p_i)=q_S K_i(m_i-d)$, with integration
against $dz$ since the arrival is uniform on the remaining
horizon. Altogether we obtain $q_S B(S,s)$, from which we
must deduct $d$ on expiry, an event of probability $q_S$.
This proves the first identity.

Factoring out $q_S$ lets us decide the sign by comparing $B(S,s)$
with $d$. For $0\le z\le1$ the factor $e^{s\gamma z}$ is
nondecreasing in $s$, and adding a label multiplies the product
by $1+K_i z\ge1$. All coefficients in $B$ are nonnegative.
Thus if $B(S,s)\le d$, the inequality persists as time runs out
and labels leave the pending set. The first identity then gives
$w_{\rm first}\le d$ in every future state. Against this continuation
value, every positive offer is worth taking and a zero can be rejected.

For finitely many labels, let $N$ count all observations and let
$L$ bound all payoffs. We claim that $v_S(s)\le w_{\rm first}(S,s)
+L\PP(N>j)$ for every integer $j\ge0$. For $j=0$ this follows
since both rules earn the full running reward if $N=0$.
For the induction step, condition on the first observation. After
rejection the induction hypothesis bounds the difference of the
two continuation values by $L$ times the conditional probability
that more than $j$ observations remain. Taking the maximum with
the observed amount cannot increase this difference, and the
first-positive rule attains that maximum against its own continuation.
Averaging proves the claim for $j+1$. Since the stream has finite
rate, $\PP(N>j)\to0$, proving optimality.

For countably many labels, each finite prefix $T\subset S$ has
$B(T,s)\le B(S,s)\le d$ and $q_T\ge q_S$. Both factors in the
deficit $q_T(d-B(T,s))$ are therefore at least as large as for
$S$, so $w_{\rm first}(T,s)\le w_{\rm first}(S,s)$. Thus
$v_T(s)\le w_{\rm first}(S,s)$, and the same holds for $v_S(s)$
by \eqref{at:cut}.

Finally, if $B>d$, then $v_S(s)\ge w_{\rm first}(S,s)>d$,
so both positive parts vanish.
\end{proof}

The sign of $B(S,s)-d$ therefore determines the decision. When
rejecting $d$ is better, the first-positive rule gives a lower
bound on the improvement. When taking $d$ is better, the lemma
gives the entire advantage over optimal continuation.

For example, consider the decision at $d=0.85$ in
Figure~\ref{fig:jump}. Just before the failure, there is one pending
label, with $K_i=1$ and $m_i=1.4$. At $s=0.55$, we get
\[
 B=0.55(1+1/2)+(1.4-0.85)=1.375 .
\]
Rejecting is better by at least $(1.375-0.85)/2=0.2625$. Just after
the failure, $B=0.55$ and $q_S=1$, so taking the offer is better by
exactly $0.30$. We need to average these advantages over the clocks.

\subsection{The time available to accept the minimum}

Fix the ordinary arrival times, including those after play has
ended. Write $S_s$ for the ordinary labels still pending with $s$
units left. If the distinguished offer were to arrive then, the
price of rejecting it would be $v_s=v_{S_s}(s)$.

A trial at $d$ wins just when all ordinary offers fail, so
calibration gives selection probability $cq$. The probability
of eligibility, $\E\int_0^1\ind_{\{v_s<d\}}\,ds$, is at least
this large, since the player may already have stopped. As
$v_s\ge s$, we get $d\ge cq$. We improve this by estimating how
much of the last $d$ units of time is lost to the prospect of
ordinary successes. To combine the contributions of different
sources, we sum their log rates above each level.

\begin{lemma}[Time available for accepting the minimum]\label{lem:cutoff}
Let $F_O(y)=\PP(O\le y)$. Denote the integral of the negative
logarithm of $F_O$ by $K_O$ and the duration with rejection price
below $d$ by $T_d$. Thus
\[
 K_O=\int_0^V-\log F_O(y)\,dy,\qquad
 T_d=\int_0^1\ind_{\{v_s<d\}}\,ds .
\]
For $d\le1$ and $0\le\delta\le\min(d,1/2)$ such that
$\delta+\lambda(d+\delta)/2\le K_O$, we have
\begin{equation}\label{ran:13}
 cq\le\E T_d\le d(1-\delta)+\max(d,1/2)\delta^2 .
\end{equation}
\end{lemma}

\begin{proof}
At $s=d$, waiting to expiry already matches $d$. An ordinary
label still pending at that time makes it worth waiting longer,
for two reasons. Its excess over $d$ can be collected, and even
a success paying only $d$ lets us collect running reward until
its arrival. The difficulty is that the label may disappear
while we wait. First we quantify its contribution as long as
it remains pending.

Write $U_i=1-t_i$ for the remaining time when $i$ arrives.
The $U_i$ are independent uniforms and $S_s=\{i:U_i<s\}$.
Throughout $d-\delta\le s<d$, eligibility requires
\[
        d>B(S_s,s)\ge s+s\,b_0+\sum_{U_i<s} b_i ,
\]
where the contributions from the stream and labels are
\[
 b_i=K_i\left(m_i-d+\frac{d-\delta}{2}\right),\qquad
 b_0=\int (y-d)\nu(dy)+\gamma\frac{d-\delta}{2}.
\]
Indeed, keep only the constant term of $G_{S_s}$ in the
prize gains and the constant and linear terms in the running
reward. Its linear coefficient $s\gamma+\sum_{U_i<s}K_i$
enters with factor $s/2\ge(d-\delta)/2$. All terms omitted
from these products are nonnegative. For infinitely many pending
labels, apply this estimate to each finite subset and use the
monotonicity of $B$ under inclusion.

The total weight $b_0+\sum_i b_i$ is at least
$K_O-\lambda(d+\delta)/2\ge\delta$. To see this, integrate
\[
 -\log F_O(y)=\nu((y,\infty))-\sum_i\log(1-\PP(X_i>y))
 \le \nu((y,\infty))+\sum_i\frac{\PP(X_i>y)}{1-p_i}
\]
from $d$ to $V$. Since $F_O\ge q$ on $[0,d]$, the integral
on the left is at least $K_O-\lambda d$. The right side integrates
to the excess terms $\int(y-d)\nu(dy)+\sum_iK_i(m_i-d)$ in the
weights. The remaining terms add $(d-\delta)(\gamma+\sum_i K_i)/2$,
at least $(d-\delta)\lambda/2$. The weights are summable since
the amounts are bounded, $\sum_i p_i<\infty$, and $K_i\le2p_i$
except for the finitely many labels with $p_i>1/2$.

\emph{Delay due to pending labels.}
To stay in the interval $[d-\delta,d]$ where the estimate
applies, keep the stream weight and finitely many label weights,
scaling them down proportionally if their sum exceeds $\delta$.
Call the resulting weights $\omega_0,\omega_i$, set all others
to zero and put $\theta=\omega_0+\sum_i\omega_i\le\delta$.

If the pending set stayed fixed, we could charge each
pending label its full weight and obtain the linear
improvement $d\delta$ in expectation as $\theta\to\delta$.
In the estimate for $i$ alone, give every other source its full
delay first, even if some of those labels have meanwhile arrived.
Count for $i$ only time left over before its own arrival.
Thus, writing $L(s)$ for the weight available at $s$, the
starting point for charging $i$ is $t_{-i}$, where
\[
 L(s)=s\omega_0+\sum_{U_i<s}\omega_i,\qquad
 t_{-i}=d-d\omega_0-\sum_{j\ne i,\,U_j<d}\omega_j .
\]
Now $t_{-i}$ is independent of $U_i$. We can count the weight
$\omega_i$ only up to the remaining time before $i$ arrives,
and only if it is still pending at $t_{-i}$. More precisely,
$T_d\le d-\Delta s$, where
\[
 \Delta s=\omega_0(d-L(d))+\sum_i g_i,\qquad
 g_i=\min\{\omega_i,(t_{-i}-U_i)_+\}.
\]
We have $0\le\Delta s\le L(d)\le\theta$, since $g_i$ vanishes for
$U_i\ge d$. We show that every eligible $s$ satisfies $s\le d-\Delta s$.
This holds already for $s\le d-L(d)$. Otherwise $s\ge d-\delta$,
so eligibility implies $s+L(s)\le B(S_s,s)<d$.

If every $i$ with $g_i>0$ is pending at $s$, then
$\Delta s\le L(s)$, since also $\omega_0(d-L(d))\le\omega_0s$.
If some such label has already arrived, then $s\le U_i<t_{-i}$.
All terms in $\Delta s$ other than $g_i$ sum to at most $d-t_{-i}$.
The truncation $g_i\le t_{-i}-U_i$ now gives
$\Delta s\le d-t_{-i}+g_i\le d-U_i\le d-s$ in this case too.
This proves the claim.

The cost of this precaution is only quadratic in $\omega_i$.
Indeed, conditional on the other arrival times we have
$\omega_i\le t_{-i}\le1$ since $\theta\le d\le1$. In the
integral over $U_i$ we lose just a triangle of area
$\omega_i^2/2$ from the rectangle of height $\omega_i$
and width $t_{-i}$. Since $\E t_{-i}=d-d(\theta-\omega_i)$,
\[
 \E g_i=\omega_i\bigl[d-d(\theta-\omega_i)-\omega_i/2\bigr]
       \ge\omega_i\bigl[d-\max(d,1/2)\theta\bigr],
\]
because $0\le\omega_i\le\theta$. The stream contributes
$\omega_0(d-d\theta)$ in expectation since $\E L(d)=d\theta$.
Summing gives $\E\Delta s\ge d\theta-\max(d,1/2)\theta^2$.
As the lists increase to all labels, $\theta\to\delta$ since the
original weights sum to at least $\delta$. The duration $T_d$
refers to the full game throughout, so $\E T_d\le d-\E\Delta s$
gives the claimed upper bound in the limit.

For the lower bound, calibration at $d$ gives
\[
 cq=\E\int_0^1 H_D(1-s)\ind_{\{v_s<d\}}\,ds\le\E T_d ,
\]
where we replaced the indicator of reaching the distinguished clock
by one.
\end{proof}

\subsection{Probability of the distinguished minimum}

Return to the trial at $a$. We now have an upper bound on
the gain per selection, $a-d$ in the limit, because we have
a lower bound on $d$. The other half of the argument gives
a lower bound on the gain per \emph{trial}. Dividing then
forces enough selections, and by calibration enough mass at $d$.

\begin{lemma}[Mass at the distinguished minimum]\label{lem:mass}
If $0.25\le q\le 0.52205$, then $p=\PP(D=d)\ge 0.45q$.
\end{lemma}

\begin{proof}
We first derive estimates valid for every $q\in(0,1)$.
Take the sources $i$ of Lemma~\ref{lem:contact}, using a constant
sequence for an atom at $a$. Omitting $i$ raises the probability
of no ordinary success from $q$ to $q_i$ for a label and leaves
$q_i=q$ for a stream trial. Withholding $i$ in the experiment
of Lemma~\ref{lem:survival} gives an expiry probability
$\alpha_i$. The contribution to $R_i(a)$ from trials after the
distinguished arrival at $t_D$ is
\[
 R_i^{\rm after}(a)
 =\E\int_0^1 H_i(t)\ind_{\{W_i(t)<a\}}\ind_{\{t_D<t\}}\,dt .
\]
Pass to a common subsequence of these bounded quantities along which
\[
 q_i\to\bar q\in[q,1],\qquad
 \alpha_i\to\alpha_{\rm exp},\qquad R_i^{\rm after}(a)\to R_{\rm after} .
\]
Here $\alpha_{\rm exp}$ concerns play with the trial withheld,
whereas $\bar q$ concerns only the other offers. Put $R_a=cp\bar q$.
Lemma~\ref{lem:contact} gives
\[
 R_i(a)\to R_a,\qquad A_i(a)\to R_a\Delta_a .
\]

\paragraph{Before and after the distinguished arrival.}
It would be convenient to put $\bar q=q$ in $R_a=cp\bar q$.
But withholding the only ordinary label in a game without
a stream gives $\bar q=1$, however small $q$ is. The same
operation also makes the game more likely to run to expiry.
In particular a trial taken after $D$ might have been the
only ordinary success, in which case withholding it can
turn a selection into an expiry. We quantify this effect
and bound the part of $R_a$ that it misses,
\begin{equation}\label{cap:trial}
 \alpha_{\rm exp}\ge\eta+(\bar q-q)R_{\rm after},\qquad
 R_{\rm after}\ge R_a-2p^2\Delta_a^2 .
\end{equation}
Actual expiry implies expiry with $i$ withheld. To see how
withholding a label can create additional expiries, mark the
times after $D$ when play with $i$ withheld is still active
and the rejection price for $i$ is below $a$. The independent
clock of $i$ falls in this set with probability $R_i^{\rm after}(a)$.

Keep all arrival times of the labels and the distinguished
amount fixed, but resample the ordinary amounts and the
stream independently. With probability $p_iq_i$ we obtain
a sample with $i$ the only ordinary success.

On the marked event, the rejection of $D$ in the first sample persists, since
its price depends only on the arrival times and no earlier
positive offer intervenes. Both plays reach the marked time.
The actual rule then takes $i$ because the price is unchanged
and the amount is at least $a$. With $i$ withheld there is
nothing left to take.
Since resampling preserves the law of the game,
\[
 \alpha_i\ge\eta+q_i p_i R_i^{\rm after}(a)
             =\eta+(q_i-q)R_i^{\rm after}(a).
\]
For a stream trial $q_i=q$ and the extra term vanishes. The first
inequality in \eqref{cap:trial} follows on taking limits.

For the second inequality, suppose $D$ is still pending. Waiting
for it and taking it gives a rejection price of at least $\E D+s/2$,
since the remaining wait is uniform on $[0,s]$. As $D\ge a$
outside $\{D=d\}$, this price is at least
$a-p\Delta_a+s/2$. Thus $a$ can be eligible before $D$ only if
$s<2p\Delta_a$. At remaining time $s$, the probability that $D$ is
pending is $s$, so
\[
 R_i(a)-R_i^{\rm after}(a)\le
 \int_0^{\min(1,2p\Delta_a)}s\,ds\le 2p^2\Delta_a^2 .
\]
Taking limits proves the second inequality.

\emph{Trials after $D$.}
Near expiry the mean rejection price tends to zero, although
the price with a particular label pending need not. To bound
the probability of selection we find an interval on which $a$
is eligible for \emph{every} pending set. For the expected gain
we can average over pending sets. We shall use an upper bound
$\bar V$ on $V$. First take $\bar V=V$.

For $x\in[q,1]$, write $\Gamma_x=1+\bar V\log(1/x)$. Let
$u=\min(1,(a-\bar V(1-\bar q))_+)$ and set
\[
 B_a=\int_0^u(1-s)\,ds=u-u^2/2,\qquad
 I_a=\int_0^1(1-s)(a-\Gamma_{\bar q}s)_+\,ds .
\]
Then
\begin{equation}\label{cap:trial2}
 R_{\rm after}\ge\alpha_{\rm exp} B_a,\qquad
 R_a\Delta_a\ge\alpha_{\rm exp} I_a .
\end{equation}
At fixed $s$, condition on the other pending indicators. These
determine both the price and whether $D$ has arrived. By
Lemma~\ref{lem:survival}, the conditional probability of reaching
the trial is at least $\alpha_i$. Thus we may multiply either the
eligibility indicator or the nonnegative surplus by $\alpha_i$
before averaging over the clocks.

Once $D$ has arrived, the player can earn at most $s$ in running
reward. The remaining ordinary sources are a subset of those
counted in $q_i$, with only $s$ units of stream time left. Hence
the chance of a future success is at most $1-q_i$, and the
rejection price is at most $s+\bar V(1-q_i)$. A trial at $a$ is
therefore eligible whenever $0<s<u_i:=\min(1,(a-\bar V(1-q_i))_+)$.
The probability that $D$ has arrived is $1-s$, giving
$R_i^{\rm after}(a)\ge\alpha_i\int_0^{u_i}(1-s)\,ds$.

For the gain, fix $0<s<1$ and suppose $D$ has arrived.
For $z>0$, let $N_z$ count the remaining ordinary offers above $z$,
omitting label $i$ for a label trial. The player can earn at most
$s+z+\bar V N_z$. Each other ordinary label is pending with
probability $s$, so
\[
 \E[N_z\mid t_D<1-s]
 =s\Bigl(\nu((z,\infty))+\sum_{j\ne i}\PP(X_j>z)\Bigr)
 \le s\log(1/q_i).
\]
The sum includes all ordinary labels for a stream trial. The
inequality uses $\PP(X_j>z)\le p_j\le-\log(1-p_j)$.
Thus the mean rejection price given $t_D<1-s$ is at most
$\Gamma_{q_i}s+z$ for every $z>0$. Letting $z$ decrease to zero
gives a mean surplus of at least $a-\Gamma_{q_i}s$. Since the
surplus is nonnegative, the lower bound improves to
$(a-\Gamma_{q_i}s)_+$. Including the factors for survival and
the arrival of $D$ gives
\[
 A_i(a)\ge\alpha_i\int_0^1(1-s)(a-\Gamma_{q_i}s)_+\,ds .
\]
Since $\bar q\ge q>0$ and the surplus integrand is bounded by $a$,
we may take limits in both bounds to obtain \eqref{cap:trial2}.
Increasing $\bar V$ now only decreases $u$ and increases
$\Gamma_{\bar q}$, so the estimates hold for any $\bar V\ge V$.

\paragraph{Contradiction for a small mass.}
We now restrict $q$ to $[0.25,0.52205]$. By \eqref{cap:wait}
and $c<0.723$ from Lemma~\ref{lem:half}, we may take
$\bar V=0.723(2-q)/(2\cdot 0.277)$. Theorem~\ref{thm:attain}
gives $a\le V\le\bar V$. Under $p\le0.45q$, calibration bounds $R_a$ and
$R_a\Delta_a$. To compare these with \eqref{cap:trial2}, we
sharpen the bound on $\Delta_a$ using Lemma~\ref{lem:cutoff}.
For $d\le1$, take $0\le\delta\le\min(d,0.5,\lambda a/(2+\lambda))$.
Since $F_O=q$ on $[0,a)$,
\[
 \delta+\lambda(d+\delta)/2
 \le\lambda a/2+\lambda d/2\le\lambda a\le K_O.
\]
Lemma~\ref{lem:cutoff} and the bound $c\ge0.72$ from
Theorem~\ref{thm:windows} therefore give
\begin{equation}\label{cap:improved}
 d\ge 0.72q +d\delta-\max(d,0.5)\delta^2 .
\end{equation}
For fixed $\delta$, the right side is nondecreasing in $d$.
Its slopes $\delta$ and $\delta-\delta^2$ are both nonnegative.
Thus each lower bound on $d$ lets us choose an admissible $\delta$
and substitute that bound for $d$ on the right. Capping the result
at one extends the new lower bound to $d>1$.

Appendix~\ref{cap:atomnum} verifies that no parameters satisfy
\eqref{cap:trial}, \eqref{cap:trial2}, and \eqref{cap:improved}
with $0\le\alpha_{\rm exp}\le1$, $0\le R_{\rm after}\le R_a=cp\bar q$,
$\eta=1-c$, and
\[
 0.25\le q\le 0.52205,\quad q\le\bar q\le1,\quad
 0.72q\le d<a\le \bar V,\quad 0\le p\le 0.45q,\quad 0.72\le c\le0.723 .
\]
Here \eqref{cap:improved} is required only when $d\le1$. The
test subdivides only the ranges of $q,\bar q,a$ into products
of intervals, called boxes. Starting at $d^{(0)}=0.72q_-$,
where $q_-$ is the lower endpoint for $q$, it computes successive
lower bounds through $d^{(4)}$. If $d^{(4)}\ge a_+$, the upper
endpoint for $a$, the box contradicts $d<a$. Otherwise
$\Delta_a\le a_+-d^{(4)}$ bounds both the gain $R_a\Delta_a$
and the contribution from trials before $D$ in \eqref{cap:trial}.
The resulting comparisons exclude every box, ruling out $p\le0.45q$.
\end{proof}

The first guarantee gave us a lower bound on the minimum
itself in \eqref{cap:improved}. We now have the required mass
at the minimum. With probability at least $0.45q$ we can
count on the short window for $d$, exactly what the stronger
guarantee required in this range.

\begin{corollary}[The remaining rates]\label{cap:remaining}
Every normalized extremal game satisfies $q>0.52205$ and
$0<\lambda<0.65$.
\end{corollary}
\begin{proof}
By Theorem~\ref{thm:attain}, $q\in(0,1)$, so $\lambda>0$.
If $q\le 0.52205$, Lemma~\ref{lem:mass} supplies the additional
hypothesis of Theorem~\ref{thm:windows} when needed. We would obtain
$c\ge 0.72263539>C$ by Proposition~\ref{thm:restricted}, contradicting
$c\le C$. Thus $q>0.52205$. Since
$0.52205\sum_{j=0}^{10}0.65^j/j!>1$, we have
$q e^{0.65}>1$ and hence $\lambda<0.65$.
\end{proof}

\subsection{A lower bound on the ordinary log rate}

We have excluded games with too many ordinary successes.
At the other extreme, if $q$ were close to one, waiting for
$D$ would be nearly as good as waiting for the maximum while
also earning half the running reward on average. Inequality
\eqref{cap:wait} would then force $V$ down towards, or below,
$c/(2(1-c))$. To exclude this possibility we need a lower
bound on $V=c(1+\E M)$. If $M$ were often small, the
prophet could gain substantially from a stream trial at an
intermediate amount $h$. The inequality $G_0(h)\ge0$ requires the
player to gain at least $c$ times as much. We bound that gain
by following the squared shortfall below $h$ as observations arrive.
For the present purpose we need only the whole expectation.
Keeping the estimate on an arbitrary event also lets us restrict
it to ordinary maxima below the largest distinguished amount.

\begin{lemma}[Truncated first moment of the maximum]\label{lem:moment}
In the normalized extremal game of Theorem~\ref{thm:attain}, every
event $\mathcal E$ of probability $\beta>0$ satisfies
\begin{equation}\label{cap:conditional}
       \E[M\ind_{\mathcal E}]=\beta\,\E[M\mid \mathcal E]\ge\sqrt{1+c\beta^2/(1-c)}-1 .
\end{equation}
Together with Theorem~\ref{thm:windows} and Corollary~\ref{cap:remaining},
this gives
\[
 V\ge c/\sqrt{1-c}>1.3606,\qquad
 V<1.93,\qquad 0.04<\lambda<0.65 .
\]
\end{lemma}

\begin{proof}
To bound the contribution from an event $\mathcal E$, we
can choose a level $h\ge0$ and charge the entire shortfall below
$h$ to that event. With $\psi(u)=\E(u-M)_+$,
\[
        \E[M\ind_{\mathcal E}]\ge \beta h-\psi(h).
\]
To bound the loss $\psi(h)$, recall that a stream trial
of $h$ earns the player at least $c\psi(h)$. While play
lasts, such a trial earns exactly the shortfall of the
current price below $h$, so we would like to integrate
that shortfall along the price path.

The natural primitive at price $u$ is
$[h^2-(h-u)_+^2]/2$. We retain the quadratic remainder at
jumps. It gives a variance whose second moment cancels the one
on the left below, since on selection the amount has the law
of $M$. With $Y$ zero at expiry, we claim
\begin{equation}\label{cap:variance}
       \E(h-Y)_+^2\ \ge\ 2 A_0(h)+c\Var((h-M)_+).
\end{equation}
\emph{Proof of \eqref{cap:variance}.}
We first recover $2A_0(h)$ by integrating over the time
spent playing, keeping the squared changes at observations
for the variance term. Write $b(u)=(h-u)_+$ and
$L(u)=h^2-b(u)^2$. This choice gives $L(0)=0$ on expiry
and $L'(u)=2b(u)$ up to and beyond the cutoff.

\emph{Up to the first arrival.}
Start with finitely many labels. With $S$ pending and $s$
time left, put $u=v_S(s)$.
At an arrival let $x$ be the offer, $v$ its rejection price and
$w=\max(x,v)$ the value after seeing the offer. Then
\[
 L(w)-L(u)+(b(w)-b(u))^2
       =2b(u)(b(u)-b(w))\le2b(u)(w-u).
\]
Both sides vanish if $b(u)=0$. Otherwise use $b(u)=h-u$
and $b(w)\ge h-w$.

As in Lemma~\ref{lift:restore}, integrate over arrivals at their
rates $d\rho_{S,s}$, using $1/s$ times each pending label's law
and the stream measure $\nu$. Since $L'(u)=2b(u)$ and
$u'=1+\int(w-u)\,d\rho_{S,s}$ by \eqref{at:flow}, we get
\[
 \frac{d}{ds}L(u)+(\gamma+|S|/s)L(u)
 \ge 2b(u)+\int\big[L(w)+(b(w)-b(u))^2\big]\,d\rho_{S,s}.
\]
Here $\gamma$ is the stream rate. For a label $i$ we can bound
the mean squared change from below by
\[
 J_i(v)=\Var\big(b(\max(X_i,v))\big),
\]
since centering at the mean minimizes squared error and $b(u)$
is fixed before the draw. A stream arrival leaves all labels
pending, so $v=u$ and the squared change integrated over marks
is exactly
\[
 J_0(v)=\int(\min(x,h)-v)_+^2\,\nu(dx).
\]

On rejection $L(w)=L(v)$ gives the initial value for the next
comparison. On acceptance $L(w)=L(x)$. To pass to the limit over
finite approximations, bound the acceptance contribution from
below by the continuous function
\[
            L_n(x,v)=\min\{1,n(x-v)_+\}\,L(x),
\]
which vanishes on rejection. As in Lemma~\ref{lift:restore},
multiply the differential inequality by the no-arrival probability
$e^{-\gamma(s_0-s)}(s/s_0)^{|S|}$ and integrate from $0$ to $s_0$,
where $s_0$ is the initial time left. At zero the factor vanishes
if labels remain, and otherwise $L(0)=0$.

For source $j$ the contribution at rejection price $v$ is
\[
                 J_j(v)+\int L_n(x,v)\,\mu_j(dx),
\]
where $\mu_0=\nu$ and $\mu_j=\mathcal L(X_j)$ for a label.
As in Lemma~\ref{lift:restore}, average each pending label's
contribution over its uniform clock, withholding that label
until the trial and counting the contribution only if the rule
reaches the trial. Subtract the sum of these averages from
$L(v_S(s))$. In the first-arrival inequality the label terms
then cancel, leaving the running rate $2b(u)$ plus the stream
contribution at $v=u$.

The expected integral of this remaining rate until stopping
satisfies the same recursion with equality. All these quantities
are bounded, since the list of labels and the stream measure are
finite. The induction and supremum argument of
Lemma~\ref{lift:restore} therefore bounds the expected integral
from above by $L(v_S(s))$ less the label averages. At the initial
state the integral of $b(u)$ until stopping has mean $A_0(h)$
by \eqref{at:A}. Putting the label averages back gives
\[
 2A_0(h)+\sum_j\E\int_0^1 H_j(t)
 \left[J_j(W_j(t))+\int L_n(x,W_j(t))\,\mu_j(dx)\right]dt
 \le L(V)\le h^2 .
\]
All contributions are nonnegative, so we may retain just a finite
list of sources including the stream.

For fixed list and $n$, pass to the extremal game as in
Lemma~\ref{at:variation}. Prices and survival indicators converge
almost everywhere, and the functions of prices and marks are
bounded and continuous. For a variance, use the mean square of
the positive part of the difference of two independent copies
and approximate both draws. Stream marks rounded to zero
contribute nothing.

Since $0\le L_n(x,v)\le h^2$, dominated convergence as
$n\to\infty$ replaces $L_n(x,v)$ by $L(x)\ind_{\{x>v\}}$.
Keep the list finite until we have bounded each $J_j$ term
from below. When we sum over all sources, the acceptance
terms will give $\E L(Y)$ by monotone convergence, since
$L(Y)=0$ at expiry. Subtracting this from $h^2$ will leave
$\E b(Y)^2$.

\emph{The contribution of each source.}
The remaining difficulty is to turn the variation in what
the player sees into variation in the maximum. For two
independent maxima $M,M'$, symmetry gives
\[
 \Var(b(M))=\E[(b(M')-b(M))_+^2]
           =2\int_0^h \PP(M>u)\psi(u)\,du .
\]
Indeed, integrate $2(u-M')_+$ up to $\min(h,M)$.
Thus it will suffice at each level $u$ to collect the
shortfall $\psi(u)$ once for every source that can exceed
$u$, weighted by its probability of doing so and by $c$.

Apply the same symmetry to the variance $J_i(v)$ for two
independent copies $X_i,X'_i$,
\[
 \begin{aligned}
 J_i(v)&=\E\bigl(\min(X_i,h)-\max(X'_i,v)\bigr)_+^2\\
       &=2\int_0^h\PP(X_i>u)\,\E(u-\max(X'_i,v))_+\,du .
 \end{aligned}
\]
For the second equality integrate $2(u-\max(X'_i,v))_+$ from
zero to $\min(X_i,h)$, then average over $X_i$ first.

The first copy supplies exactly the desired tail probability.
For the second, keep $X'_i=y$ fixed. We can charge the
increase from $y$ to $u$ at the prophet's rate because
$y$ lies in the support almost surely. In detail, writing
$\psi_i(u)=\E(u-M_{-i})_+$, averaging over reached trials gives
\[
 \begin{aligned}
 \E\int_0^1 H_i(t)(u-\max(y,W_i(t)))_+\,dt
 &= A_i(u)-A_i(\min(y,u))\\
 &\ge c\bigl[\psi_i(u)-\psi_i(\min(y,u))\bigr].
 \end{aligned}
\]
If $y\ge u$, both differences vanish. If $y<u$, the inequality
holds for almost every draw $y$ because $A_i-c\psi_i$ is minimized
on the support by Lemma~\ref{lem:cal}. Averaging over $X'_i$ now gives
\[
 \E[\psi_i(u)-\psi_i(\min(X'_i,u))]
      =\E(u-\max(X'_i,M_{-i}))_+=\psi(u).
\]
Thus label $i$ contributes at least $2c\int_0^h\PP(X_i>u)\psi(u)\,du$.

For the stream, the integral of $J_0$ over reached trials is
\[
 \int\nu(dy)\,\E\int_0^1 H_0(t)(\min(y,h)-W_0(t))_+^2dt
 =2\int_0^h\nu((u,\infty))A_0(u)\,du .
\]
Indeed, integrate $2(u-W_0(t))_+$ up to $\min(y,h)$ and
interchange integrals. Since $A_0\ge c\psi$, we get the same
bound as for a label with $\nu((u,\infty))$ in place of its
tail probability. Substitute these bounds in the finite sum
and let the list exhaust the sources. Summing the tails counts, in expectation,
all offers above $u$. This is at least $\PP(M>u)$, so the
$J_j$ terms contribute at least
\[
             2c\int_0^h \psi(u)\PP(M>u)\,du=c\Var((h-M)_+).
\]
This proves \eqref{cap:variance}.

To deduce \eqref{cap:conditional}, recall from Lemma~\ref{lem:cal}
that the player makes a selection with probability $c$ and that
conditional on selection $Y$ has the law of $M$. At expiry $Y=0$.
Thus
\[
 \E(h-Y)_+^2=(1-c)h^2+c\,\E(h-M)_+^2 .
\]
Expanding the variance on the right of \eqref{cap:variance}
cancels $c\,\E(h-M)_+^2$. Using $A_0(h)\ge c\psi(h)$ gives
\[
             (1-c)h^2+c\psi(h)^2\ge 2c\psi(h).
\]

Writing $r=c/(1-c)$, the forbidden values of $\psi(h)$ are
those inside the ellipse $h^2+r(1-\psi(h))^2<r$. Since
$\psi(0)=0$ and $\psi$ is continuous, for $0\le h<\sqrt r$
we must stay below its lower arc. Indeed, crossing $\psi=1$
would require $h^2\ge r$. Consequently
\[
 \E[M\ind_{\mathcal E}]\ge\beta h-\psi(h)
 \ge\beta h-1+\sqrt{1-h^2/r}.
\]
Here the first inequality uses just the shortfall on $\mathcal E$.
To maximize the last expression, write $z=\sqrt{1+r\beta^2}$.
The two nonconstant terms are the scalar product of
$(\sqrt r\,\beta,1)$ with the unit vector
$(h/\sqrt r,\sqrt{1-h^2/r})$. Taking $h=r\beta/z$ makes these
vectors parallel. Indeed $h^2+r/z^2=r$, so
\[
 \E[M\ind_{\mathcal E}]\ge\beta h-\psi(h)
 \ge\beta h-1+1/z=z-1,
\]
as asserted in \eqref{cap:conditional}.

Take $\beta=1$. Since $V=c(1+\E M)$ and Theorem~\ref{thm:windows}
gives $c\ge0.72$, we get $V\ge c/\sqrt{1-c}\ge0.72/\sqrt{0.28}>1.3606$.
Lemma~\ref{lem:half} and Proposition~\ref{thm:restricted} give
$c\le C<0.72263539$.
If $\lambda\le0.04$, then $1-q\le-\log q\le0.04$ and
\eqref{cap:wait} gives $V<0.72263539(1.04)/(2(1-0.72263539))<1.3606$,
a contradiction. Corollary~\ref{cap:remaining} gives $\lambda<0.65$
and $q>0.52205$. Substituting this last bound in \eqref{cap:wait}
gives $V<1.93$.
\end{proof}

We now know that $0.04<\lambda<0.65$. More often than not
all rivals fail, leaving the prophet only $D$ to take. This
happens with probability $q=e^{-\lambda}>0.52205$.
On the complementary event, which has positive probability,
the best ordinary offer is worth at least $a>d$. It therefore
beats the minimum $d$ of $D$, but need not beat a larger
realization of $D$.

\section{Why the distinguished amount is constant}\label{ran:setting}

\begin{lemma}[Constancy of the distinguished offer]\label{lem:ranbase}
In the normalized extremal game, $D=d$ almost surely.
\end{lemma}

Suppose $D$ is nonconstant. By Theorem~\ref{thm:attain} it has
an atom of mass $p>0$ at $d$ and otherwise exceeds $a$, the
lower endpoint of the positive ordinary offers. Thus
\[
       d<a<b:=\max\supp D .
\]
Consider first what would happen if $d$ were just below $a$.
Whenever an ordinary trial at $a$ wins, the prophet's
alternative is $d$. The surplus from taking it is only
$\Delta_a=a-d$. For a player who has already rejected
$D$, the alternative near expiry can be worth almost
nothing. Yet by Lemma~\ref{lem:contact} the player's
\emph{mean} surplus on accepting the trial must also be
$\Delta_a$, in the limit if necessary. The surplus on
late trials alone will keep $\Delta_a$ away from zero.

The other comparison concerns the distinguished label itself.
Here $G_D(d)$ need not vanish. But $d$ and $b$ both minimize
$G_D$ by Lemma~\ref{lem:cal}. Subtract the gains at these two
amounts and cancel the increase $b-d$ on decisions that already
favored $d$, using calibration at $d$. What remains is the gain
on decisions changed by the higher offer. Both this gain and the
frequency of a switch are $c$ times the corresponding quantities
for the prophet. Thus their mean gains conditional on switching
agree, each on its own set of switches.

The prophet switches only for an ordinary maximum between $a$
and $b$, gaining at most $b-a$. The player can also switch at
prices between $d$ and $a$, gaining more. The farther the price
falls below $a$ there, the more switches are needed above $a$.
This limits the gap if we can control how often a failure makes
the price jump over it (Figure~\ref{fig:jump}).

Both comparisons use the bounds already proved
(Theorem~\ref{thm:windows}, Proposition~\ref{thm:restricted},
$c\le C$ and Lemma~\ref{lem:moment}),
\[
  0.72\le c\le c_+:=0.72263539,\qquad
  0.04<\lambda<0.65,\qquad 1.3606<V<1.93 .
\]
\subsection{How much the smallest ordinary offer must earn}

There are two ways a trial at $a$ might earn very little.
The player might seldom take it, or might earn little when
taking it. The former possibility led us to bound $p$ in
Section~\ref{cap:lower}. We now need the two effects together.

Use a source $i$ with an atom at $a$ if one exists. Otherwise
approach $a$ through support points, allowing the source to
vary. Write $q_i$ for the probability of no ordinary success
when label $i$ is omitted, or $q_i=q$ for a stream trial.
On a win at $a$ all the other ordinary offers fail and $D=d$,
so the winning margin is exactly $\Delta_a$. Lemma~\ref{lem:contact}
gives the corresponding gain and selection probability,
\begin{equation}\label{ran:limits}
         A_i(a)=cpq_i \Delta_a+o(1),\qquad R_i(a)=cpq_i+o(1).
\end{equation}
A trial near expiry after the rejection of $D$ earns something
even as $\Delta_a$ decreases to zero with $a$ fixed. Indeed the
bound \eqref{cap:trial2} on the gain from just these trials did
not require $q\le0.52205$.
Pass to a subsequence with $q_i\to\bar q$. Taking $\bar V=V$
in \eqref{cap:trial2}, using the probability $\alpha_{\rm exp}\ge1-c$
of expiry with the trial withheld, and writing
$\Gamma_{\bar q}=1+V\log(1/\bar q)$, we obtain
\[
 cp\bar q \Delta_a\ge(1-c)\int_0^1(1-s)(a-\Gamma_{\bar q}s)_+\,ds
      \ge \frac{(1-c)a^2}{2\Gamma_{\bar q}}\left(1-\frac{a}{3\Gamma_{\bar q}}\right).
\]
For $a\le \Gamma_{\bar q}$, integrate up to $a/\Gamma_{\bar q}$ to obtain equality in the
second step. For $a>\Gamma_{\bar q}$, integrating up to one gives
$a/2-\Gamma_{\bar q}/6$, which exceeds $a^2(1-a/(3\Gamma_{\bar q}))/(2\Gamma_{\bar q})$ by
$(a-\Gamma_{\bar q})^3/(6\Gamma_{\bar q}^2)$.

We can eliminate the identity of the source. Omitting a label
more likely to pay a positive amount increases $\bar q$ but reduces
the competition $\Gamma_{\bar q}$ on the right. For their
product use the following bound, valid for $0<\bar q\le1$ and
$v>0$. Apply $\log t\le t-1$ with
$t=\exp(1/v-1)/\bar q$ to get
\[
 \bar q(1+v\log(1/\bar q))\le v\exp(1/v-1).
\]
The left side is affine in $v$, so we need only bound it at
$1$ and $1.93$. The right side equals one at the first endpoint
and is less than $1.2$ at the second, since for $z'=1-1/1.93$
we have $e^{z'}\ge1+z'+(z')^2/2+(z')^3/6>1.93/1.2$.
Thus $\bar q\Gamma_{\bar q}\le 1+0.22(V-1)$ throughout the
range of $V$. Using also $\Gamma_{\bar q}\ge1$, we obtain
\begin{equation}\label{ran:mass}
 p\ge\frac{(1-c)a^2(1-a/3)}{2c\Delta_a\,\big(1+0.22(V-1)\big)} .
\end{equation}
For fixed $a,c,V$ the required mass at $d$ therefore grows
as $1/\Delta_a$. In particular $p\le1$ already puts a lower
bound on the gap. We can say more if we know the mean
$\bar d=\E D$. Writing
\[
       \Delta_b=b-a,\qquad
       \vartheta=\frac{\bar d-d}{b-d},
\]
we have $0<\vartheta<1$ and $p\le1-\vartheta$ since
$\bar d-d\le(1-p)(b-d)$. Thus a mean close to $b$ leaves
even less mass available at $d$.

This estimate on $p\Delta_a$ still lets us trade a small
gap for a large atom. We can remove the atom from the
comparison altogether if we condition on acceptance after
the distinguished arrival. For this we need to know how
late an ordinary trial is certain to be eligible. Recall
that $O$ is the ordinary maximum and write
\[
       w=1-q,\qquad F_O(x)=\PP(O\le x),\qquad M_o=\E O.
\]
Since $q>0.52205$ by Corollary~\ref{cap:remaining}, $w<1/2$
and $M_o\le wV<1$.

\paragraph{A final interval of eligibility.}
After $D$ has arrived the only alternative to the trial is to
play the ordinary game. Even if every ordinary label is still
pending, its value cannot reach $a$ with less than
$2(a-M_o)_+/(1+q)$ time left. Indeed, up to that level we can
use the rule taking the first positive offer. It receives at
most $M_o$ from the offer itself and plays for at most the
fraction $(1+q)/2$ of the horizon on average when the ordinary
maximum has its full law. We give the argument also for other
levels $x$ because the same time restriction applies to a
crossing of the rejection price at $D$. For $0<x\le b$, put
\begin{equation}\label{ran:cutoff}
 \sigma(x)=\frac{2(\min(x,a)-M_o)_+}{1+q}
                    +(x-\max(a,M_o))_+ .
\end{equation}
Consider first the finite approximations used to count crossings.
They have finitely many independent labels and no stream, with the
same unit running reward, maximum law $F_O$ and lower bound $a$ on
positive amounts. In these games a price of at least $x$ requires
at least $\sigma(x)$ time left. Since adding pending labels can only
help, it suffices to consider the case in which all are present.

For $x\le a$, if the optimum reaches $x$, so does the rule taking
the first positive offer, by Lemma~\ref{lem:first}. Its mean selected
amount is at most $M_o$. To bound the running reward, observe that
the rule reaches fraction $u$ of the horizon with probability
$\prod_i(1-p_i u)$. The product lies below the chord from $1$
to $q$. Indeed, if the product so far has value $Q$ at $u=1$
and lies below $1-u+uQ$,
multiplying this bound by $1-p_i u$ leaves it below the new
chord by $p_i u(1-u)(1-Q)\ge0$. Integrating gives
$x\le M_o+s(1+q)/2$, as required.

Above $a$, the optimal rule may reject positive offers. Increasing
$s$ by $\epsilon$ changes only the running reward of a fixed rule
in relative time, by at most $\epsilon$. The optimum satisfies the
same bound. If $M_o<a$, reaching $a$ already requires
$2(a-M_o)/(1+q)$ time, and reaching $x>a$ requires at least $x-a$
more. If $M_o\ge a$, the value is at most $M_o+s$. This proves
the claim in both cases.

In the original game we need the cutoff at $a$. Write $s_a=\sigma(a)$
and suppose $s_a>0$, since otherwise the time bound is automatic.
Give the player all ordinary labels and the full stream
on the unit horizon, with running reward $s_a$ per unit time. The
first-positive survival probability now includes the factor
$e^{-\gamma u}$. Starting with the chord of this exponential and
passing to the limit over finite products gives the same bound on
the mean duration. Thus the first-positive rule earns at most
$M_o+s_a(1+q)/2=a$.

In Lemma~\ref{lem:first} use $a$ as the comparison level. With
running reward $s_a$, the coefficient of $\int_0^1G_S(z)\,dz$
in $B$ on the unit horizon is $s_a+\int(y-a)\nu(dy)$. The bound
just proved gives $B\le a$. Removing labels and reducing the stream
measure to $s\nu$ can only decrease $B$, since every positive amount
is at least $a$. Reducing the running reward to $s<s_a$ then gives
$B<a$. This is the game with $s$ time left, expressed in relative
time. Thus every trial at $a$ after $D$ is eligible when $s<s_a$.

\subsection{The surplus per accepted ordinary trial}

The two equalities in \eqref{ran:limits} prescribe a mean
surplus. Since $q_i\ge q>0$,
\[
             \frac{A_i(a)}{R_i(a)}\longrightarrow\Delta_a,
\]
whatever the mass at the minimum. If $\bar d=\E D\ge a$, an
offer of $a$ is never taken while $D$ is pending, since simply
waiting for $D$ is worth $\bar d+s/2$. In this case a lower
bound $Z$ on the mean surplus after $D$ will give
$\Delta_a\ge Z$. When $\bar d<a$ we shall have to deduct the
effect of the earlier acceptances.

Consider first a history just after $D$ has been rejected.
If no ordinary sources other than the trial remain and
there are $\xi$ units of time left, the rejection price is
just $s$ at remaining time $s$. Conditional on acceptance,
$s$ is uniform on $[0,\min(a,\xi)]$. The mean surplus is
therefore at least $a/2$.

With rivals, the player might already have stopped. Conditioning
on no previous positive offer would simplify the calculation but
lose some acceptances from the denominator. Instead start the
calculation afresh each time the player rejects a positive offer.
With the trial withheld, the period from one such rejection
to the next positive offer (or expiry) contains only failures,
which the player always rejects. In each period we know
exactly how to condition on survival. If the expected surplus
earned in every period is at least $Z$ times the probability of
taking the trial there, the same is true after summing, since
both terms have the same probability of reaching the period.

Start with any subset of the ordinary labels excluding the trial
label and a remaining horizon $\xi\in(0,1]$. At $s\le\xi$, let
$q_s=q(S_s,s)$ denote the probability of no future ordinary success
given the pending set $S_s$, now for this reduced set of sources.
Write $v_s$ for the corresponding continuation value. The unindexed
$q$ still refers to the full ordinary game. Given the label clocks,
the probability of no positive offer between $\xi$ and $s$ is $q_\xi/q_s$.
This is exactly the probability of still being in the interval
at $s$, even though the run itself may continue beyond its end.

For a label trial, keep the withheld label pending for decisions
before the trial. For a stream trial, insert the trial independently
into the original game. In either case the trial time is independent
of play without the trial and uniform on the full unit horizon. Its
density on the interval is therefore one, with no division by $\xi$.
Writing $E_s=\{v_s<a\}$ for eligibility, the conditional contributions
of the interval to acceptance probability and expected surplus are
$q_\xi R(\xi)$ and $q_\xi A(\xi)$, respectively, where
\[
 R(\xi)=\int_0^\xi \E\!\left[\frac{\ind_{E_s}}{q_s}\right]ds,\qquad
 A(\xi)=\int_0^\xi \E\!\left[\frac{(a-v_s)_+}{q_s}\right]ds .
\]
Both depend on the initial set as well as on $\xi$. The common
factor $q_\xi$ cancels in their ratio.

Survival favors schedules on which many labels are still
pending, since these labels cannot have stopped us yet.
Hence the weight $1/q_s$ is largest just where the price
may be high and the surplus small. The same schedules have
a compensating advantage. A short delay removes more
competition on average. By comparing an eligible trial
with the same trial a little later we will obtain
\[
 A(\xi)\ge\int_0^\xi \E\!\left[\ind_{E_s}
          \left(\frac a2+\frac{s}{4}(q_s^{-1}-1)\right)\right]ds .
\]
Thus even the extra weight $q_s^{-1}-1$ in $R(\xi)$ earns
some surplus.

To see the size of the resulting improvement, write
$T=(1-q)/q$. On a relative time scale $u=s/\xi$, we can
bound the mean extra weight among eligible trials by $uT$.
We can also arrange that $\xi\ge s_a$. If all times were
eligible, replacing the extra weight by $uT$ and $s$ by
$s_a u$ in the comparison would give numerator
$a/2+Ts_a\int_0^1u^2\,du/4$ and denominator
$1+T\int_0^1u\,du$. The proof checks that eligibility only
improves the resulting bound,
\[
 T=(1-q)/q=e^\lambda-1,\qquad
 Z=\frac{qa+(1-q)s_a/6}{1+q}
   =\frac{a/2+Ts_a/12}{1+T/2}.
\]

\begin{lemma}[Conditional ratio]\label{ran:ratio}
For every initial subset and horizon $\xi\in(0,1]$, we have
\begin{equation}\label{ran:19}
 A(\xi)\ge ZR(\xi) .
\end{equation}
\end{lemma}

\begin{proof}
First take finitely many labels, keeping the stream and using
$s_a$ and $Z$ from the full game. We may assume $\xi\ge s_a$.
Indeed, when $\xi<s_a$ the trial is eligible throughout the
interval by \eqref{ran:cutoff}. Stretch the horizon by $s_a/\xi$
and reduce the stream measure per unit time to $(\xi/s_a)\nu$.
At corresponding relative times the pending sets and remaining
stream laws agree, so the failure probabilities agree as well.
The extra running reward increases $B$. But with fraction $u<1$
of the stretched horizon left, the remaining stream measure is
$\xi u\nu$ and the running reward on the relative unit horizon
is $s_a u<s_a$. Thus $B<a$ as above, so the trial remains eligible
except possibly at the initial instant. Hence $R(s_a)/s_a=R(\xi)/\xi$ and
$A(s_a)/s_a\le A(\xi)/\xi$, with the left sides referring to the
stretched game. It suffices to prove the inequality there.

\emph{Delaying a trial.}
The delay is for comparison only. The player must still decide
on the spot. We compare the total surplus with that available
in the last fraction $\omega$ of the same period, rescaling
the trial times by $\omega$. The shorter interval contains at
most the full surplus. On the other hand, each eligible trial
is now more profitable. To compare the two, first remove the
different survival weights at the two times.
Use Lemma~\ref{lem:first} at comparison level $a$ and recall
$G_s(z)=G_{S_s,s}(z)=e^{s\gamma z}\prod_{i\in S_s}(1+K_i z)$,
where $\gamma$ is the current stream rate. Thus $G_s(1)=q_s^{-1}$.
With $B_s=B(S_s,s)$ the lemma gives
\[
 \ind_{E_s}=\ind_{\{B_s<a\}},\qquad q_s^{-1}(a-v_s)_+=(a-B_s)_+ .
\]
Collect the integrands in that lemma to write $B_s=\int_0^1 b_s(z)\,dz$ with
\[
 b_s(z)=s\left(1+\int(y-a)\nu(dy)\right)G_s(z)
       +\sum_{i\in S_s}K_i(m_i-a)G_{S_s\setminus\{i\}}(z).
\]
Here $\nu$ includes any rescaling of the stream measure
per unit time.

Compare $s$ with $\omega s$, where $0<\omega<1$.
Conditional on $S_s$, each label stays pending independently
with probability $\omega$. Thus in expectation every product
simply has $z$ replaced by $\omega z$, just as in the stream
exponential. Observe that both terms of $b_s$ acquire one
\emph{additional} factor $\omega$. In the first it comes
from the time remaining, in the second from requiring $i$
itself to stay pending, independently of the other labels
in the product. Thus
\[
 \E[b_{\omega s}(z)\mid S_s]=\omega b_s(\omega z),\qquad
 \E[B_{\omega s}\mid S_s]=\int_0^\omega b_s(z)\,dz .
\]

Thus the saving in expected $B$ is the integral over
$[\omega,1]$. In the shorter interval count only trials
already eligible at $s$. Their density in the original
variable $s$ is multiplied by $\omega$, giving
\[
 \frac{A(\xi)}{\omega}\ \ge\ \int_0^\xi \E(a-B_{\omega s})_+\,ds
 \ \ge\ A(\xi)+\int_0^\xi \E\left[\ind_{E_s}\int_\omega^1 b_s(z)\,dz\right]ds .
\]
Indeed $(a-B_{\omega s})_+\ge\ind_{E_s}(a-B_{\omega s})$.
In the limit of a small delay the gain per unit of
$1-\omega$ on the right is $b_s(1)$ on each eligible path.
More precisely, $b_s$ is nondecreasing, so
$\int_\omega^1 b_s\ge(1-\omega)b_s(\omega)$. Subtracting
$A(\xi)$, dividing by $1-\omega$ and letting $\omega\uparrow1$
gives
\[
             A(\xi)\ge\int_0^\xi\E[\ind_{E_s}b_s(1)]\,ds .
\]
Dominated convergence applies since $0\le b_s(\omega)\le b_s(1)$
and $b_s(1)$ is bounded for the finite set of labels.

Since all excesses over $a$ are nonnegative, $b_s(z)-sG_s(z)$ is
nondecreasing in $z$. As in the argument after \eqref{ran:cutoff},
$G_s$ lies below the chord from $G_s(0)=1$ to $G_s(1)=q_s^{-1}$.
Indeed, each factor $1+K_i z$ preserves the chord bound, starting
with the exponential. Thus
\[
 b_s(1)-B_s\ge s\left(q_s^{-1}-\int_0^1 G_s(z)\,dz\right)
 \ge s(q_s^{-1}-1)/2.
\]
Averaging the lower bound involving $b_s(1)$ with the identity
$A(\xi)=\int_0^\xi\E[\ind_{E_s}(a-B_s)]ds$ leaves precisely the
difference $b_s(1)-B_s$ to estimate. Hence
\begin{equation}\label{ran:surplus}
 A(\xi)\ge\int_0^\xi \E\left[\ind_{E_s}\left(\frac a2+\frac s4(q_s^{-1}-1)\right)\right]ds .
\end{equation}

\emph{Averaging over the clock.}
It remains to compare the weight in \eqref{ran:surplus} with
$q_s^{-1}=1+(q_s^{-1}-1)$ in $R(\xi)$. Put $u=s/\xi$ and
$P_s=\PP(E_s)$. Adding a pending label can only decrease the
eligibility indicator and increase $q_s^{-1}$. Independence of
the pending indicators therefore gives the first inequality in
\[
 \E[\ind_{E_s}(q_s^{-1}-1)]\le P_s(\E[q_s^{-1}]-1)\le P_s u T .
\]
Indeed, conditional on one pending indicator, the two conditional
means vary in opposite directions with that indicator. Their
covariance is nonpositive, and induction on the number of remaining
indicators gives the same sign for the conditional covariance.
For the second inequality,
$\E[q_s^{-1}]=e^{\gamma\xi u}\prod_{i\in S_\xi}(1+uK_i)$ has
endpoints one and at most $1/q$. The same chord bound gives
$\E[q_s^{-1}]-1\le u(1/q-1)=uT$.

We must check the direction of this last substitution,
since a larger weight increases \emph{both} integrals.
Subtract $ZR(\xi)$ from \eqref{ran:surplus} and lower $s$
to $s_a u$ in the extra surplus. Each unit of extra weight
now earns $s_a u/4$ against a cost $Z$. In fact
$M_o\ge(1-q)a$ and \eqref{ran:cutoff} give
\[
 s_a\le2qa/(1+q)=a/(1+T/2),\qquad Z\ge s_a/2.
\]
Thus the net cost is nonnegative and $u(Z-s_a u/4)$
is nondecreasing. Using the upper bound on the weight gives
\[
 A(\xi)-ZR(\xi)\ge\int_0^\xi P_s\left[a/2-Z-Tu(Z-s_a u/4)\right]ds .
\]
This explains the choice of $Z$. The bracket is decreasing
and its mean is $a/2-Z-T(Z/2-s_a/12)=0$. The weight $P_s$
only improves the comparison, since increasing $s$ on a
fixed schedule extends the horizon and adds pending labels,
increasing $v_s$ and decreasing $P_s$.

Indeed, if the continuous bracket vanishes at $s_*$, we
can replace $P_s$ throughout by $P_{s_*}$. This lowers the
integrand on both sides of $s_*$ and leaves integral zero.

For countably many labels, retain increasing finite subsets on the
same clocks. The prices converge from below with error bounded by
the sum of omitted means. The failure probabilities converge by the
product formula and stay above $q$, so the surplus integrals converge
by dominated convergence. In the acceptance integrals a price
approaching $a$ from below could give the wrong limiting indicator.
Replace each finite indicator by $\ind_{E_s}$ for the full set.
This only decreases the right side of \eqref{ran:19}, and the
resulting integrals converge to $R(\xi)$ even at ties.
\end{proof}

\paragraph{From one interval to the whole active period.}
Write $R_i^{\rm after}(a)$ for the probability of accepting the trial
after $D$ arrives. We want $A_i(a)-ZR_i^{\rm after}(a)\ge0$.
First retain finitely many labels, including $D$ and the trial
label if there is one. Keep $Z$ from the full game.

The state $S$ excludes the withheld
label. In this paragraph $v_S(s)$ includes $D$ if it belongs to
$S$. At a trial with $s$ units left, count the surplus and
subtract $Z$ for acceptance after $D$, giving the integrand
\[
 f_S(s)=(a-v_S(s))_+-Z\ind_{\{D\notin S,\ v_S(s)<a\}} .
\]
Let $Q^0_S(\xi)$ be the expected integral up to the first positive
offer or expiry, obtained with all decision thresholds zero.
When $D\notin S$, the calculation preceding Lemma~\ref{ran:ratio}
gives
\[
 Q^0_S(\xi)=q_\xi[A(\xi)-ZR(\xi)]\ge0 .
\]
When $D\in S$, the integrand stays nonnegative up to the first
positive offer, since $D$ itself is positive. Thus $Q^0$ is
nonnegative in every state.

Now let $Q^\pi$ use the actual prices $\pi$ before the trial, with
the trial label kept pending for decisions. Each additional rejection
starts another interval with nonnegative expected integral $Q^0$.
In the first-arrival equation of Lemma~\ref{at:variation} this gives
$L_0 Q^0\le L_\pi Q^0$. To compare $Q^0$ with $Q^\pi$, induct on
$|S|$. Rejection of a label leaves a smaller set, so only a stream
rejection can carry a positive difference $Q^0-Q^\pi$ back to the
same state. Over all horizons at most one, the supremum of the
positive part of this difference is therefore at most itself times
$1-e^{-\gamma}$, the probability of any stream arrival in a unit
interval. The supremum is finite since $|f_S|\le a+Z$, so it is
zero. Hence $Q^0\le Q^\pi$. Starting at
$\xi=1$ with all labels other than the withheld one gives
$Q^\pi=A_i(a)-ZR_i^{\rm after}(a)\ge0$.

This last inequality passes to the full game on the same clocks.
As in Lemma~\ref{lem:slope}, decisions before the trial eventually
agree almost surely. There are only finitely many positive offers
almost surely, their prices converge uniformly as the omitted
means tend to zero, and ties have probability zero. The surplus
therefore converges in mean. Every trial strictly accepted after
$D$ in the full game is eventually accepted after $D$ in the
finite games. Intersect each finite acceptance event after $D$
with the corresponding event in the full game. This can only
decrease its probability, and the indicators of the intersections
converge almost surely to the full indicator. Dominated convergence
gives the required inequality for $R_i^{\rm after}(a)$.

We still need to account for trials taken while $D$ is pending.
Waiting for $D$ is then worth $\bar d+s/2$, so acceptance at $a$
requires $s<2(a-\bar d)_+$. The distinguished label is pending
with probability $s$, giving a contribution to $R_i(a)$ of at most
$\int_0^{2(a-\bar d)_+}s\,ds=2(a-\bar d)_+^2$. Consequently
\[
 A_i(a)\ge ZR_i^{\rm after}(a)\ge Z[R_i(a)-2(a-\bar d)_+^2].
\]
By \eqref{ran:limits},
$cpq_i(Z-\Delta_a)\le 2Z(a-\bar d)_+^2+o(1)$. If $Z-\Delta_a\ge0$, use $q_i\ge q$ and
take the limit. For $Z-\Delta_a<0$, the left side is negative.
In both cases,
\begin{equation}\label{ran:18}
 cpq(Z-\Delta_a)\le 2Z(a-\bar d)_+^2 .
\end{equation}

This finishes the lower bounds. One, \eqref{ran:mass}, requires
enough mass at $d$ to account for the total surplus. The other,
\eqref{ran:18}, requires $\Delta_a\ge Z$ if $\bar d\ge a$,
with a loss quadratic in $a-\bar d$ otherwise. Thus reducing
the gap below $Z$ would require early acceptances. We will
have to account for what those acceptances cost when we
propose $b$, even if $b$ is only a limit point of the support.

\subsection{An upper bound from the distinguished offer}

Compare the decisions at $d$ and $b$ on the same history. If
the player reaches $D$ and switches from rejection to acceptance,
the rejection price lies between $d$ and $b$. We shall prove
that its conditional mean on these paths is
\[
                   \E[O\mid 0<O\le b]\ge a ,
\]
where $O$ is the ordinary maximum. The farther the price can
fall below $a$, the more compensation is needed above $a$.
The latter is limited by $\Delta_b$.

With $s$ units left let $S_s$ be the set of pending ordinary
labels. Their arrival times determine the entire path of the
rejection price $v_s=W_D(1-s)=v_{S_s}(s)$, even beyond a stop.
The player learns of arrivals only as they occur. Given the
history, the pending labels have their original laws and
independent uniform times on the remaining interval, and the
future stream is independent. Write $v_{\rm all}(1)$ for the
ordinary value at the outset.

As in \eqref{at:R}, withhold $D$ until elapsed time $1-s$,
keeping it pending in earlier decisions. Then $H_D(1-s)$
indicates that the player is still observing. Averaging over
the independent uniform arrival time of $D$ gives
\[
 R_D(x)=\E\int_0^1 H_D(1-s)\ind_{\{v_s<x\}}\,ds .
\]
Thus $\mathrm{d}R_D$ has total mass equal to the probability of
reaching $D$. On $(d,b)$ it counts switches. Weighting each
switch by $b-x$ at price $x$ gives its contribution to the
unconditional gain $I$ below. If switches have probability
$m>0$, the mean gain conditional on a switch is $I/m$.
We can compute $I$ from the law of
$O$ and bound it below by limiting how closely the prices can
cluster near $b$.

A uniform arrival time samples a price more often where the
price moves slowly. To put an upper bound on the probability
of a switch in a short price interval, we therefore need
a lower bound on the speed of the price. For $v\ge0$, put
\[
 T_0(v)=\int_0^1 e^{-vu}\,du .
\]
For a fixed set of ordinary labels, the value with $D$ removed
increases by at least $T_0(\lambda)=w/\lambda$ per unit of extra
time. Take any rule on the shorter horizon. We may have it reject
every zero before expiry without losing reward. Dilate this rule
and thin the stream as in Lemma~\ref{lem:slope}. The selected amount
has the same law, and the extra running reward equals the increase
in the horizon times the fraction of the game played.

The rule reaches fraction $u$ of the horizon
whenever no positive offer has arrived by then. For a label of
success probability $p_i$, the probability of no success by this
time is $1-p_i u\ge(1-p_i)^u$. For the stream it is at least
$e^{-\gamma u}$ since the horizon is at most one. Multiplying gives
a probability of at least $e^{-\lambda u}$ even with all labels
present. Integration bounds the expected fraction played below by
$T_0(\lambda)$. Taking the supremum over the original rules gives
the claimed slope bound. We abbreviate $T_0(\lambda)$ to $T_0$.

On a fixed schedule, increasing $s$ can only add pending labels.
Thus $v_s$ satisfies the same lower slope bound, with possible
upward jumps. It spends at most $\epsilon/T_0$ time in any price
interval of width $\epsilon$, so $R_D$ is Lipschitz with constant
$1/T_0$.

\begin{lemma}[Mass and first moment between the two amounts]\label{ran:area}
Split the probability $w$ of an ordinary success at the level $b$.
Put $r=\PP(0<O\le b)=F_O(b)-q$ and $z=\PP(O>b)=w-r$.
Write $m=R_D(b)-R_D(d)$ for the
mass of prices between $d$ and $b$ on plays that reach the clock,
and $I=\int_d^b(b-x)\,dR_D(x)$ for the expected gain on these paths. Then
\begin{equation}\label{ran:1}
 \begin{gathered}
  0<r\le w,\qquad m=cr,\qquad
  I=c\,\E[(b-O)\ind_{\{0<O\le b\}}],\\
  T_0m^2/2\le I\le m\Delta_b.
 \end{gathered}
\end{equation}
There exists $\zeta>0$ such that every point of $\supp D$ above
$d$ is at least $a+\zeta$. In addition, $d\ge cq$ and
\begin{equation}\label{ran:2}
 V\le\frac{c(1+(1-z)b)}{1-cz},\qquad
 wa\le M_o\le zV+rb-I/c .
\end{equation}
\end{lemma}

\begin{proof}
At every positive point $x$ of $\supp D$, calibration gives
$R_D(x)=c\PP(O<x)=cF_O(x)$. In particular $O$ has no atom at
$b$, even if $b$ itself has zero probability under $D$.
Since $d<a$, we have $R_D(d)=cq$. Subtracting at $b$ and $d$
gives $m=cr$. Also $v_s\ge s$, so $cq=R_D(d)\le d$.

In fact $R_D(x)>R_D(d)$ for every $d<x\le b$. A particular
schedule of arrivals may skip $(d,x)$ entirely. We exhibit
schedules of positive probability on which the price visits
this interval, using $v_{\rm all}(1)>b$ from \eqref{at:strict}.

If $d<1$, use the stream alone. Its value varies continuously
from zero at horizon zero to at least one at horizon one.
If $d\ge1$, keep all ordinary labels pending. At horizon zero,
in relative time, only the labels remain, so the value is at
most $M_o<1$. At horizon one it exceeds $b$. Again continuity
gives the desired price.

In either case there is an open interval of interior horizons on
which the chosen price stays a positive distance inside $(d,x)$.
At each such horizon, require the first $n$ labels all to have
arrived in the first case, or all to be pending in the second.
This event has positive probability. The error from the remaining
labels is at most the sum of their means. Since
$\sum_i\E X_i\le V\sum_i p_i\le V\lambda$ for the ordinary labels,
we may take $n$ so large that the price remains in $(d,x)$. Given
the clocks, the run survives with probability at least $q$, since
it survives whenever all ordinary sources fail. Hence these
prices contribute positive mass.

In particular, $R_D(b)>R_D(d)$, so $r>0$. If $a\in\supp D$,
calibration would give $R_D(a)=c\PP(O<a)=cq=R_D(d)$, a
contradiction. The support is closed and has no points in
$(d,a)$, proving the asserted gap above $a$.

By integration by parts, $I=\int_d^b[R_D(x)-R_D(d)]\,dx$.
Since $A_D'=R_D$ and $G_D(b)=G_D(d)$ by \eqref{at:priors},
\[
 I=A_D(b)-A_D(d)-(b-d)cq=c\big(\E[(b-O)_+]-qb\big),
\]
where we used $\E[(d-O)_+]=qd$. The contribution from $O=0$
cancels, leaving
\[
 I=c\,\E[(b-O)\ind_{\{0<O\le b\}}]
 =c\int_d^b [F_O(x)-q]\,dx .
\]
Since every positive $O$ is at least $a$, this is at most
$cr(b-a)=m\Delta_b$.

For a lower bound, the cheapest way for $R_D$ to rise by
$m$ is to wait as long as possible and then rise at the
maximum allowed rate. Indeed, Lipschitz continuity gives
$b-T_0m\ge d$ and $R_D(x)-R_D(d)\ge m-(b-x)/T_0$. The
triangle under this line on $[b-T_0m,b]$ has area
$T_0m^2/2$, so $I\ge T_0m^2/2$.

Finally, $\E[O\ind_{\{0<O\le b\}}]=rb-I/c$, and the contribution
from $O>b$ is at most $zV$. This gives the bounds on $M_o$.
Since $D\le b$, we also have
$V=c(1+\E\max(D,O))\le c(1+(1-z)b+zV)$.
\end{proof}

Thus the mean price conditional on a switch is
$b-I/m=\E[O\mid 0<O\le b]\ge a$. If the price distribution
$\mathrm{d}R_D$ has density at least $\rho_*$ on $(d,a)$,
the switches in this interval alone require
\[
 \rho_*\Delta_a(\Delta_b+\Delta_a/2)=\rho_*\int_d^a(b-x)\,dx\le I\le cr\Delta_b .
\]
The left side grows at least quadratically in $\Delta_a$
for fixed $\rho_*>0$ and $\Delta_b$, whereas
\eqref{ran:mass} requires $p\Delta_a$ to stay bounded below.
The two bounds would tell us little if the price could simply
jump across $(d,a)$ on almost every path. The next estimates
control the frequency of such jumps and the speed of continuous
crossings.

\paragraph{Can a jump skip a given price?}
A price can be skipped when a label arrives. We need to
control the combined effect of the individual labels,
whereas our information about the rivals
so far concerns only $O$. Two families with the same maximum
can have different expected counts above $x$. Both counts
are bounded by the rate a Poisson stream would need to
reproduce the maximum above $x$.

Thus we associate to $O$ the \emph{ordinary log measure}
$\ell$ on $(0,V]$ with tail $-\log F_O(x)$ for $x\ge0$.
The probability of no mark above $x$ in a stream with this
measure is $F_O(x)$, so the stream has the same maximum in law
as the ordinary offers. The first moment of $\ell$ is $K_O$ from Lemma~\ref{lem:cutoff},
\[
 K_O=\int y\,d\ell(y)=\int_0^V-\log F_O(x)\,dx,\qquad
 \lambda_b=-\log(1-z).
\]
The total mass of $\ell$ is $\lambda$, of which $\lambda_b$ lies
above $b$. Since the failure probabilities multiply, each ordinary
label contributes its own log measure with tail
$-\log(1-\PP(X_i>x))$. The stream contributes its intensity measure.
For $0\le x<y$, we have $0<q\le F_O(x)\le F_O(y)\le1$.
Applying $\log t\le t-1$ to $F_O(x)/F_O(y)$ and its reciprocal gives
\[
 F_O(y)-F_O(x)\le\ell((x,y])=\log F_O(y)-\log F_O(x)
 \le \frac{F_O(y)-F_O(x)}{F_O(x)} .
\]
Thus $\ell$ dominates $dF_O$ on $(0,V]$. Applying the lower bound
to the individual label distributions shows that $\ell$ also
dominates the sum of the positive label laws and the stream intensity.
On $(b,V]$, we have $d\ell\le dF_O/(1-z)$ since $F_O(b)=1-z$.
These interval bounds include atoms.

An upper bound on the amount of competition is particularly
useful here. Allowing the ordinary offers to be very large
would allow the price to skip too many levels. But the more
we have to pay for switches (the larger $I$), the smaller
both $V$ and $K_O$ can be. For fixed $O$, the convex
function $D\mapsto\max(D,O)$ lies
below its chord between $d$ and $b$. By independence, the mean
weights on the two endpoints conditional on $O$ are $1-\vartheta$
and $\vartheta$. On $0<O\le b$ the mean chord value is therefore
$b-(1-\vartheta)(b-O)$. Integrating the last term over this event
gives the correction $(1-\vartheta)I/c$. On $O=0$ the mean is
$\bar d$, and on $O>b$ the maximum is at most $V$. Since
$V=c(1+\E\max(D,O))$, we obtain
\begin{equation}\label{ran:11}
 \begin{aligned}
 \E\max(D,O)&\le q\bar d+rb+zV-(1-\vartheta)I/c,\\
 V&\le\frac{c(1+q\bar d+rb)-(1-\vartheta)I}{1-cz}.
 \end{aligned}
\end{equation}
We also have
\begin{equation}\label{ran:12}
 \begin{gathered}
 \lambda a\le K_O\le
 \min\{\lambda V,M_o/T_0,\lambda_b V+(\lambda-\lambda_b)b-I/c\},\\
 M_o\le K_O-(\lambda-w)a .
 \end{gathered}
\end{equation}
Indeed, $-\log F_O$ equals $\lambda$ below $a$ and lies between
zero and $\lambda$ elsewhere. For $K_O\le M_o/T_0$, use
$1-e^{-y}\ge T_0 y$ on
$[0,\lambda]$ with $y=-\log F_O(x)$ and integrate over $x$.
For the third upper bound, integrate
$-\log F_O(x)\le\lambda-[F_O(x)-q]$ up to $b$, where the integral
of the subtracted term is $I/c$. Thereafter $-\log F_O(x)\le\lambda_b$.
Finally, $-\log F_O(x)-(1-F_O(x))$ equals $\lambda-w$ below $a$
and is nonnegative elsewhere, so $K_O-M_o\ge(\lambda-w)a$.
Waiting solely for $D$ gives $\bar d+1/2\le V$. Combining this with
$V\le c(1+q\bar d+wV)$ yields $V\le c(1+w)/(2(1-c))$.

\subsection{Continuous crossings of a price interval}

A lower bound for the density of $dR_D$ must account for two
ways a price interval can contribute little to $I$. Play may have
stopped before the price enters the interval. Even on an active
path, the price can jump over the entire interval when a label
joins the pending set in reverse time.

For instance, on the failure path in Figure~\ref{fig:jump}, the
price as a function of remaining time is $s$ up to $0.55$, then
$0.7+0.75s$. A uniform trial on this path gives price density $1$
below $0.55$, zero between $0.55$ and $1.1125$, and $4/3$ between
$1.1125$ and $1.45$. The gap is caused by the jump. To estimate
the density at a given level, we must bound both the chance of
skipping it and the speed at which it is crossed.

We can dispense with all the stopping decisions before $D$
by counting only paths on which no positive ordinary offer
has yet arrived. Conditional on the label arrival
times, the chance of no future success is $q_s=q(S_s,s)$ from
Lemma~\ref{lem:first}. Past and future failures are then
independent and their joint probability is $q$, so the chance
of no past success is $q/q_s$. This gives the measure
\[
 \Xi(E)=\E\int_0^1\frac q{q_s}\ind_{\{v_s\in E\}}\,ds
 \qquad (E\text{ Borel}).
\]
In the run withholding $D$, every zero is rejected before expiry,
so these plays all survive. Other plays may survive by rejecting
positive offers. Thus $\Xi\le dR_D$.

To count continuous crossings we first pass to finitely many
labels and no stream. We preserve the law of $O$, and hence the
bound $\sigma(x)$, while approximating both the prices $v_s$
and the weights $q/q_s$ in $\Xi$.

\begin{lemma}[Finite approximation for the price path]\label{ran:slots}
Retain the first $n$ ordinary labels, replacing any omitted labels
by one draw of their maximum on a fresh uniform clock. Represent the
stream by $n$ independent labels drawing the maxima of streams of
mark measure $\nu/n$. These operations preserve $F_O$ exactly.
At each fixed $s>0$, the finite price $v_s^{(n)}$ and the probability
$q_s^{(n)}$ of no future ordinary success converge in mean under a
coupling to $v_s$ and $q_s$, respectively. The finite measures
\[
 \Xi_n(E)=\E\int_0^1\frac q{q_s^{(n)}}\ind_{\{v_s^{(n)}\in E\}}\,ds
\]
converge weakly to $\Xi$.
\end{lemma}

\begin{proof}
Keep the original clocks of the retained labels and take fresh
independent uniform clocks for the tail maximum and the stream
slots. Combining the retained labels with the tail draw preserves
the label maximum law. Superposition gives the original stream
maximum law for the maximum over the slots, independently of
the labels.

Let $R_n$ be the omitted label maximum. Compare both price
paths with the one using just the retained labels and the original
stream. For a lower bound on this common price, retain only the
first $n-1$ labels and truncate at $1/(n+1)$. By \eqref{at:cut}
the original price exceeds the truncated one by at most
$1/(n+1)+\E R_{n-1}$. Adding the single tail draw to the common
game raises its price by at most $V\PP(R_n>0)$, since the gain
over proposing zero is at most the proposed amount.
The failure probabilities differ by at most
$\PP(R_n>0)$, since each tail failure factor lies between
$\PP(R_n=0)$ and one. These errors vanish, as only finitely many
labels succeed almost surely.

Now replace the stream. At remaining time $s$, the number $N$ of
pending slots has law $\operatorname{Binomial}(n,s)$. Given their
identities, apply Lemma~\ref{lem:slots} on the relative unit horizon
with running reward $s$ and amount bound $V$. This compares the
slots to a stream of total mark measure $(N/n)\nu$ with error
tending to zero uniformly in $N\le n$. Changing this measure to
$s\nu$ changes the value by at most $(V+s)\gamma|N/n-s|$ by
thinning. The two failure factors $e^{-\gamma N/n}$ and
$e^{-\gamma s}$ differ by at most $\gamma|N/n-s|$.
Since $\E|N/n-s|\le1/\sqrt n$, both errors tend to zero in
mean. At $s=1$ the prices are deterministic almost surely, so
$v_{\rm all}^{(n)}(1)>b$ for all sufficiently large $n$.
For any bounded continuous $\phi$, this convergence gives
\[
 \int \phi\,d\Xi_n=\E\int_0^1
       \frac q{q_s^{(n)}}\phi(v_s^{(n)})\,ds
 \ \longrightarrow\ \E\int_0^1\frac q{q_s}\phi(v_s)\,ds
 =\int\phi\,d\Xi .
\]
Indeed, the pairs of prices and failure probabilities lie in
$[0,V+1]\times[q,1]$. Uniform continuity of $(v,r)\mapsto
q\phi(v)/r$ there gives convergence in mean for each $s>0$.
The bound $\|\phi\|_\infty$ then permits integration in $s$.
\end{proof}

In particular $s_a\le\sigma(b)\le1$ by applying the time bound to a
finite approximation with $v_{\rm all}^{(n)}(1)>b$. To obtain
$\sigma(d)\le c$, fix $0<y<d$. The finite price is below $y$
for $s<\sigma(y)$, and $q/q_s^{(n)}\ge q$. Hence
$\Xi_n((-\infty,y])\ge q\sigma(y)$. Test weak convergence with
the function equal to one up to $y$, zero from $d$ onwards and
linear in between. This gives
\[
 q\sigma(y)\le\Xi((-\infty,d])\le R_D(d)=cq .
\]
Let $y$ increase to $d$ and use continuity of $\sigma$.

Fix a finite approximation with $v_{\rm all}^{(n)}(1)>b$
and drop the superscript $(n)$. We can now count paths
through a given level $x\in(d,b)$. Each continuous crossing
contributes its probability times the time spent per unit
of price, with the weight $q/q_s$ for survival. A jump past
$x$ contributes nothing.

By \eqref{ran:cutoff}, a crossing has at least $\sigma(x)$
units of time left. Keep any lower bound $0\le s_0\le\sigma(x)$.
To estimate the speed there, recall that extending the
horizon rewards the player only for the fraction actually
played. We can force an early stop on some paths by finding
a final fraction in which every positive offer is taken if
reached. Denote the square of this fraction by $\phi_x$,
\[
 \phi_x=\left(1-\frac{(x-a)_+}{T_0s_0}\right)_+^2 ,
\]
with the dependence on $s_0$ understood. When $s_0=0$, set
$\phi_x=1$ for $x\le a$ and $\phi_x=0$ for $x>a$.
Suppose the value is $x$ with time $s\ge s_0$ left. When the
remaining time falls to $u$ with $u/s<\sqrt{\phi_x}$, the lower
slope bound and deletion of labels give a price at most
$x-T_0(s-u)<a$. Thus the final fraction $\sqrt{\phi_x}$ has the
required property, vacuously so when $\phi_x=0$.

\paragraph{Which levels can a jump skip?}
Freeze the pending set at $S$. For a fixed price level $x$ the
cutoff
\[
 t_S=t_S(x)=\int_0^1\ind_{\{v_S(s)<x\}}\,ds
\]
separates horizons with value below $x$ from those with value
at least $x$. Adding a label $i$ moves this cutoff to the left.
If its arrival occurs with remaining time strictly between
$t_{S\cup\{i\}}$ and $t_S$, the price is above $x$ with $i$ and
below $x$ without it. Up to endpoint ties, this is exactly when
the jump skips $x$.

Let $\delta_i\in[0,1]$ bound $t_S-t_{S\cup\{i\}}$ for every $S$
omitting $i$. We cannot simply multiply the probabilities of
avoiding the intervals. The arrival times are independent, but
each interval depends on which other labels are pending.
Nevertheless the probability of a continuous crossing is at
least $\prod_i(1-\delta_i)$. In fact we will need its weighted
version. If label $i$ is still pending, it could not have
stopped play, so the survival weight increases by a factor
$1/(1-p_i)=1+K_i$. This is the source of the extra term
$K_i s_0$ in the first product below. The further improvement
involving $\phi_x$ comes from the time the player would leave
unplayed after a success. As before $k_i=-\log(1-p_i)$.
Omit labels that always fail.

\begin{lemma}[Counting crossings]\label{ran:density}
For almost every $x\in(d,b)$ and any such bounds $\delta_i$, we have
\begin{equation}\label{ran:displace}
 \frac{d\Xi_n}{dx}(x)\ge q\left[
 (1+\phi_x/2)\prod_i(1-\delta_i+K_i s_0)
       -(\phi_x/2)\prod_i(1-\delta_i)\right].
\end{equation}
\end{lemma}

\begin{proof}
Let $N$ be the number of labels and $q_S=\prod_{j\in S}(1-p_j)$.
At remaining time $s$ the probability of pending set $S$ is
$s^{|S|}(1-s)^{N-|S|}$. Averaging over the clocks first gives
\[
 \Xi_n((-\infty,x])=
 \sum_S\frac q{q_S}\int_0^{t_S(x)}s^{|S|}(1-s)^{N-|S|}\,ds .
\]
Each $t_S$ is nondecreasing. Hence almost every level is a point
of differentiability for all these finitely many functions.
At such a level, writing $s=t_S(x)$, the contribution of $S$ is
$q s^{|S|}(1-s)^{N-|S|}t'_S(x)/q_S$. The weight vanishes for
$s=0$ or $1$ since $t_\varnothing>0$ and $t_{\rm all}<1$.
For $0<s<1$, the factor $s^{|S|}(1-s)^{N-|S|}$ is precisely the
probability of a continuous crossing with pending set $S$. Indeed,
$v_S(s)=x$ and almost surely no clock rings at this fixed time.

First sum these crossing probabilities without the time or
survival factors. In the unit cube of arrival times, measured
in time left, the box for $S$ has interval $[0,t_S]$ in
coordinate $i$ if $i\in S$, and $[t_S,1]$ otherwise. A path
crosses $x$ continuously at most once. If all cutoffs agreed
these boxes would partition the cube up to their boundaries.
Between the boxes for $S$ and $S\cup\{i\}$ the gap in
coordinate $i$ is at most $\delta_i$.
Translate each interval $[t_S,1]$ to the left by $\delta_i$.
The translated boxes cover $\prod_i[0,1-\delta_i]$. Indeed they are
\[
 \prod_{i\in S}[0,t_S]\ \times\
 \prod_{i\notin S}[t_S-\delta_i,1-\delta_i].
\]
Given a point of $\prod_i[0,1-\delta_i]$, visit its coordinates
in increasing order, starting with $S$ empty.
Add $i$ to $S$ if its coordinate is at most $t_{S\cup\{i\}}$.
The last coordinate added is at most the final $t_S$, hence so are
all earlier additions. If we skip $i$, its coordinate exceeds
$t_{S\cup\{i\}}\ge t_S-\delta_i$. As $S$ grows, $t_S$ can only
decrease, so this lower bound still holds for the final set. The
point thus lies in the box for that set.
Translation preserves volume. Even if the translates overlap,
the sum of the crossing probabilities is therefore at least
$\prod_i(1-\delta_i)$.

We also need the probability of crossing with a specified set
$\mathcal I$ still pending, since $1/q_S=\prod_{i\in S}(1+K_i)$
contains $\prod_{i\in\mathcal I}K_i$ precisely for $S\supseteq\mathcal I$.
We claim
\[
 \sum_{S\supseteq\mathcal I}t_S^{|S|}(1-t_S)^{N-|S|}
 \ge s_0^{|\mathcal I|}\prod_{i\notin\mathcal I}(1-\delta_i).
\]
Here $s_0^0=1$. Write $S=R\cup\mathcal I$ with $R$ a subset of the
$N'=N-|\mathcal I|$ other labels. Since $t_S\ge t_{\rm all}\ge s_0$,
we can take out $s_0^{|\mathcal I|}$. It remains to show
\[
 \sum_R t_{R\cup\mathcal I}^{|R|}
         (1-t_{R\cup\mathcal I})^{N'-|R|}
 \ge\prod_{i\notin\mathcal I}(1-\delta_i).
\]
This is the same box inequality in the remaining coordinates,
with $\mathcal I$ kept pending in every cutoff. Adding a label
still moves the cutoff by at most $\delta_i$.

It remains to bound the time per unit of price, $t'_S(x)$. Under the
future law from $(S,s)$, every positive offer in the final fraction
$f=\sqrt{\phi_x}$ is taken if reached. For $0\le u<f$, the
probability of a positive offer between remaining fractions $f$
and $u$ is
\[
 1-\prod_{j\in S}(1-p_j(f-u))\ge (1-q_S)(f-u),
\]
by the product bound after \eqref{ran:cutoff} with $f-u$ in
place of $u$. On this event play must have stopped by remaining
fraction $u$. The expected fraction of time left unplayed
is therefore at least $(1-q_S)f^2/2$, the integral of the
right side over $0\le u\le f$.

Now shorten the horizon to $r$, keeping the rule unchanged
in relative time. The selected amount is the same, and
we lose running reward only on the fraction actually
played. Hence
\[
 x-v_S(r)\le (s-r)[1-(1-q_S)\phi_x/2].
\]
For small $h>0$ take $r=t_S(x-h)$, so the left side equals $h$.
Dividing by $h$ and letting $h$ decrease to zero gives
$t'_S(x)\ge1+(1-q_S)\phi_x t'_S(x)/2$. Thus $t'_S(x)\ge1$.
Using this on the right and dividing by $q_S$ gives
\begin{equation}\label{ran:5}
 \frac{t'_S(x)}{q_S}\ge 1+(1+\phi_x/2)(1/q_S-1).
\end{equation}
In this last bound the constant monomial in the $K_i$ has
coefficient one and the others carry the factor $1+\phi_x/2$.
Multiply by the crossing probabilities and sum over $S$.
For each monomial use the box bound with its own set
$\mathcal I$. Restoring the factor $q$ gives \eqref{ran:displace}.
\end{proof}

\subsection{The effect of one label on a cutoff}

We still have to bound $\delta_i$, the time saved in reaching
price $x$ by adding $i$. If the label could be collected
without stopping play, its mean $p_i m_i$ would bound its
contribution to the value. That estimate wastes the reward
forgone on accepting it. Even with no rivals this loss is
appreciable. When
$x\le a$ and the horizon is $0<s<x$, taking a success
costs on average half of the running reward $s$. The value
with $i$ is $s+p_i(m_i-s/2)$, so the time saved in reaching
$x$ (when both cutoffs are interior) is exactly
$p_i(m_i-x/2)/(1-p_i/2)$.

The same upper bound on the time saved works
with any number of rivals up to level $a$. For the rule
taking the first success, the chance of reaching $i$ is
exactly the fraction of time played without $i$, in
expectation. That fraction multiplies both the extra prize
and the value of extra time, so it cancels when we compare
them. Above $a$ the rule may reject a success. There we
will have to bound the gain and the value of time separately.

\begin{lemma}[Movement of a cutoff when a label is added]\label{ran:movement}
In the finite approximation with no stream, for $i\notin S$,
\begin{equation}\label{ran:disp}
 t_S-t_{S\cup\{i\}}\le\frac{p_i}{1-p_i/2}
 \begin{cases}
  m_i-x/2,&0<x\le a,\\
  (m_i-a/2)/T_0(\lambda-k_i),&x>a.
 \end{cases}
\end{equation}
\end{lemma}

\begin{proof}
The proof works for any finite set of labels with no stream,
unit running reward, bounded amounts in $\{0\}\cup[a,\infty)$
and $p_j<1$ for each label. Here $\lambda=\sum_j k_j$. A label
that always fails does not change any value and we may set its
$m_j$ to zero. If the cutoffs coincide there is nothing to prove.
Otherwise compare a shorter game with $i$ to a longer game
without it. For $t_{S\cup\{i\}}<s<t<t_S$,
\[
               v_{S\cup\{i\}}(s)\ge x>v_S(t).
\]
Adding $i$ at horizon $s$ must therefore be worth at least
as much as extending play from $s$ to $t$. A uniform bound on
$t-s$ also bounds the gap between cutoffs. Otherwise moving each
cutoff inward by a third of the excess would give $s,t$ violating
the bound. Write
\[
 \Pi_R(u)=\prod_{j\in R}(1-up_j),\qquad T_R=\int_0^1\Pi_R(u)\,du .
\]

\emph{If $x\le a$,} we need only tell whether the optimal
value reaches $x$. The first-positive rule gives the same
answer by Lemma~\ref{lem:first} with comparison level $x$,
since every success pays at least $x$. In particular, writing
$F$ for the value of this rule, we have
$F_{S\cup\{i\}}(s)\ge x>F_S(t)$. Without $i$ its value is
\[
 F_S(s)=sT_S+\sum_{j\in S}p_jm_j T_{S\setminus\{j\}} .
\]
Here $T_S$ is the expected fraction played. It is also
the chance that a new label with an independent uniform
arrival time will be reached. Thus extending the game earns
$T_S(t-s)$, while inserting $i$ adds $p_i m_i T_S$ before
we account for the old rewards displaced by $i$.

To bound this displacement, take any old term in $F_S(s)$.
At elapsed fraction $u$ its survival factor is $\Pi_R(u)$,
where $R=S$ for running reward and $R=S\setminus\{j\}$ for
the reward from $j$. Inserting $i$ multiplies the factor
by $1-up_i$. The average $u$ under every one of these
weights is at least $T_S/2$, since
\[
 \int_0^1 u\Pi_R(u)\,du
 \ge \int_0^1\Pi_R(u)\int_0^u\Pi_R(v)\,dv\,du
 = T_R^2/2\ge T_ST_R/2 .
\]
Thus we lose at least $p_i T_S F_S(s)/2$ in old rewards.
Since $F_{S\cup\{i\}}(s)\ge x>F_S(t)$, the shortfall
$\epsilon=x-F_S(s)$ satisfies
\[
 T_S(t-s)\le\epsilon\le p_iT_S(m_i-x/2+\epsilon/2).
\]
Dividing both bounds by $T_S$ eliminates the probability
of reaching $i$. More explicitly,
$(1-p_iT_S/2)(t-s)\le p_i(m_i-x/2)$, and $T_S\le1$
gives the first bound of \eqref{ran:disp}.

\emph{If $x>a$,} the first-positive rule need no longer
reach $x$. We work instead with the optimal values. We
will show that adding $i$ increases $v_S(s)$ by at most
\[
               p_i\big[m_i-\tfrac12\min(a,v_S(s))\big].
\]
If $i$ were offered immediately, the player would have to
give up at least $\min(a,v_S(s))$ of the prize on every
success, either by accepting in place of continuing or by
rejecting the whole prize. We need half this deduction
even though the offer actually arrives at a uniform time.
The following bound on the other labels makes it possible
to carry the deduction back to the start of the game.

Write $\mu_i=p_i m_i$, $g_j(v)=\E(X_j-v)_+$ and $R-j=R\setminus\{j\}$.
For the comparison we need to know how much the other
arrivals could earn in excess of their rejection prices
if any one of them arrived now. Denote the sum of these
expected gains by $B_R(u)=\sum_{j\in R}g_j(v_{R-j}(u))$.
With $n=|R|$, the first-arrival equation \eqref{at:flow} becomes
\[
 u v_R'(u)+n v_R(u)=u+B_R(u)+\sum_{j\in R} v_{R-j}(u).
\]

In fact $B_R(u)\le v_R(u)-u$. To see why the sum fits,
fix a horizon $h$. While waiting for the first arrival,
each of these possible gains can only increase. Even after
one label is removed, the gains for the others are at least
as large as at the outset. Formally, induct on $|R|$, with
equality for the empty set. Write $L=B_R(h)$. For $0<u\le h$
and $j\in R$ the induction hypothesis on $R-j$ gives
\[
 v_{R-j}(u)+g_j(v_{R-j}(u))\ge u+L ,
\]
by the preceding monotonicity. Summing over $j$ in the
first-arrival equation gives
$uD'(u)+nD(u)\le0$ for $D(u)=u+L-v_R(u)$. Hence
$u^nD(u)$ is nonincreasing. Boundedness gives limit zero at zero
for $n>0$, so $D(h)\le0$ as claimed.

We now compare the games with and without $i$ in every
state reachable before its arrival. We want to deduct a
fixed fraction of the old value in all these states. Take
$\theta=\min(a,v_S(s))/v_S(s)$ at the original game. Then
$\theta v_R(u)\le\min(a,v_R(u))$ for every $R\subseteq S$
and $0<u\le s$. If $i$ arrived now, its expected gain would
be at most
\[
       g_i(v_R(u))\le\mu_i-p_i\theta v_R(u).
\]
With a uniform arrival we can retain half this deduction.
Writing $w_i=1-p_i\theta/2$, we claim
\[
 v_{R\cup\{i\}}(u)\le\mu_i+w_i v_R(u).
\]
Indeed the deduction at arrival is $2(1-w_i)v_R(u)$.
One half allows for the term $u+B_R(u)\le v_R(u)$ in the
old equation, and the other gives the saving in the claim.
Subtract $w_i$ times the equation for $R$ from that for
$R\cup\{i\}$. Adding $i$ cannot increase the gains of the other
labels. When we apply the claim inductively to $R-j$ for each
$j\in R$, the terms $\mu_i$ cancel in the equation for
$D(u)=v_{R\cup\{i\}}(u)-\mu_i-w_i v_R(u)$, leaving
\[
 uD'(u)+(n+1)D(u)
 \le (1-w_i)(u+B_R(u)-v_R(u))\le0 .
\]
This also holds for $R=\varnothing$, when the sum is empty.
As before, $u^{n+1}D(u)$ has limit zero at zero, proving the claim.

Finally let $\epsilon=x-v_S(s)$. Taking $R=S$ and $u=s$ in
the claim bounds $\epsilon$ by $p_i(m_i-\min(a,v_S(s))/2)$.
Since $x>a$, we have $\min(a,v_S(s))\ge a-\epsilon$, giving
$\epsilon\le p_i(m_i-a/2+\epsilon/2)$. The total log rate on $S$
is at most $\lambda-k_i$, so the slope estimate gives
$T_0(\lambda-k_i)(t-s)\le v_S(t)-v_S(s)\le\epsilon$.
Solving gives the second bound of \eqref{ran:disp}.
\end{proof}

\subsection{A lower bound on the frequency of switches}
At fixed price $x$, $\delta_i$ bounds the horizontal distance
between two cutoffs, with and without label $i$. Keeping that
label pending at a crossing increases the survival weight. In
\eqref{ran:displace} the two effects occur together in
$1-\delta_i+K_i s_0$. We need to bound only the part of
$\delta_i$ that survives this compensation.

We shall do so using two quantities unchanged in all the
finite approximations. The first is the log rate $\lambda$
of an ordinary success. The second is the contribution
$N_a=\int(y-a)\,d\ell(y)$ of the excess above the minimum
mark $a$. Both are determined by the law of $O$.

\begin{lemma}[A density bound using the ordinary excess]\label{ran:combined}
Set $N_a=K_O-\lambda a$ and $H_{\rm den}=e^{-\lambda/2}(1+\lambda^2/32)$.
Choose a measurable $s_0$ with $0\le s_0(x)\le\sigma(x)$. In the
original game, for almost every level $x\in(d,b)$, we have
\begin{equation}\label{ran:23}
 R_D'(x)\ge q(1-J_x)_+
      \left[1+\tfrac12 \phi_x(1-e^{-\lambda s_0})\right].
\end{equation}
The two formulas for $J_x$ are
\begin{align}
 x\le a:\quad J_x&=\lambda(a-x/2-s_0)_++N_a
       +\min\left\{\frac{\lambda N_a}{2},
            \frac{\lambda^2}{2}\left(\frac{V-a}{4}-s_0\right)_+\right\},
       \label{ran:24}\\
 x>a:\quad J_x&=\frac{\lambda(a/2-H_{\rm den}s_0)_++N_a}{H_{\rm den}}.\label{ran:25}
\end{align}
\end{lemma}

\begin{proof}
In the finite approximation, take $\delta_i$ to be the smaller
of one and the right side of \eqref{ran:disp}. The factor
$1-\delta_i+K_i s_0$ in \eqref{ran:displace} may exceed one.
Only its deficit $r_i=(\delta_i-K_i s_0)_+$ can reduce the product.
Thus a bound on $\sum_i r_i$ suffices, since
\[
 \prod_i(1-\delta_i+K_i s_0)
 \ge\prod_i(1-r_i)\ge\Big(1-\sum_i r_i\Big)_+ .
\]
In \eqref{ran:displace}, the first product is at least
$e^{\lambda s_0}$ times the second. Indeed, convexity gives
$e^{k_i s_0}\le1-s_0+s_0e^{k_i}=1+K_i s_0$ since $0\le s_0\le1$.
Thus
\[
 1-\delta_i+K_i s_0\ge(1-\delta_i)(1+K_i s_0)
 \ge(1-\delta_i)e^{k_i s_0}.
\]
The bracket in \eqref{ran:displace} is therefore at
least the first product times $1+\phi_x(1-e^{-\lambda s_0})/2$.
It remains to show that $\sum_i r_i\le J_x$.

Separate the amount $a$ common to every success from the excess
above it. Write $h_i=\E(X_i-a)_+$ and
$N_{a,i}=\int_a^V-\log(1-\PP(X_i>y))\,dy$. Since
$-\log(1-u)\ge u$, we have $h_i\le N_{a,i}$. The logarithmic
tails sum to $-\log F_O(y)$, which equals $\lambda$ below $a$,
so $\sum_i N_{a,i}=K_O-\lambda a=N_a$.

\emph{If $x\le a$,} we use $p_i/(1-p_i/2)\le k_i$. Indeed,
$-\log(1-u)-u/(1-u/2)$ vanishes at zero and has derivative
$1/(1-u)-1/(1-u/2)^2\ge0$ on $[0,1)$. It follows that
$1/(1-p_i/2)=1+p_i/(2-p_i)\le 1+k_i/2$. Splitting $p_i m_i=p_i a+h_i$ gives
\[
 \delta_i\le k_i(a-x/2)+(1+k_i/2)h_i .
\]
Since $K_i\ge k_i+k_i^2/2$,
\[
 r_i\le k_i(a-x/2-s_0)_+
     +\left(h_i+\tfrac12 k_i h_i-\tfrac12 k_i^2s_0\right)_+ .
\]
The first option in \eqref{ran:24} ignores the saving
$k_i^2s_0/2$ and uses $\sum_i k_i h_i\le\lambda N_a$.
For the second, compare this saving with the extra cost
$k_i h_i/2$. A large $h_i$ makes the cost larger but also
makes $h_i\le N_{a,i}$ wasteful. To use the difference,
put $u(y)=\PP(X_i>y)$ and $\bar u=h_i/(V-a)$. Integrating
$-\log(1-u)\ge u+u^2/2$ on $[a,V]$ and using
$\int_a^V(u(y)-\bar u)^2\,dy\ge0$ gives
$h_i+h_i^2/[2(V-a)]\le N_{a,i}$. Completing the square in
$k_i h_i/2-h_i^2/[2(V-a)]$ yields
\[
 h_i+\tfrac12 k_i h_i-\tfrac12 k_i^2s_0
 \le N_{a,i}+\tfrac12 k_i^2\big((V-a)/4-s_0\big).
\]
Taking the positive part of the last correction and using
$\sum_i k_i^2\le\lambda^2$ gives the other option in \eqref{ran:24}.

\emph{If $x>a$,} the denominator in \eqref{ran:disp} contains
two factors that vary in opposite directions with $k_i$. To obtain
a uniform lower bound, write
\begin{align*}
 (1-p_i/2)T_0(\lambda-k_i)
 &=e^{-\lambda/2}\cosh(k_i/2)
     \frac{\sinh((\lambda-k_i)/2)}{(\lambda-k_i)/2}\\
 &\ge e^{-\lambda/2}\big(1+k_i^2/8+(\lambda-k_i)^2/24\big)\ge H_{\rm den} ,
\end{align*}
taking the quotient to be one at zero. The first inequality
keeps the constant and quadratic terms of both power series.
The quadratic $k_i^2/8+(\lambda-k_i)^2/24$ has minimum $\lambda^2/32$
at $k_i=\lambda/4$. Since $p_i\le k_i$, we obtain
$\delta_i\le(k_i a/2+h_i)/H_{\rm den}$. Subtracting $K_i s_0$,
using $K_i\ge k_i$, and taking positive parts yields
\[
 r_i\le\frac{k_i(a/2-H_{\rm den}s_0)_++h_i}{H_{\rm den}}.
\]
Summing proves \eqref{ran:25}.

\emph{Passage to the original game.}
Fix a measurable choice $0\le s_0(x)\le\sigma(x)$ and call the
right side of \eqref{ran:23} $g_{\rm den}(x)$. Since the law of
$O$ and the bound $V$ are common to all approximations, the
same $g_{\rm den}$ bounds $d\Xi_n/dx$ from below almost everywhere
on $(d,b)$ for all sufficiently large $n$. We have weak convergence
of the measures, so we pass to the limit on \emph{intervals}.
For $d<x<y<b$,
\[
 \int_x^y g_{\rm den}(u)\,du\le\Xi_n((x,y]).
\]
Indeed, for a nondecreasing function the integral of its derivative
is at most its increment. For small $\epsilon>0$ majorize the
interval indicator by a continuous function equal to one on
$[x,y]$, zero outside $(x-\epsilon,y+\epsilon)$ and linear on
the two intervening intervals. Lemma~\ref{ran:slots} gives
\[
 \int_x^y g_{\rm den}(u)\,du
 \le\Xi((x-\epsilon,y+\epsilon])
 \le R_D(y+\epsilon)-R_D(x-\epsilon).
\]
The last step counts only plays with no previous ordinary success,
all of which survive. Let $\epsilon$ decrease to zero, using
continuity of $R_D$. Thus $R_D(x)-\int_d^x g_{\rm den}(u)\,du$
is nondecreasing on $(d,b)$. Its derivative is nonnegative almost
everywhere, giving \eqref{ran:23}.
\end{proof}

We have reached the upper restriction on $\Delta_a$.
Write $g_{\rm den}$ for the right side of \eqref{ran:23}.
In particular,
\[
  \int_d^a (a-x)g_{\rm den}(x)\,dx
   \le \int_a^b (x-a)\,dR_D(x)
   \le \frac{\Delta_b^2}{2T_0}.
\]
The first inequality is the condition that the mean switching
price is at least $a$. The second uses the upper density
$1/T_0$. Thus a long interval below $a$ with frequent
switches requires room above $a$ to compensate. For the
numerical bound we keep the full integrals of $g_{\rm den}$
and $(b-x)g_{\rm den}$ over $(d,b)$, bounded above by $m$
and $I$ respectively.

\paragraph{Restrictions on the distinguished law.}
The compensation is necessary even if we propose a smaller
support point than $b$. This bounds the entire upper part
of the support away from $a$.

Let $\rho_*\ge0$ bound $R_D'$ below almost everywhere on $(d,a)$.
Fix any point $y$ of $\supp D$ above $d$. By
Lemma~\ref{ran:area}, $y>a$. Whether or not $y$ is an atom,
both $d$ and $y$ minimize $G_D$. Hence
$A_D(y)-A_D(d)=c(\E[(y-O)_+]-qd)$. Since every positive $O$
is at least $a$, we have $\E[(y-O)_+]\le F_O(y)(y-a)+qa$.
Using $A_D'=R_D$, $R_D(y)=cF_O(y)$ and $R_D(d)=cq$ gives
\[
 \int_d^a [R_D(x)-R_D(d)]\,dx
 \le \int_a^y [R_D(y)-R_D(x)]\,dx .
\]
On the left the integrand is at least $\rho_*(x-d)$ by absolute
continuity. On the right it is at most $(y-x)/T_0$. Consequently
$\rho_*\Delta_a^2/2\le(y-a)^2/(2T_0)$, or $y-a\ge\Delta_a\sqrt{T_0\rho_*}$.
This holds for every such $y$, so integrating over $D$ gives
$\bar d-d\ge(1-p)\Delta_a(1+\sqrt{T_0\rho_*})$. Hence
\begin{equation}\label{ran:29}
 p\ge1-\frac{\bar d-d}{\Delta_a+\Delta_a\sqrt{T_0\rho_*}}.
\end{equation}

There is also a limit to how low the mean $\bar d$ can be.
Consider the event $\{O\le b\}$, of
probability $q+r$. On this event the chord
in \eqref{ran:11} gives $\E[M\ind_{\{O\le b\}}]\le q\bar d+rb-(1-\vartheta)I/c$.
Applying Lemma~\ref{lem:moment} for the lower bound gives
\begin{equation}\label{ran:31}
 q\bar d+rb-(1-\vartheta)I/c\ge\sqrt{1+c(q+r)^2/(1-c)}-1.
\end{equation}

\subsection{The cost of stopping early when we propose \texorpdfstring{$b$}{b}}

There is one way the two comparisons might still be reconciled.
A high $b$ would leave room to offset many switches below $a$.
If at the same time $\bar d<a$, early acceptances would weaken
the lower bound on the gap in \eqref{ran:18}. But a player
who stops before seeing $D$ risks missing the very prize $b$
on which this explanation depends. We can compute how much
this must cost by proposing $b$ on every path.

The player has no advance notice of the proposal. Keep all
earlier decisions under the original law of $D$ and propose $b$
at its arrival. Compare $V_{\rm prop}(b)$ with $b+1/2$ from waiting for
$b$. The first quantity is already determined by optimality
of the law of $D$. Indeed, for a proposal $x$, the histories
reaching $D$ are unchanged. The increase over proposing zero
is $A_D(x)$ for the player and $\E(x-O)_+$ for the prophet.
Consequently
\[
 V_{\rm prop}(x)-c(1+\E\max(x,O))
 =V_{\rm prop}(0)-c(1+\E O)+G_D(x).
\]
By Lemma~\ref{lem:cal} the right side is constant on $\supp D$.
Averaging over the law of $D$ recovers the original game, in which
$V=cP$. Thus the constant is zero. Even if $\PP(D=b)=0$,
\[
 V_{\rm prop}(b)=V+A_D(b)-\E A_D(D)=c(1+b+\E(O-b)_+).
\]
Thus we know the shortfall from waiting for $b$ without
having to compute any earlier stopping probabilities,
\[
 b+1/2-V_{\rm prop}(b)
       =\tfrac12-c+(1-c)b-c\,\E(O-b)_+ .
\]

Here the left side is a signed difference. The player may
even improve on waiting for $b$ by rejecting it when the
price exceeds $b$. A positive shortfall has only one possible
source. With $s$ units left an ordinary offer $y$ must have
been taken when waiting for $b$ would have paid more on
average. On such a path
\[
                    \bar d+s/2<y<b+s/2 .
\]
The first inequality holds because the player still expects
$\bar d$ when deciding whether to take $y$. The second expresses
the loss when the proposal is in fact $b$. Below $b$ it is
the first inequality that limits the time available to make
a mistake. Above $b$, writing $y=b+\epsilon$, the second
requires $s>2\epsilon$. Integrating with weight $s$, the
probability that $D$ is pending, gives the following bounds
on loss per offer in the two ranges,
\[
 u_b=b-\bar d,\qquad L_{\le}=4u_b^3/3,\qquad
 L_{>}(\epsilon)=(1/2-\epsilon)_+^2-\tfrac23(1/2-\epsilon)_+^3 .
\]

Write $P_{\rm pre}$ for the probability of an early selection,
$z=\PP(O>b)$ and $\lambda_b=-\log(1-z)$. Above $b$ the
prophet's gain and the player's possible loss depend on
the same excess $\epsilon$, so we bound their sum in
$H_{\rm loss}$. We also need an upper bound $p_*$ on
$P_{\rm pre}$ to count how often the player reaches and
rejects $b$. Define
\begin{equation}\label{ran:17params}
 \begin{aligned}
 H_{\rm loss}&=\max_{\epsilon\in\{0,V-b\}}\{c\epsilon+L_{>}(\epsilon)/(1-z)\},\\
 p_*&=\min\{1-T_0,(\lambda-\lambda_b)\min(1/2,2u_b^2)+\lambda_b/2\},\\
 r_0&=1-p_*-c_+.
 \end{aligned}
\end{equation}

\begin{lemma}[The cost of an early selection when proposing $b$]\label{ran:compare}
We have $P_{\rm pre}\le p_*$ and
\begin{equation}\label{ran:17}
 \tfrac12-c+(1-c)b\le
 L_{\le}\left(\lambda-\frac{I}{c(b-d)}-z-z^2/2\right)+zH_{\rm loss}
       -\tfrac12 T_0(r_0+c_+z)_+^2 .
\end{equation}
\end{lemma}

\begin{proof}
\emph{Counting the possible early selections.}
We can overcount quite freely here. Include every ordinary
offer $y>\bar d+s/2$ while $D$ is pending, even if it was
preceded by another acceptable offer. For the probability
estimate we charge one per offer, for the loss estimate
$(b+s/2-y)_+$, since conditional on the history the
remaining arrival time of $D$ is uniform.

Let $\mu_o$ be the sum of the positive ordinary label laws
and the stream intensity. We can treat both estimates and
all their nonnegative linear combinations together by writing
\[
 \mathcal C(f)=\int\int_0^1 s f(s,y)\,ds\,\mu_o(dy),
 \qquad
 f_{\alpha,\beta}(s,y)=\ind_{\{y>\bar d+s/2\}}
             [\alpha+\beta(b+s/2-y)_+] .
\]
The factor $s$ is the probability that $D$ is pending.
Write $A_{\rm rej}=\E\int_0^1 H_D(1-s)(v_s-b)_+\,ds$ for the
gain on reaching and rejecting $b$. We claim that
\[
 P_{\rm pre}\le \mathcal C(f_{1,0}),\qquad
 b+1/2-V_{\rm prop}(b)\le \mathcal C(f_{0,1})-A_{\rm rej}.
\]

\emph{Justification with observable failures.}
There is a dependence to respect here. Seeing $y$ removes
one of the alternatives to $D$ even if $y=0$. In particular,
we cannot compute the gain from rejecting $b$ on an independent
schedule of ordinary arrivals. We charge all potential losses
on the original schedule and keep the actual decisions on
that same schedule until reaching $D$.

To check both estimates together, give weight $\alpha\ge0$
to the probability and $\beta\ge0$ to the loss. First keep
finitely many labels and the stream. Use a bounded continuous
nonnegative majorant $f$ of $f_{\alpha,\beta}$ on the range
of observations, with $f(s,0)=0$. For pending ordinary labels
$S$, let $\pi_S(s)=v_{S\cup\{D\}}(s)$ be the value with $D$
pending and $v_S(s)$ the value without it.

A game starting with $s$ time left has distinguished arrival
density $1/s$. Multiply the comparison by $s$ so that we
can integrate over possible trial times without this
normalization. In the resulting difference $B_S$, subtract
the cost $\mathcal C_S$ of \emph{all} potentially acceptable
ordinary offers,
\[
 \begin{aligned}
 W(s)&=\alpha+\beta(b+s/2),\\
 \mathcal C_S(s)&=\int_0^s u\int f(u,y)\,\nu(dy)\,du
       +\frac1s\sum_{i\in S}\int_0^s u\,\E f(u,X_i)\,du,\\
 B_S(s)&=s[W(s)-\beta\pi_S(s)]-\mathcal C_S(s).
 \end{aligned}
\]
The remaining $1/s$ in $\mathcal C_S$ is the density of each
ordinary label's arrival. In particular $\mathcal C_S(1)=\mathcal C(f)$
with all ordinary labels pending in the finite game. To recover
the comparison for a proposal of $b$, we must still account
for the original payoff on reaching $D$. The corresponding
integrand is
\[
 F_S(s)=\alpha+\beta[b-\E\max(D,v_S(s))].
\]
We show that $B_S$ is at most the expected integral of $F$ up to
stopping with prices $\pi$.

Indeed, differentiating the label clock density in $\mathcal C_S$
subtracts the contribution of each arriving label. Explicitly,
\[
 \mathcal C'_S(s)=s\int f(s,y)\,\nu(dy)
 +\sum_{i\in S}\left[\E f(s,X_i)
       -\frac{\mathcal C_S(s)-\mathcal C_{S-i}(s)}s\right].
\]
The advantage of charging all the offers in advance is that
the comparison can now stop at the first acceptance.
Differentiating $B_S$
by \eqref{at:flow}, the term for $D$ in
$B'_S+(\gamma+|S|/s)B_S$ combines with $(sW)'$ and the
running reward to give $F_S$. Each ordinary offer gives
\[
 s[W(s)-\beta\max(y,\pi_T(s))]-\mathcal C_T(s)-sf(s,y).
\]
For the stream integrate this expression against $\nu$ with $T=S$.
For each label $i$ take its expectation at $y=X_i$ with $T=S-i$
and divide by $s$. On rejection the expression is at most $B_T(s)$.
On acceptance, $y>\pi_T(s)\ge\bar d+s/2$, so
$f(s,y)\ge W(s)-\beta y$ and the expression is nonpositive.
Consequently
\[
 B'_S+(\gamma+|S|/s)B_S\le F_S+(L_\pi B)_S .
\]
Here $L_\pi B$ sums the continuation terms on rejection,
at rate $1/s$ for each pending label and with measure $\nu$
for the stream. Since $B_S(s)\to0$ at zero, integration up
to the first arrival and induction on the pending set give
the asserted bound, as in Lemma~\ref{lift:restore}. The same
comparison in operator notation is proved in
Lemma~\ref{at:variation}.

For countably many labels the finite costs are bounded above
by $\mathcal C(f)$. Values and trial integrals converge as in
Lemma~\ref{at:variation}, since $F_S$ is continuous in the price.
Finally replace the indicator in $f_{\alpha,\beta}$ by a linear
ramp from zero to one on $[\bar d+s/2-\epsilon,\bar d+s/2]$
with $0<\epsilon<\bar d$. Let $\epsilon$ decrease to zero.
Dominated convergence applies since $\mu_o$ is finite and for
each $y$ the boundary is at most a single time. Thus, with all
ordinary labels initially pending and $D$ withheld, we have
\[
 \alpha+\beta(b+1/2-V)-\mathcal C(f_{\alpha,\beta})
 \le \E\int_0^1 H_D(1-s) F_{S_s}(s)\,ds .
\]
For $(\alpha,\beta)=(1,0)$ the trial integral is $1-P_{\rm pre}$.
For $(0,1)$ it is $A_D(b)-\E A_D(D)-A_{\rm rej}$, by writing
$b-v_s=(b-v_s)_+-(v_s-b)_+$. Substituting these two expressions
proves the claim. In particular,
\[
 (1-c)b+\tfrac12-c\le \mathcal C(f_{0,1})+c\,\E(O-b)_+-A_{\rm rej}.
\]

\emph{Credit for rejecting $b$.}
Of the mass $1-P_{\rm pre}$ that reaches $D$, exactly
$R_D(b)=c(1-z)$ takes $b$. The rest, $m'=1-P_{\rm pre}-c(1-z)$,
must have prices above $b$. At density at most $1/T_0$ the
least possible surplus comes from placing this mass immediately
above $b$. To obtain the triangular area bound directly, use
$(v-b)_++(b+h-v)_+-(b-v)_+\ge h$ for $h\ge0$. Integrating
over plays reaching $D$ and using the Lipschitz bound gives
\[
 h(1-P_{\rm pre})\le A_{\rm rej}+A_D(b+h)-A_D(b)
 \le A_{\rm rej}+hR_D(b)+h^2/(2T_0).
\]
Thus any lower bound on $m'$ lets us choose $h$ and obtain a
corresponding credit for rejection.

\emph{Loss on earlier offers.}
Split $\mathcal C(f_{0,1})=L_{\rm low}+L_{\rm high}$ at $b$,
including $b$ in the first part. The time integral extends to
$\min(1,2(y-\bar d)_+)$. To compare the intensity $\mu_o$ with
the law of $O$ we use different intervals in the two ranges.
Below $b$ we know how much the ordinary maximum falls short
of $b$ on average through $I$. Above $b$ the same offers
already enter the benchmark through $\E(O-b)_+$.

For $a\le y\le b$, put $l=(y-\bar d)_+$. Extending the time
integral to $2l$ gives the bound
\[
 \int_0^{2l}s(b-y+s/2)\,ds
       =2l^2(u_b-l/3)\le L_{\le}\,\frac{y-d}{b-d}.
\]
Indeed, the chord $4u_b^2l/3$ exceeds the cubic by
$2l(u_b-l)(2u_b-l)/3\ge0$, and $l(b-d)\le u_b(y-d)$.
To integrate the resulting linear bound, split $(0,b]$ at any
$d<x\le b$. The two interval comparisons for $\ell$ give
\[
 \mu_o((x,b])+F_O(x)-q
 \le \ell((x,b])+\ell((0,x])=\lambda-\lambda_b .
\]
Integrating in $x$ from $d$ to $b$ gives
$\int_{(0,b]}(y-d)\,\mu_o(dy)$ from the first term, since
$y\ge a>d$ on the support of $\mu_o$. The second contributes
$I/c$ by \eqref{ran:1}. Thus
\[
 L_{\rm low}\le L_{\le}\left[\lambda-\lambda_b-\frac{I}{c(b-d)}\right].
\]

For $y=b+\epsilon>b$, the loss integral is at most
$\int_0^1s(s/2-\epsilon)_+ds=L_{>}(\epsilon)$. The secant slope
of $L_{>}$ from zero is $-1/2+2\epsilon^2/3$ up to $1/2$ and
$-1/(6\epsilon)$ thereafter. These expressions agree at $1/2$
and are increasing. Thus $c\epsilon+L_{>}(\epsilon)/(1-z)$ lies
below its chord on $[0,V-b]$, so
\[
 L_{>}(\epsilon)\le(1-z)\big(H_{\rm loss}-c(y-b)\big).
\]
This time we use $(1-z)\mu_o((b,x])\le F_O(x)-F_O(b)$ for
$b<x\le V$. Taking $x=V$ compares the masses of $(1-z)\mu_o$
and $dF_O$ on $(b,V]$. Integrating in $x$ compares their integrals
of $V-y$. Since
$H_{\rm loss}-c(y-b)=[H_{\rm loss}-c(V-b)]+c(V-y)$
has nonnegative coefficients, we can integrate it against $dF_O$
to obtain an upper bound. The term $-c(y-b)$ then cancels the
benchmark contribution, giving
\[
 L_{\rm high}+c\,\E(O-b)_+\le z H_{\rm loss}.
\]

Finally, the probability of no ordinary success before the
distinguished clock is at least $\int_0^1 e^{-\lambda t}\,dt=T_0$.
This gives $P_{\rm pre}\le1-T_0$. Alternatively, integrate $s$ up
to $\min(1,2(y-\bar d)_+)$, giving at most $\min(1/2,2u_b^2)$ for
$y\le b$ and $1/2$ above $b$. The two regions have $\ell$-masses
$\lambda-\lambda_b$ and $\lambda_b$, respectively. Thus
$P_{\rm pre}\le p_*$ and
\[
 1-P_{\rm pre}-c(1-z)\ge (1-p_*-c_+(1-z))_+=(r_0+c_+z)_+ .
\]
Taking $h=T_0(r_0+c_+z)_+$ in the rejection estimate gives
$A_{\rm rej}\ge T_0(r_0+c_+z)_+^2/2$. Combining this with
the loss estimates and using
$\lambda_b\ge z+z^2/2$ proves \eqref{ran:17}.
\end{proof}

\subsection{Incompatibility of the bounds on the gap}

For a proposed game we now have two tests of the same
quantity, $\Delta_a$. The gain on an ordinary trial at $a$
is fixed by calibration. It has to cover both the gain
available near expiry and the lower bound obtained by
conditioning on acceptance, as required by \eqref{ran:mass}
and \eqref{ran:18}. A distinguished trial requires room for all
the switches in \eqref{ran:23}. We cannot maximize that
room independently of the first test. For example, raising
$b$ to allow more compensation above $a$ increases the
left side of \eqref{ran:17}. The switches themselves take
away some of the allowance on its right.

The five quantities that we vary are the probability $w$ of an
ordinary success, the three distances $d,\Delta_a,\Delta_b$ between successive
levels $0,d,a,b$, and the relative position $\vartheta$ of the mean of $D$
between its two extremes. They determine
\[
 \begin{gathered}
 q=1-w,\qquad \lambda=-\log q,\qquad
 a=d+\Delta_a,\qquad b=a+\Delta_b,\\
 \bar d=d+\vartheta(\Delta_a+\Delta_b).
 \end{gathered}
\]
Only bounds are needed for the other quantities.
\begin{center}
\begin{tabular}{@{}ll@{}}
\toprule
Quantity & Meaning\\
\midrule
$p=\PP(D=d)$ & Mass at the distinguished minimum\\
$r=\PP(0<O\le b)$ & Probability that the ordinary maximum lies in $(0,b]$\\
$z=w-r$ & Probability that the ordinary maximum exceeds $b$\\
$m=cr$ & Probability of a switch from rejecting $d$ to taking $b$\\
$I=\int_d^b(b-x)\,dR_D(x)$ & Gain on switches, including their probability\\
$M_o=\E O$ & Mean ordinary maximum\\
$K_O=\int_0^V-\log F_O(x)\,dx$ & First moment of the measure $\ell$\\
$V$ & Online value, including running reward\\
\bottomrule
\end{tabular}
\end{center}

The same crossings constrain both $m$ and $I$. A larger $m$
forces $r$ up, leaving less probability $z=w-r$ above $b$ to
cover the shortfall in \eqref{ran:17}. A larger $I$ reduces
the allowance below $b$. The numerical comparison keeps both
constraints together with the ordinary trial bounds.

\begin{lemma}[Incompatibility of the two price comparisons]\label{ran:finite}
Let $0.04\le\lambda\le0.65$ and $0.72\le c\le c_+$.
With the preceding definitions, no choice of
$(d,\Delta_a,\Delta_b,\vartheta,p,r,I,M_o,K_O,V)$ satisfies all the conditions
below. Require $\Delta_a,\Delta_b>0$, $0<r\le w$, $0<\vartheta<1$,
$0<p\le 1-\vartheta$, and
\[
 1.3606<V\le\frac{c(1+w)}{2(1-c)},\quad
 b\le V,\quad \bar d+1/2\le V,\quad d\ge cq,\quad
 \sigma(d)\le c,\quad \sigma(b)\le1 .
\]
Impose the following additional conditions.
\begin{enumerate}
\item Set $m=cr$. Require $T_0m^2/2\le I\le m\Delta_b$ from
\eqref{ran:1} and the scalar bounds on $V$, $M_o$, $K_O$, and $q\bar d+rb-(1-\vartheta)I/c$
in \eqref{ran:2}, \eqref{ran:11}, \eqref{ran:12}, and \eqref{ran:31}.
For $d\le1$, \eqref{ran:13} requires
\[
 cq\le d(1-\delta)+\max(d,1/2)\delta^2
\]
whenever $0\le\delta\le\min(d,1/2)$ and $\delta+\lambda(d+\delta)/2\le K_O$.
\item Integrate the right side of \eqref{ran:23} on $(d,b)$ using
\eqref{ran:24}--\eqref{ran:25}. With weights $1$ and $b-x$, the
integrals must be at most $m$ and $I$, respectively. Also require
\eqref{ran:29} for each uniform nonnegative lower bound $\rho_*$
supplied by \eqref{ran:23} on $(d,a)$.
\item Require the ordinary trial bounds \eqref{ran:mass} and
\eqref{ran:18} and the comparison at $b$ in \eqref{ran:17}.
\end{enumerate}
The density constraints in item~2 must hold for every measurable
choice of $0\le s_0(x)\le\sigma(x)$.
\end{lemma}

\begin{proof}
Appendix~\ref{ran:num} subdivides the five coordinates
$(1-q,d,\Delta_a,\Delta_b,\vartheta)$, retaining bounds on
the other variables. The calculation repeats the implications
of the three groups of conditions until each box is rejected.
\end{proof}

\begin{proof}[Proof of Lemma~\ref{lem:ranbase}]
If $D$ were nonconstant, its support would have a maximum $b>a$.
The gain on taking the lowest positive rival and the value of
waiting on a switch from $d$ to $b$ would then give bounds on
the same gap $a-d$. Lemma~\ref{ran:finite} shows that these bounds,
with the other restrictions on the game, are incompatible.
Thus the distinguished offer is constant, $D=d$ almost surely.
\end{proof}

\section{A fixed distinguished offer}\label{sec:fixed}

We have reached the game in which the comparison suggested at
the start of the paper has a chance of working. One offer is
already constant by Lemma~\ref{lem:ranbase}. Keep it, and replace
the ordinary offers by a single stream with the same maximum.
The prophet earns exactly as much as before. By
Proposition~\ref{thm:restricted} the player in the stream game
earns at least $CP$.

We want to earn at least this guarantee in the original game.
Copying the decisions of the stream player can cost us reward,
even with just one competing offer (Example~\ref{ex:two}).
There is one decision we can improve without having to redesign
any earlier part of the rule. On reaching $d$, we know the set
of ordinary labels still pending. We can reconsider whether to
accept and, on rejection, play optimally from then on. The
following bound allows for both the loss on the way to $d$ and
the advantage of observing failures.

\begin{theorem}[The excess value of individual ordinary labels]\label{thm:fixed}
In the normalized extremal game of Theorem~\ref{thm:attain}, suppose that
$D=d$ is constant and $0.04\le\lambda\le 0.65$. For each ordinary
label, write $p_i=\PP(X_i>0)$ and $k_i=-\log(1-p_i)$. Then
\[
 V\ge CP+10^{-6}\sum_i p_i k_i .
\]
Since $V=cP$ and $c\le C$, this forces $c=C$ and
$p_i=0$ for every ordinary label.
\end{theorem}

The strict term must allow a positive offer to be arbitrarily
rare. A stream with the same failure probability as
$i$ has mean count $k_i=-\log(1-p_i)$. The expected number
of points beyond the first is
\[
                  k_i-p_i=p_i^2/2+O(p_i^3).
\]
The gain from information can be just as small. Knowing
that $i$ is pending can increase the value of waiting by
an amount of order $p_i$. To gain from changing the decision
at $d$, this increase must reverse the comparison with $d$. If the
continuation value crosses $d$ at a fixed nonzero speed,
a change of that size shifts the crossing by order $p_i$.
The expected gain is then the area of a region of width
and height both of order $p_i$. This calculation suggests
why even the leading coefficients matter. It is only a scale
comparison. The proof bounds each effect in units of
$p_i k_i\sim p_i^2$, uniformly over the possible laws.

There is a further difficulty. The loss depends on what
amount the label pays. The decision at $d$ can use only its
law, since the amount is still unknown. We shall express
the loss as an average over possible amounts and find a
lower bound on the information gain that can be averaged
in exactly the same way.

As in Lemma~\ref{lem:first}, omit ordinary labels with $p_i=0$
throughout, including in finite approximations. They contribute
zero to the sum in Theorem~\ref{thm:fixed}. For the remaining
labels, recall the odds of success and the conditional mean
\[
 K_i=p_i/(1-p_i),\qquad m_i=\E[X_i\mid X_i>0].
\]
Write $v_S(s)$ for the value of playing for the ordinary offers alone,
with pending labels $S$ and remaining time $s$.

\paragraph{Bounds from extremality.}
By Theorem~\ref{thm:attain}, every positive ordinary amount $y$
satisfies $d<y\le V$. Thus $H_*=V-d$ bounds the excess $y-d$. We use
\begin{equation}\label{fix:inputs}
 d\ge cq,\qquad
 H_*\le\frac{c-(1-c)d}{1-c(1-q)},\qquad v_{\rm all}(1)>d .
\end{equation}
Indeed, $d$ wins with probability $q=e^{-\lambda}$, the chance
of no ordinary success. By calibration the player takes it with
probability $cq$. Waiting to expiry earns $s$, so acceptance
requires $s\le d$, giving $cq\le d$ by uniformity. Only an
ordinary success can increase the maximum above $d$. Thus
$P\le1+d+(1-q)H_*$, which gives the bound on $H_*$ upon
substituting $V=cP=d+H_*$. Finally, \eqref{at:strict} bounds
$d$ strictly by the value $v_{\rm all}(1)$ after deleting $D$.

\subsection{Replacing the ordinary offers by a stream}\label{fix:replacement}

The mark measure we need is exactly the log measure $\ell$ of
Section~\ref{ran:setting}. For $y\ge0$ let
$\overline F_i(y)=\PP(X_i>y)=1-F_i(y)$. Taking negative logarithms
in the product formula for $\PP(O\le y)$ gives
\[
 \Lambda(y)=\ell((y,\infty))=\nu((y,\infty))+\sum_i k_i(y),\qquad
 k_i(y)=-\log(1-\overline F_i(y)) .
\]
A Poisson stream with mark measure $\ell$ therefore has the
required distribution function $e^{-\Lambda(y)}$ for its maximum.
Each term $k_i(y)$ is a rate, whereas the corresponding
label supplies only $\overline F_i(y)$ offers above $y$
in expectation. We will have to pay for this difference
only at times when an offer above $y$ can be taken.

\subsection{When the stream player takes the constant}

In the stream game, rejecting $d$ with $s$ units of time
left gives a continuation value depending on $s$ alone.
This value decides whether to take $d$, and after rejection
the same function of remaining time gives the threshold
for an ordinary offer. We call it the \emph{spent} threshold,
reserving \emph{pending} for the threshold while $d$ is still
to come.

\paragraph{Units and cutoff.}
Use $d$ as the origin for amounts. When the threshold is exactly
$d$, the running reward contributes one per unit time and every
stream offer above $d$ contributes its excess. For the pooled
stream with measure $\ell$ their combined rate is
\[
 G_{\rm raw}=1+\int (y-d)\ell(dy).
\]
In fact this single moment and the total rate $\lambda$ suffice
to decide when to take $d$. They need not determine the optimal
decision at an ordinary offer. Write $G$ for the combined rate,
initially $G_{\rm raw}$. We will also compare with a stream in
which the lowest offers have been increased. Subtract $d$ from
amounts and divide by $G$, so an offer $y$ has normalized
mark $x=(y-d)/G$ and the spent threshold starts at $-u=-d/G$
at expiry. As long as this threshold is negative every
ordinary mark beats it. At height $x$ the gain per unit
of extra time is then $1-\lambda x$, since each point
contributes an additional $-x$ over its excess above $d$.
This is the part of the Bellman equation we can solve
without knowing the mark distribution.

Solving $v'=1-\lambda v$ from $v(0)=-d/G$ gives
$v(s)=I(s-\alpha)$ until it first reaches zero, where
\[
 u=d/G,\qquad
 I(s)=(1-e^{-\lambda s})/\lambda,\qquad
 u_\lambda(\alpha)=(e^{\lambda\alpha}-1)/\lambda .
\]
Indeed $-I(-\alpha)=u_\lambda(\alpha)$, so the initial
condition requires $u=u_\lambda(\alpha)$. If $0<\alpha<1$,
the player takes $d$ in the last $\alpha$ units of time
(with indifference at the boundary). For $G=G_{\rm raw}$
write $\alpha_{\rm raw}$ for this candidate cutoff.

\subsection{Bounds on the original cutoff}\label{fix:cutoff}

An arrival very near the cutoff is where learning that a
label failed is most likely to change the decision. To count
the benefit on either side we must first show that the cutoff
is inside the horizon. We locate it in $[0.1,0.9]$ by comparing
$G_{\rm raw}u_\lambda(s)$ with $d$ at the two endpoints.
The harder direction is to exclude a stream player willing
to take $d$ almost all the time. We know how often the
\emph{original} player takes $d$, and must relate these two
games.

For the lower endpoint a rough bound on the excess suffices. By
Theorem~\ref{thm:windows} and Proposition~\ref{thm:restricted},
$0.72\le c<0.723$. Since $q=e^{-\lambda}\ge1-\lambda\ge0.35$,
\eqref{fix:inputs} gives $d\ge0.72q\ge0.252$ and
\[
 H_*\le H_{\rm cap}(d)\le1.5,\qquad
 H_{\rm cap}(d)=\frac{0.723-0.277d}{1-0.723(1-q)} .
\]
Thus $G_{\rm raw}\le1+\lambda H_*\le2$. The tangent bound
$e^{-0.1\lambda}\ge1-0.1\lambda$ now gives
\[
 G_{\rm raw}u_\lambda(0.1)
 \le 2\cdot\frac{0.1}{1-0.1\lambda}\le 2\cdot0.12\le d .
\]

For the later estimates on individual marks we need a unit bound.
Applying the same tangent bound at $-\lambda/4$ gives
$q\ge(1-\lambda/4)^4\ge0.837^4>0.49$. Thus for any $w\ge0.72q$,
\[
 H_{\rm cap}(w)
 \le\frac{0.723-0.277\cdot0.72\cdot0.49}{1-0.723\cdot0.51}<1 .
\]
In particular, at $w=d$ this gives $H_*<1$.

For the upper cutoff, recall that calibration fixes the
probability of taking $d$ at $cq$. With $\gamma$ the rate of
the original stream, the probability of no ordinary success
before the last $s$ units of time is
\[
 e^{-(1-s)\gamma}\prod_i[(1-p_i)(1+K_i s)]
 \ \ge\ e^{-(1-s)\gamma}\prod_i(1-p_i)^{1-s}
 =q e^{\lambda s},
\]
where $1+K_i s\ge(1+K_i)^s$. On these paths the player reaches
$d$ if it arrives with $s$ units left. Choose
$b_*=\log(1+0.723\lambda)/\lambda\le0.723$. If every pending
set favored acceptance strictly throughout this final interval,
counting just these paths would give
\[
 \PP(\text{take }d)\ge q\int_0^{b_*}e^{\lambda s}\,ds
 = q\,\frac{e^{\lambda b_*}-1}{\lambda}=0.723q>cq,
\]
contradicting calibration. Thus some pending set $S$
with $0<s\le b_*$ must allow continuation to do at least as
well as acceptance. By Lemma~\ref{lem:first} this requires
$B(S,s)\ge d$.

We can dispense with the unknown set $S$ by bounding $B(S,s)$
uniformly. Write $T=e^\lambda-1$ for the odds of an ordinary
success. For $0<s\le1$ the cap on each excess and the total log
moment give two bounds on the prize contribution,
\begin{equation}\label{fix:Bcap}
 B(S,s)\le s(1+T/2)+\min\{TH_*,e^\lambda(G_{\rm raw}-1)\}.
\end{equation}
Here $G_S(z)=e^{s\gamma z}\prod_{i\in S}(1+K_i z)$. For the running term, use the
chord of $G_S$ and $G_S(1)\le e^\lambda$. To use the cap,
differentiate $\log G_S$ term by term. This is valid since
$K_i/(1+K_i z)\le K_i\le e^\lambda p_i$ and $\sum_i p_i<\infty$.
Thus
\[
 G'_S(z)=s\gamma G_S(z)+\sum_{i\in S} K_i G_{S\setminus\{i\}}(z).
\]
Replace each excess by $H_*$ in Lemma~\ref{lem:first}. The stream
term and any finite sum of label terms are together at most
\[
 H_*(G_S(1)-1)\le H_*T,
\]
since the corresponding terms of the derivative sum to at most
$G'_S$. The bound persists on taking the limit over finite sums.
For the second bound, omitting label $i$ gives
$G_{S\setminus\{i\}}(z)\le (1-p_i)G_S(1)$, canceling the denominator
in $K_i$. Also
$p_i(m_i-d)=\int_d^\infty \overline F_i(y)\,dy\le\int_d^\infty k_i(y)\,dy$.
Adding the stream contribution gives at most
\[
 e^\lambda\int(y-d)\ell(dy)=e^\lambda(G_{\rm raw}-1).
\]

Applying \eqref{fix:Bcap} to the set and time with $B(S,s)\ge d$ gives
\[
 d\le (1+T/2)b_*+\min\{TH_*,e^\lambda(G_{\rm raw}-1)\}.
\]
Suppose now that $d>G_{\rm raw}u$ with $u=u_\lambda(0.9)$.
In the two bounds on the prize contribution we may then use
$H_*\le H_{\rm cap}(d)$ and $G_{\rm raw}\le d/u$, respectively.
The last restriction on $d$ becomes
\[
 (1+T/2)b_*\ge\max\{d-TH_{\rm cap}(d),\,d-e^\lambda(d/u-1)\}.
\]
The first affine function increases. If $u<e^\lambda$, the
second decreases, so their maximum is least at their intersection
$d_*$. Since $T/e^\lambda=1-q$, this point satisfies
$d_*=u(1+(1-q)H_{\rm cap}(d_*))$. Substitution gives the cap
$H_c=H_{\rm cap}(d_*)$ displayed below. It remains to compare
the common value $d_*-TH_c$ with $(1+T/2)b_*$.

\begin{lemma}[Endpoint estimates for the cutoff]\label{fix:cutnum}
For $0.04\le\lambda\le 0.65$, put $\alpha_0=0.9$.
Recall the odds $T=e^\lambda-1$. Set $u=u_\lambda(\alpha_0)$,
$b_*=\log(1+0.723\lambda)/\lambda$ and
\[
 H_c=\frac{0.723-0.277u}{1-0.723(1-q)+0.277u(1-q)} .
\]
Then $u<e^\lambda$ and
\[
 u(1+(1-q)H_c)-TH_c-(1+T/2)b_* > 0.1.
\]
\end{lemma}

Appendix~\ref{sec:fixnum} proves Lemma~\ref{fix:cutnum}.
Thus $u<e^\lambda$ as required. For $d\le d_*$ the second affine
function is at least $d_*-TH_c$, and for $d\ge d_*$ the first
is at least this large. Since $d_*-TH_c>(1+T/2)b_*+0.1$, both
cases contradict the bound above. Hence
\[
 G_{\rm raw}u_\lambda(0.1)\le d\le G_{\rm raw}u_\lambda(0.9).
\]
Continuity of $u_\lambda$ gives a cutoff
$\alpha_{\rm raw}\in[0.1,0.9]$.

\subsection{Two rules to copy}\label{fix:choice}

Knowing when to take $d$ does not tell us whether we will get
there. A low threshold on the ordinary offers may end play
long before $d$ appears. To price these earlier decisions,
consider a reference stream with measure $\ell_0$ in original
units, of rate $\lambda$, with bounded marks above $d$. Use its own
$G=1+\int(y-d)\ell_0(dy)$ and cutoff $\alpha\in(0,1)$.
For now one can take $\ell_0=\ell$.
With $s$ units of time remaining, write $U(s)$ for the normalized
pending threshold and $\bar v(s)$ for the normalized spent threshold.
The rule takes an ordinary mark $x$ if it exceeds the applicable
threshold. At the distinguished clock, the rule compares the
normalized mark $0$ with $\bar v(s)$, accepting $d$ if
$\bar v(s)\le0$. We will see that this is equivalent to $s\le\alpha$.

For the optimal stream rule, the two thresholds in original units,
$d+GU(s)$ and $d+G\bar v(s)$, are the continuation values after
rejecting an ordinary offer. In the game with individual labels,
the continuation value after rejecting $d$ is $v_S(s)$ and
depends on which ordinary labels are pending.
If the stream game gives enough above $CP$ to absorb a loss,
we can use explicit thresholds depending only on the cutoff and
rate. Where there may be no margin, we need optimal thresholds
for a suitably chosen stream.

At a normalized threshold $x$, the corresponding amount is $d+Gx$.
The expected gain per unit time from the running reward and the
option to take an ordinary offer is, in normalized units,
\[
 \Phi(x)=\frac{1+\int (y-d-Gx)_+\,\ell_0(dy)}{G}.
\]
We call $\Phi(x)$ the \emph{drift} at $x$. The optimal stream
thresholds satisfy
\begin{equation}\label{fix:bell}
 \bar v'=\Phi(\bar v),\qquad (sU)'=s \Phi(U)+(\bar v)_+ .
\end{equation}
At expiry $U(0)=0$ and $\bar v(0)=-u$.

The factor $s$ in the pending equation comes from counting
the possible positions of $d$ among finitely many draws.
With $j$ draws left there are $j+1$ equally likely positions.
If $A_j$ is the value with $d$ pending, the recursion for
$(j+1)A_j$ counts each position once.

To include the running reward in the draws, replace it by
prizes of height $H_m=m^{1/4}$ arriving at rate $1/H_m$.
Each draw $Y_m$ is the maximum of an independent Poisson
sample with measure $(\ell_0+H_m^{-1}\delta_{H_m})/m$,
with value zero for an empty sample. There is no other
reward for waiting. Work in original units and let $D_j$
be the value of the $j$ draws alone. Put
\[
 W_j=\frac{j+1}{m}A_j,\qquad g_m(w)=m\E(Y_m-w)_+ .
\]
Then $A_0=d$ and $D_0=0$. With $j+1$ draws and $d$ pending,
each draw is as likely as $d$ to arrive first. Conditioning
on the first offer gives
\[
 (j+2)A_{j+1}=(j+1)\E\max(Y_m,A_j)+\max(d,D_{j+1}).
\]
In terms of increments the two recursions read
\begin{align*}
 m(D_{j+1}-D_j)&=g_m(D_j),\\
 m(W_{j+1}-W_j)&=\frac{j+1}{m}g_m(A_j)+\max(d,D_{j+1}).
\end{align*}

Both values increase weakly with the number of draws, and
$D_j\le A_j$. Indeed the update $w\mapsto\E\max(Y_m,w)$
is nondecreasing and at least $w$. The first recursion
gives monotonicity of $D_j$. In the second, both alternatives
are at least $D_{j+1}$ if $A_j\ge D_j$. For monotonicity of
$A_j$, start with $A_1\ge d$. If $A_j\ge A_{j-1}$, then in
the expression for $(j+2)A_{j+1}$ the first $j$ draw terms
and the term for $d$ give at least $(j+1)A_j$ by the preceding
recursion. The extra draw term gives at least $A_j$.

The gain $g_m$ is nonincreasing. Summing the two recursions
from $i$ to $j-1$ and bounding each factor at the appropriate
endpoint therefore gives, for $0\le i<j\le m$,
\begin{align*}
 g_m(D_j)&\le\frac{D_j-D_i}{(j-i)/m}\le g_m(D_i),\\
 \frac{i}{m}g_m(A_j)+\max(d,D_i)
 &\le\frac{W_j-W_i}{(j-i)/m}
 \le\frac{j}{m}g_m(A_i)+\max(d,D_j).
\end{align*}

We first pass to the limit on a fixed interval $[s,t]\subseteq[0,1]$
with $s<t$. For either endpoint $r$, let $k=\lfloor mr\rfloor$.
The $k$ draws are precisely the slots of Lemma~\ref{lem:slots}
for the combined stream on an interval of length $k/m$.
For large $m$ the prize $H_m$ bounds all amounts. The slot
error is then $O(H_m/\sqrt m)$ by \eqref{at:sloterror}, and
the error in replacing the running reward is $O(1/H_m)$ by
the estimate following \eqref{eq:prizebounds}. Both vanish.
By continuity of the stream values in the time remaining,
\[
 A_k\longrightarrow A(r)=d+GU(r),\qquad
 D_k\longrightarrow D(r)=d+G\bar v(r),\qquad
 W_k\longrightarrow rA(r).
\]
At zero the finite values are always $d$ and zero, giving
the stated initial conditions. Both $A$ and $D$ inherit
monotonicity from the finite values, and $A\ge\max(d,D)$.

For $w_m\ge0$ tending to $w$, we also have
\[
 g_m(w_m)\longrightarrow
 g_\infty(w)=1+\int(y-w)_+\,\ell_0(dy).
\]
Indeed, if the mass above a level in
$\ell_0+H_m^{-1}\delta_{H_m}$ is $b$, then
\[
 be^{-(\lambda+1/H_m)/m}\le m(1-e^{-b/m})\le b .
\]
Integrate over levels above $w_m$. The extra atom contributes
$(H_m-w_m)_+/H_m$ to the integral of $b$, and the contribution
from $\ell_0$ is continuous in the threshold.

Taking $i=\lfloor ms\rfloor$ and $j=\lfloor mt\rfloor$ now
bounds the secant slopes of $D$ and $rA(r)$ on $[s,t]$.
As the endpoints coalesce at any interior point $r$, the
two bounds on each slope tend to the same value. Hence
\[
 D'(r)=g_\infty(D(r)),\qquad
 (rA(r))'=r g_\infty(A(r))+\max(d,D(r)).
\]
In the pending equation the $d$ in $(rA(r))'=d+G(rU(r))'$
cancels the $d$ in $\max(d,D(r))=d+G(\bar v(r))_+$.
Dividing both equations by $G$ and using
$g_\infty(d+Gx)=G\Phi(x)$ gives \eqref{fix:bell}.

\paragraph{An explicit pair of thresholds.}
We solved the spent equation below zero because every
ordinary mark there is acceptable. The same calculation
works all the way up to the lowest mark. Above that mark,
continuing to use $1-\lambda x$ in place of $\Phi(x)$
has a simple interpretation. A point below threshold, which
the player could ignore, is now charged its shortfall from
the threshold. In return the two equations depend only on
$\lambda$ and $\alpha$ and can be solved explicitly. We
shall return the charges when evaluating the rule.
In other words, we value waiting as if we had to take
the next stream prize unless we took the constant first.
When we use that value as a threshold we are still free
to reject a prize below it.

The affine drift gives a particularly simple description
after the constant has been rejected. The spent threshold
solves $\bar v_{\rm lin}'=1-\lambda\bar v_{\rm lin}$ and,
by our choice $u=u_\lambda(\alpha)$, crosses zero at
$\alpha$. The pending equation becomes
\[
 \frac{d}{ds}\big(e^{\lambda s}sU_{\rm lin}(s)\big)
   =e^{\lambda s}\big(s+(\bar v_{\rm lin}(s))_+\big).
\]
Thus the option of rejecting $d$ contributes only for $s>\alpha$.
With $s_\alpha=(s-\alpha)_+$, integration from zero gives
\begin{equation}\label{fix:prices}
 \bar v_{\rm lin}(s)=I(s-\alpha),\qquad
 U_{\rm lin}(s)=\frac{s-I(s)+I(s_\alpha)-s_\alpha e^{-\lambda s_\alpha}}
                      {s\lambda}\quad(s>0).
\end{equation}
For the pending threshold, rewrite
\eqref{fix:prices} for $s>0$ as
\begin{equation}\label{fix:Uint}
 U_{\rm lin}(s)=\int_0^1 I(sz)\,dz+
 \frac1s\int_0^{s_\alpha} \xi e^{-\lambda \xi}\,d\xi .
\end{equation}
Near zero, the second term vanishes and $I(sz)$ tends uniformly
to zero. Set $U_{\rm lin}(0)=0$ by continuity.

Since $\Phi(x)\ge1-\lambda x$, the same
integrating factor in \eqref{fix:bell} gives $\bar v\ge\bar v_{\rm lin}$ and then,
using $(\bar v)_+\ge(\bar v_{\rm lin})_+$, $U\ge U_{\rm lin}$.
The spent equations agree up to the lowest mark. In particular,
both spent thresholds reach zero at $\alpha$.

Both pairs satisfy $U\ge\max(0,\bar v)$. For the optimal stream
rule this is just $A\ge\max(d,D)$ in normalized units.
For the explicit rule, $U_{\rm lin}\ge0$ by \eqref{fix:Uint}
and $\bar v_{\rm lin}\le0$ until $s=\alpha$. For $s\ge\alpha$,
\eqref{fix:prices} gives
\[
 U_{\rm lin}(s)-\bar v_{\rm lin}(s)
 =\frac{(\lambda\alpha-1+e^{-\lambda\alpha})e^{-\lambda(s-\alpha)}}
        {\lambda^2s}\ge0 .
\]
Since the spent threshold never exceeds the
pending one, the pending equations also agree until the
pending threshold reaches the lowest mark.

Both drifts are at most one on
$[0,\infty)$ and $(\bar v)_+-U\le0$, so each threshold has slope at
most one wherever it is nonnegative. The optimal thresholds have
strictly positive slopes by Lemma~\ref{lem:slope}.

We need the eligible times for each mark to form an interval.
The explicit spent threshold increases with remaining time by
\eqref{fix:prices}. For the pending threshold in \eqref{fix:Uint},
put $x=\lambda s$ and $y=\lambda s_\alpha$, so
$0\le y\le x\le1$. Differentiating the two terms gives
\[
 x^2 U_{\rm lin}'(s)
 =1-(1+x)e^{-x}+\big[(1+y+xy)e^{-y}-1\big].
\]
The first term is at least $x^2/2-x^3/3$, since the difference
starts at zero and has derivative $x(e^{-x}-1+x)\ge0$.
The bracket is nonnegative since $(1+y+y^2)e^{-y}$ starts at one
and has derivative $y(1-y)e^{-y}\ge0$. This also covers
$s=\alpha$, where the second term of \eqref{fix:Uint} has derivative
zero. Thus $U_{\rm lin}'(s)\ge1/2-\lambda/3>0$.

\subsection{The cost of copying a rule}

We now have two ways to specify a rule using only the time
and the presence or absence of $d$. For either rule the
effect of replacing the stream by the original labels comes
from the same difference. A stream point can be preceded by
an earlier point of that same stream, whereas an individual
offer cannot precede itself. To separate this difference
label by label we first put all ordinary offers on individual
labels, keeping the same stream for comparison.

Use the approximation of Lemma~\ref{ran:slots}, whose construction
and price estimates involve only the ordinary offers. Retain the
first $m$ ordinary labels, or all if fewer, and replace the rest by
one draw $Y$ of their maximum, zero for an empty tail. Split the stream into $m$ independent
streams of mark measure $\nu/m$ and take the maximum of each,
using zero for an empty stream. Give all new labels independent
uniform clocks. The law of $O$ is unchanged, so $\ell$ and $P$
are unchanged as well.

Write $V^{(m)}$ for the resulting online value with $D$, and
$v_{\rm all}^{(m)}(1)$ for the value without it. We need
\begin{equation}\label{fix:finitevalues}
 \limsup_{m\to\infty} V^{(m)}\le V,\qquad
 v_{\rm all}^{(m)}(1)\longrightarrow v_{\rm all}(1)>d .
\end{equation}
For the first bound, replacing $Y$ by zero costs at most
$\E Y\le V\sum_{i>m}p_i$ by \eqref{at:trialbounds} and \eqref{at:A}.
We can discard the zero label since its independent clock can be
simulated.
Restoring the original stream in place of the slots costs at most
\eqref{at:sloterror} with $B=V$ and $J=1$. The remaining game
has value at most $V$, since the original player can ignore the
omitted labels. Both errors vanish. The second assertion follows
from the price approximation at $s=1$ in Lemma~\ref{ran:slots}.
All labels are then pending and the price is deterministic.

We shall work for a while in this finite game. It need not be
extremal. We use $H_*=V-d$ from the \emph{original} game as a
bound on excesses and take $m$ large enough that
$v_{\rm all}^{(m)}(1)>d$. The ordinary labels include the new
draws whenever they have positive success probability.

It suffices to prove the bound in Theorem~\ref{thm:fixed} for
these finite games. Indeed, suppose it holds there. Keep
only the terms $p_i k_i$ for a fixed finite set of original
labels. These terms are unchanged for large $m$, and all omitted
terms are nonnegative. Apply \eqref{fix:finitevalues} and then
let the finite sets exhaust the labels, using
$\sum_i p_i k_i\le\sum_i k_i\le\Lambda(0)=\lambda$.

\paragraph{The payoff from using the stream thresholds.}
Apply the thresholds in the finite game, ignoring the identities
of earlier failures. For the calculation only, fix the arrival
time of $d$ and trace the thresholds as if no ordinary offer
stopped play. This auxiliary path ends at $d$ if the rule
accepts it, and at expiry otherwise.

On the auxiliary path, write $t=1-s$ for elapsed time. The normalized
threshold $W(t)$ is $U(s)$ before the clock and $\bar v(s)$ after
rejection. Write $w_{\rm ref}(t)=d+GW(t)$ for the threshold in
original units and
\[
 b_t(x)=\int_0^t\ind_{\{W(\xi)<x\}}\,d\xi
\]
for the duration of eligibility of mark $x$ up to time $t$.
The threshold decreases as time elapses and can jump down at
rejection. Thus once a mark becomes eligible it stays eligible
until the path ends.

Conditional on this path the ordinary offers qualify independently.
Qualification tests the threshold at arrival even after an
earlier ordinary acceptance. The probability $\pi_i(t)$ that
$i$ qualifies before $t$ is the mean of $b_t$ over its normalized
mark, including failures, by uniformity of the arrival time.
The probabilities of no earlier qualifying offer, with and
without label $i$, are
\[
 S(t)=\prod_j(1-\pi_j(t)),\qquad S_{-i}(t)=\prod_{j\ne i}(1-\pi_j(t)).
\]

Let $V_{\rm copy}$ be the value of taking the first qualifying
offer, counting $d$ as qualifying when $s\le\alpha$. An ordinary
offer that qualifies pays the threshold plus its excess. Consider
one level $y$ of that excess. A stream with the maximum law of
$i$ supplies $k_i(y)$ opportunities per unit time to exceed $y$,
each worth counting only while \emph{all} labels have yet to
qualify. The single offer supplies only $\overline F_i(y)$,
but only its rivals can have qualified earlier. The difference,
integrated over levels and time, gives the signed loss below.
We also record the expected time $R(y)$ for which $y$ is
eligible while play continues,
\begin{align}
 \mathsf{Loss}_i&=\E\int S_{-i}(t)\int_{w_{\rm ref}(t)}^\infty
 \left[(1-\pi_i(t))k_i(y)-\overline F_i(y)\right]dy\,dt,\label{fix:Di}\\
 R(y)&=\E\int S(t)\ind_{\{w_{\rm ref}(t)<y\}}\,dt .\notag
\end{align}
The integrals end at acceptance of $d$ or expiry on the auxiliary
path. The expectation averages over the time of $d$. If we copy
the optimal thresholds of the pooled stream $\ell$, the losses
sum to the entire difference in value. Changing the comparison
stream affects both payoffs, as the two integrals below record.

\begin{lemma}[The value of copying the stream rule]\label{fix:tel}
Consider the restricted game of Proposition~\ref{thm:restricted}
with a constant offer of $d$ at a uniform time, an independent
stream with tail $\Lambda_0(y)=\ell_0((y,\infty))$, and unit
running reward. Write $V_0$ and $P_0$ for its online value and
benchmark. If the copied thresholds are optimal for this game, then
\begin{align}
 V_{\rm copy}-CP
 &= V_0-CP_0-\sum_i\mathsf{Loss}_i\notag\\
 &\quad+\int_0^\infty R(y)(\Lambda(y)-\Lambda_0(y))dy
 + C\int_{d}^\infty(e^{-\Lambda(y)}-e^{-\Lambda_0(y)})dy .
 \label{fix:telesc}
\end{align}
If $G=1+\int(y-d)\ell(dy)$ and the explicit thresholds
\eqref{fix:prices} are used throughout, then
\begin{equation}\label{fix:telAffine}
 V_{\rm copy}=d+GU_{\rm lin}(1)-\sum_i\mathsf{Loss}_i+
 \E\int S(t)\int(w_{\rm ref}(t)-y)_+\,\ell(dy)\,dt .
\end{equation}
\end{lemma}
\begin{proof}
Consider what is paid at an ordinary stop at time $t$. The
running reward already earned is $t$. At threshold
$w=w_{\rm ref}(t)$, an acceptance pays $t+w$ plus the excess
of the offer over $w$. We shall see that the terms $t+w$,
the payments at $d$ and the reward at expiry all cancel in
the comparison with the stream.

Conditional on the arrival time of $d$, consider the first
ordinary offer to qualify. Its density is $-S'(t)$, since
each $\pi_i$ is an integral of the probability of passing
the test and hence the product $S$ is absolutely continuous.
More explicitly,
\[
 -S'(t)=\sum_i S_{-i}(t)\overline F_i(w_{\rm ref}(t))
 \quad\text{a.e.}
\]
We want to know what the possibility of stopping at such
an offer is worth compared with continuing in the stream.
We therefore weight the optimal stream value $t+w$ by
survival under the copied rule.

Before $d$ arrives, neither $S(t)$ nor $w$ depends on
which later time it will arrive, so averaging over these
arrival times gives a factor $s=1-t$. With
$g(w)=\int(y-w)_+\,\ell_0(dy)$, \eqref{fix:bell} gives
\[
 -\frac{d}{dt}\big[sS(t)(t+w)\big]
 =s\{S(t)g(w)-S'(t)(t+w)\}
   +S(t)\big[t+d+G(\bar v(s))_+\big].
\]
To average over the arrival time of $d$, add
\[
 s\int_0^t\big[S(u)g(w_{\rm ref}(u))-S'(u)(u+w_{\rm ref}(u))\big]\,du
\]
to the product inside the derivative. Since $s=1-t$, this
replaces the first term on the right by the integral alone,
the cost accumulated up to $t$ while $d$ is pending.
The last term accounts for an arrival of $d$ at $t$, with
density one. On acceptance it is the payment weighted by
survival. On rejection it is the initial value of $S(t)(t+w)$
with the threshold for the remaining ordinary offers. From then on,
\[
 -\frac{d}{dt}\big[S(t)(t+w)\big]=S(t)g(w)-S'(t)(t+w),
\]
and the terminal value $S(1)$ accounts for expiry. These products
are absolutely continuous by \eqref{fix:bell}, including at expiry.

Integrating and averaging over the time of $d$ expresses $V_0$
as the payments at $d$ or expiry plus the expected integral of
$Sg(w)-S'(t)(t+w)$ along the auxiliary path. In $V_{\rm copy}$
the first two payments and the contribution $-S'(t)(t+w)$
are identical. What replaces $Sg(w)$ is the expected excess
from the individual offers. For label $i$ this excess carries
the weight $S_{-i}(t)$, since $i$ itself arrives at $t$.

Write both excesses as integrals over $y>w$. To separate the
loss from using individual labels from the effect of modifying
the stream, add and subtract $S\Lambda$.
Since $S=S_{-i}(1-\pi_i)$ and $\Lambda=\sum_i k_i$
in the finite reduction,
\[
 \sum_i S_{-i}\overline F_i-S\Lambda_0
 =-\sum_i S_{-i}\big[(1-\pi_i)k_i-\overline F_i\big]+S(\Lambda-\Lambda_0).
\]
Here, the survival factors depend on $t$ and the tails on $y$.
Integration gives $V_{\rm copy}-V_0$ as
$-\sum_i \mathsf{Loss}_i+\int_0^\infty R(y)(\Lambda(y)-\Lambda_0(y))\,dy$.
The difference $P_0-P$ is the integral of
$e^{-\Lambda(y)}-e^{-\Lambda_0(y)}$ over $y>d$, proving
\eqref{fix:telesc}.

For the explicit thresholds the same calculation starts at
$d+GU_{\rm lin}(1)$ with reference measure $\ell$, so the tail
difference vanishes. The affine drift uses $y-w_{\rm ref}$ in
$g$ even when negative.
Using $-(y-w_{\rm ref})=-(y-w_{\rm ref})_++(w_{\rm ref}-y)_+$
gives the correction in \eqref{fix:telAffine}.
\end{proof}

For example, if the stream has tail $\Lambda$ and online
value $V_0$, copying its optimal rule costs exactly
\[
                   V_0-V_{\rm copy}=\sum_i\mathsf{Loss}_i .
\]
At an ordinary stop the threshold is the value of continuing
in the stream game. Only the excess over it enters the
comparison. For a different reference stream
we must also account for the change in the excesses and
in the prophet's reward. For the explicit rule we must
restore the shortfalls charged on the rejected offers.

\subsection{The loss of a single label}

The discrepancy in the number of opportunities favors
the stream, whereas survival favors the single offer. At
level $y$ the signed difference in \eqref{fix:Di} is
\[
 \bigl(k_i(y)-\overline F_i(y)\bigr)-\pi_i(t)k_i(y).
\]
Both terms are quadratic in small probabilities, but they
count different pairs. The first concerns two offers above
the \emph{same} level. In the second, a label could have
qualified earlier at one level while a fresh stream offer
would now exceed another.

We can represent the second term exactly by two independent
draws. One, $X$, has the normalized law of a success on
label $i$. It tells us how long the label would have been
eligible. For the other, draw a point from the measure with
tail $k_i(y)$ divided by its positive mass $k=k_i$, and
normalize the amount by subtracting $d$ and dividing by $G$.
Call the result the \emph{log draw} $X^\ell$. Take both
draws independent of the arrival time of $d$. The first
term will be bounded using the minimum of this very pair.

To compare the draws, order the label's log measure from highest
amount to lowest. Let the local rank $\rho\in[0,k]$ measure mass
from the top, with an atom occupying an interval of ranks.
A uniform rank gives $X^\ell$. To generate $X$, use density
$e^{-\rho}/p_i$ instead. Indeed, at any boundary between amounts,
the first $\rho$ units of log mass correspond to unconditional
probability $1-e^{-\rho}$. Within an atom the choice of rank
leaves the mark unchanged.

Write $x(\rho)$ for the normalized mark at rank $\rho$.
Pairing $(\rho,\sigma)$ with $(\sigma,\rho)$ gives
\[
 \E X-\E X^\ell
 =\frac1{p_i k}\int_{0<\rho<\sigma<k}
 (e^{-\rho}-e^{-\sigma})(x(\rho)-x(\sigma))\,d\rho\,d\sigma\ge0 .
\]
Both factors are nonnegative, and ranks in the same atom give
zero. Applying the same argument to indicators of upper tails
also gives stochastic dominance. In particular any increasing
affine lower bound on the gain in terms of the mean of $X$
will still hold with the mean of $X^\ell$. There is a reason
to prefer this second draw. If we give the law of $X^\ell$
weight $k_i$ and sum over labels, we recover the very measure
$\ell$ of the comparison stream, in normalized units.

In \eqref{fix:Di} the extra count at level $y$ is
$k_i(y)-\overline F_i(y)$. We bound it by a multiple of
$\overline F_i(y)k_i(y)$, so that the whole integral can be
estimated using the two draws just defined. The multiplier
$\theta=1/2+k/12$ will do for every level of this label.

\begin{lemma}[A loss bound from two independent draws]\label{fix:minloss}
Let $X^*=\min(X,X^\ell)$. Then
\begin{equation}\label{fix:pair}
 \frac{\mathsf{Loss}_i}{G p_i k}
 \le \E\int S_{-i}(t)
 \left[\theta(X^*-W(t))_+-b_t(X)(X^\ell-W(t))_+\right]dt .
\end{equation}
\end{lemma}
\begin{proof}
Put $v=k_i(y)\in[0,k]$ and $p=\overline F_i(y)=1-e^{-v}$.
Then $v-p\le(1/2+v/12)pv\le\theta pv$. Indeed, multiplying
the first difference $(1/2+v/12)pv-(v-p)$ by $12e^v$ gives
\[
 f(v)=(v^2-6v+12)e^v-(v^2+6v+12).
\]
We have $f(0)=f'(0)=f''(0)=0$ and $f'''(v)=v^2e^v\ge0$.
Now change variables from $y$ to the normalized mark $x=(y-d)/G$.
Independence gives $\overline F_i(y)k_i(y)=p_i k\,\PP(X^*>x)$ for $y\ge0$.
Thus, on each auxiliary path,
\[
 \int_{w_{\rm ref}(t)}^\infty \overline F_i(y)k_i(y)\,dy
     =Gp_i k\,\E(X^*-W(t))_+ .
\]
For the subtracted term in \eqref{fix:Di}, use
$\pi_i(t)=p_i\,\E b_t(X)$ and
$\int_{w_{\rm ref}(t)}^\infty k_i(y)\,dy=Gk\,\E(X^\ell-W(t))_+$.
Independence of $X$ and $X^\ell$ now gives \eqref{fix:pair}.
\end{proof}

If a label has only one positive amount, the two draws agree
and the bracket in \eqref{fix:pair} is
\[
 (\theta-b_t(X^\ell))(X^\ell-W(t))_+ .
\]
The bound allows a loss early in the period of eligibility
and gives a saving once the elapsed eligible time $b_t(X^\ell)$
exceeds $\theta$. For a positive coefficient we can bound $S_{-i}$ by one. For a
negative one we can still count the event of probability
$e^{k-\lambda}$ that all other labels fail. This gives
\begin{equation}\label{fix:loss}
 \mathcal L_i(x)=\E\int(x-W(t))_+
 \left[\theta-b_t(x)+(1-e^{k-\lambda})(b_t(x)-\theta)_+\right]dt .
\end{equation}

For a general label we want to use this same function of
just $X^\ell$. Replacing $X$ by $X^\ell$ in the minimum
only increases the first term. But the replacement also
changes the length of past eligibility, and the resulting
error can have either sign. We will pair the assignments
of the higher and lower marks to the two draws. Only a
difference in eligibility exceeding half the horizon can
survive the cancellation with a positive sign.

In the next comparison both $x$ and $y$ are normalized marks.
Write $r(y)$ and $h(y)$ for the lengths of the sets of remaining
times $s\in[0,1]$ on which $U(s)<y$ and $\bar v(s)<y$,
respectively. Thus $r(y)\le h(y)$ and $h(y)\ge\alpha$ for $y\ge0$.
Let $H\le1$ bound the original labels' normalized marks from
above. We can use any $H\in[H_*/G,1]$, since $G\ge1$ and
Section~\ref{fix:cutoff} gave $H_*\le1$.
The error left by the pairing depends only on the lower mark.
The two parts of the bound below allow for the time before
the arrival of $d$ and the time after rejecting it, respectively.
If $r(y)\ge1/2$, set $J_{\rm pair}(y)=0$. Otherwise, put
\begin{equation}\label{fix:J}
 J_{\rm pair}(y)=\frac{\lambda}{240}+(H-y)_+
 \left[\frac{1-\alpha^2}{2}(1/2-h(y))_+
       +\frac{(1/2-\alpha)_+^2}{4}\right].
\end{equation}

\begin{lemma}[Loss in terms of the log draw]\label{fix:logloss}
For either choice of thresholds,
\[
                  \frac{\mathsf{Loss}_i}{G p_i k}\le\E[\mathcal L_i(X^\ell)+J_{\rm pair}(X^\ell)] .
\]
\end{lemma}
\begin{proof}
As just observed, after the substitution the bounds
$e^{k-\lambda}\le S_{-i}\le1$ give $\E\mathcal L_i(X^\ell)$
upon integration. It remains to bound the original expression
minus its replacement. Fix a high mark $x$ and a lower one $y$.
The differences in their eligibility times and in their
current gains are
\[
 \Delta b=b_t(x)-b_t(y),\qquad
 \Delta u=(x-W(t))_+-(y-W(t))_+ .
\]
For $W=W(t)$ the two possible differences are
\[
 \begin{aligned}
 X=x,\ X^\ell=y &: \quad -\Delta b(y-W)_+,\\
 X=y,\ X^\ell=x &: \quad \phantom{-}\Delta b(x-W)_+-\theta\Delta u .
 \end{aligned}
\]
The first difference is nonpositive. It also has the larger
weight, since the corresponding ranks satisfy $\rho_x<\rho_y$.
We can therefore bound the sum of the two differences first
and account for the weights afterwards. The sum is
$(\Delta b-\theta)\Delta u\le(\Delta b-1/2)\Delta u$.
We will bound the integral of $S_{-i}(t)(\Delta b-1/2)\Delta u$
by $J_{\rm pair}(y)$ after averaging over the time of $d$.
Only times when the higher mark has had more than
half a unit of additional eligibility can contribute positively.
Write $r=r(y)$ and $h=h(y)$.

\emph{Before the distinguished clock.}
Let $R=r(x)$ and use remaining time $s=1-t$. For $s>R$ we
have $\Delta u=0$. For $s<R$ we have $\Delta b=\min(R-s,R-r)$,
so there is no positive contribution if $R-r\le1/2$.
Otherwise $r<R/2$ since $R\le1$, and
$\Delta b-1/2\le R-s-1/2\le R/2-s$. For $s\le R/2$ we may bound
$\Delta u$ above by $x-U(s)$. For $s>R/2$ the factor $R/2-s$ is
negative, but then $s>r$ and $\Delta u=x-U(s)$ exactly.

The probability that $d$ is still pending is $s$. In this case
$S_{-i}(1-s)$ is nondecreasing in $s$. Replacing it by its value
at $s=R/2$ increases the positive part of the bound and decreases
the magnitude of the negative part. Thus the contribution is at most
\[
 S_{-i}(1-R/2)\int_0^R s(R/2-s)(x-U(s))\,ds .
\]

Observe that a gain $x-U(s)$ proportional to $R-s$ would
cost us nothing in this integral, since $s(R-s)$ is
symmetric about $R/2$ and $R/2-s$ is antisymmetric.
We can therefore subtract a secant through the right
endpoint and pay only for the curvature.

For either rule, we claim that
\begin{equation}\label{fix:bend}
 F(s)=U(s)+\lambda s^2/2\quad\text{is convex on }[0,1].
\end{equation}
Use $\Phi$ from \eqref{fix:bell} for the optimal thresholds and
$\Phi(x)=1-\lambda x$ for the explicit ones. Put
$g(s)=(U(s)-(\bar v(s))_+)/s$ for $s>0$. Then $U'=\Phi(U)-g$.
To bound $g'$ for $s<\alpha$, compare the drift at smaller
remaining times with $\Phi(U(s))$. For $0<t<s$,
\[
 \frac{d}{dt}\left(tU(t)-t^2\Phi(U(s))/2\right)
 =t[\Phi(U(t))-\Phi(U(s))]+(\bar v(t))_+\ge0
\]
by monotonicity of $U$ and of the drift. The expression in
parentheses starts at zero, so $s\Phi(U(s))\le2U(s)$. For
$s<\alpha$ this gives $sg'=\Phi(U)-2g\le0$.
For $s>\alpha$, $sg'=\Phi(U)-\Phi(\bar v)-2g\le0$.
Hence $g$ is nonincreasing by continuity at $\alpha$.
Since $\Phi$ is $\lambda$-Lipschitz and $0\le U'\le1$,
$\Phi(U(s))+\lambda s$ is nondecreasing. So is $F'$, proving
\eqref{fix:bend}.

Choose the secant of $F$ through $R/2$ and $R$ so that the
direction of comparison switches precisely where the weight
changes sign. If $m$ is its slope, the line lies below $F$ to
the left of $R/2$ and above it between $R/2$ and $R$. Write
$D=x-U(R)\ge0$ to allow for $R=1$ when the mark is eligible
throughout. Then
\begin{align*}
 &\int_0^R s(R/2-s)(x-U(s))\,ds\\
 &\quad\le\int_0^R s(R/2-s)\big[D+m(R-s)+\lambda(s^2-R^2)/2\big]\,ds\\
 &\quad=\lambda R^5/240-DR^3/12\le\lambda/240 .
\end{align*}
The term in $m$ integrates to zero. Since survival lies in $[0,1]$,
this also bounds the contribution before the clock.

\emph{After rejection.}
Let $s_D>\alpha$ be the time remaining at the distinguished clock.
Only times with $y\le W(t)<x$ contribute to $\Delta b$.
The low mark is eligible for the final
$\max(r,\min(h,s_D))$ units of the path. Thus $\Delta b$ is at
most one minus this length. If $r\ge1/2$, the signed difference
is nonpositive both here and before the distinguished clock, so
we may take $J_{\rm pair}(y)=0$. Otherwise, we have
$(\Delta b-1/2)_+\le(1/2-h)_++(1/2-s_D)_+$.
The interval after rejection has length $s_D$, and $\Delta u\le H-y$.
Integrating over $s_D$ gives the second term in \eqref{fix:J},
using $\int_\alpha^{1/2}s_D(1/2-s_D)ds_D\le(1/2-\alpha)^2/4$
when $\alpha<1/2$.

Now subtract $J_{\rm pair}(X^\ell)$ from each integrated error.
The first error remains nonpositive, and the sum is at most
$J_{\rm pair}(y)-J_{\rm pair}(y)-J_{\rm pair}(x)\le0$.
The two densities are $e^{-\rho_x}/(p_i k)$ and
$e^{-\rho_y}/(p_i k)$, respectively. Reducing the first to the
second can only increase the weighted sum, which is therefore
nonpositive. Equal marks have zero error even before subtraction.
Integration over the paired ranks gives the claim.
\end{proof}

\subsection{The gain from observing which labels are pending}

The cost of ignoring the identities of the ordinary offers
is now bounded in terms of their individual laws. To pay
for it we have one decision, whether to take $d$. Recall
Figure~\ref{fig:jump}. With $0.55$ units of time left,
waiting is worth $1.1125$ if the other label is pending and only
$0.55$ if it has failed. The player should reject $0.85$ in the
first case and accept it in the second. A rule using only the time
must make the same decision in both cases.

Let $\mathsf{Gain}$ denote the improvement over $V_{\rm copy}$
when we follow the copied rule up to the distinguished clock and
there choose the best action and continuation for the observed
pending set. If $d$ arrives with $s$ units of time left, the probability
that label $i$ has not yet qualified is
\[
 S_i^{\rm pre}(s)=1-\int_s^1\PP(X_i>d+GU(\xi))\,d\xi .
\]
Either $i$ is still pending,
with probability $s$, or it arrived earlier and failed the test,
with probability $S_i^{\rm pre}(s)-s$. The copied rule reaches
the distinguished clock exactly when no label has qualified.
This condition applies separately to each label. Given survival,
the pending indicators remain independent with means $s/S_i^{\rm pre}(s)$.
For a pending label, survival imposes no condition on its amount
or on the position of its clock in the remaining interval.

The probability of making a different decision is of little
use by itself. We need the \emph{cost} of the wrong decision.
If $s\le\alpha$, the copied rule takes $d$. The alternative
of taking the first ordinary success is worth
$d+q_S(B(S,s)-d)$ by Lemma~\ref{lem:first}. If $s>\alpha$,
the copied rule continues and earns at most $v_S(s)$.
Thus the two improvements available are at least
\[
\begin{array}{ll}
 q_S(B(S,s)-d)_+, & s\le\alpha,\\
 (d-v_S(s))_+=q_S(d-B(S,s))_+, & s>\alpha.
\end{array}
\]
The first line uses only a feasible continuation, while
the second uses the exact shortfall of the optimum below $d$.

We shall need to average these inequalities over the
pending set. The factor $q_S=\prod_{i\in S}(1-p_i)$ varies
with that same set, but has exactly the product form that
preserves independence on reweighting. Equivalently, for
purposes of integration, we require all pending labels
to fail. The player has no such information. Label $i$ now
gets weight $s(1-p_i)$ if pending and $S_i^{\rm pre}(s)-s$
if it has already arrived and failed the test. Thus the
total weight $h_i$ and conditional probability $z_i$ of
still being pending are
\[
 h_i(s)=S_i^{\rm pre}(s)-sp_i,\qquad
 z_i(s)=\frac{s(1-p_i)}{h_i(s)} .
\]
Let $A_s$ contain each $i$ independently with probability
$z_i(s)$. Since the arrival time of the distinguished offer
is uniform, we obtain
\begin{equation}\label{fix:info}
 \mathsf{Gain}\ge\int_0^1\left(\prod_i h_i(s)\right)\E
 \begin{cases}
 (B(A_s,s)-d)_+,&s\le\alpha,\\
 (d-B(A_s,s))_+,&s>\alpha
 \end{cases}ds .
\end{equation}
The bounds $1-p_i\le h_i\le1-sp_i$ give $\prod_i h_i\ge q$.
To compare nearby times in \eqref{fix:info}, we need to know how
fast the probabilities $z_i$ can change. For either rule $U$
increases, by Lemma~\ref{lem:slope} or the derivative bounds after
\eqref{fix:Uint}. On any interval the slope of the chord of $h_i$
is the average of $\PP(X_i>d+GU(s))-p_i$ there. This integrand
is nonincreasing and lies in $[-p_i,0]$. Thus $h_i$ is concave
and nonincreasing, and $z_i$ increases from zero to one.
For $s\le\alpha$, $0\le h_i(s)-h_i(\alpha)\le p_i(\alpha-s)$.
Using $h_i(s)\ge1-p_i$ in the ratio
$z_i(s)/z_i(\alpha)=s h_i(\alpha)/(\alpha h_i(s))$ gives
\begin{equation}\label{fix:tilt}
 \frac{s}{1+(1-s)K_i}\le z_i(s)\le s,\qquad
 1-\frac{z_i(s)}{z_i(\alpha)}
 \le(\alpha-s)(1/\alpha+K_i)\quad(s\le\alpha).
\end{equation}
The first pair of bounds holds throughout $[0,1]$ by the bounds on $h_i$.

\paragraph{From a change of decision to a variance.}
At the cutoff the sign of $B(A_\alpha,\alpha)-d$ determines
which change pays. A positive difference favors continuing just
below $\alpha$ in remaining time. A negative one favors accepting
just above it. A gain at the cutoff itself counts for nothing,
since $d$ arrives there with probability zero.

Suppose the difference has magnitude $h$. If the conditional
mean of $B(A_s,s)$ moves by at most $L|s-\alpha|$ in the
unfavorable direction, the gain persists for at least $h/L$
units of time. The triangle under this linear bound has area
$h^2/(2L)$. Averaging gives a mean square. Since the pending
indicators are independent under the new law, the variations
explained by the individual indicators add. We can therefore
compare this gain with the separate losses for each label.

To fit the triangle on the right inside $[0,1]$ we will use
$B(\mathrm{all},1)>d$. Otherwise the finite-label argument
in the proof of Lemma~\ref{lem:first} would
give $v_{\rm all}^{(m)}(1)\le d$, contrary to \eqref{fix:finitevalues}
for the chosen $m$.

We need two properties of the pending set. At the cutoff
we want the indicators to be independent so that we can
isolate their separate contributions to the variance.
Near the cutoff we want to know how quickly this set can
change. The expectation in \eqref{fix:info} uses just the
marginal law at each time, so we may couple these laws
by drawing independent uniform $U_i$ once and taking
$A_s=\{i\mid U_i\le z_i(s)\}$ throughout.
Now condition on $A_\alpha=A$ and let
$f_A(s)=\E[B(A_s,s)\mid A_\alpha=A]$. Write
$b_A=B(A,\alpha)$ and $b_1=B(\mathrm{all},1)$.

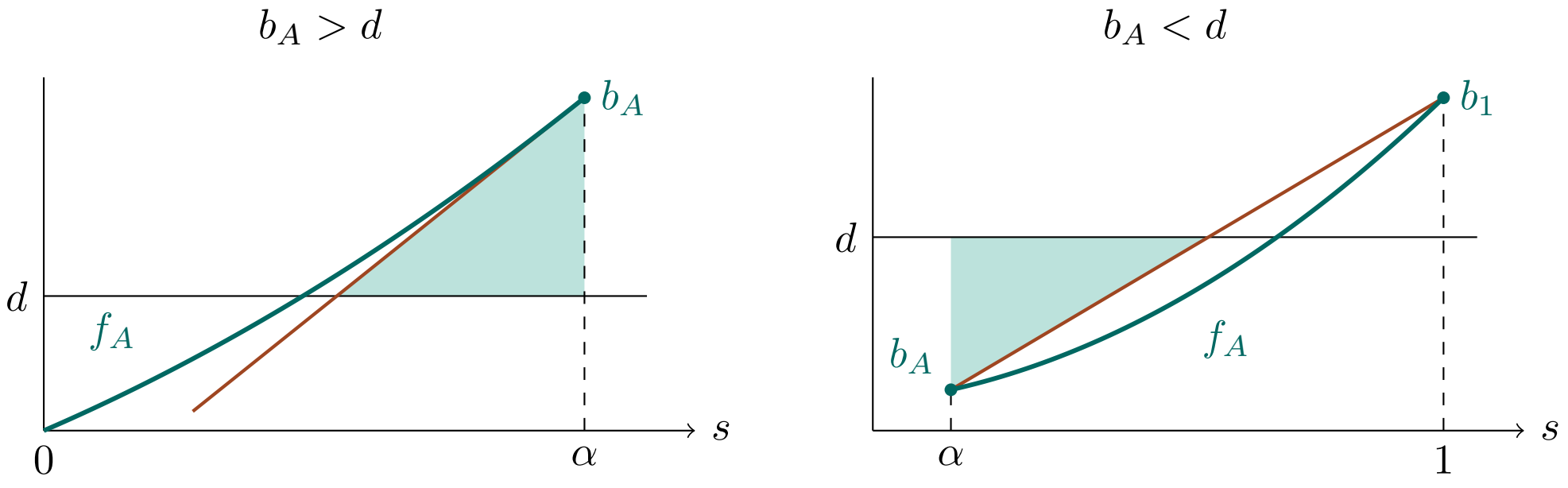
\begin{figure}[htbp]
\centering
\begin{tikzpicture}[x=1cm,y=1cm,font=\small]
\definecolor{wash}{HTML}{BCE2DC}
\begin{scope}
\node at (2.65,3.54) {$b_A>d$};
\fill[wash] (2.79,1.30)--(4.85,1.30)--(4.85,2.95)--cycle;
\draw[->] (.35,.18)--(5.77,.18) node[right] {$s$};
\draw[thin] (.35,.18)--(.35,3.12);
\draw[thin] (.35,1.30) node[left] {$d$}--(5.37,1.30);
\draw[thin,dashed] (4.85,.18) node[below] {$\alpha$}--(4.85,2.95);
\draw[rustink,thick] (1.59,.34)--(4.85,2.95);
\node[below] at (.35,.18) {$0$};
\draw[tealink,line width=1.1pt] plot[domain=.35:4.85,samples=60]
(\x,{2.95+.8*(\x-4.85)+(.83/20.25)*(\x-4.85)^2});
\fill[tealink] (4.85,2.95) circle(1.5pt) node[right] {$b_A$};
\node[tealink] at (.92,1.005) {$f_A$};
\end{scope}
\begin{scope}[xshift=6.9cm]
\node at (2.78,3.54) {$b_A<d$};
\fill[wash] (1,.52)--(1,1.79)--(3.14,1.79)--cycle;
\draw[->] (.35,.18)--(5.77,.18) node[right] {$s$};
\draw[thin] (.35,.18)--(.35,3.12);
\draw[thin] (.35,1.79) node[left] {$d$}--(5.38,1.79);
\draw[thin,dashed] (1,.18) node[below] {$\alpha$}--(1,.52);
\draw[thin,dashed] (5.1,.18) node[below] {$1$}--(5.1,2.95);
\draw[rustink,thick] (1,.52)--(5.1,2.95);
\draw[tealink,line width=1.1pt] plot[domain=1:5.1,samples=60]
(\x,{.52+2.43*(\x-1)/4.1-.09*(\x-1)*(5.1-\x)});
\fill[tealink] (1,.52) circle(1.5pt) node[above left] {$b_A$};
\fill[tealink] (5.1,2.95) circle(1.5pt) node[right] {$b_1$};
\node[tealink] at (3.29,.94) {$f_A$};
\end{scope}
\end{tikzpicture}
\caption{Lower bounds on the gain near the cutoff, conditional on
$A_\alpha=A$ under the reweighted law. On the left, the line
lies below $f_A$, giving a lower bound on the gain from continuing.
On the right, the line lies above $f_A$, giving a lower bound on
the gain from accepting. Each bound is $q$ times the shaded area.}
\label{fig:triangles}
\end{figure}

\begin{lemma}[Gain from variation in the pending set]\label{fix:variance}
Suppose $B(\mathrm{all},1)>d$ and $0\le e_i=m_i-d\le H_0$ for every
label. Here $e_i$ is the mean excess conditional on success.
Let $T=e^\lambda-1$ be the odds of at least one ordinary success.
To bound the slopes in Figure~\ref{fig:triangles}, put
\begin{align*}
 N&=\begin{cases}
 (1/\alpha+T)T,&\alpha\ge1/2,\\
 e^\lambda(\lambda/\alpha+T-\lambda),&\alpha<1/2,
 \end{cases}\\
 L_*&=\max\left\{1+\frac{(1/2+H_0)T}{1-\alpha},
       \ 1+T/2+(\alpha/2+H_0)N\right\},\\
 \sigma_i&=K_i\min\{1/(1-\alpha),1/\alpha+K_i\},\qquad
 L_{\rm av}=L_*-\sum_i\sigma_i(H_0-e_i).
\end{align*}
The two entries in $L_*$ bound a chord slope and a tangent
slope, respectively. The coefficient $\sigma_i$ measures how much
we can reduce both bounds when $e_i$ falls below $H_0$.
Let $\Delta_i$ be the increase in the conditional mean of
$B(A_\alpha,\alpha)$ when indicator $i$ is set to one instead of zero.
Then $L_{\rm av}>0$ and
\[
 \mathsf{Gain}\ge\frac q{2 L_{\rm av}}\sum_i
 z_i(\alpha)(1-z_i(\alpha))\Delta_i^2,\qquad
 \Delta_i\ge K_i(e_i+\alpha/2).
\]
\end{lemma}
\begin{proof}
Independence survives
the conditioning. For $s<\alpha$, only members of $A$ can belong to $A_s$,
each with probability $z_i(s)/z_i(\alpha)$. For $s>\alpha$
all members of $A$ are present, and each other label joins
with probability $(z_i(s)-z_i(\alpha))/(1-z_i(\alpha))$.

We will prove
\[
 b_A-f_A(s)\le L_{\rm av}(\alpha-s)\quad(s\le\alpha),\qquad
 f_A(s)-b_A\le L_{\rm av}(s-\alpha)\quad(s\ge\alpha).
\]

\emph{Controlling the two sides of the cutoff.}
On moving to the right of $\alpha$, every label in $A$ stays.
Terms in $B$ involving no new label change only through the
running reward. The remaining terms vanish at $\alpha$,
so we bound how quickly they appear by a chord to the
all-pending state at $1$. Put $\tau=(s-\alpha)/(1-\alpha)$.
Since $h_i(s)-s(1-p_i)$ is concave and vanishes at one, it is at
least $(1-\tau)[h_i(\alpha)-\alpha(1-p_i)]$. Dividing by
$h_i(s)\le h_i(\alpha)$ gives
$1-z_i(s)\ge(1-\tau)(1-z_i(\alpha))$. Thus a label absent
from $A$ joins $A_s$ with conditional probability at most $\tau$.

First hold the time fixed at $\alpha$. Expanding $B(A_s,\alpha)$
in Lemma~\ref{lem:first} gives monomials in the indicators with
nonnegative coefficients. A monomial requiring any label absent
from $A$ has conditional mean at most $\tau$ times its value with
every label present. All other monomials are unchanged. Hence
\[
 \E[B(A_s,\alpha)\mid A_\alpha=A]
 \le (1-\tau)b_A+\tau B(\mathrm{all},\alpha).
\]
Increasing the time to $s$ adds at most the running reward increment
with every label present, $\tau(b_1-B(\mathrm{all},\alpha))$. Thus
$f_A(s)\le(1-\tau)b_A+\tau b_1$.

To bound the chord slope $(b_1-b_A)/(1-\alpha)$, use
$b_A\ge\alpha$ and estimate the two parts of $b_1$. The product
$G_S(z)=\prod_{i\in S}(1+K_i z)$ from Lemma~\ref{lem:first}
is convex on $[0,1]$. Since $G_{\rm all}(1)=1+T$, integrating
its chord bounds the running contribution to $b_1$ by $1+T/2$.
Replacing all excesses by $H_0$ gives a prize contribution
$H_0\int_0^1 G_{\mathrm{all}}'(z)\,dz=H_0T$. Restoring each
$e_i$ reduces this bound by at least $K_i(H_0-e_i)$ before division
by $1-\alpha$, since the product over the other labels is at least
one. This gives the first entry in $L_*$ with a reduction of
$K_i(H_0-e_i)/(1-\alpha)$ for each label.

On the left we lose labels already present at the cutoff.
Here a chord would bound $f_A$ in the wrong direction.
Instead start from $A_s$ and restore the time and the
missing labels separately. Changing $s$ to $\alpha$ in
$B(A_s,s)$ adds at most $(\alpha-s)(1+T/2)$ by the running
reward estimate. By \eqref{fix:tilt}, the conditional
probability of having to restore $j\in A$ is at most
$(\alpha-s)(1/\alpha+K_j)$.
Restore the missing labels one at a time. Whatever set $S$ is
present just before restoring $j$, we have
$G_S(z)\le G_{\mathrm{all}\setminus\{j\}}(1)=e^\lambda(1-p_j)$.
Thus integrating $\alpha K_j z G_S(z)$ bounds the running
increment by $(\alpha/2)e^\lambda p_j$. With all excesses equal
to $H_0$, the prize increment is $H_0 K_jG_S(1)\le H_0e^\lambda p_j$.
Using the actual excesses reduces this increment by at least
$K_j(H_0-e_j)$ from $j$ alone, since the coefficients of
the other excesses can only increase when $j$ is restored.
The resulting upper bound on the increment is nonnegative.
We may therefore multiply it by the bound on the probability
of restoring $j$ and sum over all labels, including those
outside $A$. This gives a reduction in the slope bound of
$(1/\alpha+K_j)K_j(H_0-e_j)$ for each $j$.

Summing the bounds for the missing labels gives the second
entry in $L_*$ provided that
\[
 e^\lambda\sum_j(1/\alpha+K_j)p_j\le N .
\]
The summand at $k_j=x$ is
\[
 \phi(x)=(1/\alpha+e^x-1)(1-e^{-x})
        =e^x-1+(1/\alpha-1)(1-e^{-x}).
\]
When $\alpha\ge1/2$, we have
$\phi''(x)=e^x-(1/\alpha-1)e^{-x}\ge0$ on $x\ge0$. Since
$\phi(0)=0$, the chord on $[0,\lambda]$ gives
$\sum_j\phi(k_j)\le\phi(\lambda)$ using $\sum_j k_j=\lambda$.
This gives $e^\lambda\phi(\lambda)=(1/\alpha+T)T$.
For any $\alpha\in(0,1)$, we can use $1-e^{-x}\le x$
to get $\phi(x)\le x/\alpha+e^x-1-x$. Summing and using
$\sum_j(e^{k_j}-1)\le e^\lambda-1=T$ gives the second choice of
$N$, valid also on intervals crossing $1/2$.

Since $\sigma_i$ is the smaller of the two reduction coefficients
for label $i$, these estimates give the two claimed inequalities.
Finally,
\[
 \sum_i\sigma_i(H_0-e_i)
 \le\frac{1/2+H_0}{1-\alpha}\sum_i K_i
 \le\frac{(1/2+H_0)T}{1-\alpha}.
\]
Subtracting this bound from the first entry of $L_*$ shows
that $L_{\rm av}\ge1$.

\emph{The gain on the two sides.} By conditional Jensen's
inequality in \eqref{fix:info}, replacing
$B(A_s,s)$ by $f_A(s)$ inside the positive parts gives a lower
bound. If $b_A>d$, the line of slope $L_{\rm av}$ through
$(\alpha,b_A)$ lies below $f_A$ on the left and crosses $d$ there
since $f_A(0)=0$. If $b_A<d$, the line lies above $f_A$ on the right
and crosses $d$ there since $f_A(1)=b_1>d$. This gives the triangles
in Figure~\ref{fig:triangles}, each with base $|b_A-d|/L_{\rm av}$.
Using $\prod_i h_i\ge q$ and averaging over $A=A_\alpha$ gives
\[
 \mathsf{Gain}\ge\frac q{2L_{\rm av}}\E[(b_A-d)^2].
\]

\emph{Separating the labels.}
Even if the player learned only whether $i$ was pending,
that information alone would explain a part of the variation
at the cutoff. With $Z=B(A_\alpha,\alpha)$,
$I_i=\ind_{\{i\in A_\alpha\}}$ and $z_i=z_i(\alpha)$,
\[
          \E[Z\mid I_i]-\E Z=\Delta_i(I_i-z_i).
\]
These predictions are orthogonal for different labels by
independence. Also $\E[(Z-d)(I_i-z_i)]=z_i(1-z_i)\Delta_i$.
Thus their mean squares can all be counted in the same
triangle bound,
\[
 0\le\E\left[\left(Z-d-\sum_i\Delta_i(I_i-z_i)\right)^2\right]
 =\E[(Z-d)^2]-\sum_i z_i(1-z_i)\Delta_i^2 .
\]
Even if $i$ were the only label, its presence would add
$K_i e_i$ in the prize term and $K_i\alpha\int_0^1 z\,dz$
in the running term. The other terms in the expansion
are nonnegative, giving $\Delta_i\ge K_i(e_i+\alpha/2)$.
\end{proof}

\paragraph{From a mean to individual amounts.}
It is tempting to compare the gain and loss conditional on
each successful amount. There is an obstacle. The player
at $d$ knows which labels are pending, but has yet to learn
their amounts. Accordingly the gain bound squares a
\emph{mean}. Putting the realized excess inside the square
and averaging would increase our lower bound without
justification. We first take an affine minorant, for which
averaging is exact.

Fix $i$ and write $k=k_i$, $K=K_i$, so $p_i=1-e^{-k}$.
Let $t_i$ be the lower bound on $z_i(\alpha)$ in \eqref{fix:tilt}
and $a_i^*$ the resulting coefficient in the variance bound,
\[
 t_i=\frac{\alpha}{1+(1-\alpha)K},\qquad
 a_i^*=\frac{qK^2}{2p_i k}\min\{t_i(1-t_i),\alpha(1-\alpha)\}.
\]
For comparison with the loss we measure the contribution
of $i$ in units of $G p_i k$. Indeed, $e_i=G\E X$,
where $X$ has the law of $(X_i-d)/G$ conditional on $X_i>0$.
By \eqref{fix:tilt}, $z_i(\alpha)\in[t_i,\alpha]$, and
$z(1-z)$ is smallest at one of the two endpoints by
concavity. Even if we give up the reductions in the
denominator due to all the other labels, we still have
$L_{\rm av}\le L_*-\sigma_i(H_0-e_i)$. Thus label $i$
alone contributes at least
\[
 \frac{a_i^*(e_i+\alpha/2)^2}{G[L_*-\sigma_i(H_0-e_i)]}.
\]
At this stage the fraction is nonnegative, so we may replace
$a_i^*$ by any $\widetilde a_i\in[0,a_i^*]$. For $b=e_i+\alpha/2$
and $L=L_*-\sigma_i(H_0-e_i)>0$, write
\[
  \frac{b^2}{L}=2wb-w^2L+\frac{(b-wL)^2}{L}.
\]
Discarding the square gives an affine bound in $e_i$, exact at
$w=b/L$. For any fixed $w\ge0$, substitution of $e_i=G\E X$
now gives the lower bound $\E\mathcal T_i(X)$, where
\begin{equation}\label{fix:tangent}
 \mathcal T_i(x)=\widetilde a_i\left[(2w-w^2\sigma_i)x
       +\frac{w\alpha-w^2(L_*-\sigma_i H_0)}G\right].
\end{equation}
The same $w$ must serve for all marks of $i$ since the tangent
was taken at the mean. Also, reducing the coefficient \emph{after}
taking the tangent could increase the bound where the tangent
is negative. We may decrease the constant and slope of
$\mathcal T_i$ since $x\ge0$. We keep the slope nonnegative so
that we can replace $X$ by the log draw $X^\ell$ of smaller
mean.

\subsection{How much of the loss remains}\label{fix:ranges}

We copied a stream rule up to the arrival of the constant and
then reconsidered whether to take it knowing which rivals remained.
We can now compare the gain from this information with the loss of
repeated chances on the same scale. Restoring the index on the log
draw, we have
\[
 \sum_i\mathsf{Loss}_i-\mathsf{Gain}\ \le\
 G\sum_i p_i k_i\,\E\big[
   \mathcal L_i(X_i^\ell)+J_{\rm pair}(X_i^\ell)-\mathcal T_i(X_i^\ell)
 \big].
\]
This estimate does not say that observing failures makes up
for the loss at every mark. In fact the rest of the comparison
depends on how much the reference rule itself can earn above
the required $CP$.

For most cutoffs, even the explicit rule earns enough in total
to allow a deficit at some marks. Its thresholds are known, so
we can compare its payoff directly with the prophet's. This
leaves a range where the restricted game may itself be extremal.
There we can count on no fixed margin at all. We shall need
the optimal rule and a comparison that holds separately at
each mark. The ranges below give the extent of the two
estimates, with $\alpha_{\rm raw}$ the cutoff for the unmodified
stream bounded in Section~\ref{fix:cutoff}.

\[
 \begin{array}{lll}
 \toprule
 \lambda&\alpha_{\rm raw}&\text{reference thresholds}\\\midrule
 {[0.04,0.455]}&[0.1,0.565]\cup[0.64,0.9]&\text{explicit, Section~\ref{sec:affine}}\\
 {[0.455,0.65]}&[0.1,0.9]&\text{explicit, Section~\ref{sec:affine}}\\
 {[0.04,0.455]}&[0.565,0.64]&\text{raised stream, Section~\ref{sec:raised}}\\
 \bottomrule
 \end{array}
\]
Both arguments apply on their common boundaries. Only in
the last row do we change $G$ and hence the cutoff $\alpha$.

\section{Direct comparison in descending order of the marks}\label{sec:affine}

Consider the explicit thresholds $U,\bar v$ of \eqref{fix:prices},
with $G=G_{\rm raw}$ and $\alpha=\alpha_{\rm raw}$. Apart from
the loss just estimated, the one unknown in the player's payoff
\eqref{fix:telAffine} is how much we get back for having charged
shortfalls on rejected offers. An amount $y$
below threshold now was below every earlier threshold.
Thus the only offers which could have prevented us from
recovering its charge were \emph{higher} than $y$. The
prophet, too, cares about the higher offers, since $y$
contributes to the maximum only if none of them occurs.
Thus we can compare the two payoffs rank by rank, provided
we rank each mark among \emph{all} ordinary offers.

Pool the log measures, counting mass from the top down
and giving each atom an interval of ranks of length equal
to its mass. If the
amount at rank $\rho\in(0,\lambda)$ is $d+Gx(\rho)$,
then
\begin{equation}\label{fix:rankP}
 \frac1G=1-\int_0^\lambda x(\rho)\,d\rho,\qquad
 \frac{P}G=\frac1G+u+\int_0^\lambda e^{-\rho}x(\rho)\,d\rho .
\end{equation}
The first identity is the definition of $G_{\rm raw}$
divided by $G$. To see the second, note that the prophet
takes rank $\rho$ with density $e^{-\rho}$, in the sense
that this density gives the correct law of the amount
even at atoms. Indeed, for every $y\ge d$ the ranks with
$d+Gx(\rho)>y$ form an initial interval of length
$\Lambda(y)$, of mass $1-e^{-\Lambda(y)}$ under this
density. This is precisely the probability of exceeding
$y$. The remaining mass $e^{-\lambda}$ goes to $d$, giving
the formula on integrating the excess over $d$.

To express the copying loss and the gain on this same scale
we must dispense with the identity of the label at rank
$\rho$. First we need an upper bound on its mark. Put
\[
 d_{\min}=\max(0.72q,u),\qquad H_0=H_{\rm cap}(d_{\min}),
\]
where $H_{\rm cap}$ bounds excesses in the original units as in
Section~\ref{fix:cutoff}.
Since $d=Gu\ge u$ and $d\ge0.72q$, we have $H_*\le H_0$ and
$1\le G\le1+\lambda H_0$. Also $d_{\min}\ge0.72q$, so
the calculation in Section~\ref{fix:cutoff} gives $H_0\le1$.
Thus $H=H_0$ also bounds the normalized marks in \eqref{fix:J}.
For each label $i$ in the finite reduction choose one tangent
\eqref{fix:tangent} of nonnegative slope. Bound the net loss
in Section~\ref{fix:ranges} by means of a nonnegative step
function $\mathcal D$ on $[0,1]$ satisfying
\begin{equation}\label{fix:debit}
 \mathcal D(x)\ge p_i[\mathcal L_i(x)+J_{\rm pair}(x)-\mathcal T_i(x)]
                      \qquad\text{for every label } i .
\end{equation}
Indeed, our estimates for label $i$ are in units of $G p_i k_i$.
Dividing by $G$ and spreading the result over its $k_i$ units
of log mass leaves the factor $p_i$. Thus $\mathcal D(x)$ bounds
the loss left after improving the decision at $d$, per unit of
log mass and for any label supplying the mark $x$. We can
afford to compare with $c_+P$, where
$c_+=0.72263539>C$ by Proposition~\ref{thm:restricted}.

\begin{proposition}[Comparison by the rank of an ordinary mark]\label{prop:direct}
Let $A_\rho(x)$ be the following lower bound on the normalized
correction per unit of log mass in \eqref{fix:telAffine},
\[
 A_\rho(x)=\int_0^1 e^{-\rho(1-s)}
 [s(U(s)-x)_++(1-s)(\bar v(s)-x)_+]\,ds .
\]
Then
\begin{equation}\label{eq:direct}
 \frac{V^{(m)}-c_+P}G\ge (1-c_+)u+U(1)-c_+ +
 \int_0^\lambda\inf_{0\le x\le1}
 \{A_\rho(x)+c_+(1-e^{-\rho})x-\mathcal D(x)\}\,d\rho .
\end{equation}
\end{proposition}
\begin{proof}
We must give the player credit for having charged a
shortfall at marks below the threshold. Fix a rank $\rho$.
We need this credit only on paths with $W(t)>x(\rho)$.
On such a path the thresholds at all earlier times also
exceed $x(\rho)$. Hence only a draw above this mark can
have stopped the player. If the probability of such a draw
on one label is $p'$, that label's factor in $S(t)$ is at
least $1-tp'\ge(1-p')^t$. The sum of the corresponding
$-\log(1-p')$ over the labels is at most $\rho$. At an atom
it counts only the ranks preceding the entire tied interval.
Multiplication gives
\[
 S(t)(W(t)-x(\rho))_+\ge e^{-\rho t}(W(t)-x(\rho))_+ .
\]
There are two contributions on averaging over the arrival
time of $d$. With probability $s=1-t$ it has yet to arrive.
For the spent threshold to contribute, we must have
$\bar v(s)>x(\rho)\ge0$, hence $s>\alpha$. In that case
\emph{every} earlier arrival of $d$ would have been rejected,
so the full probability $1-s$ counts. These are the weights
in $A_\rho$. Integrating in time and rank gives at least
$\int_0^\lambda A_\rho(x(\rho))\,d\rho$ for the last term
of \eqref{fix:telAffine} divided by $G$.

Integrating \eqref{fix:debit} against the log measure of label $i$
means evaluating it at the log draw $X_i^\ell$, taking the expectation
and multiplying by $k_i$. By Lemma~\ref{fix:logloss} and the
gain bound \eqref{fix:tangent}, summing gives
\[
 \frac{\sum_i \mathsf{Loss}_i-\mathsf{Gain}}{G}
 \le\sum_i k_i\E\mathcal D(X_i^\ell)
 =\int_0^\lambda\mathcal D(x(\rho))\,d\rho .
\]
The last equality uses only that the log measures sum to $\ell$,
so it allows overlapping supports and atoms.

We can now express both payoffs in terms of the same ranks.
For the first line below, use
$V^{(m)}\ge V_{\rm copy}+\mathsf{Gain}$ and \eqref{fix:telAffine}.
For the second, eliminate $1/G$ between the identities in
\eqref{fix:rankP}.
\begin{align*}
 \frac{V^{(m)}}G &\ge u+U(1)+
 \int_0^\lambda [A_\rho(x(\rho))-\mathcal D(x(\rho))]\,d\rho,\\
 \frac {c_+P}G &= c_+(1+u)-c_+\int_0^\lambda (1-e^{-\rho})x(\rho)\,d\rho .
\end{align*}
Subtracting leaves just one unknown at rank $\rho$, the mark
$x(\rho)$. Minimizing independently over $x\in[0,1]$ at each
rank drops the monotonicity constraint on the marks and thus
gives a lower bound.

The step function $\mathcal D$ may jump, but the pointwise
infimum in \eqref{eq:direct} is integrable. Subtract
$c_+(1-e^{-\rho})$ from it. For fixed $x$, both $A_\rho(x)$
and $c_+(1-e^{-\rho})(x-1)$ are nonincreasing in $\rho$.
Subtracting $\mathcal D(x)$ from their sum preserves this
monotonicity, as does taking the infimum over $x$. The resulting
function is bounded because $\mathcal D$ is bounded. This proves
\eqref{eq:direct}.
\end{proof}

\begin{lemma}[The direct integral bound]\label{fix:directcheck}
In each of the ranges
\[
 \begin{split}
 0.04\le\lambda\le0.455,\quad &\alpha\in[0.1,0.565]\cup[0.64,0.9],\\
 0.455\le\lambda\le0.65,\quad &\alpha\in[0.1,0.9],
 \end{split}
\]
there are choices of tangents and $\mathcal D$ as above for which
the right-hand side of \eqref{eq:direct} exceeds $10^{-6}$.
Here, $H=H_0=H_{\rm cap}(d_{\min})$ and $1\le G\le1+\lambda H_0$ as above.
\end{lemma}

On each mark interval the proof in Appendix~\ref{sec:fixnum}
bounds the remaining loss uniformly over $0<k\le\lambda$.
Thus in each finite reduction we can use the same $\mathcal D$
for all labels. Since $C<c_+$ and $G\ge1$,
Proposition~\ref{prop:direct} and Lemma~\ref{fix:directcheck}
give $V^{(m)}-CP>10^{-6}$. The ordinary labels of the reduction
satisfy $\sum_i p_i k_i\le\sum_i k_i=\lambda<1$, so in particular
\[
 V^{(m)}-CP\ge 10^{-6}\sum_i p_i k_i .
\]
Keep just the terms from any fixed finite set of original labels.
They occur unchanged for all sufficiently large $m$.
By \eqref{fix:finitevalues} the same partial sum, multiplied by
$10^{-6}$, is at most $V-CP$. Taking the supremum over finite
sets proves Theorem~\ref{thm:fixed} in the first two ranges.

\section{Comparison with a stream whose lowest marks are raised}\label{sec:raised}

Suppose $0.04\le\lambda\le0.455$ and
$0.565\le\alpha_{\rm raw}\le0.64$. The stream with the same
maximum as the original offers may itself have $V_0=CP_0$.
If we simply copy its optimal rule and improve the decision
at $d$, we are left with the difference between $\mathsf{Gain}$
and $\sum_i\mathsf{Loss}_i$. Our estimates allow a deficit on
the smallest marks. Yet it is just these marks that we can
afford to change in the comparison game.

Consider a mark just above $d$. Raising it increases the
maximum at each level it crosses if no other offer exceeds
that level. For the player, the change at that level counts
only while play continues and the threshold is low enough.
Near $d$ there may be very little such time. We can use
the difference to pay for the deficit on low marks. We
need to calculate it with the thresholds of the \emph{raised}
stream, since these are the ones we copy in the original game.

\subsection{The change in the two payoffs}

In original units replace each stream amount $y$ by
$\max(y,d+Gz_*)$. Raising the marks changes both the unit $G$
and the cutoff $\alpha$. We therefore need
\begin{equation}\label{fix:G}
 G=1+\int\max\{y-d,G z_*\}\ell(dy),\qquad d=G u_\lambda(\alpha).
\end{equation}
For the moment suppose these equations hold, with
$\alpha\in[0.5,0.64]$. We will choose the level $z_*$ and prove
existence of the parameters after deriving the comparison.

For $0\le x\le z_*$, put $y=d+Gx$ and
$\delta(x)=\lambda-\Lambda(y)$, the log mass at or below $y$.
The raised tail is $\lambda$
below $z_*$ and equals the original tail at and above it. Hence the
two integral terms in \eqref{fix:telesc}, divided by $G$, sum to
\begin{equation}\label{fix:change}
 \int_0^{z_*}\{Cq(e^{\delta(x)}-1)-\delta(x) R(d+Gx)\}\,dx .
\end{equation}
At a crossed level the prophet's probability of exceeding $y$
increases from $1-qe^\delta$ to $1-q$. The loss to the player
is linear in the missing mass $\delta$, with coefficient $R(y)$,
the expected time for which $y$ is eligible while play continues.
For small $\delta$ the comparison is therefore between $Cq$
and $R(y)$. To decide how far up we can go we need to estimate
this duration, including the effect of earlier stops.

\paragraph{Eligibility and survival.}
Start with the explicit thresholds \eqref{fix:prices} for
the new cutoff $\alpha$. Given the time of $d$, follow these
thresholds to acceptance of $d$ or expiry, ignoring ordinary
stops. Let $L_x$ be the total time on this path for which the
normalized threshold is below $x$. Thus $L_x$ is $b_t(x)$ at
the end of the path. Recall the eligibility lengths $r=r(x)$
while $d$ is pending and $h=h(x)$ after rejection.
If $d$ arrives with $s_D$ units of time left, then
\begin{equation}\label{fix:length}
 L_x=\begin{cases}
 (r-s_D)_+,&s_D\le\alpha,\\
 \max(r,\min(h,s_D)),&s_D>\alpha .
 \end{cases}
\end{equation}
Acceptance ends the path at the distinguished clock. After
rejection the mark is eligible for the final $\min(h,s_D)$ units
of time. If it was already eligible before the clock, then
$s_D<r\le h$ and its total eligible time is $r$.
Write $\bar L(x)=\E L_x$ and $R_2(x)=\E L_x^2/2$. The first
counts available time. The second counts ordered pairs of
eligible times, allowing for a stop at the earlier one.

For $x\le z_*$ this calculation is exact even for the
optimal thresholds of the raised stream.
Every normalized mark in the raised stream is at least $z_*$,
so $\Phi(x)=1-\lambda x$ for $x\le z_*$. The optimal spent threshold
solves the affine equation up to its crossing of $z_*$. While
the optimal pending threshold is below $z_*$, so is the spent
threshold. Hence the pending equation in \eqref{fix:bell} also
agrees with the affine one up to its crossing. Both rules give
the same eligibility lengths for $x\le z_*$. Above $z_*$, the
slope bounds from Section~\ref{fix:choice} give lower bounds of
$\min(1,r(z_*)+x-z_*)$ and $\min(1,h(z_*)+x-z_*)$ on the two
eligibility lengths for the optimal rule.

To account for stops at ordinary offers, now follow the optimal
thresholds on the auxiliary path in the finite reduction.
Whenever the normalized threshold is
below $x$, any amount above $y$ qualifies. Thus label $i$
qualifies before $t$ with probability at least
$b_t(x)\overline F_i(y)$. With $b=b_t(x)$,
\[
 S(t)\le\prod_i(1-b\overline F_i(y))
 \le 1-b+b\prod_i(1-\overline F_i(y))
 =1-b(1-e^{-\Lambda(y)}).
\]
For the middle inequality, add one factor at a time. If $Q$ is
the product of the preceding failure probabilities at level $y$
and $p$ is the new tail probability, then
$(1-b+bQ)(1-bp)=1-b+bQ(1-p)-b(1-b)p(1-Q)$.

For total eligible length $L$, integrating $b_t(x)$ over
eligible times gives $L^2/2$ by counting pairs $\xi<t$.
The optimal thresholds are at
least the explicit ones, so $L\le L_x$. The function
$l\mapsto l-(1-e^{-\Lambda(y)})l^2/2$ increases on $[0,1]$.
Replacing $L$ by $L_x$ and averaging over the clock gives
\[
 R(y)\le \bar L(x)-(1-e^{-\Lambda(y)})R_2(x).
\]
With $g_0=0.72\le c\le C$ by
Theorem~\ref{thm:windows}, substitute $e^{-\Lambda(y)}=qe^\delta$
to obtain the following bound on the integrand in \eqref{fix:change},
\begin{align*}
 Cq(e^\delta-1)-\delta R(y)
 &\ge g_0q(e^\delta-1)-\delta\big[\bar L-(1-q)R_2\big]
             -\delta q(e^\delta-1)R_2\\
 &\ge C_1(x)\delta+E_1(x)\delta^2 .
\end{align*}
Here
\begin{equation}\label{fix:C1}
 C_1(x)=g_0 q-\bar L(x)+(1-q)R_2(x),\qquad
 E_1(x)=g_0q/2-\frac{1-q}{\lambda}R_2(x).
\end{equation}
For the positive term, we used $e^\delta-1\ge\delta+\delta^2/2$.
For the last term, which is subtracted, the chord on $[0,\lambda]$ gives
$q(e^\delta-1)\le\delta(1-q)/\lambda$.

\subsection{Choosing how far to raise the marks}

The mass crossing a level may be arbitrarily small. If the
linear coefficient $C_1(x)$ in our lower estimate is negative,
the quadratic term cannot cover the deficit for all small
$\delta$. We therefore raise marks up to a zero $z_*$ of
this coefficient, where
\[
              \bar L(z_*)-(1-q)R_2(z_*)=g_0q .
\]

For each proposed cutoff $\alpha$ we can solve this equation
using the explicit thresholds, since the eligibility lengths
agree up to $z_*$. As $x$ increases, $L_x$ is nondecreasing
on each path, so $E_1$ is nonincreasing. The same holds for
$C_1$, since $l-(1-q)l^2/2$ increases on $[0,1]$. Hence
$C_1(x)\ge0$ for $x\le z_*$. In fact this suffices for the
quadratic term as well. We have $\bar L\ge2R_2$ since
$0\le L_x\le1$, so $(1+q)R_2\le g_0q$ and
\[
 E_1(x)\ge g_0q\left(\frac12-\frac{1-q}{\lambda(1+q)}\right)
 \ge0 .
\]
Indeed, after multiplication by $e^\lambda$, the inequality
$2(1-q)\le\lambda(1+q)$ says that $t+2-(2-t)e^t$ is nonnegative
at $t=\lambda$. This function vanishes at zero and has derivative
$1-(1-t)e^t\ge0$ for $t\ge0$.

\begin{lemma}[Reference parameters]\label{fix:params}
For $0.04\le\lambda\le 0.455$ and $0.5\le\alpha\le 0.64$, the
equation $C_1(z_*)=0$ has a positive root with
$\alpha\le r(z_*)<1$. At $\alpha=0.5$, we have
$u_\lambda(0.565)(1-\lambda z_*)>u_\lambda(0.5)$.
\end{lemma}

Appendix~\ref{sec:fixnum} proves the lemma. To choose a
consistent scale, recall that proposing $\alpha$ fixes
$G(\alpha)=d/u_\lambda(\alpha)$. Raising the marks to $Gz_*$
above $d$ must give back this same rate. We first show that
$z_*$ varies continuously with $\alpha$.
Parameterize the mark by $x=U_{\rm lin}(r)$, $\alpha\le r\le1$,
so the pending duration is exactly $r$. Inverting the spent
threshold in \eqref{fix:prices} gives
\[
 h(x)=\min\left\{1,r-\frac1\lambda
 \log\left(1-\frac{\lambda\alpha-1+e^{-\lambda\alpha}}{\lambda r}\right)
 \right\}.
\]
The numerator in the fraction lies strictly between zero and
$\lambda\alpha$. Thus $h(x)$ varies continuously with $\alpha$
at fixed $r$, and so does $C_1(x)$ by the moment formulas in
the proof of Lemma~\ref{fix:params}.

To compare two pending durations $r<t\le1$, first increase the
spent duration to $h(U_{\rm lin}(t))$. This can only decrease
$C_1$. With the spent duration now fixed, the same moment formulas
give the secant slope of $C_1$ in the pending duration as
\[
 -\frac{r+t}{2}+(1-q)\left(\frac{r^2+rt+t^2}{3}
                                    -\frac{\alpha^2}{2}\right)<0,
\]
since $2rt\le r^2+t^2$ and $r^2+t^2\le r+t$. Thus
$C_1(U_{\rm lin}(r))$ decreases strictly in $r$ and the root
duration is unique.

Choose a duration just above the root and below one. The sign
there is negative and stays negative for nearby cutoffs. Likewise
any duration strictly between $\alpha$ and the root keeps its
positive sign. If the root equals $\alpha$, the cutoff itself
provides the lower bound. Thus the root duration varies continuously
with $\alpha$, and so does the corresponding mark $z_*(\alpha)$.
We have $z_*\le1$ since $U_{\rm lin}(0)=0$ and $U_{\rm lin}'\le1$.

The rate after raising is $B(Gz_*)$, where
$B(t)=1+\int\max(y-d,t)\ell(dy)$. We have $B(0)=G_{\rm raw}$
and $B$ is nondecreasing and $\lambda$-Lipschitz.
At $\alpha=0.5$,
Lemma~\ref{fix:params} and $\alpha_{\rm raw}\ge0.565$ give
\[
 G(1-\lambda z_*)>d/u_\lambda(0.565)\ge G_{\rm raw},
 \qquad B(Gz_*)\le G_{\rm raw}+\lambda Gz_*<G .
\]
At $\alpha=0.64$, $G\le G_{\rm raw}\le B(Gz_*)$ since
$\alpha_{\rm raw}\le0.64$. The intermediate value theorem applied to
$B(Gz_*)-G$ gives a solution to \eqref{fix:G}.

To bound ordinary excesses in the original units, take
$H_0=H_{\rm cap}(\max\{0.72q,u/(1-\lambda z_*)\})$, with $H_{\rm cap}$ from
Section~\ref{fix:cutoff} and $u=u_\lambda(\alpha)$. We have
\begin{equation}\label{fix:scale}
 d\ge\max\left\{0.72q,\frac{u}{1-\lambda z_*}\right\},
 \qquad
 \frac1{1-\lambda z_*}\le G\le
 \max\left\{\frac1{1-\lambda z_*},1+\lambda H_0\right\}.
\end{equation}
Every raised excess is at least $Gz_*$. Thus \eqref{fix:G} gives
$G\ge1/(1-\lambda z_*)$, hence the lower bound on $d$. Since $H_{\rm cap}$
is decreasing, $H_*\le H_0$. Applying \eqref{fix:G} again with
raised excesses at most $\max(Gz_*,H_0)$ gives the upper bound on $G$.

\paragraph{Contribution of one label.}
In the finite reduction, let $X_i^\ell$ be the log draw from
label $i$. Then $\delta(x)=\sum_i k_i\PP(X_i^\ell\le x)$.
Discard the nonnegative quadratic term. In the linear term
each draw below $z_*$ contributes at every level between the
draw and $z_*$. Interchanging expectation and integration
therefore bounds \eqref{fix:change} below by
\[
             \sum_i k_i\E\int_{\min(X_i^\ell,z_*)}^{z_*} C_1(x)\,dx .
\]
In the units $G p_i k_i$ used for the loss, the extra allowance
at a mark $x<z_*$ is therefore $p_i^{-1}\int_x^{z_*} C_1(t)\,dt$.
At a mark above $z_*$ there is no allowance. There we still
need the decision at $d$ alone to cover the entire loss.

\subsection{The gain at the distinguished offer}

To compare with the loss at every mark, we strengthen the
gain estimate \eqref{fix:tangent}. In bounding $\Delta_i$ we
counted only the terms label $i$ would contribute on its own.
Its presence also increases the coefficients of the other
pending labels in $B$, and conversely these labels increase the
contribution of $i$. Here $\alpha\ge1/2$ allows us to retain
part of both increases.

For example, with just $i$ and $j$, restoring $i$ to the
pending set when $j$ is already present adds more than
$K_i(e_i+\alpha/2)$. The product
$(1+K_i z)(1+K_j z)$ contributes an extra
$\alpha K_iK_j/3$ to the running term. The two prize terms
together add a further $K_iK_j(e_i+e_j)/2$. We can keep
all such pair contributions because the omitted higher
products have nonnegative coefficients.

Let us see how much the other labels can contribute to the
bound for label $i$. We will use only their total log mass
$\lambda-k$, where $k=k_i$. For $j\ne i$ we have
$\sigma_j\ge k_j/\alpha$, since $K_j\ge k_j$ and
$1-\alpha\le\alpha$. Moreover, with
$\eta_0=\alpha(1-(\lambda-k)^2/12)$ and
$\omega=\eta_0(\lambda-k)$, \eqref{fix:tilt} gives
\[
 K_j z_j(\alpha)\ge\frac{\alpha K_j}{1+K_j/2}
 =2\alpha\tanh(k_j/2)\ge\eta_0 k_j .
\]
The last step uses $\tanh x\ge x-x^3/3$ for $x\ge0$, obtained by
integrating $1-\tanh^2 x\ge1-x^2$, and $k_j\le\lambda-k$.
For a fixed pending set $S$ excluding $i$, retain the constant
and linear terms $1+z\sum_{j\in S}K_j$ of $G_S(z)$ in the running
term and in the term for $i$. In each prize term for $j\in S$,
bound the product over $S\setminus\{j\}$ below by one. As in
the two-label calculation, restoring $i$ adds at least
\[
 K_i\left[e_i+\frac\alpha2+
   \sum_{j\in S}K_j\left(\frac{e_i+e_j}{2}+\frac\alpha3\right)\right]
\]
to $B(S,\alpha)$. By independence we can average over
$S=A_\alpha\setminus\{i\}$ regardless of whether $i$ is present.
Each $K_j$ in the sum then carries the weight $z_j(\alpha)$,
so $K_jz_j(\alpha)\ge\eta_0 k_j$ gives
\[
 \frac{\Delta_i}{K_i}\ge
 (1+\omega/2)e_i+\alpha(1/2+\omega/3)
 +(\eta_0/2)\sum_{j\ne i} k_j e_j .
\]
As in \eqref{fix:tangent}, first lower the coefficient of the
square to $\widetilde a_i$. This time use the tangent
$2w\Delta_i/K_i-w^2L_{\rm av}$ with the full denominator from
Lemma~\ref{fix:variance}. A large $e_j$ increases $\Delta_i$,
while a small one reduces $L_{\rm av}$. For $j\ne i$ the two
effects together contribute at least
\[
 k_j\big[w\eta_0 e_j+(w^2/\alpha)(H_0-e_j)\big]
 \ \ge\ k_j H_0\min(w\eta_0,w^2/\alpha).
\]
The bracket is affine in $e_j\in[0,H_0]$, so it suffices to take
the smaller endpoint value. Summing uses
$\sum_{j\ne i}k_j=\lambda-k$. In units of $G p_i k$, the resulting
lower bound is $\E \mathcal T_i(X)$, where
\begin{align}
 \mathcal T_i(x)=\widetilde a_i\bigg[&
 \{w(2+\omega)-w^2\sigma_i\}x \notag\\
 &+\frac{w\alpha(1+2\omega/3)-w^2(L_*-\sigma_i H_0)
 +H_0(\lambda-k)\min(w\eta_0,w^2/\alpha)}{G}\bigg].
 \label{fix:centralgain}
\end{align}
If the slope is nonnegative, $\E \mathcal T_i(X)\ge\E \mathcal T_i(X^\ell)$
since $\E X\ge\E X^\ell$. The decision at $d$ precedes observation
of a pending label's amount, so we need the same affine bound
for every mark on that label.

\begin{lemma}[Comparison for each mark]\label{fix:centralcheck}
Suppose the parameters lie in the range of Lemma~\ref{fix:params}
and satisfy \eqref{fix:scale}. For each $0<k\le\lambda$, one can
choose a single pair $w\ge0$, $0\le\widetilde a_i\le a_i^*$
in \eqref{fix:centralgain} so that the slope is nonnegative and,
for \emph{every} $0\le x\le1$,
\[
 \mathcal T_i(x)+\frac{1}{p_i}\int_{\min(x,z_*)}^{z_*} C_1(t)\,dt
           -\mathcal L_i(x)-J_{\rm pair}(x)\ge 10^{-6}.
\]
Use $H=1$ in \eqref{fix:J}. The original marks satisfy
$(y-d)/G\le H_*/G<1$ by Section~\ref{fix:cutoff} and $G\ge1$.
\end{lemma}

Appendix~\ref{sec:fixnum} chooses a single pair
$(w,\widetilde a_i)$ for all marks and all label rates in each
tested interval. The bound is uniform in the stream above $z_*$.

Apply the lemma at $X_i^\ell$, take expectations, multiply by
$G p_i k_i$ and sum over the finite reduction. The terms in
$\mathcal T_i$ are bounded above by the gain $\mathsf{Gain}$
from observing the pending set. In the integral, $1/p_i$ cancels
the factor $p_i$, leaving $G k_i$. Thus the integrals together
are bounded above by the net gain from raising marks, namely
$G$ times \eqref{fix:change}. The two subtracted terms for each
label bound its copying loss $\mathsf{Loss}_i$ from above by
Lemma~\ref{fix:logloss}.

The finite reduction has benchmark $P$.
Since Proposition~\ref{thm:restricted} gives $V_0\ge CP_0$ for
the raised stream, \eqref{fix:telesc} gives
\[
 V^{(m)}-CP\ge V_{\rm copy}+\mathsf{Gain}-CP
            \ge 10^{-6}G\sum_i p_i k_i .
\]
The sum runs over the ordinary labels of the finite reduction,
including the slots and any label for the omitted tail. Since
$G\ge1$, we may drop this factor and keep just the terms from any
fixed finite set of original labels. All these terms are present
for sufficiently large $m$. Taking the upper limit in $m$ and
using \eqref{fix:finitevalues} gives the same lower bound for
$V-CP$. Taking the supremum over finite sets proves
Theorem~\ref{thm:fixed} in the last range as well.

\section{Returning to finite games}\label{sec:finitegames}
\label{sec:conclude}

\subsection{The sharp ratio and the strict gap at a fixed horizon}\label{sec:assembly}

\begin{proof}[Proof of Theorem~\ref{thm:main}]
Start with any sequence of finite instances with ratios tending to
$c$. Theorem~\ref{thm:attain} now gives us a normalized game with
$V=cP$. Let $q$ be the probability that no ordinary
offer is positive. The percentile bound of Lemma~\ref{lem:rank} permits a
window rule with guarantee $0.72$. With this much known about $c$,
Lemma~\ref{lem:mass} supplies the extra mass at the distinguished
minimum needed for the stronger window rule. If $q\le0.52205$ we
would obtain $c\ge0.72263539>C$, which is impossible. Thus
Corollary~\ref{cap:remaining} and Lemma~\ref{lem:moment} place
the ordinary rate strictly between $0.04$ and $0.65$.

In this range Lemma~\ref{lem:ranbase} makes $D$ constant.
The comparison with a stream in Theorem~\ref{thm:fixed} therefore
gives
\[
       CP\ge cP=V\ge CP+10^{-6}\sum_{i\ {\rm ordinary}}
                      p_i[-\log(1-p_i)] .
\]
The expected number of positive offers is finite, so
$\sum_i p_i<\infty$. Outside a finite set $p_i<1/2$, hence
$-\log(1-p_i)\le\log 2\le1$ and the displayed sum converges.
Every term is at least $p_i^2$. Hence $c=C$ and every ordinary
label has success probability zero. All positive rivals come
from the stream, which therefore has positive rate $\lambda$.

A bounded number of offers cannot produce a stream of positive
rate in the limit. Indeed, if the infimum at some fixed horizon
were $c$, we could have started with a sequence at that horizon.
The last assertion of Theorem~\ref{thm:attain} would then have
given a game with no stream, a contradiction.
\end{proof}

\subsection{Approaching equality with IID draws}

To obtain finite examples, replace the running reward by a rare prize and then
approximate the combined stream by $m$ independent draws. A
larger prize $H_m$ improves the first approximation but makes a
discrepancy in the second more costly. The choice $H_m=m^{1/4}$
balances the two error bounds, of orders $1/H_m$ and $H_m/\sqrt m$.

\begin{corollary}[A limiting game and its finite approximations]\label{cor:finiteapprox}
There exist $d>0$ and a finite measure $\nu$ on bounded positive
amounts, with total mass $\lambda\in(0.04,0.65)$, such that the
game with a constant offer of $d$, a stream of intensity $dt\,\nu(dx)$
and a running reward at rate $J=1$ attains the ratio $c$.
Fix any pair $(d,\nu)$ satisfying these conditions, including
$0.04<\nu((0,\infty))<0.65$. For each integer $m\ge1$, put
$H_m=m^{1/4}$. Give each of $m$ ordinary labels an independent
draw of the maximum of a Poisson sample with intensity measure
\[
             \frac1m\left(\nu+\frac1{H_m}\delta_{H_m}\right),
\]
with value zero for an empty sample. Here $\delta_{H_m}$ is a
unit point mass at $H_m$. Give all $m$ draws and the constant
offer of $d$ independent uniform clocks. With no running reward,
the ratios of these finite games tend to $c$.
\end{corollary}
\begin{proof}
In the normalized extremal game, every ordinary label pays zero
almost surely. Removing these labels preserves $P$ and cannot
increase $V$, since the player could ignore them. The remaining
game is a restricted stream game, so Proposition~\ref{thm:restricted}
gives the reverse bound $V\ge CP=cP$. This supplies the required
pair, with the entire ordinary rate coming from the stream.

For the approximation, fix \emph{any} pair as in the
statement. It is useful to keep the two comparisons separate.
Take $m$ large enough that the prize $H_m$ exceeds a fixed
bound $B$ on all regular amounts, including $d$. Replacing
the running reward by a stream of these prizes at rate
$1/H_m$ leaves the player with at most $V$ and the prophet
with at least $e^{-1/H_m}P$ by \eqref{eq:jackpot}
and \eqref{eq:prizebounds}.

The second replacement, of the combined stream by $m$
independent draws, preserves this new benchmark exactly.
Indeed, the maximum of the $m$ maxima is the maximum over
the superposition, whose rate is $\lambda+1/H_m$. It is
now the player's information that changes. In applying
Lemma~\ref{lem:slots} we must use $H_m$ as the bound on
all amounts. The possible increase in value is at most
\[
 E_m=H_m\left(\frac{\pi(\lambda+1/H_m)}{2\sqrt m}
                  +\frac{(\lambda+1/H_m)^2}{2m}\right).
\]
Since these are finite games, the definition of $c$ and
\eqref{eq:prizebounds} give
\[
 c\le\frac{V_{m+1}}{P_{m+1}}
   \le\frac{V+E_m}{e^{-1/H_m}P}\longrightarrow\frac VP=c ,
\]
where $E_m=O(m^{-1/4})$ and $P>0$. Thus one constant and IID
draws approximate the worst game, including its reward for waiting.
\end{proof}

Conversely, every sequence of finite games with ratios tending
to $c$ must have horizons tending to infinity. Otherwise one
horizon would recur infinitely often, contrary to the strict
gap in Theorem~\ref{thm:main}.

\subsection{The value of the sharp constant}\label{sec:value}

It remains to take the infimum over the number of IID draws,
their common law and the constant. Part~\ref{part:ratio}
evaluates this infimum by comparing the draws with a Poisson
stream. The upper bound comes from a stream with a rare large
prize and a continuous range of intermediate rewards. The lower
bound comes from a rule that uses only arrival times and ranks
once the rate of offers above the constant is fixed.

Combining Theorems~\ref{thm:main} and~\ref{thm:ratio} gives
\[
 \begin{aligned}
 c&\ge\certlow,\\
 c&<\certhigh.
 \end{aligned}
\]
Both endpoints round to $\certrounded$ at 28 decimal places.

At a fixed number $n$ of IID draws, the sharp ratio $c_n$ is
algebraic. Theorems~\ref{thm:main} and~\ref{thm:finite} give
$0<c_n-c\le 1.41/(n+1)$ for $n\ge2$.

\clearpage
\markboth{Notation}{}
\phantomsection\label{notation}\pdfbookmark[1]{Notation}{notation}
\noindent{\Large\bfseries Notation}\hfill
\begingroup\small
\hyperref[win:solve]{Scores and windows in Section~\ref*{win:solve} on page~\pageref*{win:solve}}\par\smallskip
\begingroup\renewcommand{\arraystretch}{1.07}
\noindent\begin{tabular}{@{}p{5.5em}@{\hspace{.6em}}l@{}}
$c,\ C$ & Sharp ratios for all finite games and for one constant plus IID draws\\
$\tau,\ Y$ & Stopping time and amount taken, with $(\tau,Y)=(1,0)$ on expiry\\
$J,\ M$ & Running reward per unit time and largest regular amount\\
$V,\ P$ & Online value $\sup\E(Y+J\tau)$ and prophet's benchmark $J+\E M$
\end{tabular}\par
\smallskip
\noindent With $n$ labels, no stream and $J=0$, we have $(V,P)=(V_n,P_n)$.
In the \hyperref[thm:attain]{normalized extremal game}, $J=1$, $D$ is the distinguished amount and $O$ is the largest ordinary amount (zero if none is positive).\par
\smallskip
\noindent\begin{tabular}{@{}p{5.5em}@{\hspace{.6em}}l@{}}
$d,\ p$ & Minimum of $D$ and its probability $\PP(D=d)$\\
$a$ & Infimum of the positive points of the ordinary supports\\
$q,\ \lambda$ & Probability $\PP(O=0)$ and its negative logarithm\\
$p_i,\ k_i$ & Probability $\PP(X_i>0)$ for ordinary label $i$ and $-\log(1-p_i)$\\
$H_i(t)$ & Indicator that the player reaches a trial at $i$ at time $t$\\
$W_i(t)$ & Continuation value after rejecting that trial\\
$M_{-i}$ & Maximum of the other offers, with $M_{-0}=M$ for a stream trial\\
$A_i(x),\ R_i(x)$ & Expected gain and selection probability for a trial at $x$ in \eqref{at:A}--\eqref{at:R}\\
$G_i(x)$ & Difference of gains $A_i(x)-c\,\E(x-M_{-i})_+$ in \eqref{at:G}
\end{tabular}
\endgroup
\par\smallskip
\noindent In the normalized extremal game, at every positive support point $x$
of source $i$, \hyperref[lem:cal]{calibration} gives
$R_i(x)=c\,\PP(M_{-i}<x)$. This holds even when the source has no atom at $x$.
The mean gain on acceptance equals the mean winning margin
when $G_i(x)=0$ and the chance of winning is positive.
See the discussion following Lemma~\ref{lem:cal}.

\par\medskip
\noindent\textbf{One constant and IID draws}\quad
\hyperref[sec:recursions]{Appendices~\ref*{sec:recursions}--\ref*{sec:finiten}}\par\smallskip
\begingroup\renewcommand{\arraystretch}{1.07}
\noindent\begin{tabular}{@{}p{5.5em}@{\hspace{.6em}}l@{}}
$U_n,\ P_{n+1}$ & Player's and prophet's values with $n$ draws and the constant $d$\\
$c_n$ & Infimum of $U_n/P_{n+1}$ for $P_{n+1}>0$, with $C=\inf_{n\ge1}c_n$\\
$\Upois,\ \Ppois$ & Corresponding values for Poisson arrivals, with ratio at least $\Cpois=C$\\
$\lambda_0,\lambda$ & Rate of all ordinary arrivals and rate of those above $d$\\
$v,\ x(v)$ & Rank in units of expected arrivals and the corresponding reward\\
$U(s), V(s)$ & Values with time $s$ left, with the constant pending and after rejection\\
$W(s)$ & $sU(s)$ in the two-state Bellman equations \eqref{eq:poissonbellman}\\
$H,\ 1/H$ & Size and arrival rate of the jackpot in Appendix~\ref{sec:upper}\\
$Q,\ \lambda_{\rm int}$ & Quantile function and rate of the intermediate rewards\\
$\ell(v),\beta$ & Density of the selected ordinary rank and probability of taking $d$\\
$g,\ p_{\rm miss}$ & Target ratio and probability of accepting nothing in Appendix~\ref{sec:lower}\\
$\Delta$ & Excess $1-p_{\rm miss}-g$ in Lemma~\ref{lem:rank-mass}\\
$\mathcal H(\lambda)$ & Scaled excess $\lambda\Delta$ on the middle interval in \eqref{eq:short-residual}
\end{tabular}\endgroup
\endgroup

\clearpage
\appendix
\markboth{Numerical estimates for Part I}{}
\pdfbookmark[1]{Numerical estimates for Part I}{appendices}
\thispagestyle{opening}
\noindent{\LARGE\bfseries Numerical estimates for Part I}\par\medskip
\phantomsection\label{app:guide}
\noindent The following table lists the estimates used in the proof
and the arguments that depend on them.

\begin{center}
\small
\renewcommand{\arraystretch}{1.2}
\begin{tabular}{@{}c >{\raggedright\arraybackslash}p{.50\linewidth} >{\raggedright\arraybackslash}p{.35\linewidth}@{}}
\toprule
App. & Estimate & Use in the proof\\
\midrule
\ref{app:witness} & A finite example with ratio below $0.72263539$
 & Proposition~\ref{thm:restricted}\\
\ref{win:num} & Bounds on the two window recursions
 & Lemma~\ref{win:finite}\\
\ref{cap:num} & Mass at the distinguished minimum for
$0.25\le q\le0.52205$ & Lemma~\ref{lem:mass}\\
\ref{ran:num} & Incompatibility of the price bounds for two
distinguished amounts & Lemma~\ref{ran:finite}\\
\ref{sec:fixnum} & Cutoffs, parameters and the two comparisons
for a fixed distinguished offer & Lemmas~\ref{fix:cutnum},
\ref{fix:directcheck}, \ref{fix:params} and~\ref{fix:centralcheck}\\
\bottomrule
\end{tabular}
\end{center}

A test on a box covers the entire box. If it is inconclusive,
we subdivide, including the common boundary in both children.
The Lean proofs use exact arithmetic. Paths to proofs, including
generated proofs, are relative to \texttt{lean/ProphetSecretary/Proofs/}.
Paths to generators are relative to \texttt{lean/}.

\section{One finite example below the comparison threshold}\label{app:witness}

The stronger window guarantee can rule out a range of games
only if it exceeds $C$. Here we check the strict inequality
$C<0.72263539$ independently of the sharper numerical bounds
in Part~\ref{part:ratio}. A finite example suffices.

Take a constant $d=0.822$ and $n=10^8$ IID draws. Each draw pays
$H=H_{\rm prize}=10^{10}$ with probability $1/(nH)$. There are
$m=1000$ intermediate prizes, each with probability
$p_{\rm mid}=0.407/(nm)$ and amount
\[
 y_j=1.2236+0.1924 t_j+0.0247 t_j^2,\qquad
 t_j=\frac{2j-1}{2m},\quad 1\le j\le m .
\]
Thus $d<y_1<\cdots<y_m<1.5$. All other outcomes pay zero.
The rare large prize supplies almost one unit of expected reward
to the prophet, but contributes at most $1/n$ per remaining
draw to the player.

\paragraph{The player.}
If rejecting an offer leaves continuation value $x\ge0$, the
large prize contributes an expected gain of
$(H-x)_+/(nH)\le1/n$. Including the intermediate prizes, the value of one
draw followed by this continuation is at most
\[
 T_{\rm up}(x)=x+\frac1n+p_{\rm mid}\sum_{j=1}^m(y_j-x)_+ .
\]
Writing $(y_j-x)_+=\max(y_j,x)-x$ leaves a term
$(1-mp_{\rm mid})x$ with positive coefficient and a sum of
nondecreasing terms. Thus an upper bound on the continuation
value gives an upper bound one step earlier. With $i$ draws
left write $v_i$ for the bound
after the constant has passed and $u_i$ for the bound while it
is still to come. Thus $v_0=0$ and $u_0=d$.

While the constant is pending it comes next with probability
$1/(i+1)$, and rejection leaves all $i$ draws, with bound $v_i$.
Otherwise an IID draw comes next, and rejection leaves $i-1$
draws and the constant, with bound $u_{i-1}$.

We round up the update for an ordinary draw and then the average
over the two possible types of arrival.
Put $h=10^{-18}$, write $\lceil x\rceil_h$ for rounding up to
a multiple of $h$, and set $T_h(x)=\lceil T_{\rm up}(x)\rceil_h$.
Thus for $i\ge1$ we can take
\[
 v_i=T_h(v_{i-1}),\qquad
 u_i=\left\lceil\frac{iT_h(u_{i-1})+\max(d,v_i)}{i+1}\right\rceil_h .
\]
In particular, $u_n$ bounds the initial online value.

\paragraph{The prophet.}
Set $y_0=d$. If the maximum reaches $y_j$, credit the prophet
with the increment $y_j-y_{j-1}$ in addition to the base amount
$d$ and all earlier increments. The chance of reaching $y_j$ is
at least $1-(1-(m+1-j)p_{\rm mid})^n$, since it suffices for one
of the draws to pay an intermediate prize at or above $y_j$.

If any draw pays $H$, we can also credit $H-1.5$, since $y_m<1.5$.
For $p=1/(nH)$, induction on $k$ gives
$(1-p)^k\le 1-kp+k^2p^2/2$. Thus the chance of at least one large
prize is at least $1/H-1/(2H^2)$.
Since $(H-1.5)(1/H-1/(2H^2))\ge1-2/H$, the prophet's expected
reward is bounded below by
\[
 P_-=d+1-2/H+
 \sum_{j=1}^m(y_j-y_{j-1})\left[1-(1-(m+1-j)p_{\rm mid})^n\right].
\]

\paragraph{Bounding many steps at once.}
A direct computation would require $10^8$ rounded updates. For
most of them even the set of prizes worth taking stays the same.
Between successive changes of that set, $T_{\rm up}$ is affine.
There is still a variable coefficient in the recursion for $u_k$,
but it disappears if we sum over the $k+1$ possible positions of
$d$ instead of averaging. Indeed,
\[
 (k+2)u_{k+1}\le (k+1)T_{\rm up}(u_k)+\max(d,v_{k+1})
                    +(k+1)h+(k+2)h .
\]
If $T_{\rm up}(x)=ax+b$, its contribution here is just
$a[(k+1)u_k]+(k+1)b$.

There is no need to store an upper bound for every $k$.
A pair of cubics suffices for a whole block of consecutive
steps. In a block beginning at $k_0$, the proposed bounds
at $k=k_0+t$ are
\[
               v_k\le A(t),\qquad (k+1)u_k\le B(t).
\]
For $0\le t\le\ell-1$, where $\ell$ is the block length, we
locate $A(t)$ and $B(t)/(k+1)$ in affine pieces $a_r x+b_r$
and $a_q x+b_q$ of $T_{\rm up}$. It suffices to check that
\[
 \begin{aligned}
 A(t+1)&\ge a_r A(t)+b_r+h,\\
 B(t+1)&\ge a_q B(t)+(k+1)(b_q+h)+\max(d,A(t+1))+(k+2)h .
 \end{aligned}
\]
The point is that only the \emph{bounds} have to lie in
the prescribed affine pieces. The actual values may lie
elsewhere, since by monotonicity we can replace them by
their upper bounds before applying the update. The first
block starts at $(0,d)$, and the end of each block supplies
the starting values of the next.

Check the second line separately for each argument of the maximum.
Together with the four inequalities locating the two affine pieces,
this gives seven polynomial inequalities of degree at most three
after clearing denominators. For $p(t)=a+bt+ct^2+et^3$ and
$L=\ell-1$, we check
\[
        a\ge0,\quad 3a+bL\ge0,\quad 3a+2bL+cL^2\ge0,\quad p(L)\ge0 .
\]
The four left sides are the coefficients of $p(Lx)$ in the basis
$(1-x)^3,x(1-x)^2,x^2(1-x),x^3$, all nonnegative on $[0,1]$.
For $L=0$ only the constant term matters. The $1{,}451$ blocks in
\texttt{Witness/Certificate.lean} cover all $10^8$ steps. Their
cubic coefficients are given in units of $h^2$, so the seven tests
and the checks at the joins use only integers after clearing denominators.

\paragraph{Final comparison.}
We compute the prophet's lower bound on the same grid.
For each power in $P_-$ we start at one and read the binary digits
of $n$ from most significant to least significant. At each digit
we square the current value and, if the digit is one, multiply by
$1-(m+1-j)p_{\rm mid}$. We round up after every multiplication,
including each squaring.
Since the power is subtracted from one, rounding it up gives a
lower bound on the tail probability. Rounding each summand down
and combining with the cubic bounds for the player gives
\[
 u_n\le 1.440685047=:U_{\rm num},\qquad
 P_-\ge 1.993654161502539073=:P_{\rm num} .
\]
For the comparison, multiply by $10^{26}$ to obtain the integer difference
\[
 72263539\cdot1993654161502539073
 -10^8\cdot1440685047000000000
 =552251030900759347 .
\]
Thus $0.72263539 P_{\rm num}-U_{\rm num}=5.52251030900759347\cdot10^{-9}>0$ and
$C\le U_{\rm num}/P_{\rm num}<0.72263539$.

\section{Verification of the window inequalities}\label{win:num}

In the window construction a profile $F$ assigns a duration
to each interval of common scores by integration. The required
total time is $T=\int_0^1 F$. Suppose $T>1$. Recall the difficulty
in proving that \eqref{win:sum} gives a smaller upper bound.
Besides the terms common to the game there is a residual for
each label. We can afford a fixed allowance for $D$, which
occurs just once. An allowance of any positive size for each
ordinary label would be useless, since their number is unbounded.

The rank identity \eqref{win:rankid} lets us redistribute these
terms. Replacing $H$ by $Z=H+\ell$ subtracts $J_i(\ell)$ from
each residual, with a known total to add back,
$\int_0^1(-\log r)\ell(r)\,dr$. We choose $\ell$ piecewise linear
so that $Z$ is nondecreasing, every ordinary residual is
nonpositive and the four remaining terms sum to less than one.

The calculation has to accommodate two unknowns, the common
profile and the law on a single label. A test fixes an interval
of $q$ and bounds $L\le F\le U$ by two polygons. Within these
bounds the same adjustment $\ell$ works for all profiles in
the test. The recursion following Lemma~\ref{win:grid} then allows
all admissible choices on the label. The $196$ tests require
$150$ pairs of polygons.

In each row of the table, the intervals for $q$ start at $q_*$
and run consecutively to the listed right endpoints. We use the
same cutoff $q_*$ for the constant part of the distinguished tail
throughout the row. When $q_*>0$, we verify the bound
$-\log q\le\lambda_*$ by checking $e^{-\lambda_*}\le q_0$ at the
left endpoint $q_0$ of each test.
\begin{center}
\begin{tabular}{@{}rrlrr@{}}
\toprule
$g$ & $q_*$ & Right endpoints & $\lambda_*$ & Tests\\
\midrule
$0.72$ & $0$   & $0.130,0.250,0.355,0.400$ & --- & 4\\
 & $0.400$ & $0.450$ & $0.917$ & 1\\
 & $0.450$ & $0.500,0.550$ & $0.799$ & 2\\
 & $0.550$ & $0.600$ & $0.598$ & 1\\
 & $0.600$ & $0.650$ & $0.511$ & 1\\
 & $0.650$ & $0.700,0.750$ & $0.431$ & 2\\
 & $0.750$ & $0.800,0.850,0.900,1$ & $0.288$ & 4\\
\midrule
$0.72263539$ & $0$ & $0.130,0.250,0.355,0.400$ & --- & 38\\
 & $0.400$ & $0.425,0.450$ & $0.917$ & 16\\
 & $0.450$ & $0.47237$ & $0.799$ & 13\\
 & $0.47225$ & $0.510$ & $0.751$ & 35\\
 & $0.510$ & $0.52205$ & $0.674$ & 79\\
\bottomrule
\end{tabular}
\end{center}
The outer intervals include zero and one, and the ranges
$[0.450,0.47237]$ and $[0.47225,0.510]$ deliberately overlap.
The subdivision can depend on the profile. In the first row for
the larger $g$, seven of the eight regions of profiles use the
four intervals shown. In the remaining region we divide each of
the last two intervals into quarters at
\[
 0.27625,\ 0.30250,\ 0.32875
 \quad\text{and}\quad 0.36625,\ 0.37750,\ 0.38875 .
\]
Hence this row needs $7\cdot4+(2+2\cdot4)=38$ tests.

\paragraph{Arithmetic.}
We check the proposed bounds by rational comparisons, independently
of the accuracy of the search that produced them. We round lower
bounds down and upper bounds up, including for negative quantities.
The ordinates of the initial polygons are multiples of $10^{-8}$
and those of $L,U$ are multiples of $10^{-9}$.

For the exponential on $[-1,1]$ we use the Taylor polynomial of
degree $36$. For logarithms we reduce the argument to $x\in[3/5,1]$
by taking reciprocals and multiplying by powers of $3/5$, keeping
track of the sign and the multiples of $\log(3/5)$. This ensures
$|w|\le1/4$ in the expansion
\[
  \log x=2\sum_{j=0}^{33}\frac{w^{2j+1}}{2j+1}+\text{remainder},
  \qquad w=\frac{x-1}{x+1}.
\]
We enclose the reduced arguments in intervals with endpoints
on the $10^{-40}$ grid, evaluate the polynomials exactly at those
endpoints and round outwards on the same grid. One extra unit on
each side covers the remainders. For the exponential this follows
from $3/37!<10^{-40}$. For the logarithm, expanding
$\log(1+w)-\log(1-w)$ through degree $67$ cancels the even powers.
The sum of the two absolute tail bounds is at most
$2(1/4)^{68}/(1-1/4)<10^{-40}$.

\subsection{The initial upper polygon}\label{win:initial}

The first polygon is common to all the tests for a given
guarantee $g$. Lemma~\ref{win:order} lets us improve it even
before imposing any of the restrictions on $q$ in the table.
We divide the common score interval $[0,1]$ into $100$ equal cells,
round the upper bound in \eqref{win:profile} up at each node and
improve it in six rounds. In each round $U$ interpolates the
current ordinates linearly, so $F\le U$ by convexity. Capping the
ordinates at $2.4$ before interpolation gives the nonincreasing
$U_c$ used in $E_y$. Trapezoids integrate both polygons exactly,
even on partial cells. We use the exact value of
$\epsilon=\int_0^1 U-1$ and lower bounds on $b_y$ and $E_y$.

At each interior score node $y$ we use two numbers.
The first, $b>0$, bounds $b_y$ below. The second, $M$,
bounds the \emph{mean} of $E_y$ below. For the latter
the midpoint rule has the right sign by convexity, so if
$e_j$ are nonnegative lower bounds on $E_y$ at the midpoints
of $25$ equal subintervals of $[0,y]$, we can take
\[
 0<M\le\min\left\{by,\frac1{25}\sum_{j=1}^{25}e_j\right\},
\qquad c_y=by-M .
\]
The additional restriction $M\le by$ ensures $c_y\ge0$.

\paragraph{A bound that telescopes.}
In Lemma~\ref{win:order} a step of size $z$ reduces the remaining
mass from $r$ to $r-z$ and contributes $v=z\delta$ to the upper
bound on $\Delta(y)$. We seek a nonnegative, nondecreasing $P$ with
\[
                  v\le P(r)-P(r-z).
\]
The sum then telescopes to give $\Delta(y)\le P(1)$, no
matter how many labels there are.

Two simple cases suggest the form of $P$. First, by
\eqref{win:edge} we can have $\delta>0$ only for $r>y$,
so we set $P=0$ below $y$. Second, as $z$ tends to zero
with $r>y$ fixed, the bound on $\delta$ tends to $1-y/r$,
whereas the difference quotient of $P$ tends to its left
derivative. We take $1-y/r$ as the derivative above a
point $k$ and match a quadratic to it below. Thus, with
$y<k\le1$ and $p=1-y/k$, we take
\[
 P(r)=\begin{cases}
 h+p(r-k)+a(r-k)^2/2,& y\le r\le k,\\
 h+r-k-y\log(r/k),& k\le r\le1 .
 \end{cases}
\]
We check $P(y)\ge0$ and $0\le a\le y/k^2$. The two pieces agree
in value and slope at $k$, and $P$ is convex on $[y,1]$ with
$0\le P'\le1$. It remains to check steps with $\delta>0$.

\paragraph{Steps with $r-z\ge y$.}
In \eqref{win:edge} we can decrease the exponent $b_y v$ to
$bv$. Jensen's inequality for the reciprocal and the lower
bound $M$ on the mean of $E_y$ then give
\[
 r\ge e^{bv}\left(Mz+\frac{y}{1-\delta}\right)
   \ge Mz+(1+bv)\frac{y}{1-\delta},
\qquad \delta\le\frac{r-y-Mz}{r+c_y z}.
\]
We need the last fraction to lie below the secant slope of $P$
on $[r-z,r]$. For $r\le k$ this slope is $p+a(r-k-z/2)$,
affine in $z$, whereas the fraction is convex in $z$. At $z=0$
the limiting slope is at least the tangent to $1-y/r$ at $k$
since $a\le y/k^2$ and $r\le k$. Concavity puts $1-y/r$ below
that tangent. At the other endpoint $z=r-y$ we check
\[
[p+a((r+y)/2-k)] [r+c_y(r-y)]-(1-M)(r-y)\ge0
\]
at $y,k$ and at any interior minimum of this quadratic in $r$.

For $r>k$, put $d=\max\{a,y/(rk)\}$. On $[y,r]$ we have
$P'(t)\ge1-y/r-d(r-t)$, by the formula for $P'$ above $k$ and
the slope $a$ of $P'$ below it. The secant slope is therefore at
least $1-y/r-dz/2$. Subtracting the fraction above from $1-y/r$
gives $yz(br-c_y)/(r(r+c_y z))$. Since $z\le r-y$, it suffices to check
\[
2y(br-c_y)\ge r[r+c_y(r-y)]d .
\]
For $d=a$ and $d=y/(rk)$, the left side minus the right is concave
in $r$. It suffices to check the endpoints $r=k$ and $r=1$.

\paragraph{Steps with $r-z<y$.}
Here $P(r-z)=0$, so we must rule out $v>P(r)$. Suppose this
strict inequality holds and put $Q(r)=r e^{-bP(r)}$ and $x=z/Q(r)$.
Then $Q(r)\ge r e^{-b_y v}$. Enlarging the denominators in
\eqref{win:edge} accordingly and multiplying by $z$ gives
\[
 P(r)+J(x)<xQ(r),\qquad
 J(x)=\int_0^y\frac{x}{1-xE_y(t)}\,dt,\qquad
 0\le x\le e^{bP(r)} .
\]
The upper bound on $x$ uses $z\le r$. Convexity in $t$ of the
integrand follows from that of $E_y$, so the midpoint rule gives
$J(x)\ge(y/25)\sum_j x/(1-xe_j)$. This sum is convex in $x$.
Its tangents $\alpha x-d$ therefore bound $J$ from below whenever
the contact point is nonnegative and all midpoint denominators
there are positive.

We partition $[y,1]$ into intervals and prove $P(r)+J(x)\ge xQ(r)$
on each by one of three comparisons.
\begin{itemize}
\item If $Q\le y$, use $J(x)\ge yx$.
\item If $\alpha\le Q$, then $\alpha x-d-xQ$ is smallest at
$x=e^{bP(r)}$, where $xQ=r$. We check $P(r)+\alpha e^{bP(r)}-d-r\ge0$.
\item For two lines with slopes bracketing $Q$, let $x_0\ge0$ be
the abscissa of their intersection. The maximum of the lines minus $xQ$
is minimized at $x_0$. We check $P(r)+\alpha x_0-d-x_0Q(r)\ge0$
using the first line. If its intercept is zero, we may omit the
check $\alpha\le Q$, since for $Q<\alpha$ the first line alone
gives $J(x)\ge\alpha x\ge xQ$.
\end{itemize}
Since $Q'=e^{-bP}(1-brP')$ and $0\le brP'\le1$, both factors are
nonnegative and nonincreasing. Thus $Q$ is nondecreasing and
concave. We need only the interval endpoints to compare $Q$ with
the slopes. For the other comparisons, tangents at a specified
point of the interval bound $P$ and $e^{bP}$ from below and $Q$
from above. It suffices to check the resulting affine lower bound
at the two ends.

\paragraph{Updating the polygon.}
At each interior node a verified bound $P(1)\le D\le1$ gives
$F(y)\le g/(1-gD)$ by \eqref{win:profile}. We round up, using
the same old polygon for all nodes. We then pass from left to right,
taking the minimum of the estimate, the old ordinate and the new
ordinate immediately to the left. The last is an upper bound since
$F$ is nonincreasing. The endpoints stay fixed.

For example, the sums of the trapezoids after the sixth
update, in units of $1/(200\cdot10^8)$, are $20405957788$
and $20564515661$ in order of increasing $g$. These are the
areas $1.0202978894$ and $1.02822578305$ used for comparison
in Section~\ref{win:ordersec}. Here the first and last ordinates
enter once and each interior ordinate twice (see
\path{tools/window_initial.py} with six rounds).

\subsection{Covering the possible profiles}\label{win:regions}

An upper bound valid for every profile still permits very
different shapes. If the profile lies low at one node, it
has less room to rise at nearby nodes by convexity. Conversely,
it cannot stay low for long if its integral exceeds one. We
can use both restrictions by splitting according to the height
at a few nodes.

The three trees in \path{Windows/StripSaved.lean} cover $[0,1]$ at
$g=0.72$ and $[0,0.25]$, $[0.25,0.52205]$ at $g=0.72263539$.
At $q=0.25$ we use the third tree for the larger target. Each
branch splits a closed interval of $q$ values at a specified point
or compares $F(i/100)$ with a specified height. In the latter case
the children impose opposite weak inequalities, so together they
cover all profiles at the parent. At each leaf we check that the
test contains the current interval, uses the required $g,\beta$
and records exactly the comparisons on its path. Coverage follows
by induction up the tree.

Combining the coarse upper polygon with the bounds on the path,
take any two upper ordinates $u,v$. By concavity, $1/F$ lies
above the chord from $1/u$ to $1/v$. Thus at relative position
$t$ we can bound $F$ from above by
\[
                C_{u,v}(t)=\frac{uv}{(1-t)v+tu}.
\]
We verify each improvement of a coarse upper ordinate using one
such pair. We then join the improved ordinates by straight segments
and round up at the fine nodes $x_i=i/m$, $m=4000$, to obtain $U$.
Convexity of $F$ justifies both linear interpolations.

\paragraph{An extra lower bound near zero.}
Since $F(y)=g/S(s(y))$, we can bound $F$ from below by limiting
how fast $S$ grows from $1-g$. For $q_*>0$, independence gives
$q=\prod_{i\ne D}(1-p_i)$ and hence
$\sum_{i\ne D}p_i\le-\log q\le\lambda_*$.
At almost every $s$, $B_i'(s)=\PP(d_i(Q_i)>s)$. An ordinary
failure has score zero, so $B_i'\le p_i$ for ordinary $i$.
Including $B_D'\le1$ gives $\sum_i B_i'\le1+\lambda_*$.
In $S'/S$ we split $B_i'/B_i$ as $B_i'+B_i'(1/B_i-1)$.
The product $1/S=\prod_i 1/B_i$ is at least
$1+\sum_i(1/B_i-1)$ since all higher terms are nonnegative.
Together with $0\le B_i'\le1$ this gives
\[
 S'=S\sum_i B_i'/B_i
 \le S\left(1+\lambda_*+\sum_i(1/B_i-1)\right)\le 1+\lambda_* S .
\]
Put $S_*(y)=S(s(y))$. For $x,y$ consecutive fine nodes,
$\int_{s(x)}^{s(y)}S=g/m$ by definition of the common score.
Since $S$ is nondecreasing, $1\le S(s)/S_*(x)$ on this interval.
Integrating the bound for $S'$ therefore gives
\[
 S_*(y)-S_*(x)\le \frac g m\left(\lambda_*+\frac1{S_*(x)}\right).
\]
Starting from $S_*(0)=1-g$, we iterate
\[
 S_*\longmapsto\min\left(1,S_*+\frac g m(\lambda_*+1/S_*)\right)
\]
with upward rounding. Since $g/(m(1-g)^2)<1$, the map is
nondecreasing for $S_*\ge1-g$. An upper bound at one fine node
therefore gives an upper bound at the next, hence a lower bound on
$F=g/S_*$ there.

\paragraph{Lower polygon.}
The chord argument for the upper polygon gives the wrong
inequality here. Since $F$ is nonincreasing, we can instead
compare \emph{both} endpoint values of $L$ on a fine cell with
$F$ at its right endpoint.

Work from right to left, starting at $L(1)=F(1)=g$. For a
proposed ordinate $L(x_{i-1})=v$ we need $v\le F(x_i)$.
If this does not follow from $L(x_i)$, a coarse comparison or
the survival bound, suppose $F(x_i)\le v$. This may contradict
a lower bound at $x_i$ itself, or a reciprocal chord from $v$
to a coarse upper ordinate may violate a lower bound at an
intervening node.

In the remaining cases we show that $F(x_i)\le v$ would force
$T\le1$. We choose coarse nodes on either side of $x_i$ and join
their upper ordinates to $v$ by two reciprocal chords. Outside
this interval we use reciprocal chords between successive coarse
upper ordinates. Each contributes its interval length times a
mean bounded by
\[
  \int_0^1 C_{u,v}(t)\,dt
   \le \frac{2uv}{u+v}
   \left(\sum_{j=0}^4\frac{z^j}{2j+1}+\frac{z^5}{11(1-z)}\right),
 \qquad z=\left(\frac{u-v}{u+v}\right)^2 .
\]
Indeed, averaging the values at $t$ and $1-t$ leaves the factor
$1/(1-z(2t-1)^2)$ after extracting $2uv/(u+v)$. We integrate
the first five terms of its geometric series and bound the
remaining denominator below by $1-z$. The sum of the resulting
upper bounds on the areas is at most one in each such test,
contradicting $T>1$.

Now both endpoint values of $L$ on each fine cell are at most
the minimum of $F$ there, namely its value at the right endpoint.
This proves $L\le F$ throughout the cell. We also check
$g\le L\le U$ and that both polygons are nonincreasing.

\subsection{Choosing the weights and computing the base term}

A weight calculated from the full product $LU$ cannot in
general be used unchanged. To reserve the fraction $\chi$
of the area between $U$ and $F$ we must have
$W\le(1-\chi)LU$, and reducing $W$ may destroy the very
estimate $k_G\ge\chi$ that allowed us to make the reservation.

There is a simple way of choosing the two together.
The kernel in \eqref{win:kernel} depends on $W$ only through
integrals of $W$ over intervals, with nonnegative coefficients.
If we retain at least a fraction $c_\chi$ of a reference
weight \emph{everywhere}, we retain at least that fraction
of its kernel everywhere. We can therefore compute the kernel
bound just once, with no reservation. For this reference
weight $W_0$ take on $[x_i,x_{i+1})$ the infimum
$L(x_{i+1})U(x_{i+1})$ of $LU$, rounded down. Write $H_0$
for its primitive vanishing at zero. For $q_*=0$ we can
keep $W=W_0$ and $\chi=0$.

For $q_*>0$ we need a bound valid for every $G$ along the
interpolation from $L$ to $F$. The endpoint $Y=Y(G)$ of the
constant tail decreases as $G$ increases, so we seek grid points
\[
              Y_0\le Y(U)\le Y(G)\le Y(L)\le Y_1 .
\]
The defining integral $\int_0^Y (1-\int_y^Y U)^{-1}dy$ increases
with $Y$ while its integrand decreases with $y$. Thus a left
endpoint sum rounded up to at most $q_*$ certifies $Y_0\le Y(U)$.
For $Y(L)\le Y_1$ we use a right endpoint sum for $L$ rounded down
to at least $q_*$. A nonpositive denominator would already put the
trial endpoint beyond the solution. We check positivity even for
$U$ at the chosen $Y_1$, so the left sum for
$(1-\int_y^{Y_1} U)^{-2}$ bounds $A$ from above. We also have
$G(Y)\le U(Y_0)$.

For each cell $j$ with $x_{j+1}\le Y_0$, use
\[
             e_j=\left(1-\int_{x_{j+1}}^{Y_0} L\right)^{-2}
\]
rounded down as a lower bound on $\zeta(y)^{-2}$ there. For $v$
in cell $i$ with $x_{i+1}\le Y_0$, both differences of $H_0$ in
\eqref{win:kernel} are nonnegative. Thus we can omit cell $i$
entirely, integrating in $y$ over cells $j<i$ and in $z$ over
cells $j>i$ with $x_{j+1}\le Y_0$. We lower the terminal value
to $H_0(Y_0)$, the multiplier $G(Y)$ to $L(Y_1)$ and the inverse
squares to the corresponding $e_j$. The resulting bound is uniform
in $v$ and uses only sums of $e_j/m$ and
$e_j\int_{x_j}^{x_{j+1}}H_0$ on either side of cell $i$.
Trapezoids give the latter integrals exactly.

Dividing by the upper bound on $1+G(Y)A$ gives a lower bound
$\chi_i^0$ for the kernel with weight $W_0$. We use zero beyond
$Y_0$. We verify the following bounds with the same
$c_\chi\ge0$ for all cells.
\[
 0\le\chi_i\le c_\chi\chi_i^0,\qquad
 c_\chi W_{0,i}\le W_i\le(1-\chi_i)L(x_{i+1})U(x_{i+1}).
\]
Indeed, $H(t)-H(s)\ge c_\chi(H_0(t)-H_0(s))$ for $t\ge s$.
Consequently $k_G(v)\ge c_\chi\chi_i^0\ge\chi_i$ in cell $i$
throughout the interpolation, and the last inequality gives
the other requirement of \eqref{win:sum}.

On each fine cell, $1/U$ and $\mathcal D(y)$ are convex, $U$ and
$L$ are linear, and the weights are constant. Since $W\ge0$, the
integrand of $\mathcal B$ is convex there. The trapezoidal rule
therefore gives an upper bound, using limits from inside each
cell at both ends because $W$ and $\chi$ can jump. The modified
$W$ need not be decreasing. Only nonnegativity is used below.

\paragraph{The contribution of the constant tail.}
For $q_*>0$ we bound $\mathcal M_L(q_*)$ in \eqref{win:sum}
using a separate pair of grid points $y\le Y(L)\le u$. In the
integral $\int_0^y(1-\int_v^y L)^{-1}dv$ the denominator is
concave in $v$, so its reciprocal is convex wherever the denominator
is positive. We require the upper trapezoid estimate at $y$ to be
at most $q_*$ and the lower midpoint estimate for the analogous
integral at $u$ to be at least $q_*$. A nonpositive denominator at
$u$ already implies $Y(L)\le u$.

The crude bound $q_*H(u)$ uses only the mass $q_*$ of
the measure defining $\mathcal M_L(q_*)$. We can recover
at least the loss from using $H(u)$ on the part up to $y$,
\[
 \mathcal M_L(q_*)\le q_*H(u)-
       \int_0^y\frac{H(u)-H(v)}{1-\int_v^y L}\,dv .
\]
Indeed, equality holds with $Y(L)$ in place of $y$. Restricting
the integral to $[0,y]$ and increasing the denominator by replacing
$Y(L)$ by $y$ can only decrease the amount subtracted. The integrand
is convex on each cell, being a product of two nonnegative,
nonincreasing convex functions. We therefore bound the subtracted
integral from below by the midpoint rule.
Write $s_L(x)=\int_0^x L$. Since $L$ is linear on the cell,
\[
 s_L\left(\frac{x_i+x_{i+1}}2\right)
 =\frac{s_L(x_i)+s_L(x_{i+1})}2+\frac{L(x_i)-L(x_{i+1})}{8m}.
\]
This identity gives upper bounds on the midpoint denominators.

\subsection{Uniform bounds for the unknown endpoint}

Even within a fixed pair of polygons, the endpoint $Y$ of
a label's window depends on its law. In the recursion it
enters twice, once in an average of $H$ and once in the
coefficient of a subtracted term. The two estimates thus
need opposite directions of rounding.

Consider a positive grid probability $u=j/n$ ($n=1000$).
Because of rounding, the true probability $\pi$ may be as small as
$\pi_-=(j-1)/n$. For a score cell $I$ with right endpoint
$t_+$, Lemma~\ref{win:grid} asks us to allow every feasible
endpoint $Y$ and every $\pi\ge\pi_-$. We first remove the
dependence on $\pi$. In the average $K_L(\pi,Y)$ of
\eqref{win:average}, the unnormalized weight at $Y$ is one
and the density below $Y$ is
\[
 \frac{\pi L(Y)}{[1-\pi(s_L(Y)-s_L(y))]^2}.
\]
For $\pi_->0$, the ratio of the weights at $\pi$ to those at
$\pi_-$ is nonincreasing in $y$ and equals one at the atom.
Thus increasing $\pi$ puts relatively more mass at smaller $y$.
As in Lemma~\ref{win:single}, the average of the nondecreasing
function $H$ can only decrease. For $\pi_-=0$ the upper bound
is simply $H(Y)$. Decreasing $\pi$ also enlarges the feasible
range in \eqref{win:feas}. Put
\[
 \Theta(Y)=\int_0^Y\frac{dy}{1-\pi_-(s_L(Y)-s_L(y))}.
\]
It suffices to consider $Y$ with $\pi_-s_L(Y)\le g$ and
$\Theta(Y)\le t_+$. In particular $Y\le\Theta(Y)\le t_+$.
In this subsection $A(Y)$ and $A_H(Y)$ refer to \eqref{win:average}
with $G=L$, $\pi=\pi_-$.

On this enlarged set of endpoints write $K_{I,j}$ for the
supremum of $K_L(\pi_-,Y)$ and $l_{I,j}$ for the infimum of
$L(Y)$. The set contains zero, and $0\le K_L\le H(1)$.
The two types of label can use the same tables, even if
different estimates of the entries are available. To see what
precision is needed, recall the deduction
$\Omega_I u(r-u)l_{I,j}$ in the backward recursion. As the
mean $r$ of the earlier probabilities runs from $u$ to $1$,
this deduction varies linearly from zero to
$\Omega_I u(1-u)l_{I,j}$. Thus the two entries we tabulate are
\begin{equation}\label{win:cell}
                 u K_{I,j},\qquad u(1-u)l_{I,j},
                 \qquad u=j/n .
\end{equation}
We round the first up and the second down.

\paragraph{Moments at grid points.}
Expanding in $\pi_-$ lets us use the same coefficients for
every probability cell at a fixed endpoint $Y$. We need lower
bounds on $\Theta,A$ and upper bounds on $A_H$. Thus for
$\theta(y)=s_L(Y)-s_L(y)$ on $[0,Y]$ we bound
$I_k=\int_0^Y\theta^k$ from below and $I_k^H=\int_0^Y H\theta^k$
from above for $0\le k\le24$, adding one mesh cell at a time.

For $Y>0$ the normalized distance $\theta/s_L(Y)$ lies in $[0,1]$.
If $Y'$ is the next point and $\alpha=s_L(Y)/s_L(Y')$, the new
normalized distance on the old interval is
$\alpha\theta/s_L(Y)+1-\alpha$. Its $k$th power averages the old
powers of orders $k-j$ with weights
$\binom{k}{j}\alpha^{k-j}(1-\alpha)^j$.
We keep the weights for $j\le4$, rounded down. For a lower bound
we discard the missing weight. For an upper bound we assign it to
the old zeroth moment with weight $H$, since all normalized powers
are at most one. At the first step the old integrals vanish.

On the new cell the normalized distance to $Y'$ is nonnegative,
decreasing and convex. The midpoint rule bounds the integral of
its $k$th power from below. Since $H$ and the power are oppositely
ordered, the mean of their product is at most the product of their
means. Thus for an upper bound on the weighted integral we multiply
the trapezoid estimate for the power by the mean of $H$, which is
affine on the cell. Multiplying by $s_L(Y')^k$ restores the
original scale.

At both endpoints of each interval used below we check
$\pi_-s_L(Y)\le4/5$. Expanding the reciprocal powers gives the terms
\[
       \pi_-^k I_k,\qquad
       (k+1)\pi_-^k I_k,\qquad
       (k+1)\pi_-^k I_k^H
\]
for $\Theta,A,A_H$, respectively. Summing through order $24$
gives lower bounds for the first two since all terms are
nonnegative. For the third we multiply the last term by six
to include the tail, since $\pi_-\theta\le4/5$ and
$\sum_{j\ge0}(1+j/25)(4/5)^j<6$.

\paragraph{Bounds between two mesh points.}
We check a rectangle of the tables at once, taking consecutive
score cells and a range of positive grid probabilities. Write
$t_0,t_1$ for the first and last \emph{right} endpoints of the
score cells. For the whole rectangle we choose mesh points $a<b$
with $\pi_-s_L(b)\le4/5$ and either $b=1$ or $\Theta(b)>t_1$.
The latter inequality need only hold at the smallest $\pi_-$,
since $\Theta$ is nondecreasing in $\pi_-$. As $\Theta$ increases
with $Y$, every feasible $Y$ is at most $b$. There is no such
exclusion below $a$. Since $K_L$ need not increase with $Y$, we
carry forward an upper bound for every earlier endpoint.

We first treat $a\le Y\le b$, writing $z=(Y-a)/(b-a)$.
Bars denote affine upper bounds in $z$ and underlines affine
lower bounds. For $R=1/L$ and $H$ we use nondecreasing upper
lines, and for $L$ a nonincreasing lower line. Since $H,L$ are
affine on each cell and $1/L$ is convex there, it suffices to
check the two endpoints and all intervening mesh points.

The three integrals $\Theta,A,A_H$ enter the comparison with
different signs. We need lower lines for the elapsed time
$\Theta$ and the denominator term $A$, but an upper line for
the numerator term $A_H$. For the first two, differentiation
in the endpoint $Y$ gives a common estimate for the error
of a chord. With $\zeta(y)=1-\pi_-\int_y^Y L$, write
\[
 J_k(Y)=\int_0^Y\zeta(y)^{-k}\,dy,\qquad
 J_k'(Y)=1+k\pi_- L(Y)J_{k+1}(Y).
\]
Thus $\Theta=J_1$ and $A=J_2$. Choose common bounds
$r\ge\pi_- L(a)$ and $v\ge(1-\pi_-s_L(b))^{-1}$.
Concavity puts $\zeta$ above its
chord in $y$, so integrating inverse powers of this chord gives
\[
 J_3\le b(v+v^2)/2=:B_3,\qquad
 J_4\le b(v+v^2+v^3)/3=:B_4 .
\]
For $k=1,2$ and $a\le x\le Y\le b$, monotonicity of $L$ gives
\[
 \begin{aligned}
 J_k'(Y)-J_k'(x)
 &\le kr\big(J_{k+1}(Y)-J_{k+1}(x)\big)\\
 &\le kr\big(1+(k+1)rB_{k+2}\big)(Y-x).
 \end{aligned}
\]
The second inequality integrates the formula for $J_{k+1}'$.
Writing $c_k=kr(1+(k+1)rB_{k+2})$, we see that
$J_k(Y)-c_kY^2/2$ is concave on $[a,b]$. Thus the chord of $J_k$
exceeds $J_k(Y)$ by at most $c_k(Y-a)(b-Y)/2$.
We obtain $\underline\Theta$ and $\underline A$ by lowering
the chords through the respective lower estimates at $a,b$
by $c_k(b-a)^2/8$.

The same argument for $A_H$ would bound the error on
the wrong side. Instead measure the interval by its area
$s_L(Y)$ under $L$. In this coordinate $A_H$ is convex,
for its derivative is
$H(Y)/L(Y)+2\pi_-\int_0^Y H\zeta^{-3}$, which is nondecreasing.
Thus a chord through upper estimates $C_0\le C_1$ at $a,b$
lies above $A_H$ in the area coordinate. To use a line in
$z$ we must allow for the difference between the fraction
of the area and the fraction of the length. The former exceeds
$z$ by at most
\[
       z(1-z)\frac{(b-a)(L(a)-L(b))}{s_L(b)-s_L(a)}
\]
since $L\le L(a)$ to the left of $Y$ and $L\ge L(b)$ to the
right within $[a,b]$. We obtain $\overline C\ge A_H$ by raising
the chord in $z$ by $(C_1-C_0)$ times this bound with $z(1-z)$
replaced by $1/4$.

\paragraph{Checking the two bounds in \eqref{win:cell}.}
After division by $L(Y)$ in \eqref{win:average}, $R$ is the
weight of $H(Y)$, the largest value being averaged. Increasing
$R$ to $\overline R$ in both numerator and denominator can
therefore only raise $K_L$. We bound the new denominator below
by $D=\overline R+\pi_-\underline A$ and check $D>0$ at both ends.
Let $N$ be the chord through the endpoint values of
$u(\overline R\,\overline H+\pi_-\overline C)$. The product of
the two nondecreasing affine factors is convex, so
$D\,uK_L(\pi_-,Y)\le N$. To use the same test for a range
of score cells, allow the bound to increase with the right
endpoint $t_+$. For proposed $k,s\ge0$ we check
\[
             N\le D\,[k+s(\underline\Theta-t_0)] .
\]
For feasible $Y$, $\underline\Theta\le\Theta(Y)\le t_+$.
Thus $uK_L(\pi_-,Y)\le k+s(t_+-t_0)$, an upper bound affine
in the score cell index.

For the second bound we check that $\underline\Theta$ is strictly
increasing with $\underline\Theta(0)\le t_1$. On the extended
line let $\underline\Theta(z_1)=t_1$. Feasibility gives $z\le z_1$.
Since $\underline L$ is nonincreasing, $u(1-u)\underline L(z_1)$
is a lower bound even if $z_1>1$. It also covers $Y<a$ since
$L(Y)\ge L(a)$ there and $z_1\ge0$.

For the upper bound the induction hypothesis is
$uK_L(\pi_-,Y)\le k$ for all $Y\le a$ with positive denominators.
It holds at $a=0$.
For the next rectangle with the same probability interval we
check that its left endpoint lies in $[a,b]$ and that
$\underline\Theta$ there is at most $t_1$. Since $\underline\Theta$
is increasing, the displayed comparison bounds $uK_L$ up to that
endpoint by $k+s(t_1-t_0)$ even without the feasibility constraint.
We check that the next initial bound is at least this large.

\paragraph{Polynomial comparisons.}
To check the whole probability interval, write $u$ as a
nondecreasing affine function of $\xi\in[0,1]$. Then
$\pi_-=u-1/n$, and the moment sums have nonnegative coefficients
in $\xi$. Since $0\le\xi^j\le\xi^6$ for $j>6$, we can discard
higher powers in the lower estimates and replace them by $\xi^6$
in the upper estimate. We use quadratics in $\xi$ for $k,s$ and
for the proposed lower bound on $u(1-u)l_{I,j}$.

Clearing positive denominators gives polynomial inequalities.
For example, $D[k+s(\underline\Theta-t_0)]-N$ is quadratic in
$z$. We check that its coefficients in the quadratic Bernstein
basis $(1-z)^2,2z(1-z),z^2$ are nonnegative. This suffices since
each basis function is nonnegative on $[0,1]$. For the resulting
polynomials in $\xi$ we multiply by powers of $\xi+(1-\xi)$ to
bring all terms to a common degree $d$ and compare coefficients
of $\xi^j(1-\xi)^{d-j}$. The checks in \path{Windows/StripKernelTable.lean}
include the comparisons between successive rectangles.

\subsection{Integrating the adjustment and computing the residuals}\label{win:residuals}

For $x$ in a score cell $I=[x_i,x_{i+1})$, Lemma~\ref{win:single}
requires $\omega(x)\le yW(y)$ for $(1-g)x\le y\le x$ away from
step boundaries. The cells $\lfloor(1-g)i\rfloor\le j\le i$
cover $[(1-g)x_i,x_{i+1})$, so the minimum of $x_jW_j$ over
these cells, rounded down, suffices. We group consecutive cells
into blocks, splitting at $q_*$ and at the grid points obtained
by rounding $q_0$ down and $q_1$ up. Both recursions take $\omega$
on each block to be the least of its cell bounds. This makes
$\Omega_I$ affine in the cell index within the block.

Each test supplies $23$ signed ordinates of $\ell$ at $j/22$ in units
of $10^{-9}$, including a constant shift specific to the test.
We check that each slope plus $W_i$ is nonnegative on every
overlapping fine cell, so $Z=H+\ell$ is nondecreasing. To compute
the subtraction in $\mathcal C_I(u)$ for $t_I>0$ we set $r=t_Iv$,
giving
\[
 \int_{1-u}^1 Z(t_Iv)\,dv=\frac{1}{t_I}\int_{t_I(1-u)}^{t_I}Z(r)\,dr.
\]
We integrate $H$ and $\ell$ by trapezoids on whole cells and by
their quadratic primitives on partial cells, rounding down to
bound $\mathcal C_I(u)$ from above. At $t_I=0$ the integral is
simply $uZ(0)$.

The adjustment added back in \eqref{win:sum} requires an upper
bound. We use the primitives of
$-\log r$ and $-r\log r$ that vanish at zero,
\[
                 r(1-\log r),\qquad r^2(1-2\log r)/4 .
\]
On each piece we multiply a nonnegative intercept or slope by
the upper bound on its moment, and a negative one by the lower
bound. For these evaluations
and for $\mathcal D(y)$, the series bounds above verify intervals
of width $120/10^9$ for $-\log(i/n')$ at $1\le i\le n'$,
$n'\in\{22,4000\}$.

\paragraph{Bounding the subtracted integral on a block.}
The recursion uses a lower bound for
$P(t,u)=\int_{1-u}^1 Z(tv)\,dv$ that is affine in the score
coordinate $t$ throughout a block. For fixed $u$, join the two
lower bounds at the first and last left endpoints $b,h$. We
must lower this line by enough to cover any excess of the chord
of $P$ over $P$ itself. There is no correction when $b=h$.
It is enough to consider the upward bends of $Z$. Indeed,
write the piecewise linear function as an affine part plus
terms $d(r-z)_+$ for its slope jumps $d$ at knots $z$.
The affine part has no chord error and a negative jump
only helps.

For a unit positive jump, the chord error of $(tv-z)_+$
vanishes unless $bv\le z\le hv$. In this range it is
largest at $z=tv$, where it equals $v(t-b)(h-t)/(h-b)$.
We may therefore integrate this bound over $1-u\le v\le1$
and count only positive jumps with $(1-u)b<z<h$.

For $b>0$ we can also integrate the actual error over the full
interval $z/h\le v\le z/b$, obtaining
\[
              \frac{(t-b)(h-t)z^2}{2bth}.
\]
For $(1-u)h\le z\le b$ this interval lies in $[1-u,1]$, so the
formula is exact and we can include negative jumps at these knots.
We sum the signed numerators before bounding the common factor
from above, replacing a negative sum by zero. At $b=0$ the first
bound implies the second with $bth$ replaced by $m^{-3}$, since
every positive knot and $h$ are at least $1/m$. Both estimates use
$(t-b)(h-t)\le\lfloor m^2(h-b)^2/4\rfloor/m^2$ on the grid.

We also interpolate in probability. For $u=(1-\xi)u_0+\xi u_1$,
let $\mu\ge0$ bound the slopes of $Z$ from below on
$[b(1-u_1),h(1-u_0)]$. The derivative
$\partial_u P=Z(t(1-u))$ has slope at most $-\mu t\le-\mu b$
between knots. Thus $P(t,u)+\mu b u^2/2$ is concave in $u$,
and we may add
$\mu b\,\xi(1-\xi)(u_1-u_0)^2/2$ to the linear interpolation of
the two lower lines. Subtracting the result from the upper line
for $uK_{I,j}$ gives a bound for $\mathcal C_I(u)$ affine in the
cell index and quadratic in $\xi$.

\paragraph{Caps and recursion.}
The preceding bounds price one step of the recursion. We
must still bound the sum along every possible sequence of
steps. As with the coarse polygon, we exhibit a function
whose decrease at each step covers that step's contribution.
Here the state includes the preceding probability and a
weighted mean of earlier probabilities.

We use $\mathcal A_I$ with $h_I=h(t_I)$ and $p_{\min}=\beta q_0$.
Since $h$ is increasing, a common probability cap that includes
all allowed choices at the start of a block suffices throughout.
In the forced prefix of the distinguished label every probability
is one, so the loss in \eqref{win:disc} vanishes. We sum these
charges separately, omitting the kernel term up to $q_*$ but
retaining the subtraction of $P(t_I,1)$. The prefix still
contributes to $\Omega_I$ in every later cell.

For the remaining cells we bound the recursion from above by
\[
 V_i(u,r)=A_i(u)-(r-u)\Omega_i f_i(u),\qquad u\le r\le1,
\]
where $i$ indexes the cell $I$ and $\Omega_i=\Omega_I$. The
auxiliary tables $A_i,f_i$ vanish after the last cell and at
probability zero. For consecutive probabilities $u<v$ we check
$V_i(u,r)\le V_i(v,r)$ at $r=v,1$. Affinity gives the comparison
throughout $[v,1]$ and transitivity extends it to all $u<v$.
Above a cap we extend the value at the cap with $r$ fixed.

Thus it suffices to bound the return from a choice $u$ by
$V_i(u,r)$ even when the preceding probability is larger.
Substituting $V_{i+1}(u,r')$ into the recursion and using
$(r'-u)\Omega_{i+1}=(r-u)\Omega_i$ leaves an affine inequality
in $r-u$. Its two endpoint tests at $r=u,1$ amount to
\[
 A_i(u)-A_{i+1}(u)\ \ge\ \mathcal C_I(u)
 +\max\{0,\ \Omega_i(1-u)[f_i(u)-f_{i+1}(u)-u l_I(u)]\}.
\]
At $u=1$ the endpoints coincide and the second term vanishes.
Backward induction now gives the claimed bounds.

\paragraph{Checking whole blocks.}
It suffices to test the first and last cells when the inequalities
are affine in the cell index. Since $A_i$ enters the recursion
through its first difference, we can interpolate it quadratically.

For a block of $s$ cells ending just before index $e$, put
$\tau=(e-i)/s$. Interpolate $f_i$ linearly between boundary
values, and add $\kappa\tau(1-\tau)$ to the linear interpolant
of $A_i$ for a supplied coefficient $\kappa$. Then
$s(A_i-A_{i+1})$ is affine in $i$ and $s(f_i-f_{i+1})$ is
constant. Use the affine upper bound on $\mathcal C_I$ and a
common lower bound on $u(1-u)l_I(u)$ from \eqref{win:cell}.
The two inequalities are now affine in $i$ and $\Omega_i$.
At the first and last cells we replace $\Omega_i$ in turn by
zero and its maximum on the block.

The probability partition uses single grid steps and longer
intervals. On a longer interval we interpolate $A_i$ and
$(1-u)f_i$ by quadratic Bernstein polynomials in $\xi$. We index
the coefficients by the left endpoint, midpoint and right endpoint.
The middle coefficient is a free parameter. Both inequalities
are linear in the interpolated quantities and the bounds on the
charge and loss, so we can check them coefficient by coefficient.

For the comparisons between columns fix $i$ and write $A=A_i$,
$B=\Omega_i f_i$. Denote the coefficients of $A$ and $(1-u)B$
at position $x$ by $A_x$ and $(1-x)B_x$. For successive positions
$x<y$ we check
\[
 A_x-(y-x)B_x\le A_y,\qquad
 A_x-(1-x)B_x\le A_y-(1-y)B_y .
\]
On a quadratic interval we also check $A_x\le A_y+(y-x)B_y$.
All these differences are quadratic in $\tau$, so the three
Bernstein coefficients suffice. The second comparison orders
the coefficients of $V_i(u,1)$, making it nondecreasing in $u$.
For $r=v$ and $u<v$ in the interval, multiplying
$V_i(u,v)\le V_i(v,v)$ by $(1-u)/(v-u)$ gives
\[
 (1-u)\frac{A(v)-A(u)}{v-u}+(1-u)B(u)\ge0 .
\]
Since $A$ is quadratic, the divided difference is affine in $v$.
It suffices to take the limit $v\to u$, giving $A'(u)$, and
the secant to the right endpoint. In each case the left side is
quadratic in $u$. Its Bernstein coefficients are nonnegative by
the three comparisons above, as detailed in \path{Windows/StripHorizontal.lean}.
At a common block boundary the tables must agree, including the
extension above a cap.

\paragraph{Final comparison.}
For each test let $B_0,M_0,E_0$ be the computed upper bounds
for $\mathcal B$, $\mathcal M_L(q_*)$ and the logarithmically
weighted integral of $\ell$. Write $C_g$ for $0.999598300$ at
$g=0.72$ and $0.999999115$ at $g=0.72263539$. Set
\[
                    d_*=C_g-B_0-M_0-E_0 .
\]
The ordinary recursion must give at most zero, and $d_*$
is all that remains for the distinguished recursion. This can
be negative since we still subtract the charge below $q_*$ even
though $M_0$ already includes the cost of those scores.
For instance, in the separate reference computation recorded
in \path{inputs/secretary/windows/receipt.txt}, the test at
$g=0.72$ on $[0.600,0.650]$ gives $0.948330080$, $0.277365873$
and $0.024680149$, respectively. These add to $1.250376102$.
Thus the distinguished residual must be at most $-0.250777802$.

In
\path{Windows/StripKernelLedger.lean} both recursions start with
preceding probability and mean equal to one. At that state only
the $A_i$ term of $V_i$ remains. Using the bounds for the charge
and loss on all cells and probability intervals, and restoring
the factor $1/m$ and the forced prefix of length $k$, we check
\[
  \frac{A_0(1)}{m}\le0,\qquad
  \frac{A_k(1)+\sum_{i<k}\mathcal C_{I_i}(1)}m\le d_* ,
\]
where $I_i=[x_i,x_{i+1})$ and each check uses its own tables.
The proof in the generated file \path{Windows/FeeChecks/All.lean} combines these checks in the
leaf order of the three trees. Thus all $196$ tests meet the bounds
of Lemma~\ref{win:finite}.

\section{The mass at the distinguished minimum}\label{cap:num}
\label{cap:atomnum}

The stronger window rule needs mass at least $0.45q$ at $d$
when $0.25\le q\le0.52205$. Suppose instead that
$0\le p\le0.45q$. As an ordinary trial approaches $a$ from
the positive ordinary supports, its selection probability
tends to $R_a=cp\bar q$ and its gain to $R_a(a-d)$. Trials
after $D$ alone give lower bounds on both in \eqref{cap:trial2}.
To finish the proof of Lemma~\ref{lem:mass} we show that on
each box at least one lower bound is too large.

Here $q$ is the chance that all ordinary offers fail and
$\bar q$ is its limiting value with the trial source omitted
for an individual offer. These two probabilities and $a$ are
the only coordinates we subdivide. The worst cases for
the two tests occur at the largest allowed $R_a$ and, for
the gain test, the largest allowed $a-d$. Thus a lower bound
on $d$ suffices. Some care is needed with the expiry
probability, which depends on $R_a$ through \eqref{cap:trial}.

\paragraph{Starting bounds.}
Subscripts $-$ and $+$ denote lower and upper bounds on a box.
We use $a>d\ge0.72q$. The lower bound on $d$ follows in the game
from $d\ge cq$ before Lemma~\ref{lem:cutoff} and Theorem~\ref{thm:windows}.
The bound $a\le\bar V=0.723(2-q)/0.554$ from \eqref{cap:wait}
also gives $a<2.611$ as in
Section~\ref{sec:rank}. Thus we start with
$0.18\le a\le2.611$ and $0.25\le\bar q\le1$. Since omitting a
label cannot decrease the probability of no ordinary success,
$\bar q\ge q$, excluding any box with $\bar q_+<q_-$. In each
remaining box we bound $\bar V$ from above by
\[
 \bar V_+=0.723(2-q_-)/0.554
\]
rounded up.

We represent each endpoint by an integer multiple of $10^{-8}$
and round products and quotients down for lower bounds and up
for upper bounds. For $0<x\le1$, set $t=1-x$. The series for
$-\log(1-t)$ has nonnegative terms. Bounding $1/j$ by $1/19$
in the tail starting at $j=19$ gives
\[
 \sum_{j=1}^{12}\frac{t^j}{j}
 \le -\log x\le \sum_{j=1}^{18}\frac{t^j}{j}
                      +\frac{t^{19}}{19(1-t)} .
\]
We form successive powers by multiplying by $t$, rounding down
on the left and up on the right.

\paragraph{Improving the lower bound on the minimum.}
A better lower bound on $d$ may allow a larger $\delta$
in the estimate of the time lost to pending offers, and
so improve the bound on $d$ once more. We iterate four
times. Start with
$d^{(0)}=0.72q_-$ and take for $\lambda_-$ a lower bound
on $-\log q_+$, since $-\log q$ decreases in $q$. For
$0\le j<4$ let
\[
 \delta_j=\min\{d^{(j)},0.5,\lambda_-a_-/(2+\lambda_-)\},\qquad
 F_j(x)=0.72q_-+x\delta_j-\max(x,0.5)\delta_j^2 .
\]
In each application we round $\delta_j$ down and then
hold it fixed. This is admissible in \eqref{cap:improved}
for \emph{every} $d^{(j)}\le d\le1$, since
$\lambda/(2+\lambda)$ increases with $\lambda$. Thus
\[
 d\ge F_j(d)\ge F_j(d^{(j)}).
\]
The second inequality holds because the slopes of $F_j$ below
and above $0.5$ are $\delta_j$ and $\delta_j-\delta_j^2$, both
nonnegative. Capping the new estimate at one covers $d>1$ as
well. Keeping the better of the two lower bounds gives
\[
 d^{(j+1)}=\max\{d^{(j)},\min(1,F_j(d^{(j)}))\},
\]
rounding the positive product down and the subtracted product up.
If $d^{(4)}\ge a_+$, then $d<a$ is impossible and we exclude the
box. Otherwise, the assumption $p\le0.45q$ gives the upper bounds
\[
 p_+=0.45q_+,\quad R_+=0.723 p_+\bar q_+,\quad
 \Delta_{a,+}=a_+-d^{(4)},\quad E_+=2(p_+\Delta_{a,+})^2
\]
for $p$, $R_a$, $\Delta_a=a-d$, and $2p^2\Delta_a^2$, respectively.

\paragraph{Eligibility and surplus.}
For the first comparison in \eqref{cap:trial2}, a lower bound
on the length $u$ gives a lower bound on $B_a$. We take
$u_-=\min\{1,(a_--\bar V_+(1-\bar q_-))_+\}$ and
$B_-=u_--u_-^2/2$. This is valid since $u-u^2/2$ increases on $[0,1]$.
For the second comparison, round $1+\bar V_+\log(1/\bar q_-)$ up
to obtain an upper bound $\Gamma_+$ on $\Gamma_{\bar q}$. With
$s_*=\min(1,a_-/\Gamma_+)$ rounded down, $a_--\Gamma_+s$ is
nonnegative throughout $[0,s_*]$. Integrating
$(1-s)(a_--\Gamma_+s)$ over this interval gives the lower bound
\[
 I_-=\max\{0,a_-(s_*-s_*^2/2)-\Gamma_+s_*^2(1/2-s_*/3)\},
\]
with downward rounding of the first term and upward rounding of the
subtracted term. In particular we round $s_*^2$ up in both terms
and $s_*/3$ down in the second.

\paragraph{Eliminating the expiry probability.}
With the trial label withheld, let $\alpha_{\rm exp}$ be the
limiting expiry probability and $R_{\rm after}$ the limiting
probability of taking the trial after $D$. For
$\xi_-=(\bar q_--q_+)_+$, \eqref{cap:trial} gives
$\alpha_{\rm exp}\ge0.277+\xi_-R_{\rm after}$.
We could substitute $R_{\rm after}\ge\alpha_{\rm exp} B_-$
and solve for $\alpha_{\rm exp}$. Sometimes the other
bound $R_{\rm after}\ge(R_a-E_+)_+$ is better, but we have
only an \emph{upper} bound on $R_a$. Substituting $R_+$ in
this second estimate might give too high an expiry probability.
Both tests need only an upper bound on $R_a/\alpha_{\rm exp}$.
We use $H_{\rm exp}$ as the denominator of a comparison ratio,
without assuming $H_{\rm exp}\le\alpha_{\rm exp}$. Our bound is
$R_a/\alpha_{\rm exp}\le R_+/H_{\rm exp}$, where
\[
 H_{\rm exp}=\max\left\{\frac{0.277}{1-\xi_- B_-},
              0.277+\xi_-(R_+-E_+)_+\right\}.
\]
The first term is at most $\alpha_{\rm exp}$, by substituting
$R_{\rm after}\ge\alpha_{\rm exp} B_-$ and dividing by
$1-\xi_- B_->0$ since $B_-\le1/2$ and $\xi_-\le1$.
For the second term, the positive part is $1$-Lipschitz, so
$(R_+-E_+)_+\le R_{\rm after}+(R_+-R_a)$. Consequently
$H_{\rm exp}\le\alpha_{\rm exp}+(R_+-R_a)$.

We can absorb this excess when we replace $R_a$ by $R_+$ on
the other side as well. In each box we check $R_+\le0.18$. Thus
$R_a\le R_+\le0.18<0.277\le\alpha_{\rm exp}$, so
\[
 H_{\rm exp}R_a\le\alpha_{\rm exp}R_a+(R_+-R_a)R_a
                  \le\alpha_{\rm exp}R_+ .
\]
Multiplying \eqref{cap:trial2} by $H_{\rm exp}$, using
$R_{\rm after}\le R_a$ and the product bound just proved, and
canceling $\alpha_{\rm exp}>0$ gives
\[
 R_+\ge H_{\rm exp} B_-,\qquad R_+\Delta_{a,+}\ge H_{\rm exp}I_- .
\]
We round the left sides up and the right sides down. In particular,
we round $\xi_-B_-$ down before subtracting it from one, so the
denominator in $H_{\rm exp}$ rounds up. Failure of either inequality
excludes the entire box. Otherwise we bisect
the longest interval, breaking ties in the order $q,\bar q,a$.
We round the midpoint down and include it in both halves. The
Lean certificate verifies that the recursive subdivision excludes
the entire initial box.

\section{Ruling out a second distinguished amount}
\label{ran:num}

If $D$ were nonconstant, the constraints of Lemma~\ref{ran:finite}
would hold with $d<a<b$. We exclude this possibility throughout
$0.72\le c\le c_+$ and $0.04\le\lambda\le0.65$. We subdivide in
the probability of an ordinary success, the minimum of $D$,
the two gaps and the relative position of the mean of $D$.
There is no need to include the mass $p$ at $d$ as a sixth
coordinate. The ordinary trial gives a lower bound on $p$
that gets stronger as the gap $a-d$ shrinks. A second lower
bound comes from switches at $D$ when the gap is large.
We use the larger of the two in the surplus test.

In each box we keep upper bounds on $V,M_o,K_O$ and lower
bounds on $r,I$. The five bounds can improve one another. For example,
an upper bound on the mean ordinary maximum $M_o$ gives a lower
bound on the time needed to reach each price. Integrating the
resulting density estimate bounds $r=\PP(0<O\le b)$ and $I$
from below. Since $z=w-r$ and $b\le V$, either improvement can
lower the upper bound on $M_o$ in \eqref{ran:2}. We may repeat
the calculation with this better bound or subdivide at any stage.
Both children inherit every bound proved on the parent.

\subsection{Domains and arithmetic}\label{ran:arithmetic}

Subscripts $-$ and $+$ denote certified lower and upper bounds.
Each decimal stands for the exact rational with those digits.
The five coordinates are the probability
$w=1-q=1-e^{-\lambda}$, the minimum $d$, the two gaps
$\Delta_a=a-d$ and $\Delta_b=b-a$, and the relative position $\vartheta=(\bar d-d)/(b-d)$ of
the mean of $D$. The initial box is
\[
 \begin{gathered}
 0\le w\le0.47796,\qquad 0\le\vartheta\le1,\qquad
 0.72(1-0.47796)\le d\le1.93,\\
 0\le\Delta_a\le1.93,\qquad 0\le \Delta_b\le1.93 .
 \end{gathered}
\]
We enlarge the range of $w$ down to zero. At the upper end,
$1-e^{-0.65}<0.47796$. For this and the estimate on $T_0$ below,
put $P_n=\sum_{j=0}^{n-1}(-0.65)^j/j!$. Then
$|e^{-0.65}-P_n|\le2(0.65)^n/n!$ for $n\ge1$, since successive
terms of the tail decrease in magnitude by a factor of at least
two. Taking $n=9$ gives $e^{-0.65}>0.52204$.
The other endpoints follow from $d\ge cq$,
$c_-=0.72\le c\le c_+=0.72263539$ and
$b\le V\le c(1+w)/(2(1-c))<1.93$. We write
$\Delta_{a,-},\Delta_{a,+}$ for the endpoints of the first gap
and similarly $\Delta_{b,-},\Delta_{b,+}$ for the second. Both gaps
must be positive at a candidate, even in boxes containing zero.

The calculation stores an endpoint $x/S$ as the integer $x$, where
$S=10^8$. Products and quotients are rounded outward by integer
floor and ceiling. Thus $\lfloor xy/S\rfloor$ represents a lower
bound on $(x/S)(y/S)$. For a lower bound on a quotient we use
the upper denominator, and for an upper bound we use the positive
lower denominator. Subtraction of natural numbers takes the
positive part. When the sign matters, we move the subtracted terms
to the other side of the inequality. For square roots,
$k^2\le Sx<(k+1)^2$ gives the bounds $k/S$ and $(k+1)/S$ on
$\sqrt{x/S}$. In the scalar tests we use five integer Newton
steps to propose a value of $k$. We check both square
inequalities and use the integer square root of $Sx$ if either fails.

The rates $\lambda$ and $\lambda_b$ correspond to $x=w$ and $x=z$,
respectively, in the bounds
\[
 \sum_{j=1}^{12}\frac{x^j}{j}\ \le\ -\log(1-x)\
 \le\ \sum_{j=1}^{18}\frac{x^j}{j}+\frac{x^{19}}{19(1-x)} .
\]
The upper bound follows by replacing $1/j$ by $1/19$ in the tail
and summing the geometric series. We cap $\lambda_+$ at $0.65$ and
$\lambda_{b,+}$ at $\lambda_+$. Write $L(x)$ for the rounded upper
bound on $-\log(1-x)$ before capping. With $q_-=1-w_+$ and
$q_+=1-w_-$, we use
\[
 T_{0,-}=\max\{0.73531418,w_+/L(w_+)\},\qquad
 H_{{\rm den},-}=\sqrt{q_-}(1+\lambda_-^2/32),
\]
rounded down. Since $T_0(v)$ decreases with $v$, we can use both
$T_0(0.65)$ and $T_0(-\log(1-w_+))=w_+/(-\log(1-w_+))$ as
lower bounds. Indeed, every box containing a candidate has
$w_+\ge w>0$ and hence $L(w_+)>0$. For the constant, use
$e^{-0.65}\le P_{12}+2(0.65)^{12}/12!<1-0.65(0.73531418)$.
The bound on $H_{\rm den}$ uses $e^{-\lambda/2}=\sqrt q$.

\subsection{Updating the bounds}

Each box determines intervals for $a=d+\Delta_a$, $b=a+\Delta_b$
and $\bar d=d+\vartheta(\Delta_a+\Delta_b)$. We cap $b_+$ and
$\bar d_+$ at $1.93$. The initial bounds are $r_-=I_-=0$ and
\[
 \begin{aligned}
 V_+&=\min\{1.93,c_+(1+w_+)/(2(1-c_+))\},\\
 K_{O,+}&=\lambda_+V_+,\\
 M_{o,+}&=\min\{w_+V_+,K_{O,+}-(\lambda_--w_-)_+a_-\}.
 \end{aligned}
\]
The last bound uses \eqref{ran:12} and the fact that
$-\log(1-w)-w$ increases with $w$. For each of these
five quantities we keep the stronger of the initial bound and any
bound inherited from the parent box.

\paragraph{Duration test for the initial bounds.}
We can sometimes improve $K_{O,+}$ before we compute $M_{o,+}$.
When $d_+\le1$, we can use \eqref{ran:13} in reverse. A sufficiently
large $K_O$ would force the duration $T_d$ to have mean below
the lower bound $(\E T_d)_-=c_-q_-$ from calibration. To find
such a threshold, look for $0\le\delta\le\min(d_-,1/2)$ satisfying
\[
 d_+(1-\delta)+\max(d_+,1/2)\delta^2
       <(\E T_d)_- .
\]
Indeed, if $K_O\ge\delta+\lambda(d+\delta)/2$, then
\eqref{ran:13} would bound $\E T_d$ above by the left side,
a contradiction. Thus every such $\delta$ gives
$K_O<\delta+\lambda(d+\delta)/2$.

We bisect $[0,\min(d_-,1/2)]$ sixteen times, replacing the right
endpoint when the midpoint passes the strict test and the left
endpoint otherwise. Only a final right endpoint that passes the
test supplies a bound. The argument does not require the search
to find the smallest possible $\delta$.

\paragraph{One round of updates.}
Update $V,M_o,K_O$ in that order. In \eqref{ran:11} keep
$z=1-q-r$ until the whole weighted sum has been bounded.
Replacing $q,r$ by $q_-,r_-$ in $q\bar d+rb+(1-q-r)V$
increases it by
\[
 (q-q_-)(V-\bar d)+(r-r_-)(V-b)\ge0,
\]
since $\bar d,b\le V$. We may thus take $z_+=w_+-r_-$ and solve
for $V$ using the upper endpoints of $\bar d,b,c,\vartheta$ and
the lower endpoint of $I$. The same reasoning applies to $M_o$
in \eqref{ran:2}. Replacing $r$ by $r_-$ can only increase
$zV+rb=wV-r(V-b)$.

For $K_O$ in \eqref{ran:12}, write $\lambda_b V+(\lambda-\lambda_b)b$
as $\lambda\, b+\lambda_b(V-b)$. Since $0\le b\le V$, increasing
both rates to their upper endpoints gives an upper bound. To
substitute for the amounts, group the terms again as
\[
 \lambda_+ b+\lambda_{b,+}(V-b)
 =\lambda_{b,+} V+(\lambda_+-\lambda_{b,+})b .
\]
The cap in Appendix~\ref{ran:arithmetic} makes both coefficients
nonnegative, so we can use $V_+$ for $V$ and $\min(b_+,V_+)$ for $b$.
We retain each improvement. The second part of the round uses these
upper bounds to improve $I_-$ and $r_-$ by integration, as described
in Appendix~\ref{ran:integrate}.

\paragraph{Range tests.}
We exclude a box if its bounds contradict any of $d\ge cq$,
$b\le V$, $\bar d+1/2\le V$, $V\ge1.3606$, $M_o\ge wa$,
$K_O\ge\lambda a$, $r\le w$, or $I\le c_+w_+\Delta_{b,+}$.
For the time restrictions $\sigma(d)\le c$ and $\sigma(b)\le1$,
we first bound $\sigma(d)$ and $\sigma(a)$ from below by
\[
 s_{d,-}=\frac{2(d_--M_{o,+})_+}{1+q_+},\qquad
 s_{a,-}=\frac{2(a_--M_{o,+})_+}{1+q_+}
\]
rounded down. Test $s_{d,-}\le c_+$ and
\[
 s_{a,-}+\big(\Delta_{b,-}-(M_{o,+}-a_-)_+\big)_+\le1.
\]
The second test uses $b-\max(a,M_o)=\Delta_b-(M_o-a)_+$. This expression
is nondecreasing in $\Delta_b$ and $a$, and nonincreasing in $M_o$.
With $b_-=a_-+\Delta_{b,-}$, the test is equivalently
$s_{a,-}+(b_--\max(a_-,M_{o,+}))_+\le1$.

\subsection{Integrating the price estimates}\label{ran:integrate}

Take $s_0=\sigma$ in \eqref{ran:23}. The intervals $(d,a)$
for different points of a box need have no common point.
Each, however, has length at least $\Delta_{a,-}$. Likewise
$(a,b)$ has length at least $\Delta_{b,-}$. Measure distance
from the start of each gap, using grids on $[d_-,a_-]$ and
$[a_-,b_-]$. A grid point $x$ represents the price
\[
 X=\begin{cases}
 d+x-d_- &\text{on the first interval},\\
 a+x-a_- &\text{on the second}.
 \end{cases}
\]
Both the density and the weight $b-X$ are nonnegative, so omitting
the remaining parts of the gaps only lowers the integrals. The
translation gives $X\ge x$, $b-X\ge b_--x$, and on the second
interval $X-a=x-a_-$. With $M=M_{o,+}$, \eqref{ran:cutoff}
therefore bounds $\sigma(X)$ from below by
\[
 h(x)=\begin{cases}
 2(x-M)_+/(1+q_+) &\text{on the first interval},\\
 s_{a,-}+(x-\max(a_-,M))_+ &\text{on the second}.
 \end{cases}
\]
We split at $M$ whenever it lies inside the interval. Thus
$h$ is affine on every piece. Rounding its endpoint values down
and interpolating still gives a lower bound.

\paragraph{Two affine lower bounds.}
We need a lower bound on the product in \eqref{ran:23}.
For the first factor, which contains $1-J_X$, this requires
an upper bound on $J_X$ throughout the piece $[x,y]$. On
the first interval \eqref{ran:24} gives the minimum of two
bounds. This minimum need not be convex, so interpolating
its endpoint values could underestimate $J_X$. We use the
second alternative on the whole piece.

Write $h$ for the interpolated lower bound on the time
remaining, $N=(K_{O,+}-\lambda_-a_-)_+$ and
$H=H_{{\rm den},-}$. At each endpoint $v=x,y$, round up
the corresponding expression below to obtain $J^+(v)$,
\[
 \begin{cases}
 \lambda_+(a_+-v/2-h(v))_++N+
 \dfrac{\lambda_+^2}{2}\big((V_+-a_-)/4-h(v)\big)_+,
       &\text{first interval},\\[4pt]
 \big[\lambda_+(a_+/2-Hh(v))_++N\big]/H,
       &\text{second interval}.
 \end{cases}
\]
Both expressions are convex in $v$, being sums of
positive parts of affine functions with nonnegative coefficients
and a constant. Hence the chord through the rounded upper bounds
majorizes $J_X$ everywhere on the piece. If either endpoint bound
exceeds one, we count zero for the piece. Otherwise the line through
$P_v=q_-(1-J^+(v))$ at $v=x,y$ is nonnegative and bounds the
first factor of \eqref{ran:23} from below.

For the second factor we first choose a constant lower bound
$\Phi$ on $\phi_X$ throughout the piece. On the first interval
$\Phi=1$. On the second we take zero if $s_{a,-}=0$. Otherwise
$M<a_-$, so $h(v)=s_{a,-}+v-a_-$. Since $(v-a_-)/h(v)$ increases
with $v$, the right endpoint gives the bound
\[
 \Phi=\left(1-\frac{y-a_-}{T_{0,-}h(y)}\right)_+^2,
\]
using zero if the rounded denominator is zero. At each endpoint put
\[
 u=\lambda_-h(v),\qquad j=u+u^2/2+u^3/6,\qquad
 U_v=1+\frac{\Phi}{2}\frac{j}{1+j}.
\]
Since $e^u\ge1+j$, the fraction is at most $1-e^{-u}$. Moreover,
$1-e^{-u}$ is increasing and concave, and $h$ is affine on the
piece. Thus the chord through the rounded lower bounds $U_x,U_y$
lies below the second factor throughout.

\paragraph{Integrals of the product.}
On a piece $[x,y]$ of length $l=y-x$, use the local
coordinate $t=(v-x)/l$. The product of the two lines
is $C_0(1-t)^2+C_1t(1-t)+C_2t^2$, where
\[
 C_0=P_xU_x,\qquad C_1=P_xU_y+P_yU_x,\qquad C_2=P_yU_y .
\]
We need both its integral and its first moment about
$b_-$. Since $b_--v=(b_--y)+l(1-t)$, the two lower
bounds are
\[
 m_{xy}=l\,\frac{2C_0+C_1+2C_2}{6},\qquad
 I_{xy}=(b_--y)m_{xy}+l^2\,\frac{3C_0+C_1+C_2}{12}.
\]
The sums over both intervals, rounded down, give $m_-$ and
a lower bound on $I$. For $I_-$ we keep the largest of that
bound, its previous value and the triangle bound
$T_{0,-}m_-^2/2$.

Recall that $m=cr$ and $I\le m\Delta_b$ by \eqref{ran:1}.
Thus \emph{either} integral can improve the lower bound on $r$,
\[
 r_-\ \gets\ \max\{r_-,\max(m_-,I_-/\Delta_{b,+})/c_+\}.
\]
A zero upper bound for either gap already precludes a candidate.

\paragraph{Choice of pieces.}
A chord can overestimate a positive part when the expression
inside it changes sign. We therefore cut near the zeros of the
affine expressions in the jump bound. On either interval $[L,R]$
put $m_0=\min(R,\max(L,M))$ and cut at $m_0$ and $(m_0+R)/2$.
On the first interval we also cut near
\[
 \frac{2(a_+(1+q_+)+2M)}{5+q_+},
 \qquad M+\frac{(V_+-a_-)(1+q_+)}8,
\]
and on the second near
\[
 \max(M,a_-)+\frac{(a_+/2-Hs_{a,-})_+}{H}.
\]
We round the extra cuts to the grid, restrict them to $[m_0,R]$,
and use them in increasing order. Since the chord bounds apply
on every subinterval, these cuts affect only the strength of the
estimates. The integer formulas are in \texttt{Prices/ChordSum.lean}.

\subsection{Scalar comparisons}\label{ran:quadratic}

We have two lower bounds on the mass $p$ at $d$. The first,
\eqref{ran:mass}, uses the upper endpoint $\Delta_{a,+}>0$ in
the denominator and so applies even if $\Delta_{a,-}=0$.
We substitute $c_+$ since $(1-c)/c$ decreases with $c$. In the
numerator we round $a_-^2(1-a_-/3)$ down, since this function
increases on $[0,1.93]$. In the denominator we bound
$2(1+0.22(V-1))$ above by $2+0.44(V_+-1)$, rounded up.
A lower bound exceeding $1-\vartheta_-$ excludes the box.

The second bound, \eqref{ran:29}, needs a constant $\rho_*$ with
$R_D'\ge\rho_*$ almost everywhere on $(d,a)$. Evaluate the density
bound for the first interval at $x=d_-$ and $s_0=s_{d,-}$, now
using the smaller of the two upper bounds in \eqref{ran:24}.
Here we need no interpolation. Both jump bounds are nonincreasing
in $x$ and $s_0$, and $\phi_x=1$ throughout $(d,a)$. Thus this
choice of $\rho_*$ works on the whole interval. In \eqref{ran:29} we use
$\bar d-d\le\vartheta_+(\Delta_{a,+}+\Delta_{b,+})$ and
$\Delta_a\ge\Delta_{a,-}$. If $\Delta_{a,-}=0$, we use only
the trivial lower bound zero for this second estimate.

\paragraph{The comparison at the upper amount.}
The gain from rejecting $b$ and the loss from taking an earlier
offer both depend on $z=\PP(O>b)$. Estimating them separately
at opposite ends of the interval for $z$ could charge for a loss
at one probability and credit a gain at another. We keep the
same $z$ throughout by majorizing the right side of
\eqref{ran:17} by one quadratic.

We first need an upper bound on $p_*$ in \eqref{ran:17params}.
Use $u_b=(1-\vartheta)(\Delta_a+\Delta_b)$ and write the second
alternative as
\[
 \omega_b\lambda+(1/2-\omega_b)\lambda_b,\qquad
 \omega_b=\min(1/2,2u_b^2).
\]
Since $\lambda\ge\lambda_b$, the expression is nondecreasing in
$\omega_b$. Both rate coefficients are nonnegative, so we may
increase $u_b$ first and then both rates. In the first alternative
we lower $T_0$. Since $p_*\le1-T_0$ and $T_0(0.65)>0.735$,
we have $r_0\ge T_0-c_+>0$. Choose nonnegative lower bounds
$t,\underline r$ on $T_0,r_0$. To obtain an upper bound $\bar H$
on $H_{\rm loss}$, enlarge the interval of maximization to
$[0,V_+-b_-]$. The secant bound in Lemma~\ref{ran:compare}
again reduces the maximum to the two endpoints, where we
increase $z,c$ to $z_+,c_+$.

To replace $L_{\le}=4u_b^3/3$ by an upper bound $\bar L$, we
must check that its multiplier in \eqref{ran:17} is nonnegative.
Indeed, $I\le cr\Delta_b\le cr(b-d)$ and $\lambda\ge w+w^2/2$.
Since $w=r+z$, subtracting at most $r$ from $\lambda$ leaves
at least $z+z^2/2$. Let $\beta$ bound $I/[c(b-d)]$ from below,
using $I_-,c_+,\Delta_{a,+}+\Delta_{b,+}$. A zero upper length
would preclude $b>d$, so even $\beta=0$ suffices in that case.
With these bounds fixed, the right side of \eqref{ran:17} is at most
\[
 \bar L\big((\lambda_+-\beta)_+-z-z^2/2\big)+z\bar H
      -\tfrac12 t(\underline r+c_+z)^2
   =g_0+g_1 z-g_2 z^2/2 ,
\]
where
\[
 \begin{aligned}
 g_0&=\bar L(\lambda_+-\beta)_+-t\underline r^2/2,\\
 g_1&=\bar H-\bar L-t\underline r c_+,\qquad
 g_2=\bar L+tc_+^2 .
 \end{aligned}
\]
We round $g_1$ up and replace a negative $g_1$ by zero, which can
only increase the bound since $z\ge0$. We round $g_2$ down. The
term $tc_+^2$ alone keeps $g_2$ positive since we can take
$t\ge0.735$. The maximum on $[0,z_+]$ occurs at
$v=\min(z_+,g_1/g_2)$. For $z\le v$ the difference in favor
of $v$ is $(v-z)(2g_1-g_2(v+z))/2\ge0$. If $z>v$, then
$g_2v=g_1$ and the difference is $g_2(z-v)^2/2$.
We round $v$ up
in the linear term and down in the subtracted square. To allow for
either sign of $g_0$, we move $t\underline r^2/2$ to the left
of \eqref{ran:17} and round it down, along with $(1-c_+)b_-$.
On the right we round $\bar L(\lambda_+-\beta)_+$ up.

\paragraph{The other two tests.}
To test the surplus bound \eqref{ran:18}, first bound
$Z=(qa+(1-q)s_a/6)/(1+q)$ from below. Replacing $q$ by $q_-$
can only decrease this fraction. After clearing denominators the
difference is $(q-q_-)(a-s_a/3)\ge0$ since $s_a\le a$.
Substituting $a_-$ and $s_{a,-}$ then gives $Z_-$.

If $Z_-\le\Delta_{a,+}$, this test cannot exclude the box.
Otherwise divide \eqref{ran:18} by $Z$. The factor
$1-\Delta_a/Z$ is positive and increases with $Z$, so we may
lower $Z$ to $Z_-$ before multiplying back. Writing
$a-\bar d=(1-\vartheta)\Delta_a-\vartheta\Delta_b$ gives the
necessary inequality
\[
 c_-p_-q_-(Z_--\Delta_{a,+})\le2Z_-((1-\vartheta_-)\Delta_{a,+}-\vartheta_-\Delta_{b,-})_+^2 ,
\]
where $p_-$ is the larger of the lower bounds from \eqref{ran:mass}
and \eqref{ran:29}.

In the last test the two sides of \eqref{ran:31} both increase
with $q$ and $r$. As in the comparison at $b$, we allow the
probabilities to vary together on the two sides. Write $x_0=q_-+r_-$ and
$u=q+r-x_0$. The term $q\bar d+rb$ increases over
$q_-\bar d+r_-b$ by at most $b_+u$, since $\bar d\le b$.

On the right, $c\ge0.72$ and monotonicity of $c/(1-c)$ give
the lower bound $f(q+r)$, where
$f(x)=\sqrt{1+0.72x^2/0.28}-1$. By convexity this is at
least $f(x_0)+lu$ for any $l\le f'(x_0)$. Thus we need allow
at most $(b_+-l)_+(1-x_0)$ for the difference, since
$0\le u\le1-x_0$. Every candidate must therefore satisfy
\[
 q_-\bar d_+ + r_-b_+ - \frac{(1-\vartheta_+)I_-}{c_+}
       +(b_+-l)_+(1-x_0)\ \ge\ f_-(x_0),
\]
where $f_-(x_0)$ is a lower bound on $f(x_0)$. Use a lower bound on
the square root in $f(x_0)$ and an upper bound on it in the
denominator of $f'(x_0)=0.72x_0/(0.28\sqrt{1+0.72x_0^2/0.28})$.
Round the left side up, in particular rounding the subtracted
quotient down. Failure of this test contradicts \eqref{ran:31}.

\subsection{Completeness of the subdivision}

The certificate is a binary tree of boxes. At each internal node
we perform one round of updates and pass all five resulting bounds
to both children. To choose the coordinate to bisect, multiply
the widths in $(w,d,\Delta_a,\Delta_b,\vartheta)$ by $(6,8,4,2,1)$,
respectively. We bisect the interval of largest weighted width,
breaking ties in the listed order. We round the midpoint down to
the grid and include it in both children, so their union covers
the parent box.

At a leaf the certificate specifies a number of rounds from zero
to $25$. For zero rounds we use the range tests alone. Otherwise,
in the last round, we apply the range tests and the three scalar
comparisons of Appendix~\ref{ran:quadratic} after updating $V,M_o,K_O$.
If these tests still allow a candidate, we integrate and test
$r_-\le w_+$ and $I_-\le c_+w_+\Delta_{b,+}$ once more.

The tree generated by \texttt{repro/fo\_prices.py} records which
tests to perform. Within each block a 16-bit word below $32$
specifies a leaf's round count. A word $32+k$ specifies a split,
with $k$ words for the upper half followed by the data for the
lower half.

To verify exclusion, \texttt{Prices/Replay.lean} recomputes every
split and every update from the parent box and its bounds. A leaf
is valid only if a necessary inequality fails. At an internal
node any candidate satisfying the parent bounds belongs to at
least one child and satisfies the bounds passed to it. Exclusion
of both children therefore excludes the parent. Induction gives
exclusion of the initial box and proves Lemma~\ref{ran:finite}.

One can see which comparisons are still needed at the finest
subdivisions by counting the first failed test in the generating
program. Of the $15\,087$ leaves at depth at least $50$ (the
maximum depth is $55$), $5156$ fail the comparison at $b$,
$4071$ the moment test \eqref{ran:31}, $5734$ the surplus
test \eqref{ran:18}, and $126$ the mass test at $d$.
In each of the first three comparisons there are leaves in
the full tree where the rounded sides differ by just one
unit of $10^{-8}$. These counts depend on the order of
testing. The differences measure the precision of the box
exclusions, not the distance between the exact constraints
at a putative extremal game.

\section{Verification of the fixed-offer comparisons}\label{sec:fixnum}

The deficit allowed by the bounds in Section~\ref{fix:ranges}
is a function of a mark $x$ and the log rate $k$ of the label
that supplies it. We must bound it over all $k$ even for
one fixed mark. For the explicit thresholds the resulting
bound enters the integral in \eqref{eq:direct}. For the raised
stream each mark must earn back its own deficit, with the
additional margin in Lemma~\ref{fix:centralcheck}. The certificates
in \texttt{Fixed} cover closed rectangles, including all shared
boundaries.

\subsection{Cutoffs and elementary functions}

\begin{proof}[Verification of Lemma~\ref{fix:cutnum}]
At $\alpha_0=0.9$ the two affine functions of
Section~\ref{fix:cutoff} intersect at $d_*$ with common height
$d_*-TH_c$, where $H_c=H_{\rm cap}(d_*)$. We must check that
$u_\lambda(\alpha_0)<e^\lambda$ and that this height exceeds
$(1+T/2)b_*$ by more than $0.1$.

Divide $[0.04,0.65]$ into $610$ equal rational cells.
Convexity of the exponential and concavity of the logarithm
show that the secant slopes $u_\lambda(\alpha_0)$ and $b_*$
respectively increase and decrease with $\lambda$.
Writing $v=0.723-0.277u$, we have $H_c=v/(1-v(1-q))$.
Each cell check gives $0<u<2$, so $0<v<1$ and $H_c$ decreases
in both $u$ and $q$.
On a cell $[l,L']$, use subscripts $-,+$ for lower and upper
bounds. A lower bound for the claimed gap is
\[
 u_-(1+(1-q_+)H_{c,-})
 -(e^{L'}-1)H_{c,+}-(1+(e^{L'}-1)/2)b_*(l).
\]
For the exponential on $[0,1]$ we use the sum through
degree $14$ as a lower bound and add twice the next term
for an upper bound. Reciprocals suffice for $q$. For
$b_*(l)$ only an upper bound on $\log(1+t)$ is needed,
so we use the alternating polynomial through degree $15$
(its derivative exceeds $1/(1+t)$ by $t^{15}/(1+t)$ for
$t\ge0$). With these rational bounds,
\path{Fixed/NumericalEndpoints.lean} checks $u_+<e^l$ and a gap
strictly greater than $0.1$ on every cell.
\end{proof}

\paragraph{Enclosures.}
For the two comparisons, we represent interval endpoints by
integers in units of $10^{-40}$. Products and quotients round
outwards, including for negative operands. For $|x|\le1$, evaluate
the degree-$36$ Taylor polynomial for $e^x$ exactly, round outwards
and extend each end by one unit, since $e/37!<10^{-40}$.

Consider a rectangle $[l,L']\times[\alpha_-,\alpha_+]$ of
rates $\lambda$ and cutoffs $\alpha$. Both explicit thresholds
are nonincreasing in both parameters. For the pending threshold
this follows from \eqref{fix:Uint} and
$I(s)=\int_0^s e^{-\lambda t}\,dt$ for $s\ge0$. For the spent
threshold $I(s-\alpha)$, the argument can be negative. Even
then, convexity of $t\mapsto e^{-t(s-\alpha)}$ makes its secant
slope from zero to $\lambda$ nondecreasing in $\lambda$. The
spent threshold is the negative of this slope and decreases
with $\alpha$ as well. Denote the lower pair at
$(L',\alpha_+)$ by $(U_-,\bar v_-)$ and the upper pair at
$(l,\alpha_-)$ by $(U_+,\bar v_+)$.

At either corner we bracket each eligibility duration by adjacent
multiples of $10^{-8}$ in $[0,1]$. At the lower endpoint the upper
bound on the threshold must be at most the mark. At the upper
endpoint the lower bound must be at least the mark, unless that
endpoint is one. Both endpoints may be one if the mark stays
eligible. Strict monotonicity makes these tests sufficient, even
at equality. For $x\ge0$ we also have
$0\le r\le h\le1$ and $h\ge\alpha$.

\subsection{Integrating the loss on a mark interval}\label{fix:lossnum}

For a label of log rate $k$, recall that $\theta=1/2+k/12$
and that $b_t(x)$ counts the time before $t$ for which $x$
would have been eligible along the path determined by the
arrival of $d$. Lowering the threshold in \eqref{fix:loss} increases
$(x-W(t))_+$, but also lengthens the time $b_t(x)$ during
which the mark could already have been taken. The multiplier
of the excess decreases with this time, with slope $-1$ below
$\theta$ and $-e^{k-\lambda}$ above it. To bound the multiplier
from above we therefore need \emph{lower} bounds on the two
eligibility durations. On a mark cell $[x_-,x_+]\subset[0,1]$,
invert the upper explicit thresholds $U_+,\bar v_+$ at $x_-$
to get such bounds $r,h$, taking $h\ge r$. They hold throughout
the cell by monotonicity in the mark.

For the raised stream, use this inversion only up to a known lower
bound $z_l$ on the root $z_*$. Up to that mark the optimal and
explicit thresholds agree for each parameter pair. If $x_->z_l$,
add $x_--z_l$ to the lower bounds at $z_l$, capping each result
at one. Above $z_l\ge0$, both the optimal thresholds and the
explicit pair $U_+,\bar v_+$ have slopes at most one by
Section~\ref{fix:choice}. The extended bounds therefore apply to
both pairs, as needed in the subtracted integral below.

There remains a sign issue. With the shortened durations in
place, we want to use the smaller, explicit thresholds in
$(x-W(t))_+$ even for the raised stream. This gives an upper
bound wherever the multiplier is nonnegative. Where it is
negative we must have $t\ge b_t(x)>\theta\ge1/2$. But then less
than half a unit of time remains, and the thresholds still
agree, since $r(z_*),h(z_*)\ge1/2$.

At remaining time $s$ there are two ways the mark can matter.
The offer $d$ may still be pending (probability $s$), or we may
have rejected it when the remaining time $s_D$ exceeded both
$\alpha$ and $s$. Thus the constant term of the multiplier
contributes at most an upper bound on $\theta$ times
\[
 \int_0^1\left[s(x_+-U_-(s))_+
 +(1-\max(\alpha_-,s))(x_+-\bar v_-(s))_+\right]ds .
\]
For each lower threshold $W=U_-$ or $\bar v_-$, let $[s_1,s_2]$ enclose
the duration for which $W(s)<x_+$. Integrate up to $s_1$. The
remaining contribution is at most $(s_2-s_1)(x_+-W(s_1))_+$,
since the time weight is at most one and the excess decreases.

\paragraph{The subtracted term and the survival correction.}
With the durations shortened to $r,h$, write $B$ for the
resulting lower bound on $b_t(x)$. While $d$ is pending we
have $B=(r-s)_+$. If $d$ was rejected with $s_D$ units left,
\eqref{fix:length} gives $B=(\max(r,\min(h,s_D))-s)_+$.
We now integrate the excess twice, with weights $B$ and
$(B-1/2)_+$. The latter bounds $(B-\theta)_+$ from above.
This use of the same $B$ in both terms is justified by
monotonicity of the \emph{combined} multiplier.

Let $\beta$ be the lower limit for $s_D$. For a mark $x$,
explicit thresholds $\widetilde U,\widetilde{\bar v}$ and
$c'\in\{0,1/2\}$, put
\begin{align*}
 J_{\rm pend}(w)&=\int_0^w(w-s)s(x-\widetilde U(s))\,ds,\\
 J_{\rm spent}(c')&=\int_{\beta}^1\int_0^{s_D}
 (\max(r,\min(h,s_D))-s-c')_+(x-\widetilde{\bar v}(s))\,ds\,ds_D .
\end{align*}
In $J_{\rm pend}$ we use only $w\le r$. In $J_{\rm spent}$ the time factor
vanishes for $s>h$ because $r\le h$ and $c'\ge0$.
By construction, $r,h$ are lower bounds on the durations for the
upper explicit thresholds at $x_-$. Monotonicity in $s$ and
continuity at the endpoints give
\[
 \widetilde U(s)\le U_+(s)\le x_-\le x\quad(s\le r),\qquad
 \widetilde{\bar v}(s)\le\bar v_+(s)\le x_-\le x\quad(s\le h).
\]
This is why neither excess in these integrals needs a positive part.

Since the term with $b_t(x)$ is subtracted in \eqref{fix:loss},
we need a lower bound on $J_{\rm pend}(r)+J_{\rm spent}(0)$.
Take $x=x_-$, the upper explicit thresholds and $\beta=\alpha_+$
to minimize the excesses and shorten the interval of integration.
For the positive correction we need an upper bound on
$J_{\rm pend}((r-1/2)_+)+J_{\rm spent}(1/2)$. Take $x=x_+$,
the lower explicit thresholds and $\beta=\alpha_-$, and multiply
by an upper bound on $1-e^{k-\lambda}$.

For \eqref{fix:J}, use zero if $r\ge1/2$.
Otherwise, use upper bounds on $\lambda,H$ and lower bounds on
$\alpha,h,x$. For the raised stream, $\alpha$ and $h$ are both at least
$1/2$. The coefficient of $(H-x)_+$ vanishes, so
$J_{\rm pair}(x)\le\lambda/240\le\theta\lambda/120$.
Thus, for the raised stream with $r<1/2$, we can add $\lambda/120$
to the factor multiplied by $\theta$.

\paragraph{Evaluating the spent integral.}
For $j=1,2$, put
\[
 \Psi_j(w)=\frac1{j!}\int_0^w(w-s)^j(x-\widetilde{\bar v}(s))\,ds .
\]
The inner integral in $J_{\rm spent}$ depends on $s_D$ both
through its upper limit and through $\max(r,\min(h,s_D))$.
If $h\le\beta$, the latter is always $h$ and the integrand
vanishes beyond $h$. This gives
$J_{\rm spent}(c')=(1-\beta)\Psi_1((h-c')_+)$.

Otherwise put $w_r=(r-c')_+$ and $w_h=(h-c')_+$ and split
$[\beta,1]$ at $r,h$, omitting empty pieces. On the last piece
the inner integral is constant at $\Psi_1(w_h)$. On the middle
piece it is $\Psi_1((s_D-c')_+)$. Since $\Psi_2'=\Psi_1$ and
$\Psi_1(0)=0$, its integral from $\max(\beta,r)$ to $h$ is a
difference of $\Psi_2$ values.

On the first piece, $s_D<r$, the inner integral is $\Psi_1(w_r)$
unless $s_D<w_r$. In the latter range an antiderivative in
$s_D$ is
\[
 \int_0^{s_D}(s_D-s)(w_r-s)(x-\widetilde{\bar v}(s))\,ds ,
\]
as differentiation shows. When $\beta<w_r$, evaluating at
$w_r$ and $\beta$ gives $(w_r-\beta)\Psi_1(w_r)$ less the
correction in the last line below. Combining the pieces gives
\begin{align*}
 J_{\rm spent}(c')={}&(r-\beta)_+\Psi_1(w_r)+\Psi_2(w_h)
 -\Psi_2((\max(\beta,r)-c')_+)\\
 &+(1-h)\Psi_1(w_h)-
 \int_{\beta}^{\max(\beta,w_r)}(s-\beta)(w_r-s)(x-\widetilde{\bar v}(s))\,ds .
\end{align*}

All the remaining time integrals have polynomial weights of
degree at most two. We can evaluate them without a time grid.
For $j=0,1,2$ compute
\[
 M_j(w)=\int_0^w s^j e^{-\lambda s}\,ds,\qquad
 I_j(w)=\int_0^w s^j I(s)\,ds
       =\frac{w^{j+1}/(j+1)-M_j(w)}{\lambda}.
\]
Starting from $M_0(w)=I(w)$, use
$\lambda M_j(w)=j M_{j-1}(w)-w^je^{-\lambda w}$ for $j>0$.
Indeed, the right side vanishes at zero and has derivative
$\lambda w^je^{-\lambda w}$.
For the spent moments use $\bar v_{\rm lin}(s)=-u+e^{\lambda\alpha}I(s)$.
For the pending moments use \eqref{fix:prices} and split at
$\alpha$. In the terms involving $s_\alpha$ expand the weight in
powers of $s-\alpha$. Only degrees zero and one multiply
$sU_{\rm lin}$, so these moments suffice.

\paragraph{A common affine estimate.}
The gain in \eqref{fix:tangent} or \eqref{fix:centralgain}
comes from a decision made without knowing the pending
amounts. Its tangent must be valid at the mean of each
label even if its possible marks lie in widely separated
cells. We therefore fix $(w,\widetilde a_i)$ on $[0,1]$, using the
same pair also for all $k\in[k_-,k_+]\subset[0,L']$ with
$0<k\le\lambda$ on the rectangle in question.

To bound $a_i^*$ from below, use $K^2/(p_i k)=e^k(e^k-1)/k$.
Both factors are increasing, so evaluate them at $k_-$, using
the limiting value one at zero. The variance factor is bounded
below by the smaller value of $t(1-t)$ at
$t=\alpha_-/[1+(e^{k_+}-1)(1-\alpha_-)]$ and $t=\alpha_+$.
Take this lower bound on $a_i^*$ as $\widetilde a_i$ before
forming the tangent. In both comparisons we check that $w$
and the lower bound on the slope are nonnegative.

\subsection{The direct integral bound}

The direct comparison allows a deficit at some marks.
At each rank we have to allow for the worst mark, but we
can offset a deficit at one rank by a surplus at another.
The minimizing mark may change abruptly with rank, rate or
cutoff. Instead of tracking it, we bound the curvature from
above uniformly in the mark. Subtracting a common quadratic
then gives concave functions, whose infimum is again concave.
This requires a fixed family throughout the rectangle.

\paragraph{A common upper bound on the remaining loss.}
We take $c_+=0.72263539$ in \eqref{eq:direct}. First replace
the loss still to be charged at $x$ by a function $\mathcal D(x)$
valid throughout the rectangle. In the subsequent interpolation
no change of the loss estimate with either parameter will then
have to be accounted for.

On each rectangle enclose $H_0=H_{\rm cap}(\max(0.72q,u))$
and $1\le G\le1+\lambda H_0$. Use $H=H_0$ in \eqref{fix:J}.
To avoid estimating repeated occurrences of $H_0$ separately in
\eqref{fix:tangent}, let $P'=T/(1-\alpha)$ and group the terms
before rounding,
\[
 L_*-\sigma_iH_0
 =\max\{1+P'/2+(P'-\sigma_i)H_0,\,
  1+T/2+\alpha N/2+(N-\sigma_i)H_0\}.
\]
If $\alpha_-<1/2\le\alpha_+$, enclose both formulas for $N$ in
Lemma~\ref{fix:variance} and use the smallest interval containing
both enclosures. Otherwise use the applicable formula.

On each mark cell, maximize the upper bounds for the right side
of \eqref{fix:debit} over all label-rate cells and zero to get
$\mathcal D$. For this purpose it suffices to multiply the positive
part of $\mathcal L_i+J_{\rm pair}-\mathcal T_i$ by an upper bound
on $p_i$. At shared endpoints use the larger adjacent bound. All
four corners use this same function on the full interval $[0,1]$.

\paragraph{Error estimates.}
Write
\[
 \psi(s,x)=s(U(s)-x)_++(1-s)(\bar v(s)-x)_+,\qquad
 \widetilde A_\rho(x)=A_\rho(x)+c_+(1-e^{-\rho})x .
\]
Here $U,\bar v$ are the explicit thresholds, and $\rho$ measures
rank across all ordinary sources as in Proposition~\ref{prop:direct}.
At each corner of a rectangle we integrate
$\mathcal S_\rho(s)\psi(s,x)$ in time, where
$\mathcal S_\rho(s)=e^{-\rho(1-s)}$, using $n_t$ equal midpoint
cells. At each rank we minimize $\widetilde A_\rho(x)-\mathcal D(x)$
over marks using cells of maximum width $\Delta_x$. We then
integrate in rank by the trapezoid rule with $n_\rho$ equal cells
and interpolate in $\lambda$ and $\alpha$.

At each step we need a lower bound, but the direction of the
curvature estimate changes. A midpoint value can overestimate
the mean on a concave piece. A secant can overestimate the
function on a convex piece. Hence we need a \emph{lower} bound
on the second derivative in time and \emph{upper} bounds in the
other four variables. We use
\begin{equation}\label{fix:errors}
 (M_t,M_x,M_\rho,M_\lambda,M_\alpha)=(6,7,1/12,5,7).
\end{equation}
Specifically, the second time derivative of $\mathcal S_\rho\psi$
is at least $-M_t$, and the second derivatives of $\widetilde A_\rho$
in mark and rank are at most $M_x,M_\rho$, respectively. We
interpret these bounds in a way that allows for corners. An
upper bound $M$ in $y$ means that subtracting $My^2/2$ gives a
concave function. A lower bound $-M$ means that adding $My^2/2$
gives a convex function. The former bound thus survives taking
the infimum over marks.

\emph{Time.}
We have $0\le\psi\le s$. By \eqref{fix:prices},
\[
 (sU)'=I(s)+s_\alpha e^{-\lambda s_\alpha}.
\]
Both terms increase weakly since $\lambda s_\alpha\le1$.
Thus $sU-sx$ is convex, and so is its positive part $s(U-x)_+$.
The latter is nondecreasing, hence its product with
$\mathcal S_\rho$ is also convex.

For the spent term put $v=\bar v(s)$. Before taking the positive
part, the second time derivative of $(1-s)\mathcal S_\rho(s)(v-x)$ is
\[
 \mathcal S_\rho(s)\big[
 (2\rho(1-s)-\lambda(1-s)-2)v'
 -\rho(2-\rho(1-s))(v-x)\big].
\]
The coefficient of $v'$ in brackets is at least $-3$. If $v\le0$,
then $0<v'\le e^{0.65}<2$ and the remaining term is nonnegative.
If $v\ge0$, then $v'\le1$ and the remaining term is at least
$-2\rho$ since $v\le1$. In both cases the derivative is bounded
below by $-6$. Adding $3s^2$ gives a convex function, and its maximum
with $3s^2$ gives the same bound after taking the positive part.

\emph{The cost of taking a positive part.}
For the time estimate an upward jump of the slope did no harm.
In the other coordinates even $(W(s)-x)_+$, as a function
of $x$, has no finite upper second derivative bound at
$x=W(s)$. On an interval of marks of width $\delta$ the
secant error there can be of order $\delta$. But if the
threshold traverses that interval in time $O(\delta)$, the
integrated error is again of order $\delta^2$. We give the
constant, allowing the rate or cutoff to vary in place of
the mark.

Let $p<q$ be endpoints of the varying parameter and
$r=a p+b q$, where $a,b\ge0$ and $a+b=1$. Suppose the untruncated
term $w_t(s)P_t(s)$, with $0\le w_t(s)\le1$, has upper second
derivative bound $M(s)\ge0$ in $t$. Assume $w_t,P_t$ are continuous
in $s$ and $M$ is integrable. Suppose also
$0\le P_p(s)-P_q(s)\le\epsilon=K(q-p)$ and $P_p$ increases
in $s$ with slope at least $m>0$. We claim that replacing $P_t$
by $(P_t)_+$ adds at most $K^2/m$ to the upper bound after
integration in $s$.

Indeed, the secant at $r$ exceeds the untruncated value by at most
$M(s)ab(q-p)^2/2$. If $P_q(s)\ge0$, taking positive parts leaves
the secant unchanged and can only increase the value at $r$.
If $P_p(s)\le0$, the truncated secant vanishes. In the remaining
case write $P=P_p(s)>0>P_q(s)$. The entire truncated secant is
at most $aP$. Relative to the untruncated secant, only the right
endpoint increases, by a weighted amount at most $b(\epsilon-P)$.
Thus the extra error is bounded by both quantities, giving
\[
 \min\{a P_+,b(\epsilon-P)_+\}.
\]
Split the time interval where $P_p$ crosses $b\epsilon$, using
the nearer endpoint if it never crosses. At distance $u$ to the
left the error is at most $a(b\epsilon-mu)_+$, and at distance
$u$ to the right it is at most $b(a\epsilon-mu)_+$. The two
triangle areas sum to at most
$(ab^2+ba^2)\epsilon^2/(2m)=ab\epsilon^2/(2m)$, as claimed.

\emph{Mark and rank.}
The estimate following \eqref{fix:Uint} gives
$U'\ge1/2-\lambda/3\ge1/4$. Also
$\bar v'\ge e^{-\lambda}\ge(1-\lambda/2)^2\ge1/3$.
For $W=U$ or $\bar v$, the secant error of $(W(s)-x)_+$ in the
mark $x$ is bounded by $a(W(s)-p)_+$ when $W(s)\le r$ and
by $b(q-W(s))_+$ when $W(s)\ge r$. The time weights are at
most one. Splitting at $W(s)=r$ as above gives an error of at
most $[a(r-p)^2+b(q-r)^2]/(2m)=ab(q-p)^2/(2m)$ for a time
slope at least $m$. The two curvature bounds sum to $4+3=7$.

For ranks $p<q$ we have
$\mathcal S_p(s)-\mathcal S_q(s)\le(q-p)(1-s)$ by
$e^{-z}\ge1-z$. Thus the rank derivative of
$\mathcal S_\rho(s)\psi(s,x)$ increases by at most
$(q-p)(1-s)^2s$, since $\psi\le s$. Integrating gives
$\int_0^1(1-s)^2s\,ds=1/12$ for the curvature bound.
The remaining term $c_+(1-e^{-\rho})x$ is concave in $\rho$.

\emph{Rate and cutoff.}
The interval of ranks varies with $\lambda$. Set
$\rho=\lambda z$ to fix the integration interval. We seek upper
bounds on the second derivatives in $\lambda$ and $\alpha$
separately for
\[
 (1-c_+)u+U(1)-c_+ +
 \int_0^1\inf_{0\le x\le1}\lambda[\widetilde A_{\lambda z}(x)-\mathcal D(x)]\,dz .
\]
Below the cutoff the spent term contributes zero to
$A_{\lambda z}$ for all $x\ge0$. There we can replace the spent
threshold by $s-\alpha$ without changing the positive part.
This preserves the lower bound on the time slope and simplifies
differentiation in the parameters. For $s>0$ the two thresholds
$W=U$ or $\bar v$ now satisfy
\[
 -1/2\le W_\lambda\le0,\quad W_{\lambda\lambda}\le1/3,\quad
 -1\le W_\alpha\le0,\quad U_{\alpha\alpha}\le1/s,\quad
 \bar v_{\alpha\alpha}\le0 .
\]
In \eqref{fix:Uint}, $U$ integrates $e^{-\lambda t}$ with weight
$(s-t)/s$ on $[0,s]$ and an additional weight $t/s$ on
$[0,s_\alpha]$. The total weight at each $t$ is at most one.
The rate slope of the exponential lies in $[-t,0]$ and its
upper second derivative bound is $t^2$. Integrating these
bounds on $[0,1]$ gives $1/2$ and $1/3$. The same bounds apply
to $I(s-\alpha)$ above the cutoff, and the linear extension below
is constant in the rate. The cutoff derivatives are
$U_\alpha=-s_\alpha e^{-\lambda s_\alpha}/s$ and
$\bar v_\alpha=-e^{-\lambda s_\alpha}$, continuous across the join.

For the rate, the product rule applied to
$\mathcal S_{\lambda z}(W-x)$ gives an upper second derivative
bound $1+2(1/2)+1/3=7/3$ since $W-x\le1$. The time weights
$s,1-s$ sum to one. For the cutoff the weights are fixed, and
the factor $s$ cancels $1/s$. Taking positive parts costs at most
$7/4$ for the rate and $7$ for the cutoff by the secant estimate,
with $K=1/2$ and $K=1$ respectively.

We still need to account for the factor $\lambda$ from the
change of variables. For
$f(\lambda)=\widetilde A_{\lambda z}(x)-\mathcal D(x)$, multiplying
by $\lambda$ multiplies the secant error at $r$ by $r$ and adds
$ab(q-p)(f(q)-f(p))$. The integral $A_{\lambda z}$ is nonincreasing
in $\lambda$ because the weight and both thresholds are. Since
$\mathcal D$ is fixed and $c_+(1-e^{-\lambda z})x$ is concave
with slope at most $c_+$, we have $f(q)-f(p)\le c_+(q-p)$.
Thus the extra term contributes at most $2c_+$ to the upper
second derivative bound. Finally, $e^{0.65}\le 1/(1-0.65)<3$.
In $u=\int_0^\alpha e^{\lambda t}\,dt$ the rate curvature
of the integrand is therefore at most $3t^2$, giving
$\partial_\lambda^2u\le1$. Also
$\partial_\alpha^2u=\lambda e^{\lambda\alpha}\le0.65\cdot3<2$.
The resulting bounds, uniform in $x,z$, are
\begin{align*}
 (1-c_+)+1/3+2c_+ +0.65(7/3+7/4)&<5,\\
 2(1-c_+)+1+0.65(1+7)&<7.
\end{align*}
They pass through the infimum and the integral as required.

\paragraph{Using the bounds.}
At each rank node $\rho=j\lambda/n_\rho$, round $\rho$ up in
$e^{-\rho(1-s)}$ and down in $c_+(1-e^{-\rho})x$. Both terms
then err on the low side. Use lower bounds for the thresholds
at the exact time midpoints. The midpoint sum itself can
overestimate the time integral by at most $M_t/(24n_t^2)$,
by the midpoint inequality applied after adding $M_ts^2/2$.

For the remaining variables we use two versions of the secant
estimate. If $f(y)-My^2/2$ is concave on a cell $[a,b]$, the
secant of $f$ exceeds $f(y)$ by at most $M(y-a)(b-y)/2$.
On a cell of width $\Delta$ this costs $M\Delta^2/8$ at
worst and $M\Delta^2/12$ on average.

For marks we are taking a minimum, so we need the first
estimate. On the interior of a mark cell we subtract a constant
$\mathcal D$ from $\widetilde A_\rho$. Using the larger adjacent
value of $\mathcal D$ at a shared endpoint can only decrease
the secant. Thus the smaller endpoint bound less
$M_x\Delta_x^2/8$ works throughout the cell.

For ranks we are integrating, so the mean estimate suffices.
Take the minimum over marks at each rank node and use the
trapezoid rule. Since the time and mark errors are uniform,
the total deduction is
\[
 \frac{M_t}{24n_t^2}+\frac{M_x\Delta_x^2}{8}
             +\frac{M_\rho\lambda^2}{12n_\rho^2}
\]
for the \emph{mean} in rank. Multiply the corrected mean by
$\lambda$ and add $(1-c_+)u+U(1)-c_+$ at each corner.
Applying the pointwise secant estimate in the two parameter
coordinates in turn gives a lower bound on the whole rectangle.
It is the minimum of the four corner lower bounds less
\[
 \frac{M_\lambda(L'-l)^2+M_\alpha(\alpha_+-\alpha_-)^2}{8}.
\]

\begin{proof}[Verification of Lemma~\ref{fix:directcheck}]
The three parameter ranges are subdivided as follows.
\[
 \begin{array}{llr}
 \toprule
 \lambda&\alpha&\text{rectangles}\\
 \midrule
 {[0.04,0.455]}&[0.1,0.565]&52\\
 {[0.04,0.455]}&[0.64,0.9]&66\\
 {[0.455,0.65]}&[0.1,0.9]&255\\
 \bottomrule
 \end{array}
\]
The three trees in \texttt{tools/direct\_cert.py} specify which
rectangles to split. At each split we bisect in
$\lambda$ when $2(L'-l)>3(\alpha_+-\alpha_-)$ and in $\alpha$
otherwise, rounding the split down to a multiple of $10^{-8}$.
At depth $j$, starting at zero, put
$b=\min\{5,\max\{0,\lfloor(j-5)/2\rfloor\}\}$.
Use $n_x=64\cdot2^b$ equal mark cells of width $\Delta_x=1/n_x$
and $n_k=12\cdot2^b$ label-rate cells on $[0,L']$ with endpoints
$iL'/n_k$ rounded down in units of $10^{-40}$. The time and rank
grids have sizes
\[
 (n_t,n_\rho)=
 \begin{cases}
 (50,24),& j\le6,\\
 (100,32),& j=7,8,\\
 (200,64),& j\ge9 .
 \end{cases}
\]

At each corner and rank node the same time midpoints serve for
all marks. Scanning the mark endpoints in descending order lets
us evaluate all positive parts in one pass. When a midpoint
threshold first exceeds the mark, add its weight and its weighted
threshold to two running sums. At mark $x$, the second sum minus
$x$ times the first gives the sum of weighted positive parts.
After adding the linear correction and subtracting $\mathcal D$,
we check the proposed lower bound for that rank at every mark
endpoint.

The proof in \path{Fixed/DirectPackedCorner.lean} joins consecutive blocks
of rank samples before applying the trapezoid estimate. Thus only
the two outer endpoints receive half weight. On each rectangle
the certificate checks that all four corner estimates exceed
$10^{-6}$ plus the two interpolation errors. Joining at the split
points as in \path{Fixed/DirectCoverAssembly.lean} proves the strict
inequality on all three ranges.
\end{proof}

\subsection{The raised stream}

\begin{proof}[Verification of Lemma~\ref{fix:params}]
To locate the zero of $C_1$ on
$[0.04,0.455]\times[0.5,0.64]$, we need two moments of
eligible time. Neither requires integrating a threshold
function. Indeed, once we know how long the mark is
eligible with $d$ pending and after rejection (durations
$r$ and $h$), only the arrival time of $d$ remains random
in \eqref{fix:length}.

We use $r$ itself as a parameter for the mark, increasing
from $\alpha$ towards one. For $r\le h$ the two moments,
averaged over the arrival time of $d$, are
\begin{align*}
 \bar L&=r^2/2+(1-\alpha)h-(h-\alpha)_+^2/2,\\
 R_2&=\frac{r^3-(r-\alpha)_+^3+h^3-\max(r,\alpha)^3}{6}
 +\frac{(r-\alpha)_+r^2+(1-h)h^2}{2}\qquad(h\ge\alpha).
\end{align*}
For $h<\alpha$, use $R_2=r^3/6+(1-\alpha)h^2/2$.
Write $\mathcal C(q,\alpha,r,h)$ for $C_1$ in \eqref{fix:C1}
using these moments. By \eqref{fix:length}, $L_x$ is nondecreasing
in $r,h$ and nonincreasing in $\alpha$. Thus
$\mathcal C$ is nonincreasing in $r,h$ and nondecreasing in
$\alpha$. At fixed lengths it increases in $q$, since the
coefficient of $q$ is $g_0-R_2>0$ by $R_2\le1/2<g_0$.

For $x=U_{\rm lin}(r)$ we have $r(x)=r$ and $h(x)\ge r$. At $r=\alpha$,
use $q\ge0.61$ and $h\le1$ to get
\[
 C_1(x)\ge\mathcal C(0.61,\alpha,\alpha,1)
 =0.72\cdot0.61-1/2+0.39/6>0 .
\]
At $r=0.99$ use $q\le1$ and $h\ge r$ to get
$C_1(x)\le\mathcal C(1,\alpha,r,r)=0.72-r+\alpha^2/2<0$.
The spent duration varies continuously with $r$, so the sign
change gives a root at a duration below one. Its mark is positive
since $U_{\rm lin}$ increases from zero and $r\ge\alpha>0$.

At $\alpha=1/2$ we need a sharper upper bound on the root to
solve \eqref{fix:G}. A lower bound on the spent duration at a
trial mark will give an upper bound on $C_1$ there.
Put $c_\lambda=1/2-I(1/2)$, which increases with $\lambda$.
Solving \eqref{fix:prices} gives, for $x=U_{\rm lin}(r)$,
\[
 1-\lambda x=(1-c_\lambda/r)e^{-\lambda(r-1/2)},\qquad
 h(x)=\min\{1,r-\lambda^{-1}\log(1-c_\lambda/r)\}.
\]
On each rate interval $[l,L']$, choose $1/2\le r\le h_0\le1$
with $r<1$. The trial mark $x=U_{\rm lin}(r)$ varies with
$\lambda$, but $r,h_0$ are fixed. Check
\begin{align*}
 h_0&\le r+c_l/(rL'),&
 \mathcal C(e^{-l},1/2,r,h_0)&\le0.
\end{align*}
Also check
\begin{align*}
 u_{L'}(1/2)&<u_l(0.565)(1-c_{L'}/r)e^{-L'(r-1/2)} .
\end{align*}
Since $-\log(1-t)\ge t$, the first inequality ensures
$h_0\le h(x)$. The second then gives $C_1(x)\le0$. Thus at
$\alpha=1/2$ we can use this trial duration in place of $0.99$
as the right endpoint, giving $z_*\le x$.
In the last inequality the right side is a lower bound for
$u_\lambda(0.565)(1-\lambda x)$, hence also for
$u_\lambda(0.565)(1-\lambda z_*)$. This proves the required
strict bound. The $13$ intervals and pairs $(r,h_0)$ are given
in \path{Fixed/Parameters.lean}. For example the first interval is
$[0.04,0.14375]$ with $(r,h_0)=(0.821,0.863)$.
These tests use the same rational exponential bounds as
Lemma~\ref{fix:cutnum}.
\end{proof}

\begin{proof}[Verification of Lemma~\ref{fix:centralcheck}]
On each rectangle we bracket $z_*$ uniformly. For the lower
endpoint $z_l$ we need a lower bound on $C_1(z_l)$, so we take
$q_-$, $\alpha_-$ and upper duration bounds from $(U_-,\bar v_-)$.
For the upper endpoint $z_h$ we take $q_+$, $\alpha_+$ and
lower duration bounds from $(U_+,\bar v_+)$. The monotonicities
above justify these choices. Checking $C_1(z_l)>0$ and
$C_1(z_h)<0$ gives the bounds needed in \eqref{fix:scale} and
Appendix~\ref{fix:lossnum}. Enclose $H_0,G$ using \eqref{fix:inputs}
and \eqref{fix:scale}, and $\lambda-k$ by $[(l-k_+)_+,L'-k_-]$.
Interval arithmetic now gives bounds on the constant and slope
in \eqref{fix:centralgain}.

For a mark $x$ we can now subtract the loss from the affine
gain. The latter is smallest at the left endpoint of its cell.
If the difference is too small, the mark must earn the rest
as it is raised towards $z_*$. There is little compensation
near $z_*$ and none above it.

Accordingly we test the cells of $[0,1]$ from right to left.
On reaching a cell we have a lower bound on the integral of
$C_1/p_i$ from its right endpoint up to $z_l$ (zero above $z_l$).
This much is available to \emph{every} mark in the cell. Only
after the test do we credit the cell itself. For
$[x_-,x_+]\subset[0,z_l]$ its contribution is at least
\[
 (x_+-x_-)\min\{5,\underline C/\overline p\},
\]
where $\underline C$ is the larger of zero and our lower
bound on $C_1(x_+)$, and $\overline p$ bounds $p_i$ above.
Indeed $C_1$ is nonnegative and nonincreasing up to $z_l$.
We round the quotient and product down and may truncate the
quotient at $5$. Cells straddling $z_l$ contribute nothing
to this lower bound.
The test at each step is that the affine gain plus the
accumulated integral exceeds the loss bound by at least
$10^{-6}$. The $78$ rectangles in
\texttt{repro/fixed-plan.json} use between $256$ and $8192$ equal
mark cells each. The same file gives the subdivisions of $[0,L']$
and the tangent choices. There are $1391$ label-rate intervals
across the rectangles. The checks cover each mark and rate
interval without gaps. Together the rectangles cover
$[0.04,0.455]\times[0.5,0.64]$, as required in
Lemma~\ref{fix:centralcheck}.
\end{proof}

\paperpart{Evaluation of the sharp ratio}{part:ratio}
\section{The finite and Poisson models}\label{sec:recursions}
By Theorem~\ref{thm:main}, it suffices to evaluate the infimum
$C$ for one constant and IID draws. We call the draws ordinary
offers. For IID offers alone, Hill and Kertz~\cite{hill} determined the
sharp ratios at fixed horizons, Kertz~\cite{kertz} identified
their limit, and Correa et al.~\cite{correa} proved the uniform
guarantee. Adding a known constant gives the prophet a sure minimum.
The player can always ignore the constant, but the example
of~\cite{separation} shows that the ratio can fall below the IID
guarantee of about $0.745$.

For $n\ge1$, take $n$ independent copies of a nonnegative integrable
random variable $X$ and one constant
$d\ge0$. The labels distinguish the constant from a draw equal
to $d$. Write $U_n$ for the player's value in this game.
With $P_{n+1}=\E\max(d,X_1,\ldots,X_n)$, put
\[
 c_n=\inf_{d,X:\,P_{n+1}>0}\frac{U_n}{P_{n+1}},
 \qquad C=\inf_{n\ge1}c_n .
\]
Thus $n$ counts the ordinary draws, and $n+1$ counts all offers.

If each draw exceeds $d$ with probability $\lambda/n$, the
number that do so converges in law to a Poisson variable of
mean $\lambda$. Assigning independent uniform times to the
offers gives the required random order and suggests the
following limiting problem, related to the IID problem with
Poisson arrivals studied by Allaart~\cite{allaart}
(see also~\cite{harb,kehnekess}).

Ordinary offers arrive on $[0,1]$ according to a Poisson process
of rate $\lambda_0>0$, independently of the uniform arrival
time of $d$. Their values are independent copies of a
nonnegative integrable random variable $Y$, independent of
the times. The player knows $d$, $\lambda_0$ and the law
of $Y$, and observes the arrival times as well. Denote the
optimal stopping value and the expected maximum by $\Upois$ and
$\Ppois$, respectively, and put
\[
             \Cpois=\inf_{\lambda_0,d,Y:\,\Ppois>0}\frac{\Upois}{\Ppois}.
\]

\begin{theorem}\label{thm:ratio}
The ratio $C$ satisfies
\[
 \begin{aligned} C&\ge\certlow,\\ C&<\certhigh.\end{aligned}
\]
In particular, $C=\certrounded$ to 28 decimal places. Moreover, $C=\lim_{n\to\infty}c_n=\Cpois$.
\end{theorem}

The interval in Theorem~\ref{thm:ratio} has width less than
$1.4\cdot10^{-29}$. Write $\cstar$ for its lower endpoint.

\paragraph{Comparison and bounds.}
With Poisson arrivals we no longer have to count the remaining
draws (Lemma~\ref{lem:poissonbellman}). We may also discard
ordinary arrivals worth at most $d$ (Lemma~\ref{lem:reduce}).
For each such reduced instance of positive rate,
Proposition~\ref{prop:reverse} bounds $\limsup_n c_n$ by its ratio. The harder direction
is to rule out worse ratios in finite games. The comparison in
Proposition~\ref{prop:finite} matches draws by their chance of beating
their rivals and adjusts the Poisson rewards. The prophet earns
exactly as much and the player earns no more. This gives equality
of the two infima (Corollary~\ref{cor:equal}).

The Poisson example in Appendix~\ref{sec:upper} gives the upper
bound in Theorem~\ref{thm:ratio}. It offers a rare jackpot.
For a whole range of lesser rewards, stopping and waiting are
so close in value that the player gains little by choosing
well. The prophet can always take the best lesser reward if
the jackpot never comes.

For the lower bound we keep only Poisson draws above the constant
(Lemma~\ref{lem:reduce}) and rank them by percentile, breaking
ties at random. At a fixed
rate the times and ranks have the same distribution under every
law (Appendix~\ref{sec:ranks}). A rule using only these data
therefore selects from each range of ranks equally often under
every law.

We aim to select from each range a fixed fraction as often as the
prophet does (Lemma~\ref{lem:rank-selection}). Near the rate of our example
we match \emph{differences} first. We take the first eligible
offer and make better ranks eligible earlier. As we slide an
interval towards better ranks, the probability that the prophet
selects from it increases. We choose the admission times so that
our probability rises by the prescribed fraction of that increase
(Appendix~\ref{sec:strategy}).

Any shortfall is now the same per unit of rank everywhere.
We arrange to take the constant exactly as often as required.
Since the prophet always takes something, a shortfall anywhere
would put our overall probability of taking something below
the target fraction. Only this probability remains to be checked
(Lemma~\ref{lem:rank-mass}). The certified bounds for the example
and for the rules over all rates
(Propositions~\ref{prop:upper} and~\ref{prop:all-rates}) agree to
28 decimal places.

The same estimates restrict the rates at which the ratio
can approach $C$ (Proposition~\ref{prop:localize}). This gives
the uniform bound on $c_n-C$ in Theorem~\ref{thm:finite}.

Appendix~\ref{app:numerics} gives the numerical bounds used in
the two comparisons with the endpoints of Theorem~\ref{thm:ratio}.
The quantile and the admission times are specified in
Appendices~\ref{app:data} and~\ref{app:critical-schedule}.

\subsection{The finite recursion and one ordinary offer}\label{sec:finiterec}
We write $U_n(X,d)$ and $P_{n+1}(X,d)$ when specifying the law and the constant.
The ratio is invariant under a common change of scale. Even
taking the first offer gives
\[
       P_{n+1}\ge U_n\ge\frac{d+n\E X}{n+1}\ge\frac{P_{n+1}}{n+1},
\]
so $0<c_n\le1$.

With two draws, even an offer above $d$ can call for opposite
decisions according to whether the constant is still to come.
For example, let $d=1$ and let each draw pay $4$ with probability
$1/4$, $1.25$ with probability $1/10$, and zero otherwise.
Suppose the first ordinary draw pays $1.25$. If we have already
declined the constant, we should accept $1.25$, since the last draw is
worth only $1.125$ on average. If the constant is still to come,
we should wait. Even taking the last draw only if it arrives
before the constant and beats it, and taking the constant
otherwise, is worth $1+\tfrac12\E(X-1)_+=1.3875$.

With $k$ ordinary offers still to come, write $U_k$ for the
optimal expected reward if the constant is pending and $V_k$
if it has been rejected. No other information about past
observations is needed, since the remaining draws are IID and
their order, including the constant if present, is uniform.
This extends the two-state calculation of
\cite[Sections 2.1--2.2]{separation} to arbitrary reward laws.

For an ordinary draw with continuation value $z$, the optimal
decision gives expected reward
\[
 \mathcal M_X(z)=\E\max(X,z)\qquad(z\ge0).
\]
After rejection of $d$, each draw reduces $k$ by one. While
$d$ is pending, the next arrival is an ordinary draw with
probability $k/(k+1)$. With the remaining probability it is
$d$ itself, in which case rejection leaves \emph{all} $k$ draws
available. Conditioning on this arrival gives
\begin{equation}\label{eq:finitebellman}
 V_0=0,\quad U_0=d,\quad V_k=\mathcal M_X(V_{k-1}),\qquad
 (k+1)U_k=k\mathcal M_X(U_{k-1})+\max(d,V_k)\quad (k\ge1).
\end{equation}
The optimal online value is $U_n$. The map $\mathcal M_X$ is nondecreasing and $1$-Lipschitz, since $|\max(x,z)-\max(x,z')|\le|z-z'|$.

\begin{proposition}\label{prop:one}
$c_1=3/4$.
\end{proposition}
\begin{proof}
If the ordinary offer comes first, the player can obtain the maximum by taking it whenever it beats $d$. If the constant comes first, the player must compare $d$ with $\E X$. The prophet's value is $P_2=\mathcal M_X(d)$. Since the two orders are equally likely,
\[
 U_1=\tfrac12P_2+\tfrac12\max(d,\E X)\ge\tfrac34P_2,
\]
where the inequality follows from $P_2\le d+\E X\le2\max(d,\E X)$.

For sharpness, make the player indifferent when the constant comes first and let $P_2$ approach $d+\E X$. Take $d=1$ and let $X$ pay a jackpot $H\ge1$ with probability $p=1/H$ and zero otherwise. Then $\E X=1$, $P_2=2-p$, and $c_1P_2\le U_1=(P_2+1)/2\le3/2$. For $0<p\le1/2$ we have $(3/4+p)(2-p)\ge3/2$, so $c_1\le3/4+p$. Since $p$ can be arbitrarily small, $c_1\le3/4$.
\end{proof}

\subsection{Ranks and the reduction}\label{sec:ranks}
In the Poisson model above, ordinary offers arrive at rate $\lambda_0$
with the law of $Y$. There is no running reward. Unlike the bounded streams of
Proposition~\ref{thm:restricted}, the marks need only be
nonnegative and integrable.

For a rule that works for every law, a prescription such as
\emph{accept the best tenth of the draws} must have the same
meaning even for a constant reward. More generally we want
to observe a uniform rank along with each ordinary reward,
with the best fraction $q$ corresponding to ranks at most $q$
for every $q$. We also need to go the other way and recover
the reward from the rank. These two requirements allow us
to analyze the selection probabilities once and then use
them with different reward functions.

Write $Y$ for a generic ordinary reward in either model.
If $Y=y$, the mass strictly above $y$ must precede it and
the mass strictly below $y$ must follow it. This leaves an
interval of length $\PP(Y=y)$. Choose uniformly in that
interval by drawing an independent $\xi$ uniformly on $[0,1]$
and setting
\begin{equation}\label{eq:randomrank}
 \zeta=\PP(Y>y)+\xi\PP(Y=y).
\end{equation}
The player evaluates the probabilities under the known law of
$Y$, holding $y$ fixed. For example, if $Y$ takes values $5$ and
$2$ with probabilities $0.3$ and $0.7$, the conditional ranks
are uniform on $[0,0.3]$ and $[0.3,1]$, respectively. A rule
accepting the best tenth then takes a third of the fives and
none of the twos.

To verify uniformity, fix $q\in(0,1)$ and find the reward whose rank interval contains $q$. For $0<u<1$, let $Q_Y(u)=\inf\{y\ge0:\PP(Y\le y)\ge u\}$. Monotonicity and right-continuity of the distribution function give $\PP(Y<Q_Y(u))\le u\le\PP(Y\le Q_Y(u))$. Hence $y_q=Q_Y(1-q)$ satisfies
\[
 \PP(Y>y_q)\le q\le \PP(Y\ge y_q).
\]
Every $y>y_q$ has rank at most $q$, since its upper endpoint $\PP(Y\ge y)$ is at most $\PP(Y>y_q)$. Every $y<y_q$ has rank greater than $q$, since $\PP(Y\le y)<1-q$ by the definition of the quantile. At $y_q$ itself, the mass of the atom is exactly the length of the displayed interval. Uniform randomization assigns to ranks at most $q$ the portion of this length up to $q$. Thus
\[
 \PP(\zeta\le q)=\PP(Y>y_q)+\big(q-\PP(Y>y_q)\big)=q.
\]
If $\PP(Y=y_q)=0$, both endpoints equal $q$ and the second term vanishes. This proves uniformity for arbitrary reward laws.

The extra randomness used to break ties does not prevent us
from recovering the reward. For any $y\ge0$, the rank is at
most $\PP(Y>y)$ on $\{Y>y\}$ and at least this large on
$\{Y\le y\}$. Since a uniform rank equals this particular
number with probability zero, we have almost surely
\[
 \{Y>y\}=\{1-\zeta>\PP(Y\le y)\}=\{Q_Y(1-\zeta)>y\}.
\]
The last equality follows from the quantile definition.
It suffices to take the union of the exceptional sets for
nonnegative rational $y$, since two distinct rewards would
be separated by some such $y$. Hence $Y=Q_Y(1-\zeta)$
almost surely.

For the comparisons below we can start with the ranks and
construct the rewards. In the Poisson model we measure rank in
units of \emph{expected arrivals}. Give each arrival an independent
uniform rank $v$ in $(0,\lambda_0)$, independently of its time.
An interval of length $b$ then contains on average $b$ offers.
To recover the reward law, let $\nu(B)=\lambda_0\PP(Y\in B)$
and give rank $v$ the reward
\[
 x(v)=\sup\big(\{0\}\cup\{z\ge0:\nu((z,\infty))>v\}\big).
\]
The tail tends to zero at infinity, so the supremum is finite.
For $z\ge0$ we have
\[
 x(v)>z\quad\Longleftrightarrow\quad v<\nu((z,\infty)).
\]
Indeed, if the supremum exceeds $z$, some larger level has
tail greater than $v$, and hence so does $z$. Conversely, if
the tail at $z$ exceeds $v$, it still does so just to the
right of $z$ by right-continuity. Thus the ranks paying more
than $z$ form an interval of length $\nu((z,\infty))$.
Dividing by $\lambda_0$ gives exactly $\PP(Y>z)$. This also
identifies $x(v)$ with $Q_Y(1-v/\lambda_0)$, so the player
can generate the same ranks by taking $v=\lambda_0\zeta$
with fresh independent randomization in \eqref{eq:randomrank}.
The inverse construction applies equally to $\nu$ restricted
to rewards above $d$, using its remaining mass as the rank range.

The function $x$ is nonnegative, nonincreasing and integrable, with $\int_0^{\lambda_0} x(v)\,\mathrm{d}v=\lambda_0\E Y$. Conversely, any such function defines a reward law by evaluating it at a uniform rank on $[0,\lambda_0]$. For unbounded rewards we may have $x(v)\to\infty$ as $v\downarrow0$. Almost surely no arrival has an endpoint rank, so we may use arbitrary finite nonnegative endpoint values in integrals. Monotonicity and statements about rank intervals refer to the interior.

Thus both the time available and the range of acceptable
ranks can be read off from a single rectangle. In fact the
ordinary points $(t,v)$ form a Poisson process of unit
intensity on $[0,1]\times[0,\lambda_0]$. Conditional on $j$
arrivals, their unordered times are independent uniforms,
and so are their ranks on the rescaled interval, independently
of the times. The counts in disjoint regions of areas
$a_1,\ldots,a_m$ therefore have the multinomial law with
$j$ trials and probabilities $a_i/\lambda_0$ (with a further
cell for the complement). Mixing over
$j\sim\operatorname{Poisson}(\lambda_0)$ gives independent
Poisson counts of means $a_i$. In particular a region
of area $a$ is empty with probability $e^{-a}$.
We call this its \emph{void probability}.

The constant offer arrives separately at an independent uniform
time. Thus at a fixed rate all instances have the same law of
times and ranks. They differ only in the rewards attached to
them. The expected sum of all rewards is
$d+\lambda_0\E Y=d+\int_0^{\lambda_0} x(v)\,\mathrm{d}v$.
Since the player can generate each rank as soon as the reward
is revealed, any online rule using these ranks is admissible.

The prophet can always take $d$. Thus the part of the
rectangle that matters for the maximum is the strip of ranks
paying more than $d$. The player might want a smaller
reward after rejecting $d$, so removing the rest of the
rectangle can only make the ratio worse. With a fixed
number of draws we must keep the places of those observations
in the order, but we can set their rewards to zero.

\begin{lemma}\label{lem:reduce}
In a finite instance, replace every ordinary value at most $d$ by zero. In a Poisson instance, delete every ordinary offer worth at most $d$. Both operations preserve the prophet's value and cannot increase the optimal online value.

We may therefore take the infima defining $c_n$ and $\Cpois$ over \emph{reduced} instances. In the finite case, each ordinary reward is either zero or greater than $d$, and we may assume $\PP(X>d)>0$. In the Poisson case, we may assume that the retained rate $\lambda$ is positive and that $x(v)>d$ for almost every $v\in(0,\lambda)$.
\end{lemma}
\begin{proof}
In both models, for $z<d$ the maximum exceeds $z$ with certainty. For $z\ge d$ the modification leaves every offer above $z$ unchanged and creates no new one. Thus it preserves the distribution of the maximum.

In the finite model put $X'=X\mathbf 1_{\{X>d\}}$. Then $\mathcal M_{X'}(z)\le\mathcal M_X(z)$ for every $z\ge0$. Both recursions start at $V_0=0$ and $U_0=d$. If the modified values at $k-1$ are no larger, monotonicity in \eqref{eq:finitebellman} gives the same comparison first for $V_k$ and then for $U_k$.

In the Poisson model write $\nu'(B)=\nu(B\cap(d,\infty))$ and $\lambda=\nu'(\mathbb R)=\lambda_0\PP(Y>d)$. The retained ranks form the interval $(0,\lambda)$ up to endpoints. Restriction to this strip preserves independent Poisson counts on disjoint regions. For $\lambda>0$, the inverse tail of $\nu'$ gives the retained rewards, since for each $z\ge0$ the set of ranks paying more than $z$ has length $\nu'((z,\infty))$. In particular a uniform rank on this interval gives the conditional law of $Y$ given $Y>d$.

The original player can run any rule for the restricted process by ignoring ordinary arrivals worth at most $d$. At every retained arrival and at the constant offer the rule sees precisely the history it would see in the restricted process. This gives the same reward, even if the retained process is empty.

If no ordinary offer can beat $d$, taking the constant gives ratio one whenever the benchmark is positive. In each model the reduced class with positive chance of beating $d$ is nonempty (take $d=0$ and unit ordinary rewards), and all ratios are at most one. We may therefore omit cases with no chance of beating $d$. Every remaining instance has a reduced counterpart with ratio no larger, and every such reduced instance belongs to the original class. This proves both infimum identities.

\end{proof}

Unless otherwise stated, we now work with reduced Poisson instances of positive rate $\lambda$. Their ordinary rewards exceed $d$ almost surely.

\begin{figure}[htbp]\centering
\begin{tikzpicture}[x=9cm,y=3.1cm,font=\small]
\fill[rankblue!11] (0,0) rectangle (1,.23);
\draw[black!65] (0,0) rectangle (1,1);
\draw[dashed,rankblue] (0,.23)--(1,.23);
\foreach \t/\v in {.07/.8,.17/.52,.28/.63,.35/.34,.43/.91,.52/.23,.67/.41,.79/.75,.91/.47}
 \fill[rankblue] (\t,\v) circle[radius=2.2pt];
\draw[rankblue,thick] (.52,.23) circle[radius=5pt];
\node[above right,xshift=2pt] at (.52,.23) {smallest rank};
\node at (.25,.1) {empty strip};
\node[below] at (0,0) {$0$};\node[below] at (1,0) {$1$};
\node[below] at (.5,-.08) {elapsed time $t$};
\node[left] at (0,0) {$0$};\node[left] at (0,.23) {$v$};\node[left] at (0,1) {$\lambda$};
\node[rotate=90] at (-.1,.5) {rank};
\end{tikzpicture}
\caption{A realization in the time--rank rectangle. If any point exists, the prophet takes the point of smallest rank. Otherwise, the prophet takes the constant offer. For each fixed $v$, the strip below rank $v$ has area $v$ and is empty with probability $e^{-v}$. The constant offer is not a point of this process.}\label{fig:rank-rectangle}
\end{figure}
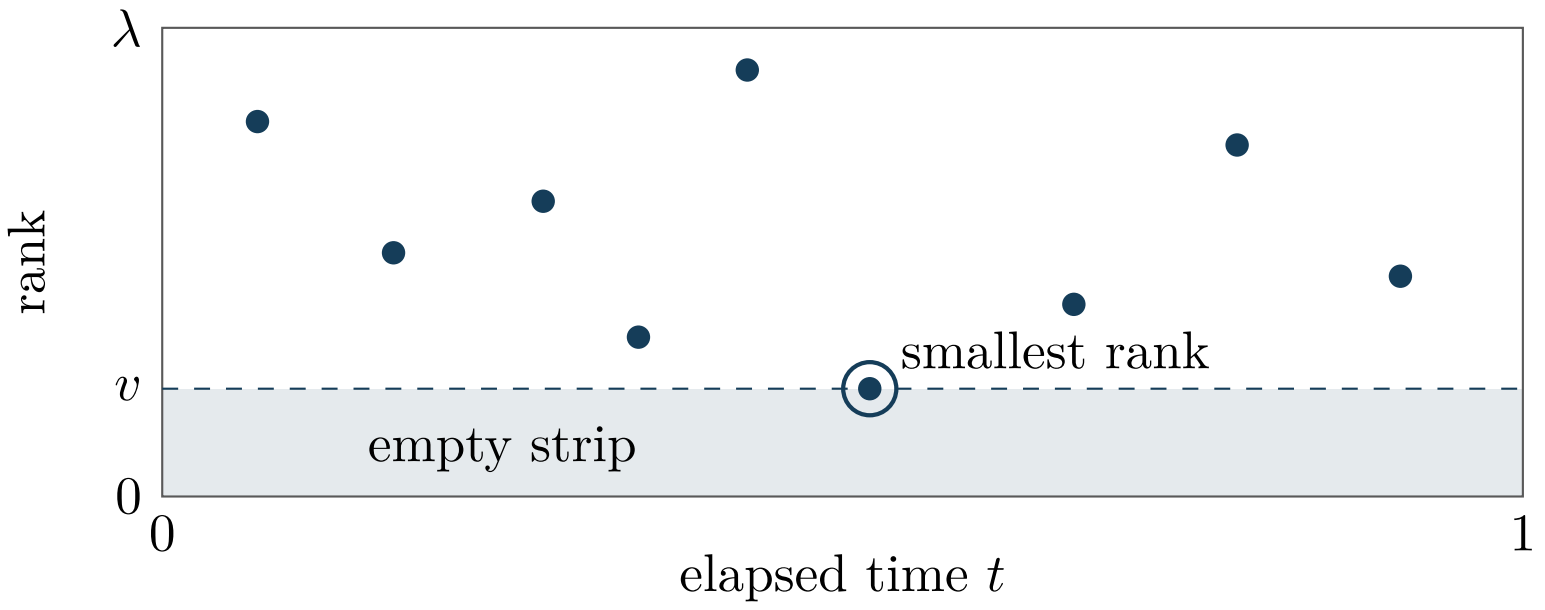

Let the prophet break ties among ordinary offers by choosing the smallest rank (Figure~\ref{fig:rank-rectangle}). For $0\le v\le\lambda$, the prophet takes an ordinary rank at most $v$ exactly when the strip $[0,1]\times[0,v]$ contains a point. Hence
\[
 \PP(\text{the prophet selects an ordinary rank at most }v)=1-e^{-v},
\]
so differentiation gives the unconditional density $e^{-v}$ on $(0,\lambda)$. Its integral is $1-e^{-\lambda}$. With the remaining probability $e^{-\lambda}$ there are no ordinary arrivals and the prophet takes the constant.

To see how this gives the law of the maximum even when
the rewards have atoms, fix $z\ge d$. If the ranks paying
more than $z$ form an initial interval of length $a$, their
total weight is $\int_0^a e^{-v}\,\mathrm{d}v=1-e^{-a}$,
exactly the probability that the maximum exceeds $z$.
Below $d$ this probability is one after including the mass
at $d$. Taking expectations gives
\begin{equation}\label{eq:prophet-rank-value}
 \Ppois=e^{-\lambda}d+\int_0^\lambda e^{-v}x(v)\,\mathrm{d}v.
\end{equation}

\subsection{Selection probabilities and continuation values}\label{sec:tools}
Even the best ordinary rank may arrive too late. To obtain the
online counterpart of \eqref{eq:prophet-rank-value}, we compute
the joint selection density in time and rank by insertion
(the Mecke equation).

Fix a rule using only past observations, the current offer, and independent random draws. We use the representation of Appendix~\ref{sec:ranks}, in which each ordinary point supplies both a rank and its reward. Any further randomization by the rule is independent of the point process. For almost every $(t,v)$ in the time--rank rectangle, let $\pi(t,v)$ be the probability of selecting an ordinary offer inserted at time $t$ with rank $v$ and reward $x(v)$. Generate the other ordinary arrivals, the arrival time of the constant offer, and all remaining randomization as usual. Run the rule from the start without telling it which point was inserted. The inserted offer has the assigned rank $v$ throughout the experiment. If the rule stops before $t$, the inserted point contributes zero. Define both integrands below to be zero on the boundary. This convention requires no value of $x$ at rank zero.

\begin{lemma}\label{lem:insert}
For every measurable region $\mathcal A\subseteq[0,1]\times[0,\lambda]$,
\[
 \PP(\text{the rule accepts an ordinary offer with (time, rank) in }\mathcal A)=\iint_{\mathcal A}\pi(t,v)\,\mathrm{d}t\,\mathrm{d}v,
\]
and the expected reward from such acceptances is $\iint_{\mathcal A} x(v)\pi(t,v)\,\mathrm{d}t\,\mathrm{d}v$. If we fix the arrival time of the constant offer at $t_d$, the same identities hold with $\pi(t,v\mid t_d)$. The line $t=t_d$ has area zero, so we may set both integrands to zero there as well. Conditioning on $t_d$ in this calculation gives the rule no advance information. We call $\pi(t,v)$ the \emph{acceptance probability} of the rule at $(t,v)$.
\end{lemma}
\begin{proof}
Let $N$ be the number of ordinary points. Given $N=j\ge1$,
number the $j$ independent uniform points before sorting them
by time. Hold the first one fixed at $(t,v)$ and let the other
$j-1$ vary. Write $\pi_{j-1}(t,v)$ for the probability that the
rule takes the fixed point, averaging also over the independent
time of the constant and the rule's randomness.

Any one of the $j$ points could play the part of the fixed
point, and at most one can be taken. By exchangeability the
probability of making a selection in $\mathcal A$ given $N=j$ is
\[
 \frac{j}{\lambda}\iint_{\mathcal A}\pi_{j-1}(t,v)\,\mathrm{d}t\,\mathrm{d}v.
\]
Here $1/\lambda$ is the uniform density on the rectangle.
Observe that the factor $j/\lambda$ is just what is needed
to restore the original Poisson law for the number of
\emph{other} points, since
$j\PP(N=j)=\lambda\PP(N=j-1)$. Thus
\begin{align*}
 \PP(\text{select an ordinary point in }\mathcal A)
 &=\iint_{\mathcal A}\sum_{k=0}^\infty\PP(N=k)\pi_k(t,v)\,\mathrm{d}t\,\mathrm{d}v\\
 &=\iint_{\mathcal A}\pi(t,v)\,\mathrm{d}t\,\mathrm{d}v.
\end{align*}
The last integral is over the insertion experiment. The same
calculation with weight $x(v)$ gives the reward identity.
All interchanges are justified by Tonelli's theorem, and by
independence we may fix the time of the constant throughout.

\end{proof}

Let $\beta$ be the probability of selecting the constant offer. For almost every rank, put
\begin{equation}\label{eq:selection-density}
 \ell(v)=\int_0^1\pi(t,v)\,\mathrm{d}t.
\end{equation}
Lemma~\ref{lem:insert} with $\mathcal A=[0,1]\times E$ gives $\PP(\text{select an ordinary rank in }E)=\int_E\ell(v)\,\mathrm{d}v$ for every measurable rank set $E$. Thus $\ell$ is the ordinary selection density even if decisions depend on the rewards themselves. Its integral equals the probability of selecting an ordinary offer, which may be less than one.

The process almost surely misses any fixed null set of ranks.
For pointwise comparisons we use the continuous version of $\ell$
when it exists, with one-sided limits at the endpoints. In terms
of $\ell$ the expected reward is
\begin{equation}\label{eq:online-rank-value}
 \beta d+\int_0^\lambda\ell(v)x(v)\,\mathrm{d}v.
\end{equation}

\paragraph{Optimal decisions for a given reward law.}
Equation~\eqref{eq:online-rank-value} will let us evaluate
a single rule for all reward laws. To give an upper example
or compare the two models we also need to optimize over
rules for a \emph{given} law. As in the finite recursion,
we distinguish two states. Time remaining takes the place
of the number of unseen draws. With $0<s\le1$ units left,
write $V(s)$ for the optimal expected reward after rejection
of the constant and $U(s)$ for the value while it is pending.
For real $z$, write $z_+=\max(z,0)$ and define
\[
 A(z)=\int_0^\lambda\max(x(v),z)\,\mathrm{d}v,\qquad
 G(z)=\int_0^\lambda(x(v)-z)_+\,\mathrm{d}v=A(z)-\lambda z.
\]
If $Y$ has the retained reward law, then $G(z)=\lambda\E(Y-z)_+$. This is the expected gain per unit time from accepting ordinary offers above a fixed continuation value $z$. Both integrals are finite and $\lambda$-Lipschitz in $z$ because their integrands are $1$-Lipschitz in $z$.

Conditional on the constant still being pending with $s>0$
units of time left, its arrival is uniform on the remaining
interval. The instantaneous arrival rate is therefore $1/s$.
At arrival the value changes from $U(s)$ to $\max(d,V(s))$,
giving the Bellman equation
\[
 U'=G(U)+\frac{\max(d,V)-U}{s}.
\]
Multiplication by $s$ absorbs the term $-U/s$ into the
derivative of $sU(s)$ and removes the singularity at expiry.

\begin{lemma}[Two-state Bellman equations]\label{lem:poissonbellman}
The functions $V$ and $W(s)=sU(s)$ are the unique solution on $[0,1]$ of
\begin{equation}\label{eq:poissonbellman}
 V'=G(V),\quad V(0)=0,\qquad
 W'=\int_0^\lambda(sx(v)-W)_+\,\mathrm{d}v+\max(d,V),\quad W(0)=0.
\end{equation}
For $s>0$, the second equation reads $(sU)'=sG(U)+\max(d,V)$, with $U(s)\to d$ as $s\downarrow0$. The online value is $\Upois=U(1)$. An optimal rule accepts an ordinary reward if it is at least the current continuation value, $U(s)$ while the constant offer is pending or $V(s)$ after its rejection. It accepts the constant offer if $d\ge V(s)$. Thus, at each time and in each state, the accepted ranks form an initial interval. The decision on the constant offer depends only on time.
\end{lemma}
\begin{proof}
\step{Solving the equations.} We first solve for $V$ and then for $W$, treating them as candidate values until we have verified optimality. Each equation has the form
\[
 y'(s)=\int_0^\lambda\big(a(s)x(v)-y(s)\big)_+\,\mathrm{d}v+r(s),\qquad y(0)=0,
\]
with $(a,r)=(1,0)$ for $V$ and
$(a(s),r(s))=(s,\max(d,V(s)))$ for $W$. We may replace $y$
by $y_+$ on the right, since for either equation every solution
starts at zero and is nondecreasing. The modified right-hand
side is continuous, uniformly $\lambda$-Lipschitz in $y$ and
bounded above by $\int_0^\lambda x(v)\,\mathrm{d}v+\max_{[0,1]}r$.
Picard--Lindelöf thus gives existence and uniqueness on $[0,1]$.
Since $W'(0)=d$, the quotient $U(s)=W(s)/s$ extends continuously
to $U(0)=d$.

For the comparison with the finite recursion we will also use an integral form of these equations. Writing $G(z)=A(z)-\lambda z$, multiplying by $e^{\lambda s}$ and integrating gives
\begin{equation}\label{eq:firstevent}
 \begin{aligned}
 V(s)&=\int_0^s e^{-\lambda t}A(V(s-t))\,\mathrm{d}t,\\
 W(s)&=\int_0^s e^{-\lambda t}\big[(s-t)A(U(s-t))+\max(d,V(s-t))\big]\,\mathrm{d}t.
 \end{aligned}
\end{equation}

\step{Ordinary offers.}
At an ordinary acceptance we can bound the reward by the
continuation value plus any excess over it. We estimate that
excess by insertion for an arbitrary admissible rule.

With $s>0$ units left initially, measure elapsed time $t$
from the start of this interval. If the
constant is pending, condition temporarily on its time $T\in(0,s)$
without revealing $T$ to the rule. The candidate value $B(t)$ is
$U(s-t)$ before $T$ and $V(s-t)$ after $T$. If the constant has
already been rejected, use $V(s-t)$ throughout.

Let $\tau,R$ be the stopping time and reward, with
$(\tau,R)=(s,0)$ if the rule takes nothing. Set
$H=(R-B(\tau))_+$ at an ordinary acceptance and $H=0$ otherwise.
We claim that
\[
 \E H\le \E\int_0^\tau G(B(t))\,\mathrm{d}t
\]
with equality for the stated threshold rule.

Indeed, an offer inserted at $(t,v)$ in Lemma~\ref{lem:insert}
cannot affect decisions before $t$, so its probability of
acceptance is at most that of still playing just before $t$.
When we give this comparison weight $(x(v)-B(t))_+$ and
integrate, the right side gives precisely the integral of
$G$ up to $\tau$ in expectation. The threshold rule attains
the bound wherever the weight is positive.

All expectations are finite
since $R$ is bounded by the sum of the rewards and
$0\le G(B(t))\le G(0)$.

After rejection of the constant, this rate is exactly the rate
at which the continuation value falls. Indeed $V'=G(V)$ gives
$\int_0^\tau G(B(t))\,\mathrm{d}t=V(s)-V(s-\tau)$ on each path.
Also $R-H\le V(s-\tau)$, with equality for the threshold rule,
even if it takes nothing, since $V(0)=0$. Hence
\[
 R-H+\int_0^\tau G(B(t))\,\mathrm{d}t\le V(s).
\]
Taking expectations and using the bound on $\E H$ gives $\E R\le V(s)$, with equality for the threshold rule.

\step{Averaging over the constant offer.}
While $d$ is pending, the same pathwise argument would miss
the change in value at its arrival. The loss of the option
to take $d$ has to be accounted for in expectation. We now
hold the ordinary points and the rule's random seed fixed
and vary only the arrival time $T$ of $d$.

Run the rule on these same ordinary arrivals as though $d$
were still to come. Its first ordinary acceptance time $a$
in this experiment ($a=s$ if there is none) is independent of $T$.
If $a<T$ the rule really does stop at $a$. Otherwise we
only need to follow it up to $T$, since the pathwise bound
above covers everything after a rejection. Let
\[
 K(t)=\int_0^t G(U(s-u))\,\mathrm{d}u,\qquad D(t)=\max(d,V(s-t)).
\]
Then $K(t)$ is the integral accumulated up to $t$ while $d$ is
pending, and $D(t)$ is the better of the two options if $d$
arrives at $t$. Hence, apart from simultaneous arrivals,
a null event,
\[
 R-H+\int_0^\tau G(B(t))\,\mathrm{d}t
 \le
 \begin{cases}
 K(a)+U(s-a), & a<T,\\
 K(T)+D(T), & T\le a .
 \end{cases}
\]
In the first case $R-H\le U(s-a)$. In the second, taking the
constant contributes $d$, and after rejection the bound from
$T$ onward is $V(s-T)$. Equality holds in both cases for the
threshold rule.

Since $T$ is uniform on $(0,s)$, the conditional mean of the
right side, multiplied by $s$, is
\[
 \int_0^a [K(t)+D(t)]\,\mathrm{d}t+(s-a)K(a)+W(s-a).
\]
Here the last two terms come from the interval $a<T<s$,
of length $s-a$. This expression has the same value $W(s)$
for every $a$. Indeed, it has that value at $a=0$, and
\[
 \frac{\mathrm{d}}{\mathrm{d}t}\big[W(s-t)+(s-t)K(t)\big]=-D(t)-K(t)
\]
because $(s-t)K'(t)=(s-t)G(U(s-t))$ cancels the corresponding
term in $-W'(s-t)$.

Dividing by $s$ and averaging over the ordinary arrivals and
the rule's randomness now gives
\[
 \E R\le \E\left[R-H+\int_0^\tau G(B(t))\,\mathrm{d}t\right]
 \le W(s)/s=U(s).
\]
The first inequality is the insertion bound, now averaged
over $T$. Both comparisons hold even for rules that remember
randomized ranks. Insertion leaves all earlier ranks unchanged,
and with the constant withheld the acceptance time is independent
of $T$. Both bounds are attained by the threshold rule. Its
thresholds are continuous in the time remaining, hence measurable.
Monotonicity of $x$ makes the accepted ranks initial intervals.
Ties may be accepted throughout.
\end{proof}

\section{Finite and Poisson ratios coincide}\label{sec:compare}
We approximate each reduced Poisson instance by finite ones to bound
$\limsup_n c_n$ from above (Proposition~\ref{prop:reverse}
and Corollary~\ref{cor:equal}). This leaves open the possibility that
finite instances with a different scaling give a smaller ratio.
To exclude this possibility, we compare the models at a fixed
horizon. For $n\ge2$ and $0<\PP(X>d)<1$, we associate to the finite
instance a Poisson instance with
\[
                      \Ppois=P_{n+1},\qquad \Upois\le U_n .
\]
An error tending to zero with $n$ would still allow a single
finite horizon to give $C<\Cpois$. In the reverse comparison such
an error suffices. For approximate bounds in both directions
for ordinary IID arrivals see Kehne and Kesselheim
\cite[Section 2.3, Lemmas 2.1--2.2]{kehnekess}.

\subsection{From finite to Poisson instances}
\begin{proposition}[Finite-to-Poisson comparison]\label{prop:finite}
For every $n\ge2$, $c_n\ge\Cpois$.
\end{proposition}
\begin{proof}
Fix a finite instance with $P_{n+1}>0$. By Lemma~\ref{lem:reduce}
we may assume it is reduced. If $p=\PP(X>d)$ is zero, taking
$d$ gives the maximum. First suppose $0<p<1$. The rate below
diverges as $p\uparrow1$, so we handle $p=1$ by thinning.

We shall preserve the prophet's expectation and compare the
players at every time, first with the constant gone and
then with it pending. In each state we want the average finite
continuation value to dominate the Poisson value weighted
by a survival probability. In the finite average we count a
history as zero if an auxiliary cutoff would already have
stopped play. Initially both weights are one, giving $U_n\ge\Upois$.
At expiry the weighted values vanish, so we can work backwards
by comparing their rates of decrease.

\step{Choosing the rank scale.}
For the prophet we need the best rank among all draws.
For a proposed draw we need the best among its rivals.
In the Poisson model the rivals of an independently inserted
point have the law of the untouched process (Lemma~\ref{lem:insert}).
In the finite game we must choose between matching the best of
$n$ draws and the best of $n-1$.

Starting with independent uniform ranks $\zeta$, we can
recover the draws from their quantiles. The best fraction
$p$ of ranks pays more than $d$. Suppose we change the rank
scale so that a single rank has density $f$ and tail $w$.
The best of $n$ ranks then has tail $w^n$ and hence density
\[
 n f(v)\,w(v)^{n-1}.
\]
Of these two factors we should like to keep $n f(v)$ in
the player's calculation, since any one of the $n$ draws
can supply the reward. We can do so by multiplying the
reward itself by $n f(v)$, provided the remaining factor
is the prophet's Poisson density $e^{-v}$.

This determines the change of rank. We require
$w(v)^{n-1}=e^{-v}$, where $w(v)=1-\zeta$, so
\[
 v=-(n-1)\log(1-\zeta),\quad r=\frac{n-1}{n},\qquad
 \lambda=-(n-1)\log(1-p),\qquad w(z)=e^{-z/(n-1)}\quad(z\ge0).
\]
Here $\lambda$ corresponds to the cutoff $\zeta=p$.
The density of a single rank is $f(v)=w(v)/(n-1)$.
On $0<v<\lambda$, invert the tail of the law of $X$
restricted to $(d,\infty)$ at $1-w(v)$, as in
Appendix~\ref{sec:ranks}. This gives $x(v)=Q_X(w(v))>d$.
For $z\ge d$, the ranks with $x(v)>z$ are precisely those
with $1-w(v)<\PP(X>z)$. They form the interval $(0,b)$
with $w(b)=1-\PP(X>z)$. For any $m\ge1$,
\[
 \int_0^b m f(v)w(v)^{m-1}\,\mathrm{d}v
 =1-w(b)^m=1-(1-\PP(X>z))^m .
\]
Thus for $m=1$ the density $f$ on $(0,\lambda)$ gives
exactly the part of the draw law above $d$. For $m=n$
we obtain the law of the maximum above $d$, with the
remaining probability $w(\lambda)^n=e^{-\lambda/r}$ at $d$
when we include the constant.

\step{A Poisson instance with the same prophet value.}
On the rectangle $[0,1]\times[0,\lambda]$, the requisite
factor for an ordinary reward is $nf(v)=w(v)/r$.
The finite prophet takes the constant with probability
$e^{-\lambda/r}$, breaking a possible tie at zero in its
favor. The Poisson prophet does so with probability
$e^{-\lambda}$. The ratio is $w(\lambda)$.

To match the contributions to the two expected maxima at each rank and at the constant, assign the Poisson rewards
\[
 \widetilde x(v)=w(v)x(v)/r,\qquad \widetilde d=w(\lambda)d.
\]
Both factors in $w(v)x(v)$ are nonnegative and nonincreasing. Also $w(v)\ge w(\lambda)$ for $v\le\lambda$, $r<1$, and $x(v)>d$ almost everywhere, so $\widetilde x(v)>\widetilde d$ almost everywhere. Integrating against the density of a single finite rank gives $\int_0^\lambda\widetilde x(v)\,\mathrm{d}v=n\E[X\mathbf 1_{\{X>d\}}]<\infty$. Thus the Poisson instance is reduced and has finite mean. Since $e^{-v}w(v)=e^{-v/r}$, its prophet value is
\[
 \Ppois=\int_0^\lambda e^{-v}\widetilde x(v)\,\mathrm{d}v+e^{-\lambda}\widetilde d
 =\frac1r\int_0^\lambda e^{-v/r}x(v)\,\mathrm{d}v+e^{-\lambda/r}d=P_{n+1} .
\]

\step{Using the Poisson cutoff on a finite draw.}
In what follows $V(s),W(s),U(s)$ and $G$ refer to the transformed
Poisson game, and $V_k,U_k$ to the original game.
We compare the reward from accepting a draw first, leaving
its continuation value arbitrary.

Indeed, at a Poisson continuation value $\xi\ge0$, take the interval
$(0,b)$ on which $\widetilde x(v)>\xi$, ignoring endpoints.
Using this same cutoff for a finite draw with continuation
value $y\ge0$ earns
\[
 \int_0^b x(v)\frac{w(v)}{n-1}\,\mathrm{d}v+w(b)y.
\]
The gain over $y$ is at most the integral of $(x(v)-y)_+$
against the density $f$ on $(0,b)$. Extending the integral to
the whole draw law gives $\mathcal M_X(y)-y$. Consequently
\[
 n\big(\mathcal M_X(y)-w(b)y\big)
 \ge \int_0^b \widetilde x(v)\,\mathrm{d}v=G(\xi)+b\xi.
\]
Here ties contribute zero to $G(\xi)$, and subtracting $\xi$ from
each accepted reward accounts for $b\xi$. We shall average this
inequality over several possible values of $y$, all with the
\emph{same} cutoff $b$.

\step{Averaging over the remaining draws.}
Assign independent uniform times to the finite draws.
An auxiliary cutoff will determine which histories receive
weight at a given time. On each of them we use the \emph{optimal}
finite value for the number of draws left. No finite player
has to know these times or follow this cutoff.

Fix a deterministic time-dependent cutoff. At time $1-s$
each draw is either unseen (probability $s$), already rejected
by this cutoff (probability $z$, say), or would have qualified.
In averaging a finite continuation value $Y_k$ we give zero
weight to histories in which any of the $m$ draws under
consideration would have qualified. Thus we use the
\emph{unnormalized} average
\[
 B_m[Y](s,z)=\sum_{k=0}^m\binom mk s^k z^{m-k}Y_k .
\]
The weights sum to $(s+z)^m$. For $s<1$ we have $z=(1-s)q$,
where $q$ is the average rejection probability conditional
on arrival. Cutoffs in $[0,\lambda]$ give $w(\lambda)\le q\le1$.

If we separate one draw from the others, its two possible
contributions give the recursion
\[
 B_0[Y]=Y_0,\qquad
 B_{m+1}[Y]=zB_m[Y]+sB_m[(Y_{k+1})_k].
\]
Keeping the survival probability in $B_m$ lets us account
for paths on which we stop simply by differentiating.
Continue with cutoff $b$ for the next $t$ units of time.
For each draw the probability of being unseen falls by $t$,
of which $tw(b)$ reappears as probability of rejection.
Write $\mathcal D_b$ for the derivative along $(s-t,z+tw(b))$
at $t=0$. We claim that
\[
 \mathcal D_b B_n[Y]=-n B_{n-1}\big[(Y_{k+1}-w(b)Y_k)_k\big].
\]
For $n=1$ this is the derivative of $zY_0+sY_1$. In the
step from $m$ to $m+1$, differentiating the two outside
weights gives $B_m[(w(b)Y_k-Y_{k+1})_k]$. By induction,
the derivatives of the two inner averages, weighted by
$z$ and $s$, give $m$ more copies of this same expression
by the recursion.

After rejection of the constant only the ordinary draws remain.
In the pending state we must also include the probability $s$
that the constant has yet to arrive. The finite counterparts of
$V(s)$ and $W(s)=sU(s)$ are therefore
\[
             F_V=B_n[(V_k)_k],\qquad F_W=s B_n[(U_k)_k].
\]
With $H_b(y)=\mathcal M_X(y)-w(b)y$, the derivative formula
and \eqref{eq:finitebellman} yield
\begin{align*}
 \mathcal D_b F_V&=-nB_{n-1}[(H_b(V_k))_k],\\
 \mathcal D_b F_W&=-snB_{n-1}[(H_b(U_k))_k]-B_n[(\max(d,V_k))_k].
\end{align*}
In the second line, differentiating the outside factor $s$
contributes $-B_n[(U_k)_k]$. The powers of $s$ inside contribute
$-nsB_{n-1}[(U_{k+1})_k]=-B_n[(kU_k)_k]$. Indeed, the
recursion counts the unseen draws by adding one to the count
among the remaining draws in the term with weight $s$. Induction
thus gives one copy of $sB_{n-1}[(U_{k+1})_k]$ per draw.
Together the two derivative terms give
the factor $k+1$ in the recursion for $U_k$, hence the separate
term involving $\max(d,V_k)$.

\step{Matching the survival probabilities.}
We seek $F_V\ge SV$ and $F_W\ge SW$ with a common survival
weight $S$. Consider first the state after rejection of $d$.
At the cutoff $b$ for $\xi=V(s)$ our estimate for a single draw gives
\[
 -\mathcal D_b F_V\ge(s+z)^{n-1}\big(V'(s)+bV(s)\big),
\]
since the weights of the other $n-1$ draws sum to $(s+z)^{n-1}$.
To compare this with the decrease of $SV$, the product rule
gives two requirements. For the $V'$ term we want
$S\le(s+z)^{n-1}$. For the $V$ term we want $S$ to decay at
relative rate at most $b$, the arrival rate of qualifying
Poisson points. Thus $\mathcal D_b\log S$ should be at least
$-b$. The rivals' own survival probability
$(s+z)^{n-1}$ can decay too fast. Its logarithmic derivative
is
\[
 -\frac{(n-1)(1-w(b))}{s+z},
\]
which is less than $-b$ for small positive $b$ whenever
$s+z<1$, since $(n-1)(1-w(b))/b\to1$.

Consider instead a constant cutoff, chosen to reproduce
the \emph{average} rejection probability $q=z/(1-s)$ so far.
Such a cutoff is $-(n-1)\log q$. Its Poisson survival
probability up to time $1-s$ is
\[
 S(s,z)=q^{(n-1)(1-s)},\qquad q=\frac z{1-s}.
\]
This choice has the required size by the arithmetic--geometric
mean inequality,
\[
 S^{1/(n-1)}=q^{1-s}\le s+(1-s)q=s+z.
\]
Moreover, as we continue with an arbitrary cutoff $b$,
\[
 \mathcal D_b\log S=(n-1)\big(\log q+w(b)/q-1\big)\ge(n-1)\log w(b)=-b
\]
by $\log u\le u-1$ at $u=w(b)/q$. In particular, the logarithmic derivative is exactly $-b$ when $q=w(b)$.

\step{Comparing the two values.}
We need only one direction of comparison at each point.
Its cutoff can be chosen afresh to suit the Poisson
continuation value there.

Take $(F,L)=(F_V,V)$ or $(F_W,W)$. We claim that $F\ge SL$
provided that at every point with $0<s<1$ and
$w(\lambda)\le q\le1$ there is a cutoff $b\in[0,\lambda]$ with
\[
 \mathcal D_b F\le -S\big(L'(s)+bL(s)\big).
\]
Since $\mathcal D_b s=-1$ and $L\ge0$, the bound on $\mathcal D_b\log S$ gives $\mathcal D_b(SL)\ge-S(L'+bL)$. Hence $\mathcal D_b(F-SL)\le0$.

It is unnecessary to construct a path of cutoffs along
which to integrate this inequality. Suppose $F<SL$ at some
point with $s=T\in(0,1)$. Take $\varepsilon$ to be half
the deficit there and minimize
\[
 F(s,z)-S(s,z)L(s)+\varepsilon s
\]
on the compact region $0\le s\le T$, $(1-s)w(\lambda)\le z\le1-s$.
The minimum is negative, since the perturbation at the given
point is at most half the deficit. At $s=0$ the expression
is zero in either state. At any point
with $s>0$ we can move a little in the chosen direction, even
on a sloping boundary. Indeed, the new value
\[
 q_{\rm new}=\frac{(1-s)q+tw(b)}{1-s+t}
\]
is a convex combination of two numbers in $[w(\lambda),1]$.
The derivative of the perturbed expression in this direction is
at most $-\varepsilon$, contradicting minimality. Thus $F\ge SL$
for $s<1$.

\step{Applying the comparison.}
After rejection of the constant we have already shown
$-\mathcal D_b F_V\ge(s+z)^{n-1}(V'+bV)$ at the cutoff for
$V(s)$. Since $V',V\ge0$ and $(s+z)^{n-1}\ge S$, the comparison
gives $F_V\ge SV(s)$.

When the constant arrives, the player can now choose
between taking and rejecting it. We have just bounded the
value of rejection. As for acceptance, recall that the
Poisson player gets only $\widetilde d=w(\lambda)d$.
Since the finite player can make the choice separately
for each $k$, we have
\[
 B_n[(\max(d,V_k))_k]\ge\max\big((s+z)^nd,F_V\big)
 \ge S\max(\widetilde d,V(s)),
\]
where $(s+z)^n\ge S(s+z)\ge Sw(\lambda)$. For the ordinary
draws use the cutoff for $\xi=U(s)$. The same estimate as before,
now with the extra factor $s$ for the pending constant, gives
by \eqref{eq:poissonbellman}
\[
 -\mathcal D_b F_W\ge S\big(sG(\xi)+sb\xi+\max(\widetilde d,V(s))\big)
 =S(W'(s)+bW(s)).
\]
This proves $F_W\ge SW(s)$.

To recover the game we started with, all $n$ draws must
still be unseen. Approach $(s,z)=(1,0)$ along $z=1-s$,
so that $q=S=1$ throughout and only the term $k=n$ survives
in the limit. We obtain
\[
 U_n=F_W(1,0)\ge W(1)=\Upois .
\]
Thus matching ranks by their chance of beating the other draws
and rescaling the rewards preserves the prophet's expectation
without increasing the player's value. In particular
$U_n\ge\Cpois P_{n+1}$.

\step{The case $p=1$.} The following approximation works for any $p>0$. Independently keep each ordinary draw with probability $\rho\in(0,1)$ and replace it by zero otherwise. Write $U_n^\rho,P_{n+1}^\rho$ for the resulting values. This can only decrease the update at each continuation value, so $U_n^\rho\le U_n$ by \eqref{eq:finitebellman}. To bound the loss to the prophet, fix $y\ge d$ and put $h=\PP(X>y)$. The probability of at least one draw above $y$ retains at least a fraction $\rho$ of its former value. This is immediate for zero draws. For the induction step, use $1-\rho h\ge1-h$ to obtain
\[
 \begin{aligned}
 1-(1-\rho h)^{n+1}
 &=\rho h+(1-\rho h)[1-(1-\rho h)^n]\\
 &\ge\rho h+(1-h)\rho[1-(1-h)^n]
 =\rho[1-(1-h)^{n+1}].
 \end{aligned}
\]
Below $d$ both maxima exceed the level with probability one. Integration gives $P_{n+1}^\rho\ge\rho P_{n+1}$. Since a modified draw beats $d$ with probability $\rho p\in(0,1)$, the preceding comparison gives $U_n\ge U_n^\rho\ge\Cpois P_{n+1}^\rho\ge\rho\Cpois P_{n+1}$. Letting $\rho\uparrow1$ proves the claim.
\end{proof}

\subsection{From Poisson to finite instances}
For the reverse inequality the rate can be held fixed
as $n$ grows. We can now afford to lose the occasional
second arrival in a short interval. What needs more care
is the position of $d$, since the finite player sees it
in one of exactly $n+1$ equally likely positions.

Following Kehne and Kesselheim~\cite[Appendix B, proof of Lemma 2.2]{kehnekess},
divide time into $n+1$ equal cells. Reserve the cell containing
$d$ for the constant, and use the first ordinary arrival in
each other cell. The reserved position is uniform but unknown
to the player. An ordinary arrival before $d$ there could
be mistaken for that cell's draw. For a cell of expected count
$z$, the probability of no arrival before an independent uniform
time in it is
\[
 f(z)=\frac{1-e^{-z}}z=\int_0^1e^{-tz}\,\mathrm{d}t\quad(z>0),\qquad f(0)=1 .
\]
In particular, $0<f(z)\le1$ for $z\ge0$, and $f$ is continuous at zero.

\begin{proposition}\label{prop:reverse}
For every reduced Poisson instance of rate $\lambda>0$ and every $n\ge1$,
\begin{equation}\label{eq:reverse}
 \frac{\Upois}{\Ppois}\ge \frac n{n+1}\, f\Big(\frac\lambda{n+1}\Big)^2c_n.
\end{equation}
\end{proposition}
\begin{proof}
Divide $[0,1]$ into $n+1$ cells of length $\vartheta=1/(n+1)$ and put $h=f(\lambda\vartheta)$ and $e_0=e^{-\lambda\vartheta}$. The finite game has constant $d$ and $n$ independent copies of a single cell reward. This reward is zero if the cell is empty, an event of probability $e_0$, and otherwise equals the first ordinary reward in the cell. Conditional on a nonempty cell, the first rank is uniform on $[0,\lambda]$ independently of the arrival times. Since $(1-e_0)/\lambda=\vartheta h$, the update at $y\ge0$ is
\[
 \mathcal M_{\rm cell}(y)=e_0 y+\vartheta h A(y).
\]
Write $U_j,V_j$ for the continuation values of this finite instance. Let $U_{\rm cell}=U_n$ be its optimal online value and $P_{\rm cell}$ its expected maximum.

\step{Online comparison.}
The probability that $d$ comes first in its cell is $h$,
independently of the cell index and draws elsewhere. This
factor appears directly in the comparison of the two recursions.
With the constant and $j$ draws pending, the next rejection leaves $j$ offers,
either $j$ draws or $j-1$ draws and the constant. We must
therefore compare $V_j$ and $U_{j-1}$ at the \emph{same}
remaining time $j\vartheta$. With $W(s)=sU(s)$ we claim
that for $0\le j\le n$,
\[
 V(j\vartheta)\ge V_j,\qquad
 W((j+1)\vartheta)\ge(j+1)\vartheta h U_j .
\]
To compare one cell $[a,a+\vartheta]\subseteq[0,1]$, use the integrating factor from \eqref{eq:firstevent}. If $y'+\lambda y\ge \xi$ on the cell, then $e^{\lambda s}(y(s)-\xi/\lambda)$ is nondecreasing, so
\[
 y(a+\vartheta)\ge e_0y(a)+(1-e_0)\xi/\lambda=e_0y(a)+\vartheta h \xi.
\]
Apply this with $y=V$ and $y=W$. By \eqref{eq:poissonbellman}, $V'+\lambda V=A(V)$ and $W'+\lambda W$ is the integral of $\max(sx(v),W(s))$ over ranks plus $\max(d,V(s))$. Both right-hand sides are nondecreasing because $V,W$ are nondecreasing and $x\ge0$. Taking $\xi$ to be the respective value at $a$ gives
\begin{align*}
 V(a+\vartheta)&\ge e_0V(a)+\vartheta h A(V(a)),\\
 W(a+\vartheta)&\ge e_0W(a)+\vartheta h\left[\int_0^\lambda\max(ax(v),W(a))\,\mathrm{d}v+\max(d,V(a))\right].
\end{align*}
The first right-hand side is $\mathcal M_{\rm cell}(V(a))$. Monotonicity of the update and $V(0)=V_0=0$ give $V(j\vartheta)\ge V_j$ by induction.

For the pending state, $a=0$ gives $W(\vartheta)\ge\vartheta h d=\vartheta h U_0$. For $1\le j\le n$, put $a=j\vartheta$ and assume $W(a)\ge ahU_{j-1}$. The shift by one cell allows us to use this estimate together with $V(a)\ge V_j$. Since $h\le1$, we have $\max(ax(v),W(a))\ge ah\max(x(v),U_{j-1})$. The two terms involving $U_{j-1}$ now combine into the cell update, giving
\[
 W(a+\vartheta)\ge ah\mathcal M_{\rm cell}(U_{j-1})+\vartheta h\max(d,V_j)
 =(j+1)\vartheta hU_j
\]
by \eqref{eq:finitebellman}. In particular,
\begin{equation}\label{eq:cellonline}
 \Upois=W(1)\ge f(\lambda\vartheta)U_{\rm cell}.
\end{equation}

\step{Prophet comparison.} For $z\ge0$, let $a_z$ be the length of the rank interval $\{v\in(0,\lambda):x(v)>z\}$. At a level $z\ge d$, the Poisson maximum exceeds $z$ with probability $1-e^{-a_z}$. A single cell draw exceeds $z$ with probability $(1-e_0)a_z/\lambda=\vartheta f(\lambda\vartheta)a_z$. Independence and $1-y\le e^{-y}$ give
\[
 \PP(\text{cell maximum}>z)=1-(1-\vartheta f(\lambda \vartheta)a_z)^n\ge1-e^{-\gamma_na_z},\qquad \gamma_n=n\vartheta f(\lambda \vartheta)\le1 .
\]
By concavity in $\gamma$, the function $1-e^{-\gamma a_z}$ lies above its chord on $[0,1]$. Thus $1-e^{-\gamma_na_z}\ge\gamma_n(1-e^{-a_z})$. For $0\le z<d$, both maxima exceed $z$ with probability one. Integrating the tails using $\E Z=\int_0^\infty\PP(Z>y)\,\mathrm{d}y$ for $Z\ge0$ gives $P_{\rm cell}\ge\gamma_n\Ppois$.

One factor of $f(\lambda\vartheta)$ in \eqref{eq:reverse} comes from the weight of $\max(d,V)$ in the pending equation. The second comes from the probability that the first arrival in a cell beats the given level. The retained rate is positive and the retained rewards exceed $d\ge0$, so $\Ppois>0$ and $P_{\rm cell}\ge\gamma_n\Ppois>0$. Combining the two estimates with the definition of $c_n$ gives
\[
 \Upois\ge f(\lambda\vartheta)U_{\rm cell}
 \ge f(\lambda\vartheta)c_nP_{\rm cell}
 \ge n\vartheta f(\lambda\vartheta)^2 c_n\Ppois .
\]
\end{proof}

\subsection{Equality of the ratios}\label{sec:equal}
\begin{corollary}[Finite--Poisson equivalence]\label{cor:equal}
$c_n\to\Cpois$ as $n\to\infty$, and $C=\Cpois$.
\end{corollary}
\begin{proof}
Proposition~\ref{prop:finite} gives $c_n\ge\Cpois$ for every
$n\ge2$. To include the single draw, recall that $c_1=3/4$ by
Proposition~\ref{prop:one}. It therefore suffices to get
down to $3/4$ with two draws, for which we already know
$c_2\ge\Cpois$.

Let $d=1$ and let $X$ pay $H=1/(2p)$ with probability
$0<p<1/2$ and zero otherwise. From $\mathcal M_X(z)\le z+1/2$
for $z\ge0$ and \eqref{eq:finitebellman},
\[
 V_2\le1,\qquad U_1\le5/4,\qquad U_2\le(2\cdot7/4+1)/3=3/2.
\]
The prophet, on the other hand, earns
\[
 P_3=1+(H-1)[1-(1-p)^2]=2-5p/2+p^2.
\]
Hence $2c_2\le3/2$ on letting $p\downarrow0$ in
$c_2P_3\le3/2$. This gives $c_1\ge c_2\ge\Cpois$.

Now fix any $b>\Cpois$. By Lemma~\ref{lem:reduce} there is a
reduced Poisson instance of positive rate with $\Upois/\Ppois<b$.
Keep this instance fixed as $n$ grows. Since $e^{-z}\le f(z)\le1$
for $z\ge0$, the factor multiplying $c_n$ in \eqref{eq:reverse}
tends to one. Thus for all sufficiently large $n$,
\[
 \frac{n}{n+1} f\Big(\frac{\lambda}{n+1}\Big)^2 c_n
 \le\frac{\Upois}{\Ppois}
 <\frac{n}{n+1} f\Big(\frac{\lambda}{n+1}\Big)^2 b .
\]
Hence $c_n<b$ eventually. Together with the lower bound this
proves $c_n\to\Cpois$. Since every $c_n\ge\Cpois$, their infimum
also equals $\Cpois$.
\end{proof}

We will prove the matching lower bound on $c_2$ in
Proposition~\ref{prop:two}.

\section{An upper bound from a rare prize and a continuous distribution}\label{sec:upper}
\begin{proposition}\label{prop:upper}
The Poisson ratio satisfies
\[\Cpois<\certhigh,\]
and consequently $C$ satisfies the same bound.
\end{proposition}
By Corollary~\ref{cor:equal}, it suffices to give one Poisson
instance. Start with the constant and a stream of jackpots
worth $H$ at rate $1/H$. This is the prize stream of
\eqref{eq:jackpot} with $J=1$, as in the Poisson version of the
two-level example of~\cite[Section 7]{blind}. Even as the chance
of seeing a jackpot tends to zero, the expected sum of jackpots
per unit time stays equal to one.

Now add a second stream, initially with a single reward
between $d$ and $H$. In deciding whether to accept it the
player must allow for the possibility of a later jackpot.
If $d$ is still to come, there is also the option of taking
$d$ should the jackpot fail to arrive in the meantime.
Consequently the same reward can be worth taking after
rejection of $d$ and worth declining while $d$ is pending,
as in~\cite{separation}.

There is a similar distinction even between two arrivals
in the \emph{same} state. A reward that barely compensates
for the loss of future opportunities at one time can be
well worth taking a little later. By varying the intermediate
reward continuously we can present the player with a close
decision at a whole interval of times.
At such a decision the player gains little by choosing
the better of the two actions. The prophet can take the
intermediate reward whenever nothing better comes along
and still collect the jackpot whenever it arrives.

\subsection{The instance}\label{sec:instance}
Besides the jackpot, the ordinary offers have a continuous
range of rewards from about $1.22$ to about $1.45$. We fix their
arrival rate $\lambda_{\rm int}$ and law as $H$ varies. Thus
the total rate $\lambda_H=\lambda_{\rm int}+1/H$ tends to
$\lambda=\lambda_{\rm int}$. We take
\[
 d=0.82195942055079696,\qquad \lambda=0.40714698330848896.
\]
The intermediate reward has continuous strictly increasing
quantile $Q$ with mean $\mu_Q=\int_0^1 Q(u)\,\mathrm{d}u$.
Its argument increases with the reward, whereas rank increases
towards worse rewards. Appendix~\ref{app:data} constructs $Q$
in three polynomial pieces and verifies
\[
 1.22<Q(0)<1.23,\qquad 1.44<Q(1)<1.45,\qquad
 1.32<\mu_Q<1.34 .
\]

This differs from the finite example with $d=0.822$ in
Appendix~\ref{app:witness}. Take $H>Q(1)$. All ordinary
rewards exceed $d$, so the retained rate is $\lambda_H$.
At each ordinary arrival we draw independently from the law
\[
 \begin{cases}
 Q(u),\quad u\text{ uniform on }[0,1], &\text{with probability }{\lambda_{\rm int}}/\lambda_H,\\
 H, &\text{with probability }1/(H\lambda_H).
 \end{cases}
\]
The constant offer arrives at an independent uniform time. In rank coordinates the jackpots occupy the first $1/H$ units of rank. At rank $v\in(1/H,\lambda_H)$ the reward is $Q(1-(v-1/H)/\lambda_{\rm int})$. A uniform rank on $(0,\lambda_H)$ gives exactly the mixture above. The two disjoint strips of the time--rank rectangle give independent Poisson streams, so we can compute their contributions separately.

\subsection{Bounding the effect of a finite jackpot}\label{sec:prizelimit}
Both the prophet and the player can gain at most one
in expectation from the jackpots. For the upper bound on
the ratio, we can afford to credit the player with the
full rate of gain until acceptance or expiry. For the prophet
we have to account for the other rewards a jackpot displaces.

With $s$ units of time left, denote the value after rejection
by $V_H(s)$ and the pending value by $U_H(s)$, and recall the
change of variable $W_H(s)=sU_H(s)$ in
Lemma~\ref{lem:poissonbellman}. The intermediate rewards contribute
\[
 F(t,y)=\lambda_{\rm int}\int_0^1(tQ(u)-y)_+\,\mathrm{d}u
\]
to the derivatives, with multiplier $t=1$ and $y=V_H$ for
$V_H'$, and $t=s$ and $y=W_H$ for $W_H'$.
In either case the corresponding contribution of the jackpot
is $(tH-y)_+/H$, which increases to $t$ for $t,y\ge0$.
Substituting this bound in the Bellman equations eliminates
$H$ from the online calculation. We then compare with the
prophet's value for a sufficiently large finite $H$.
The limiting equations are
\begin{equation}\label{eq:upperode}
 V'=1+F(1,V),\qquad W'=s+F(s,W)+\max(d,V),\qquad V(0)=W(0)=0.
\end{equation}
The right-hand sides are continuous and globally Lipschitz
in the two values. The unique solution has $W'(0)=d$, so
$U(s)=W(s)/s$ extends continuously to $U(0)=d$.

We can already see what happens just after an early rejection
of $d$, without solving these equations to high precision.
Until $V$ first reaches $Q(1)$ we have
\[
 1+\lambda\mu_Q\le V'+\lambda V\le1+\lambda Q(1).
\]
Indeed, $V'+\lambda V=1+\lambda\E\max(Q(u),V)$ for uniform
$u$. The upper inequality gives
\[
 V(s)\le (1+\lambda Q(1))(1-e^{-\lambda s})/\lambda<1.32
 \qquad(s\le1),
\]
so there is no such crossing. The lower one gives $V(1)>1.26$.
For both estimates it suffices to bound $e^{-\lambda}$ by
its alternating sums through degrees four and five.

Thus $Q(0)<V(1)<Q(1)$. In the limiting rule, even after
an early rejection of the constant a whole interval of the worst
ranks must wait. The best intermediate rewards can be taken
as soon as the constant is gone.

For every finite $H>Q(1)$ we have $V_H\le V$. Otherwise, on
a component of $\{V_H>V\}$ the difference starts at zero and
has nonpositive derivative, since $F(1,V_H)\le F(1,V)$ and
the jackpot contributes at most one. With
$\max(d,V_H)\le\max(d,V)$ the same argument gives $W_H\le W$,
in particular $U_H(1)\le W(1)$. This bounds the value without
locating the times at which either threshold, $V_H(s)$ after
rejection or $U_H(s)$ before it, crosses an intermediate reward.
The distinction between high and low rewards persists for large
finite $H$. Indeed,
$(V-V_H)'\le V_H/H\le1.32/H$ since $F(1,V)\le F(1,V_H)$,
so $V_H(1)>Q(0)$ for all sufficiently large $H$.

For the denominator we need a lower bound that approaches the limiting prophet value as $H$ grows. Let $P_b$ be the expected maximum of $d$ and the intermediate rewards. Substituting $v=\lambda_{\rm int}(1-u)$ into \eqref{eq:prophet-rank-value} gives
\begin{equation}\label{eq:upperprophet}
 P:=1+P_b=1+e^{-\lambda_{\rm int}}d+\lambda_{\rm int}\int_0^1 e^{-\lambda_{\rm int}(1-u)}Q(u)\,\mathrm{d}u.
\end{equation}
In \eqref{eq:prophet-rank-value} the first $1/H$ units of
rank now contribute $H\int_0^{1/H}e^{-v}\,\mathrm{d}v$.
Every other rank shifts by $1/H$, multiplying its weight
by $e^{-1/H}$, and the weight of the constant changes by
the same factor. Thus the prophet takes $H$ if any jackpot
arrives and otherwise receives $P_b$ in expectation.
The bound $H(e^{1/H}-1)\ge1$~gives
\[
 P_H=H(1-e^{-1/H})+e^{-1/H}P_b\ge e^{-1/H}P\ge(1-1/H)P .
\]
Consequently any strict gap $W(1)<\bar c P$, where $\bar c=\certhigh$, suffices. For every $H$ larger than both $Q(1)$ and $\bar c P/(\bar c P-W(1))$, the loss $\bar c P/H$ is smaller than this gap, so $U_H(1)\le W(1)<\bar c P_H$.

\subsection{Computing the bounds}\label{sec:compute-upper}
We need only exhibit one law with $W(1)<\bar cP$.
Choosing a piecewise polynomial quantile allows us to
integrate each piece exactly in the calculation of $F$.
We make no assumption on the form, or even the existence,
of an extremal law.

\step{Polynomial upper bounds for the online value.}
There is no need for the numerical solution to follow the
stopping boundary exactly. Suppose on a step $[a,a+h]$ we
have polynomial approximations $v,w$ to $V,W$ in the local
variable $x=(s-a)/h$. Require only that their initial values
dominate the upper bounds carried over from the preceding
step (both zero on the first step). If the slope of $v$ is
too small somewhere, increasing it throughout the step by
the largest deficit suffices. In fact the resulting increase
in $v$ can only reduce the gain from an ordinary offer.
Choose $b_v\ge0$ with
\[
 b_v\ge h\big(1+F(1,v)\big)-v'
\]
on $[0,1]$, with derivatives in $x$. Then $\bar v=v+b_vx$
satisfies $\bar v'\ge h(1+F(1,\bar v))$. The correction
to $v$ does have a cost in the second equation, since it
makes rejection of $d$ more attractive. Accordingly we use
the \emph{corrected} value in choosing $b_w\ge0$ with
\[
 b_w\ge h\big(s+F(s,w)+m\big)-w'
 \qquad\text{for both }m=d\text{ and }m=\bar v.
\]
The two inequalities give the required differential inequality for $\bar w=w+b_w x$ with $\max(d,\bar v)$. Comparing first with $\bar v$ and then with $\bar w$ as in Appendix~\ref{sec:prizelimit} shows that $\bar v(1),\bar w(1)$ bound $V(a+h),W(a+h)$.

\step{Bounding the gain on a whole step.}
It remains to bound $F(t,y)$ for $(t,y)=(1,v)$ and $(s,w)$.
The difficulty is that even when $t,y$ are polynomials in
$x$, the ranks worth taking can change within the step.
On a polynomial piece of $Q$ with endpoints $e_i,e_{i+1}$
(Appendix~\ref{app:data}), write $q(z)=Q(e_i+(e_{i+1}-e_i)z)$
and $A(z)=\int_0^zq(u)\,\mathrm{d}u$. We
integrate as if all quantiles above a proposed polynomial
cutoff $z(x)\in[0,1]$ were worth taking. To bound the cost of
a mistake we need only a bound on the \emph{payoff} error
at the cutoff. Choose $\epsilon\ge0$ so that
\[
 tq(z)-y\le\epsilon\quad\text{if }z>0,\qquad
 y-tq(z)\le\epsilon\quad\text{if }z<1 .
\]
Then
\[
 \int_0^1(tq(u)-y)_+\,\mathrm{d}u
 \le t\big(A(1)-A(z)\big)+y(z-1)+\epsilon .
\]
The first two terms integrate $tq(u)-y$ from $z$ to one.
A misplaced cutoff either omits a positive contribution or
includes a negative one. By monotonicity the respective losses
are bounded by $z\epsilon$ and $(1-z)\epsilon$, giving at most
$\epsilon$ in all. At an endpoint, test only the nonempty
interval.

Weighting these bounds by $\lambda_{\rm int}(e_{i+1}-e_i)$ and summing gives a polynomial upper bound for each gain, even on a step where the crossing moves from one piece to the next. Appendix~\ref{app:interval} describes how to bound the resulting polynomials on $[0,1]$. The certificate uses $591$ steps to reach $s=1$.

\step{The prophet integral.} On piece $i$, write $\alpha=\lambda_{\rm int}(1-e_i)$ and $\rho=\lambda_{\rm int}(e_{i+1}-e_i)$. Its contribution to \eqref{eq:upperprophet} is $\rho e^{-\alpha}\int_0^1 e^{\rho z}q(z)\,\mathrm{d}z$. For $0\le y\le1$, put $E(y)=\sum_{j=0}^{45}y^j/j!$. Then
\[
 E(y)\le e^y\le E(y)+2y^{46}/46!
\]
by comparison of the tail with a geometric series. Both $\rho z$ and $\alpha$ lie in $[0,1]$. We bound $e^{\rho z}$ below by $E(\rho z)$ and $e^{-\alpha}$ below by the reciprocal of the upper bound at $\alpha$. Since $q$ is positive, these substitutions preserve the lower bound on the contribution of the piece, and we can integrate $E(\rho z)q(z)$ exactly. The same reciprocal estimate at $\lambda_{\rm int}$ applies to the constant offer.

\step{Comparing the bounds.} The two computations give
\begin{align*}
 W(1)&\le\onlineupper,\\
 P&\ge\prophetlower,
\end{align*}
where both displayed bounds are exact decimals. Write $\bar u$ and $\underline p$ for the upper and lower bounds, respectively. Exact multiplication gives
\[
 9.51\cdot10^{-37}<\bar c\,\underline p-\bar u<9.52\cdot10^{-37}.
\]
Thus $W(1)<\bar c P$. We bounded the optimal reward from above
and the expected maximum from below with enough room to use a
finite jackpot. For $H$ as in Appendix~\ref{sec:prizelimit},
$\Cpois\le U_H(1)/P_H<\bar c$, proving Proposition~\ref{prop:upper}.

\section{A lower bound from the probability of accepting nothing}\label{sec:lower}
For fixed rate $\lambda>0$, every reduced instance has the
same Poisson process of times and ranks. Only $d$ and the
decreasing function $x$ assigning rewards to ranks vary.
The optimal rule compares each ordinary reward with $U(s)$
or $V(s)$ of Lemma~\ref{lem:poissonbellman}. Both depend on the reward law. Following the
quantile approach of~\cite{correa}, we instead prescribe
the player's selection probabilities in rank coordinates.
One way to obtain a uniform guarantee is to match a fraction $g$
of the prophet's selection probability for $d$ and of the
prophet's density at each rank, as in
\eqref{eq:prophet-rank-value} and \eqref{eq:online-rank-value}.
This is analogous to the use of inspection times in free
order~\cite{freeorder} and of acceptance windows
in Section~\ref{win:sec}.

There is some latitude here. Every rank pays at least $d$, and
a better rank can always replace a worse one. Thus it suffices
to compare the probabilities of taking \emph{anything} and of
taking a rank in each initial interval. We use this freedom at
high rates to discard the worst ranks altogether.

\begin{lemma}[Rank selection criterion]\label{lem:rank-selection}
Fix a reduced Poisson instance of rate $\lambda$ and a rule. For $0\le v\le\lambda$, let $D(v)=1-e^{-v}$ be the probability that some ordinary offer has rank in $[0,v]$. Write $L(v)$ for the probability that the rule selects such an offer and $B$ for the probability that it selects any offer. If $0\le g\le1$ and
\begin{equation}\label{eq:ranksufficient}
 B\ge g,\qquad L(v)\ge gD(v)\quad(0\le v\le\lambda),
\end{equation}
then the rule's expected reward is at least $g\Ppois$. In particular, it suffices that the probability $\beta$ of selecting the constant offer and the density $\ell$ of the selected ordinary rank satisfy
\begin{equation}\label{eq:densitysufficient}
 \beta\ge ge^{-\lambda},\qquad \ell(v)\ge ge^{-v}\quad\text{for almost every }v\in[0,\lambda].
\end{equation}
Here, $\ell$ is the ordinary selection density defined in \eqref{eq:selection-density}.
\end{lemma}
\begin{proof}
The first $d$ units of reward are easy to account for. The
prophet always gets them, and the rule gets them whenever
it accepts anything.

For the excess, observe that the ranks paying more than
$d+y$ ($y\ge0$) form an initial interval of length $a_y$
say. For fixed $y$ there is almost surely no arrival at
either endpoint, even if a whole interval of ranks pays
exactly $d+y$. Thus $L(a_y)$ and $D(a_y)$ are precisely
the probabilities of exceeding $d+y$ for the rule and the
prophet. If $Z$ is the reward of the rule (zero on a miss),
the tail integral formula gives
\[
 \E Z=dB+\int_0^\infty L(a_y)\,\mathrm{d}y,\qquad
 \Ppois=d+\int_0^\infty D(a_y)\,\mathrm{d}y .
\]
Integrating the bounds in \eqref{eq:ranksufficient} over levels
thus gives the same fraction in expectation, $\E Z\ge g\Ppois$.
For a rule using only times, ranks and the arrival of the constant,
$B$ and $L$ are the same for every reduced law at this rate. Once
we verify \eqref{eq:ranksufficient}, a single such rule works
for all of them.

The pointwise bound in \eqref{eq:densitysufficient} gives
$L(v)\ge g(1-e^{-v})$ by integration. At $v=\lambda$ this
counts every ordinary selection. Adding the probability of
taking the constant gives
$B=\beta+L(\lambda)\ge ge^{-\lambda}+g(1-e^{-\lambda})=g$.
\end{proof}

\subsection{A rule for every reward law at a fixed rate}\label{sec:strategy}
Call the player \emph{active} until acceptance or expiry.
While active, the player is in the \emph{pending} or
\emph{rejected} state according as the constant is still to
come or has been declined.

\paragraph{Matching differences of densities.}
Consider a rule that takes the first eligible offer, with
eligibility determined by rank, time and state. To compare
$\ell(u)$ with $\ell(v)$, insert an offer at time $t$ as in
Lemma~\ref{lem:insert}, first at rank $u$, then at rank $v$,
using the same history. Unless exactly one rank is eligible
the two decisions agree. Suppose we change the rule for taking
the constant only after both ranks qualify in both states for
the rest of the game. This can shift both selection densities
by the same amount but leaves $\ell(u)-\ell(v)$ unchanged.

We therefore choose the ordinary cutoffs to make $\ell$ decrease
between ranks by exactly as much as $ge^{-v}$ does. For
$0<\lambda\le4$ we require
\[
       \ell(v)-\ell(w)=g(e^{-v}-e^{-w}),
       \qquad 0<v,w<\lambda.
\]
We wait
until all ordinary ranks are eligible before we begin to accept
the constant, choosing the starting time to make its selection
probability $ge^{-\lambda}$. This still leaves the absolute
level of $\ell$ undetermined.

\begin{lemma}\label{lem:rank-mass}
Let $0<g<1$. Suppose the ordinary selection density has a continuous version $\ell$ on $[0,\lambda]$. Let $\beta$ be the probability of selecting the constant offer. Assume that
\begin{equation}
 \beta=ge^{-\lambda},\qquad \ell(0)-\ell(v)=g(1-e^{-v})\quad(0\le v\le\lambda).
 \label{eq:match}
\end{equation}
Let $p_{\rm miss}$ be the probability that the rule accepts nothing, and put $\Delta=1-g-p_{\rm miss}$. Then the rule's expected reward is
\[
 g\Ppois+\frac{\Delta}{\lambda}\int_0^\lambda x(v)\,\mathrm{d}v .
\]
In particular, $p_{\rm miss}\le1-g$ suffices for a factor $g$.
\end{lemma}
\begin{proof}
By \eqref{eq:match} the difference $\ell(v)-ge^{-v}$ has
the same value $R=\ell(0)-g$ at every rank. We can recover
this unknown constant from the probability of making any
selection. Indeed,
\[
 1-p_{\rm miss}=\beta+\int_0^\lambda \ell(v)\,\mathrm{d}v
 =ge^{-\lambda}+g(1-e^{-\lambda})+\lambda R=g+\lambda R .
\]
Thus the probability of taking nothing determines the common
difference $R=\Delta/\lambda$ at every rank. Substituting $\ell(v)=ge^{-v}+R$
and $\beta=ge^{-\lambda}$ in \eqref{eq:online-rank-value}
gives the claimed identity by \eqref{eq:prophet-rank-value}.
\end{proof}

At $R=0$ the rule earns exactly $g\Ppois$ for every reduced law
at that rate.

For each state, call the time from which a rank is eligible its
\emph{admission time} in that state. By Lemma~\ref{lem:insert},
the state's contribution to $\ell(v)$ is the integral from this
time to one of the probability of being active in that state.
The integrand is bounded by one. Thus continuous admission times
give a continuous version of $\ell$ up to the endpoints, where
we take one-sided limits.

For most rates we can use the same admission times before
and after rejection of $d$. In fact this gives a slightly
better guarantee than even the \emph{upper} bound of
Proposition~\ref{prop:upper}, ruling out these rates in
the search for the infimum.

\begin{proposition}\label{prop:all-rates}
Every reduced Poisson instance of positive rate has ratio at least $\cstar$. For $\lambda\in(0,0.30]\cup[0.55,\infty)$, its ratio is at least $g_{\rm out}=0.722635390$.
\end{proposition}

We construct the rule first for $0<\lambda\le4$. It will
be convenient to measure time from the \emph{start} of the
game. In particular, rejecting $d$ does not restart the
schedule of admission times.

\subsection{One ordinary cutoff for both states}\label{sec:common}
Take $g=g_{\rm out}$ and $\lambda\in(0,0.30]\cup[0.55,4]$.
In either state admit rank $v$ from elapsed time $\theta(v)$
onwards. We seek a strictly increasing, continuously
differentiable $\theta$ with $\theta(0)=0$. All ranks are
eligible by $T=\theta(\lambda)$. We start taking $d$ at some
$h\ge T$.

For the moment ignore $d$. At time $t\le T$ let $b(t)$ be
the largest admitted rank. To reach $t$ the player must
have seen no point under the graph of $b$. This is still
the exact condition if we restore $d$, since before $T$
the player declines it and continues with the same cutoff.
The probability of reaching $t$ is therefore
\[
 \Phi(t)=\exp\Big(-\int_0^t b(\sigma)\,\mathrm{d}\sigma\Big).
\]
Compare two ranks $u<v$. From $\theta(u)$ until
$\theta(v)$ the rule admits $u$ but excludes $v$. At every other time, including
after we begin to take $d$, inserting either rank gives
the same decision on the same history. Thus by
Lemma~\ref{lem:insert},
\[
 \ell(u)-\ell(v)=\int_{\theta(u)}^{\theta(v)}\Phi(t)\,\mathrm{d}t,
 \qquad 0\le u<v\le\lambda ,
\]
where the endpoints follow by continuity.

For the desired density difference the integral must be
$g(e^{-u}-e^{-v})$. This determines the probability of still
being active at each admission, even before we know the
admission times. Indeed, as the cutoff passes rank $v$,
the player, if still active, faces acceptable arrivals
at rate $v$. With $k(v)=\Phi(\theta(v))$, we have
\[
 \underbrace{k(v)\theta'(v)}_{\text{from the density difference}}
      =ge^{-v},\qquad
 -k'(v)=v k(v)\theta'(v)=gve^{-v}.
\]
The first equality differentiates the preceding integral
in its upper rank. The second uses $b(\theta(v))=v$.
Hence, starting with $k(0)=1$ and $\theta(0)=0$,
\begin{equation}
 k(v)=1-g+g(1+v)e^{-v},\qquad
 \theta(v)=\int_0^v\frac{g\,\mathrm{d}z}{(1-g)e^z+g(1+z)} .              \label{eq:cut}
\end{equation}
Here $k>0$, so $\theta$ is strictly increasing. To verify \eqref{eq:cut}, take $b$ to be the inverse of $\theta$ up to time $T$. The void probability $\Phi(\theta(v))$ and $k(v)$ both start at one and have logarithmic derivative $-v\theta'(v)$. Thus $k(v)$ is indeed the probability used in the density calculation, and $\ell(v)-ge^{-v}$ is constant whenever $T\le h$.

It remains to fit the constant into the time after $T$.
There the probability of no
eligible ordinary arrival before $t$ is
$\Phi(t)=k(\lambda)e^{-\lambda(t-T)}$. This need not be the
probability of still playing, for the player might already
have accepted the constant. But \emph{given} that the constant
arrives at $t\ge h$, the player takes it exactly when this
region is empty. Thus $\beta=\int_h^1\Phi(t)\,\mathrm{d}t$.
With $A=\Phi(1)$ and $\kappa=ge^{-\lambda}/A$, solving
$\beta=ge^{-\lambda}$ gives
\begin{equation}
 A=k(\lambda)e^{-\lambda(1-T)},\qquad \int_h^1\Phi(t)\,\mathrm{d}t=ge^{-\lambda},
 \qquad h=1-\frac{\log(1+\lambda\kappa)}{\lambda}.                               \label{eq:h}
\end{equation}
Since the ordinary cutoff is the same in both states, the rule takes nothing precisely when the constant arrives before $h$ and the ordinary acceptance region is empty throughout the game. These events are independent, so $p_{\rm miss}=hA$. Because $\kappa>0$ gives $h<1$, the two inequalities left to prove are $T\le h$ and $hA\le1-g$.

Without the constant, the same schedule connects with the IID
problem. Let $g$ vary and send the Poisson rate to infinity.
The rank interval becomes unbounded. Setting $\theta(\infty)=1$
and substituting $u=e^{-z}$ in \eqref{eq:cut} gives
\[
 \int_0^1\frac{\mathrm{d}u}{u-u\log u+(1/g-1)}=1.
\]
This is the classical equation for the sharp asymptotic IID
constant~\cite{kertz}. See~\cite{allaart} for the random-arrival
formulation and~\cite{multiple} for a different extension of
the IID equation to multiple selections.

\paragraph{Verification of the exterior ranges.}
The two tests involve three functions of $\lambda$, but only one
integral, $T=\theta(\lambda)$. We first reduce the tests to
inequalities at the endpoints of short intervals of rates.

Return to $g=g_{\rm out}$. Since $k'/k=-\lambda T'$ at rank $\lambda$, the
terms involving the moving endpoint $T$ cancel in the logarithmic
derivative of $A=k(\lambda)e^{-\lambda(1-T)}$. Thus
\[
 A'/A=-\lambda T'-(1-T)+\lambda T'=-(1-T),\qquad \kappa'/\kappa=-1-A'/A=-T .
\]
In particular, $\kappa$ is nonincreasing and $\kappa(\lambda)\le\kappa(0)=g$. For $0<l\le r$, monotonicity and concavity of the logarithm give
\[
 \log(1+l\kappa(l))\ge\log(1+l\kappa(r))\ge\frac{l}{r}\log(1+r\kappa(r)).
\]
Hence $h(l)\le h(r)$ by \eqref{eq:h}, and $h\ge1-g$ by
$\log(1+\lambda\kappa)\le\lambda\kappa$. Our two endpoint
tests are
\[
 T(r)\le h(l),\qquad h(r)A(l)\le1-g.
\]
It is essential to check them in this order. Only once
$T\le h<1$ is known on $[l,r]$ from the first test do we
know, by $A'/A=-(1-T)$, that $A$ is nonincreasing there.
The second test then bounds $hA$ on the whole interval.

The surplus $1-g-hA$ tends to zero as $\lambda$ tends to zero. For $0<\lambda\le0.01$ we therefore estimate it analytically. Here $T\le0.01g<1-g\le h$. Since $k(\lambda)\le1$, we have $\kappa=ge^{-\lambda T}/k(\lambda)\ge g(1-\lambda T)$. Using $\log(1+x)\ge x-x^2/2$ for $x\ge0$ gives
\[
 h\le1-\kappa+\lambda\kappa^2/2
 \le1-g+\lambda(gT+g^2/2)
 \le(1-g)(1+\lambda(1-T)),
\]
where the last inequality uses $T+g^2/2\le0.01g+g^2/2\le1-g$. Also $(1+\lambda(1-T))A\le k(\lambda)\le1$ by the exponential bound $1+x\le e^x$. Hence $hA\le1-g$.

For the remaining rates we compute $T$ by the trapezoidal rule.
To control the error, put $D_\theta(z)=(1-g)e^z+g(1+z)$ and
$\varphi(z)=\theta'(z)=g/D_\theta(z)$. Since
$0\le D_\theta'/D_\theta,D_\theta''/D_\theta\le1$ and
$\varphi\le g<1$,
\[
 \varphi''=\varphi\big[2(D_\theta'/D_\theta)^2-D_\theta''/D_\theta\big],
 \qquad |\varphi''|\le2.
\]
On a trapezoid of width $w\le w_{\max}$ the absolute error is at
most $w^3\sup|\varphi''|/12\le ww_{\max}^2/6$. The widths sum to
$\lambda$, giving total error at most $\lambda w_{\max}^2/6$.

Starting from $T(0)=0$, we accumulate the trapezoidal estimates and their error bounds up to rate four, using widths $1/1000$ and bisecting as needed. The endpoint tests hold on the verified intervals covering $[0.01,0.30]$ and $[0.55,4]$. Between the two ranges we continue the quadrature for $T$ without imposing the tests.

This proves the factor $g_{\rm out}$ on $(0,0.30]\cup[0.55,4]$.

\paragraph{Discarding the worst ranks.}
At rate four there is enough slack for the probability
of an \emph{ordinary} selection alone to exceed or equal
$g=g_{\rm out}$. Indeed, the additional check
$hA+ge^{-4}\le1-g$ gives $L(4)=1-hA-ge^{-4}\ge g$.
Beyond rate four we use the cumulative test of Lemma~\ref{lem:rank-selection}.
The mass already selected from $[0,4]$ suffices for every larger
initial interval, even if the player ignores all worse ranks.

More precisely, at rate $\lambda>4$ the points with
ranks at most four still form the rate-four process,
independent of the arrival time of $d$. Ignoring all
other points and using the same rule gives, with $R_4$
the nonnegative excess density at rate four,
\[
 \beta=ge^{-4},\qquad
 \ell(v)=\begin{cases}
  ge^{-v}+R_4,&0<v<4,\\
  0,&4<v<\lambda
 \end{cases}
 \quad\text{for almost every }v .
\]
Since $ge^{-4}+R_4>0$, the density has no continuous version across rank four. Lemma~\ref{lem:rank-mass} applies only to the retained process.

\begin{samepage}
Integrating up to four and using the extra estimate thereafter gives
\[
 \begin{aligned}
 L(v)&=g(1-e^{-v})+vR_4\ge g(1-e^{-v}) && (0\le v\le4),\\
 L(v)&=L(4)\ge g\ge g(1-e^{-v}) && (4<v\le\lambda).
 \end{aligned}
\]
The total probability of taking an offer is at least $L(4)\ge g$. Thus both cumulative bounds in Lemma~\ref{lem:rank-selection} hold.
\end{samepage}

\subsection{Different cutoffs on the middle interval}\label{sec:critical}
At $\lambda=0.407$ the common cutoff fails, even if we
lower the target from $g_{\rm out}$ to $g=\cstar$.
There is ample time to fit in the constant ($T\simeq0.2453$
and $h\simeq0.3955$). The problem is how often we end up
empty-handed. The probability $hA$ exceeds $1-g$ by about
$0.0001772$ (Appendix~\ref{app:ode}). By
Lemma~\ref{lem:rank-mass} this is an actual shortfall in reward
for every reduced law at this rate.

On every path where the rule misses all offers, it has
rejected $d$. Once $d$ is gone we can afford to be less
selective. But admitting a rank earlier after rejection
reduces the advantage of rank zero over it. To preserve
the density difference in Lemma~\ref{lem:rank-mass}, we may
then have to make the same rank wait longer while $d$
is still to come.

Throughout this subsection $0.30\le\lambda\le0.55$ and
$g=\cstar$. Keep $\theta(v)$ for the admission time while
$d$ is pending and write $S(v)$ for the admission time after
rejection. If $d$ is rejected after $S(v)$, rank $v$ is
eligible immediately thereafter.

The rule takes the first eligible offer. The constant offer is eligible from time $h$. Let $b(t)$ and $a(t)$ be the largest ranks admitted at time $t$ while pending and after rejection, respectively.

Assume for now that $\theta$ and $S$ are continuous, piecewise continuously differentiable, and zero at rank zero. We also assume that $\theta$ is strictly increasing, $S$ is nondecreasing, and $S(\lambda)<\theta(\lambda)<h<1$. We will verify these conditions for the constructed rule.

\paragraph{The two ways an ordinary offer can be selected.}
As before, $\Phi(t)=\exp(-\int_0^t b(u)\,\mathrm{d}u)$ is the probability that the region prescribed by the pending cutoff is empty before $t$. To be active \emph{and pending} at $t$, the player must also be waiting for the constant offer. Independence of its arrival time gives probability $(1-t)\Phi(t)$ for this state.

Now suppose the constant arrived at $\sigma$. For the player
to be active at $t$ after rejecting it, we need
$\sigma<\min(t,h)$ and no eligible ordinary arrival before
$t$. Up to $\sigma$ the forbidden region lies under $b$,
thereafter under $a$. Since counts in the two time
intervals are independent conditional on $\sigma$, the
probability of being in the rejected state at $t$ is
\[
 p_{\rm r}(t)=\int_0^{\min(t,h)}\Phi(\sigma)\exp\Big(-\int_\sigma^t a(u)\,\mathrm{d}u\Big)\,\mathrm{d}\sigma .
\]
In particular, $p_{\rm r}$ is absolutely continuous, starts
at zero and satisfies almost everywhere the balance equation
\[
 p_{\rm r}'(t)=\mathbf 1_{\{t<h\}}\Phi(t)-a(t)p_{\rm r}(t).
\]
Before $h$ we enter this state at rate
$\Phi(t)$, the chance of reaching $d$ given its arrival at
$t$. We leave at rate $a(t)$ whenever active in this state.

By time one the constant has certainly arrived. Thus
$p_{\rm miss}=p_{\rm r}(1)$.

For each state, integrate the probability of being active
in it over the times when it admits $v$. By insertion,
\begin{equation}\label{eq:two-density}
 \ell(v)=\int_{\theta(v)}^1 (1-t)\Phi(t)\,\mathrm{d}t+\int_{S(v)}^1p_{\rm r}(t)\,\mathrm{d}t .
\end{equation}
These are integrals of bounded functions with continuous
lower limits, so this also specifies the continuous version
of $\ell$ at both endpoints.

\paragraph{How the two cutoffs constrain each other.}
The advantage of rank zero over $v$ now has two parts.
We need
\[
 \int_0^{\theta(v)}(1-t)\Phi(t)\,\mathrm{d}t+
 \int_0^{S(v)}p_{\rm r}(t)\,\mathrm{d}t=g(1-e^{-v}).
\]
Write $k(v)=\Phi(\theta(v))$ as before. Differentiating
on each smooth piece gives
\[
 (1-\theta)k\theta'+p_{\rm r}(S)S'=ge^{-v}.
\]
Thus, once $S$ is prescribed, the pending state must account
for the part of $ge^{-v}$ left over after subtracting
$p_{\rm r}(S)S'$. Since $k'=-vk\theta'$ as in
Appendix~\ref{sec:common}, this gives
\begin{equation}
 \omega(v)=\frac{ge^{-v}-p_{\rm r}(S(v))S'(v)}{1-\theta(v)},\qquad
 \theta'=\omega/k,\quad k'=-v\omega,\qquad
 \theta(0)=0,\quad k(0)=1.                                      \label{eq:mid}
\end{equation}
To ensure that $\theta$ increases strictly, it suffices to keep
$1-\theta$, $k$ and the numerator of $\omega$ positive.

\paragraph{A first attempt.}
Set $S\equiv0$, taking the first ordinary offer after rejecting
$d$. We must recompute the pending schedule and the time to start
taking $d$. In \eqref{eq:mid} we now have the common-cutoff
equations with $ge^{-v}$ replaced by $ge^{-v}/(1-\theta)$.
At $\lambda=0.407$ this reduces the excess probability of
taking nothing from about $1.77\cdot10^{-4}$ to between
$6.69\cdot10^{-8}$ and $6.70\cdot10^{-8}$
(Appendix~\ref{app:ode}). The sign is still wrong.

In the example of Appendix~\ref{sec:prizelimit} we can see
exactly which decisions to reconsider. Just after an early
rejection, waiting is worth more than the lowest intermediate
reward, even for large finite jackpots. The rule $S\equiv0$
would take that reward.

Consider the limiting thresholds in that example. The intermediate
rewards now occupy the whole rank interval of length
$\lambda_{\rm int}$, with $x(v)=Q(1-v/\lambda_{\rm int})$.
Suppose for a moment that the rank rule were to make the
same decisions as the limiting Bellman rule in both states.
At an interior admission time the continuation value would
have to equal the reward, by continuity. At time zero the
reward need only be as large. Recalling that the Bellman
equations use \emph{remaining} time, we would have
\[
 x(v)=U(1-\theta(v))\quad (0<\theta(v)<1),\qquad
 \begin{cases}
 x(v)\ge V(1),& S(v)=0,\\
 x(v)=V(1-S(v)),& 0<S(v)<1,
 \end{cases}
 \quad d=V(1-h),
\]
where $0<h<1$. The condition $x(v)=U(1-\theta(v))$ suggests
a reward profile for an upper example given a pending schedule.
For the lower bound we use the condition involving $V$.
Since $V$ increases
from zero to a value strictly between $Q(0)$ and $Q(1)$,
all ranks paying at least $V(1)$ qualify immediately after
rejection. Only the worst ranks have to wait, and even
they qualify once $V$ falls below $Q(0)$ as time runs out.

\paragraph{Delaying the worst ranks.}
For every rate in the middle interval we therefore admit most
ranks immediately after rejection but delay the worst ones.
We need no equality of stopping boundaries.
Let $\delta$ be the length of the interval of ranks that
must wait after rejection and $\tau$ the latest time at
which any of them becomes eligible.
The following numerical choices work over the whole interval,
\[
  \delta=0.086853194394216737,\qquad
  \tau=0.040255414859911021 .
\]
Set $\Pi(r)=r+r(1-r)\psi(2r-1)$, where
$\psi(z)=\sum_{j=0}^7\psi_jz^j$ has the exact coefficients in
Appendix~\ref{app:critical-schedule}. The factor $r(1-r)$
allows the interior admission times to vary while fixing the
endpoints.

With these choices, we take
\begin{equation}\label{eq:postshape}
 S(v)=0\quad (v\le\lambda-\delta),\qquad S(\lambda-\delta+\delta r)=\tau\Pi(r)\quad(0\le r\le1).
\end{equation}
For monotonicity, put $z=2r-1$. Then $\Pi'(r)-1=-z\psi(z)+2r(1-r)\psi'(z)$, whose absolute value is at most $\sum_{j=0}^7|\psi_j|+\tfrac12\sum_{j=1}^7 j|\psi_j|<0.1$ on $[0,1]$. Thus $\Pi$ increases from zero to one.

To compute $p_{\rm r}(S(v))$ in \eqref{eq:mid} we need to know
the pending cutoff up to $S(v)$ and whether the constant could
already have been accepted. Yet the cutoff is the inverse of
$\theta$, which we are still constructing, and $h$ depends on
its final value.

The flat part of $S$ lets us determine the early cutoff first.
On $[0,\lambda-\delta]$ we can solve for $\theta$
without $p_{\rm r}$, since $S'=0$ in the interior. We require
\[
 S(\lambda)=\tau<\theta(\lambda-\delta).
\]
We then already know the pending cutoff throughout $[0,\tau]$.
We can compute $p_{\rm r}$ there and finish solving for
$\theta$ on the last $\delta$ units of rank. No inversion
of the second part of the solution is needed.

\paragraph{Verified bounds for the first rank interval.}\label{sec:verified}
Throughout $[0.30,0.55]$ the target $g$ and the schedule data $\delta,\tau,\Pi$ stay fixed as $\lambda$ varies. The enclosures of Appendix~\ref{app:ode} give $1-\theta>0$ and $k>0$ on the first rank interval and $\theta(\lambda-\delta)>\tau$ at its end, which permits the construction in two stages.
Since $S'=0$ in the interior of this interval, \eqref{eq:mid} gives $\theta'>0$ there.

\paragraph{Computing the early probabilities.}
We can avoid inverting a table of admission times. Recall
that $b(\sigma)<\lambda-\delta$ up to $\tau$, so all we
need is the inverse of the \emph{first} part of the pending
schedule. By $\theta(b(\sigma))=\sigma$ and \eqref{eq:mid},
\[
 \frac{\mathrm{d}b}{\mathrm{d}\sigma}=\frac{(1-\sigma)\Phi e^b}{g},\qquad
 \frac{\mathrm{d}\Phi}{\mathrm{d}\sigma}=-b\Phi,\qquad b(0)=0,\quad\Phi(0)=1 .
\]
For $\sigma=\tau\Pi(r)$, the cutoff after rejection is $a(\sigma)=\lambda-\delta+\delta r$. The threshold $h$ for the constant offer is still unknown. We provisionally assume that every constant offer reached by time $\tau$ is rejected and solve
\[
 \widetilde p_{\rm r}'(\sigma)=\Phi(\sigma)-a(\sigma)\widetilde p_{\rm r}(\sigma),\qquad \widetilde p_{\rm r}(0)=0.
\]
Since $0\le\Phi\le1$ and $a\ge0$, the integrating factor gives $0\le\widetilde p_{\rm r}(\sigma)\le\sigma$. We now integrate \eqref{eq:mid} on the second rank interval using $\widetilde p_{\rm r}(S(v))$ in place of $p_{\rm r}(S(v))$. Choosing $h$ will allow us to verify the provisional assumption.

On the second interval the same enclosures give $1-\theta>0$, $k>0$ and $\widetilde p_{\rm r}\le1/2$. There $v\le0.55$, so $e^{-v}\ge1-v$, and the bound on $\Pi'$ gives $S'(v)\le1.1\tau/\delta$. Hence
\[
 ge^{-v}-\widetilde p_{\rm r}(S(v))S'(v)
 \ge 0.45g-\frac{1.1\tau}{2\delta}>0 .
\]
Thus $\theta$ increases strictly on the second interval as well. Take $b$ to be its inverse and extend $b$ by $\lambda$ after the terminal time. Since $\Phi'/\Phi=-b$ and $b(\theta(v))=v$, the functions $\Phi(\theta(v))$ and $k(v)$ have the same logarithmic derivative $-v\theta'(v)$ on each interval. Both are continuous across the join and start at one. Thus $k(v)=\Phi(\theta(v))=\exp(-\int_0^{\theta(v)}b(t)\,\mathrm{d}t)$, and the probability of being active and pending at $\theta(v)$ is $(1-\theta(v))k(v)$.

\paragraph{When to take the constant.}
Only the terminal values $T=\theta(\lambda)$ and $k_f=k(\lambda)$
of the pending schedule are needed. Given that the constant
arrives at $t\ge T$, the player reaches it with probability
$\Phi(t)=k_f e^{-\lambda(t-T)}$, since all ordinary ranks are
eligible after $T$. Put $m=e^{-\lambda(1-T)}$. For $h\ge T$,
the condition $\beta=ge^{-\lambda}$ becomes
\[
 ge^{-\lambda}=\int_h^1 k_f e^{-\lambda(t-T)}\,\mathrm{d}t
 =\frac{k_f}{\lambda}\big(e^{-\lambda(h-T)}-m\big).
\]
Thus the required value of $e^{-\lambda(h-T)}$ is
$\chi=m+g\lambda e^{-\lambda}/k_f$. It exceeds $m$, and the
certificate in Appendix~\ref{app:ode} gives $\chi<1$. Consequently
$h=T-\log(\chi)/\lambda$ satisfies $\tau<T<h<1$.

This proves the assumption used in computing the early
probabilities. Every $d$ reached by time $\tau$ is rejected,
so $p_{\rm r}$ and $\widetilde p_{\rm r}$ solve the same
initial-value problem up to that time. They agree wherever
\eqref{eq:mid} uses them. Integrating
$(1-\theta)k\theta'+p_{\rm r}(S)S'=ge^{-v}$ now gives the
required density differences. Our choice of $h$ gives the
other equality in \eqref{eq:match}.

\paragraph{The probability of taking nothing.}
It remains to check $p_{\rm r}(1)\le1-g$. We can do this
without following the rejected state all the way to time
one. Classify the paths on which the player takes nothing
by the \emph{last} arrival. If it is the constant at time $t$, then
$t<h$ and the player has reached it. If it is an ordinary
offer, then the player is already in the rejected state
and its rank must exceed $a(t)$. The latter is possible
only until time $\tau$.

These alternatives have rates $\mathbf 1_{\{t<h\}}\Phi(t)$
and $(\lambda-a(t))p_{\rm r}(t)$ before we require that
nothing more arrive. Each therefore gets the same factor
$e^{-\lambda(1-t)}$. Equivalently, by the equation for
$p_{\rm r}$,
\[
 (e^{\lambda t}p_{\rm r}(t))'=e^{\lambda t}\big[\mathbf 1_{\{t<h\}}\Phi(t)+(\lambda-a(t))p_{\rm r}(t)\big].
\]
We can integrate the first term explicitly beyond $T$,
and the second vanishes beyond $\tau$. Denote the earlier
contributions, before multiplication by $e^{-\lambda}$, by
\[
 Z_f=\int_0^T e^{\lambda t}\Phi(t)\,\mathrm{d}t+\int_0^\tau e^{\lambda t}(\lambda-a(t))p_{\rm r}(t)\,\mathrm{d}t .
\]
On $[T,h]$ all ranks are eligible also in the pending state.
Thus $e^{-\lambda}e^{\lambda t}\Phi(t)=k_fm$ there. Integrating
up to time one adds $k_fm(h-T)$ to $e^{-\lambda}Z_f$. Since
$h-T=-\log(\chi)/\lambda$, it is convenient to test the sign
of $\lambda\Delta$ instead of $\Delta=1-g-p_{\rm r}(1)$.
We obtain
\begin{equation}\label{eq:short-residual}
 \begin{aligned}
 p_{\rm r}(1)&=e^{-\lambda}Z_f+k_fm(h-T),\\
 \mathcal{H}(\lambda)&:=\lambda(1-g-p_{\rm r}(1))=\lambda(1-g-e^{-\lambda}Z_f)+k_fm\log\chi.
 \end{aligned}
\end{equation}
Both integrals can be accumulated as we admit ranks, without
solving for $p_{\rm r}$ beyond $\tau$. Let $Z(v)$ use upper
limits $\theta(v)$ and $S(v)$ respectively. It starts at zero
and ends at $Z_f$. The pending contribution uses
$\Phi(\theta(v))\theta'(v)=\omega(v)$, and the other uses
$a(S(v))=v$ on the delayed ranks ($S'=0$ elsewhere). Thus
\[
 Z'(v)=e^{\lambda\theta}\omega+e^{\lambda S}(\lambda-v)p_{\rm r}(S)S' .
\]
On the first interval the second term vanishes, so we integrate
only $\theta,k,Z$. At the join these three values carry over,
while the early cutoff and probabilities $b,\Phi,p_{\rm r}$ start
at time zero. On the second interval we need them at time $S(v)$.
Appendix~\ref{app:ode} gives the equations on rescaling each
interval to $[0,1]$.

\paragraph{Verified bounds for the probability of taking nothing.}

To prove $\mathcal{H}>0$ over a continuum of rates we need bounds on its rate derivatives. Put $v=(\lambda-\delta)r$ on the first rank interval and $v=\lambda-\delta+\delta r$ on the second. Both now have fixed limits $0\le r\le1$. Each system is smooth in $(r,\lambda)$ and the state wherever $1-\theta$ and $k$ are positive. As the second system inherits the terminal values of $\theta,k,Z$ from the first, it also inherits their rate derivatives.

Near $0.407$ the test is much closer than the failed trials
might suggest. At a single rate we will
have a positive lower bound on $\mathcal{H}$ of order $10^{-31}$. To extend this to a whole
neighborhood, a lower bound on curvature is particularly
useful. It limits how far $\mathcal{H}$ can fall below the value at a
point where its slope is nearly zero. Farther away the
ordinary first derivative estimate suffices. The Taylor
enclosures of Appendix~\ref{app:ode} with the data of
Appendix~\ref{app:critical-schedule} give
\begin{align*}
 \mathcal{H}(\lambda)&>10^{-8}\lambda && (\lambda\in[0.30,0.405]\cup[0.410,0.55]),\\
 \mathcal{H}''(\lambda)&\ge0.00799 &&(0.405\le \lambda\le0.410).
\end{align*}
The verified closed rate intervals cover $[0.30,0.55]$. For the first inequality we enclose $\mathcal{H}$ at each midpoint and use a bound on $\mathcal{H}'$ to control its variation throughout the interval. For the second we differentiate both systems twice in $\lambda$. Slightly enlarging each interval for the derivative bounds includes shared endpoints in the interior. By uniqueness, computations on overlapping intervals describe the same function $\mathcal{H}$.

To control the possible loss from a nonzero slope we use a
center $\lambda_a=\qanchor$ near the minimum of
$\mathcal{H}$, smaller than $\lambda_{\rm int}$ of Appendix~\ref{sec:instance}
by $1.89727\cdot10^{-14}$. Put $\mu=0.00799$. On
$[0.405,0.410]$, the function $\mathcal{H}(\lambda)-\mu(\lambda-\lambda_a)^2/2$
is convex. Its tangent at $\lambda_a$ gives, for
$z=\lambda-\lambda_a$,
\[
 \mathcal{H}(\lambda)\ge \mathcal{H}(\lambda_a)+z\mathcal{H}'(\lambda_a)+\mu z^2/2.
\]
Thus the most we can lose from the value at $\lambda_a$ is
$\mathcal{H}'(\lambda_a)^2/(2\mu)$. To bound this loss we can use the
same inequality twice, at $z=\pm\eta$ with $\eta=10^{-16}$.
We need a lower bound at the center and \emph{upper} bounds at
its neighbors. Three evaluations with smaller integration steps
give
\[
 \begin{aligned}
 10^{36}\mathcal{H}(\lambda_a)&\ge196793,\\
 10^{36}\mathcal{H}(\lambda_a-\eta)&\le196966,\qquad
 10^{36}\mathcal{H}(\lambda_a+\eta)\le196969 .
 \end{aligned}
\]
At $z=\pm\eta$, the quadratic term contributes $39.95$ in units of $10^{-36}$. The upper bound on the right neighbor thus bounds the slope from above. On the left the sign of $z$ reverses the inequality, giving a lower bound. Together these yield
\[
 -(196966-196793-39.95)\le10^{20}\mathcal{H}'(\lambda_a)
 \le196969-196793-39.95 .
\]
In particular, $|\mathcal{H}'(\lambda_a)|\le1.4\cdot10^{-18}$.
Substituting in the bound for the maximum loss gives
\[
 10^{36}\mathcal{H}(\lambda)\ge196793-\frac{1.4^2}{2\cdot0.00799}>0 .
\]
Since $\lambda>0$, \eqref{eq:short-residual} bounds the probability
of taking nothing by $p_{\rm r}(1)\le1-g$. The common difference
in Lemma~\ref{lem:rank-mass} is therefore nonnegative at every rate
in $[0.30,0.55]$. Together with the common cutoff and its extension
to $\lambda>4$, this proves Proposition~\ref{prop:all-rates}.

\subsection{The sharp ratio and the rates that approach it}

\begin{proof}[Proof of Theorem~\ref{thm:ratio}]
Lemma~\ref{lem:reduce} allows us to take the infimum defining $\Cpois$ over reduced instances of positive rate. Proposition~\ref{prop:all-rates} gives the lower bound for every such instance, while Proposition~\ref{prop:upper} bounds the infimum from above. Corollary~\ref{cor:equal} identifies $C$ and $\lim_n c_n$ with $\Cpois$. Both endpoints round to $\certrounded$ at 28 decimal places.
\end{proof}

\paragraph{How much the rank rule loses on the upper example.}
The stopping boundaries in Appendix~\ref{sec:prizelimit} suggested
the shape of $S$. To compare the two rules on that example we
use the finite jackpot $H$, keeping $W$ for the solution of
the limiting equations. For all sufficiently large $H$, the total
rate $\lambda_H=\lambda_{\rm int}+1/H$ lies in the middle
interval and the strict gap $W(1)<\bar c P$ gives
$U_H(1)<\bar c P_H$.
Write $A_H$ for the expected reward of the rank rule at
this total rate. Since $p_{\rm miss}\le1-\cstar$,
Lemma~\ref{lem:rank-mass} gives $A_H\ge\cstar P_H$.
Since the player may generate and remember ranks, Lemma~\ref{lem:poissonbellman}
gives $A_H\le U_H(1)$. Hence
\[
 0\le \frac{U_H(1)-A_H}{P_H}
 \le \frac{U_H(1)}{P_H}-\cstar<\bar c-\cstar .
\]
The upper bound is independent of $H$, so the limit superior of the normalized payoff gap as $H\to\infty$ is at most $\bar c-\cstar<1.4\cdot10^{-29}$. This comparison of
expected rewards leaves the question of identical limiting stopping
boundaries undecided.

\paragraph{Localization of the rate.}
Outside $[0.30,0.55]$ the guarantee already exceeds the upper
bound on $\Cpois$. Inside, the surplus $\mathcal{H}(\lambda)$ gives a
quantitative improvement in the ratio away from $\lambda_a$.

\begin{proposition}\label{prop:localize}
The infimum over reduced Poisson instances is unchanged if it is restricted to $|\lambda-\lambda_a|<10^{-13}$. In particular, it may be restricted to $\lambda\le0.410$.
\end{proposition}
\begin{proof}
It is still possible that an excess probability of making
a selection buys very little reward. Here the excess is
spread \emph{uniformly} over ranks. In fact at these rates
a uniform ordinary draw is worth at least the prophet's
expected reward. For $\lambda\le1$, using $x(v)\ge d$
almost everywhere and $\lambda e^{-v}\le1$ gives
\[
 \lambda\Ppois=\lambda d+\lambda\int_0^\lambda e^{-v}(x(v)-d)\,\mathrm{d}v\le\int_0^\lambda x(v)\,\mathrm{d}v .
\]
On the middle interval, $\Delta=\mathcal{H}/\lambda\ge0$. By Lemma~\ref{lem:rank-mass}, the ratio of the rule's expected reward to $\Ppois>0$ is
\[
 g+\Delta\frac{\int_0^\lambda x(v)\,\mathrm{d}v}{\lambda\Ppois}.
\]
The factor multiplying $\Delta$ is at least one, so the ratio is at least $g+\Delta=g+\mathcal{H}/\lambda$. On the part of the middle interval outside $[0.405,0.410]$, the bound $\mathcal{H}>10^{-8}\lambda$ gives a ratio exceeding $\cstar+10^{-8}>g_{\rm out}$. Together with Proposition~\ref{prop:all-rates}, this gives the uniform lower bound $g_{\rm out}$ outside $[0.405,0.410]$, strictly above the upper endpoint of Theorem~\ref{thm:ratio}.

Within $[0.405,0.410]$, suppose $z=|\lambda-\lambda_a|\ge10^{-13}$. Dropping the positive term $\mathcal{H}(\lambda_a)$ from the quadratic lower bound and using the slope estimate gives $\mathcal{H}(\lambda)\ge0.00799z^2/2-1.4\cdot10^{-18}z$. Expanding the right side about $10^{-13}$ gives a positive linear coefficient and a nonnegative square. The constant term alone exceeds $3.97\cdot10^{-29}$. Thus $\cstar+\mathcal{H}(\lambda)/\lambda$ is at least $\cstar+3.97\cdot10^{-29}/0.410$, again uniformly above the upper endpoint.

Since $\Cpois<\bar c$, some reduced instance has ratio below $\bar c$. Every such instance satisfies $|\lambda-\lambda_a|<10^{-13}$ by the preceding estimates. Discarding all other rates therefore preserves the infimum, as does restricting to the larger set $\lambda\le0.410$.
\end{proof}

Along any sequence of reduced instances whose ratios tend to
$\Cpois$, the ratios eventually fall below $\bar c$ and the rates
then satisfy
\[
                    |\lambda-\qanchor|<10^{-13}.
\]
This localizes the rates to a fixed interval, without asserting
a unique limiting rate or optimizing law. Appendix~\ref{sec:finiten}
uses the weaker bound $\lambda\le0.410$ to estimate $c_n-C$.

\section{The ratio at a fixed number of IID draws}\label{sec:finiten}
We now know that the worst Poisson ratios can be approached
at bounded rates. This gives us a way of approximating $C$
using only finite problems. Indeed, the error in replacing a
Poisson process by $n$ draws depended on the rate, but was
uniform in the rewards.

At a fixed horizon we cap the rewards and account separately for
their mean excess. Moving the capped rewards to decision thresholds
and endpoints proves algebraicity for $c_n$. Using equally likely
rewards instead gives rational approximations to $C$.
\begin{theorem}\label{thm:finite}
For one constant and $n\ge1$ IID draws, the following statements hold.
\begin{enumerate}
\item[(a)] $c_1=c_2=3/4$.
\item[(b)] For each $n$, $c_n$ is a real algebraic number (a root of a nonzero polynomial with rational coefficients).
\item[(c)] $0\le c_n-C\le1.41/(n+1)$ for every $n\ge2$.
\item[(d)] For $N\ge2$, consider the $N^2+1$ linear programs with rational coefficients in Appendix~\ref{sec:lp}. Each maximizes an upper bound on the prophet's expected reward subject to the online value being at most one. The programs model $N$ independent draws from a list of $N^2$ equally likely capped rewards and allow a separate mean excess above the cap. Rare jackpots realize the bound in the limit. Let $R_N$ be the reciprocal of the largest of these optima. Then $R_N$ is rational and $0\le R_N-C\le1.41/(N+1)+1/N$.
\end{enumerate}
\end{theorem}
In fact $c_3<3/4$ (Proposition~\ref{prop:three}), so the first
strict drop occurs at three draws.

\subsection{The horizon error}
The comparison by cells in \eqref{eq:reverse} loses a factor
$n/(n+1)$ because we use only $n$ cells, and a factor
$f(\lambda/(n+1))$ twice, once in each player's estimate.
Here $f(z)=(1-e^{-z})/z$. At a fixed rate all three factors
tend to one. To estimate the error uniformly for a given $n$,
we use Proposition~\ref{prop:localize}. It suffices to take
the Poisson infimum over $\lambda\le0.410$. This coarse upper
bound already gives the coefficient $1+0.410$ below.

\begin{corollary}\label{cor:horizon}
For every $n\ge2$, $0\le c_n-C\le1.41/(n+1)$.
\end{corollary}
\begin{proof}
For $z>0$, the Taylor bound $e^z\ge1+z+z^2/2$ gives
\[
 e^z(1-z+z^2/2)\ge (1+z+z^2/2)(1-z+z^2/2)=1+z^4/4.
\]
Consequently $f(z)\ge1-z/2$, whence
$f(z)^2\ge2f(z)-1\ge1-z$. The loss from the two factors
of $f$ together is therefore at most $0.410/(n+1)$ on the
range of rates we need. By \eqref{eq:reverse},
\[
 \frac{\Upois}{\Ppois}\ge\Big(1-\frac1{n+1}\Big)\Big(1-\frac{0.410}{n+1}\Big)c_n\ge\Big(1-\frac{1.41}{n+1}\Big)c_n .
\]
This is a uniform error bound for the finite approximation over
the rates needed to approach the infimum. Taking the infimum
on the left gives $C=\Cpois$, so by definition of $C$ we have
$0\le c_n-C\le1.41c_n/(n+1)\le1.41/(n+1)$.
\end{proof}

\subsection{Rational linear programs and algebraicity}\label{sec:lp}
It remains to approximate $c_n$ itself. Here we can no
longer appeal to a bound on the rate. Even at a fixed
horizon and with $U_n$ normalized to one, the ordinary
draws may have arbitrarily long tails. We seek the largest
possible prophet value, in the sense of a supremum, under
this normalization. It is $1/c_n$.

The player, however, will take any amount above one.
Indeed, by ignoring some offers the player can play any
smaller game, so that $0\le U_j,V_j\le1$ for $0\le j\le n$.
Thus the entire effect of the upper tail on the player is
captured by its mean excess $a=\E(X-1)_+$. With $Y=\min(X,1)$,
\[
 \max(X,z)=\max(Y,z)+(X-1)_+\qquad(0\le z\le1).
\]

The prophet can distinguish two laws with the same $Y$ and
$a$, since when several draws exceed one only the largest
excess counts. If we credit the prophet with \emph{all}
these excesses, we obtain the upper bound $P_{n+1}(Y,d)+na$.

We allow the capped law and $a$ to vary independently. This
relaxation is exact in the limit because the excess can be
concentrated on increasingly rare jackpots. The loss from
simultaneous jackpots then tends to zero, and the construction
below keeps the stopping value at most one.

There are two ways to reduce the remaining optimization
over laws on $[0,1]$ to finitely many variables. For a
rational approximation, specify the masses and optimize the
locations of the rewards by linear programming. For an
exact characterization, allow arbitrary masses but restrict
the locations to the decision thresholds and the endpoints
of the interval. For the latter reduction we adapt the
extremal comparisons for IID stopping~\cite{hill,kertz} to
the two states.

\paragraph{The linear programs.}
Take $Y$ uniform on a list
$0\le y_1\le\cdots\le y_K\le1$, allowing repetitions. Take
$d,a\in[0,1]$. To impose the constraint on the player, a
table of \emph{upper bounds} on continuation values suffices.
Indeed, with the update
\[
 \mathcal M(z)=a+\frac1K\sum_{i=1}^K\max(y_i,z)
\]
in place of $\mathcal M_X$, consider the inequalities
\[
 \begin{aligned}
 V_0&=0,\qquad U_0=d,\qquad U_n\le1,\\
 V_j&\ge \mathcal M(V_{j-1}),\\
 (j+1)U_j&\ge j\mathcal M(U_{j-1})+\max(d,V_j)\qquad (1\le j\le n).
 \end{aligned}
\]
Since $\mathcal M$ and the maximum are nondecreasing, induction shows that each feasible $V_j,U_j$ dominates the corresponding output of the equality recursion. Conversely, those outputs themselves give a feasible choice whenever the final value is at most one. Thus for fixed $Y,d,a$ the relaxation preserves feasibility.

Each occurrence of $\max(y_i,z)$ or $\max(d,V_j)$ can now be replaced by a variable with two linear lower bounds, one for each argument. The variable enters the right-hand side with a nonnegative coefficient, so decreasing it to the actual maximum preserves the inequalities. This gives an equivalent system of linear constraints.

The prophet's objective $P_{n+1}(Y,d)+na$ is also linear once we
specify where $d$ falls in the ordered list. For each
$k_d\in\{0,\ldots,K\}$ impose $y_{k_d}\le d\le y_{{k_d}+1}$,
omitting the left inequality if $k_d=0$ and the right one if
$k_d=K$. To see the coefficients, sample $n$ independent uniform
indices from $\{1,\ldots,K\}$ and let $\iota$ be their maximum.
Then $\PP(\iota\le i)=(i/K)^n$. On these draws the prophet takes
$d$ if $\iota\le k_d$ and $y_\iota$ otherwise. Either choice at
a tie pays the same. At each level the tail of the maximum is
the sum of the probabilities of the indices for which this
reward exceeds the level. Integrating and adding the allowance
for the excess gives
\begin{equation}\label{eq:lpobj}
 na+\Big(\frac {k_d}K\Big)^nd+\sum_{i={k_d}+1}^K\Big[\Big(\frac iK\Big)^n-\Big(\frac{i-1}K\Big)^n\Big]y_i .
\end{equation}
Let $\Omega_{n,K}$ be the largest optimum among these $K+1$
programs. All coefficients are rational. Each program admits
the all-zero solution, and every objective value is at most
$n+1$ since $a,d,y_i\in[0,1]$.

Although the objective bounds the prophet's value from above
for a given capped law, rare jackpots realize it in the limit.
This is why optimizing over lists will give a lower bound on
$1/c_n$.

The optimum is attained despite the absence of explicit bounds
on the auxiliary variables. For each position of
$d$, projection onto $(d,a,y_1,\ldots,y_K)$ gives exactly the
ordered points of the unit cube satisfying $U_n\le1$ in the
equality recursion. Indeed, the actual maxima and continuation
values extend any such point to a feasible solution. The
projected set is closed by continuity of the recursion, and
the objective \eqref{eq:lpobj} depends only on these coordinates.

For fixed masses an irrational optimum would leave a
direction in which we could increase the objective without
changing any binding constraint. We give the argument
because we will need its counterpart for variable masses.
Fix an optimizer, including the auxiliary variables, for a
maximizing position of $d$. If $\Omega_{n,K}$ were irrational,
its class in the quotient of $\mathbb R$ by the rational span
of $1$ would be nonzero. Choose a rational linear functional
on this quotient taking that class to one. Composing with the
quotient map gives a $\mathbb Q$-linear map $D$ on $\mathbb R$
taking $1$ to zero and $\Omega_{n,K}$ to one.

Now replace each coordinate $x$ by $x+tD(x)$. Every rational
affine expression $b$ becomes $b+tD(b)$. In particular every
tight constraint stays tight, and for sufficiently small $t>0$
all finitely many strict inequalities persist. This also preserves
comparisons in the maxima, including ties. The new point is
feasible and has objective $\Omega_{n,K}+t$, a contradiction.

Taking $d=1$, $Y=0$, $a=0$, $U_j=1$ and $V_j=0$ gives a
feasible solution for $k_d=K$, so $\Omega_{n,K}\ge1$.

\begin{proposition}[Finite-dimensional characterization]\label{prop:lp}
For all $n,K\ge1$, $\Omega_{n,K}\le c_n^{-1}\le \Omega_{n,K}+n/K$. Moreover, $c_n$ is a real algebraic number.
\end{proposition}
\begin{proof}
\step{Every feasible objective is bounded by $1/c_n$.} The argument works for any law of $Y$ on $[0,1]$. Fix $d,a\in[0,1]$ for which the equality recursion with $\mathcal M(z)=a+\E\max(Y,z)$ gives $U_n\le1$. For $a>0$, replace each draw independently by a jackpot of size $H=a/\eta$ with probability $\eta$. The resulting reward $X_\eta$ satisfies, for every $z\ge0$,
\[
 \mathcal M_{X_\eta}(z)=(1-\eta)\E\max(Y,z)+\eta\max(a/\eta,z)
 \le \E\max(Y,z)+a,
\]
since $\E\max(Y,z)\ge z$. Monotonicity in \eqref{eq:finitebellman} gives $U_n(X_\eta,d)\le U_n\le1$. For $\eta<a$, any jackpot beats both $d$ and every possible draw of $Y$. Below $H$ the tail probability of the new maximum is the probability $1-(1-\eta)^n$ of a jackpot plus $(1-\eta)^n$ times the old tail probability. At or above $H$ both tails vanish. Integration gives
\[
 P_{n+1}(X_\eta,d)=(1-\eta)^nP_{n+1}(Y,d)+a\sum_{j=0}^{n-1}(1-\eta)^j
 \longrightarrow P_{n+1}(Y,d)+na .
\]
Taking the limit in $c_n P_{n+1}(X_\eta,d)\le1$ yields $c_n(P_{n+1}(Y,d)+na)\le1$. When $a=0$ the same inequality holds directly for $Y$, including when $P_{n+1}(Y,d)=0$. Applying it to each feasible list proves $\Omega_{n,K}\le c_n^{-1}$.

\step{The cost of using equal masses.}
Now start from an arbitrary instance and write $m=U_n$.
We can suppose $m>0$, since otherwise $P_{n+1}=0$ by the
first-offer bound. The list must avoid two kinds of error.
An overestimate of the reward may invalidate the table of
continuation values, whereas an underestimate costs the
prophet something. We will round down in quantile, so that
the only loss is in the objective.

We keep the original units and cap at $m$. To check
directly that this covers all continuation values, first
note that $V_j\le U_j$ by induction. Both terms averaged to
obtain $U_j$ in \eqref{eq:finitebellman} are at least $V_j$
if $U_{j-1}\ge V_{j-1}$. Also $V_j$ is nondecreasing and
$U_1\ge U_0$. If $U_j\ge U_{j-1}$, then
\[
 (j+2)U_{j+1}\ge j\mathcal M_X(U_{j-1})+U_j+\max(d,V_j)=(j+2)U_j,
\]
using $\mathcal M_X(U_j)\ge U_j$ for the extra ordinary term. In particular $d\le m$ and $b=\E(X-m)_+\le\E X=V_1\le m$.

Write $Y=\min(X,m)$. Divide its quantile interval into $K$
equal parts and use the left endpoint of each part, taking
zero for the first reward. Thus $Y'$ is uniform on the list
\[
 y_1=0,\qquad y_i=Q_Y((i-1)/K) \quad(2\le i\le K).
\]
For $0<z<m$ outside the finite list of rewards, the indices
with $y_i>z$ are exactly those with
$(i-1)/K>\PP(X\le z)$. Counting these grid points gives
\[
 0\le \PP(X>z)-\PP(Y'>z)\le 1/K.
\]
Above the cap $Y'$ has zero tail. Thus for $0\le u\le m$,
\[
 b+\E\max(Y',u)
 =\int_m^\infty\PP(X>z)\,\mathrm{d}z+u+\int_u^m\PP(Y'>z)\,\mathrm{d}z
 \le\mathcal M_X(u).
\]
Dividing the list, $d$, $b$ and every continuation value by $m$ therefore gives a feasible solution with $a=b/m$ and $k_d=\#\{i:y_i\le d\}$.

For $z\ge d$ the prophet beats $z$ with probability $1-(1-u)^n$ at $u=\PP(X>z)$. This function vanishes at zero and is $n$-Lipschitz on $[0,1]$. Replacing $X$ by $Y'$ thus costs at most $n/K$ in tail probability on $[d,m)$ and at most $n\PP(X>z)$ at $z\ge m$. Below $d$ the tails agree. Integration gives
\[
 P_{n+1}(X,d)\le P_{n+1}(Y',d)+nb+\frac{nm}{K}
 \le m\left(\Omega_{n,K}+\frac nK\right),
\]
where the second inequality uses the objective of the scaled solution. Taking the supremum of $P_{n+1}(X,d)/U_n$ gives $c_n^{-1}\le\Omega_{n,K}+n/K$.

\step{An exact finite-dimensional problem.}
Letting $K$ grow does not by itself give an algebraic
optimum. We need to bound the number of rewards independently
of $K$. Consider a draw between two consecutive decision
thresholds. In any given state the same decision
applies to all draws in this interval. Thus we can spread
the mass between the two endpoints without hurting the
player's bound, provided we preserve its mean. For the
prophet such a spread can only help.

Fix a feasible list and its table of upper bounds. Use as
knots the inputs $U_{j-1},V_{j-1}$ for $1\le j\le n$,
clipped to $[0,1]$, together with $1$. There are at most
$2n+1$ knots, including $V_0=0$ and $U_0=d$.

Between two consecutive knots $l<r$, none of the functions
$y\mapsto\max(y,z)$ used by the recursion changes slope.
An input $z$ in $[0,1]$ is itself a knot. An input outside
$[0,1]$ calls for a single affine function on the whole interval.

Accordingly, round a draw $y$ in $(l,r)$ to $r$ with probability
$(y-l)/(r-l)$ and to $l$ otherwise. Leave the knots fixed and
round independently across draws. Conditional on $y$, the rounded
draw has mean $y$, so the expectation of every one of the affine
functions is unchanged. The same $V_j,U_j$ still satisfy the
inequalities. By monotonicity they dominate the equality recursion
for the rounded law, whose online value is therefore at most one.

For the prophet, holding the other draws fixed makes the maximum a convex function of the remaining draw. By conditional Jensen's inequality, rounding one draw can only increase the expected maximum. Applying this successively to the independent draws gives a feasible law on at most $2n+1$ points of $[0,1]$ with objective at least that of the list.

\emph{Attainment in the enlarged space.}
We now need only $2n+1$ locations in $[0,1]$, their nonnegative
masses summing to one, and $d,a\in[0,1]$. Allowing repeated
locations and zero masses, take the supremum of
\[
 P_{n+1}(Y,d)+na\quad\text{subject to}\quad
 U_n\le1\quad\text{in the equality recursion with }
 \mathcal M(z)=a+\E\max(Y,z).
\]
By rounding, this supremum is at least $\Omega_{n,K}$ for every
$K$. Letting $K\to\infty$ in the approximation bound gives at
least $1/c_n$, and the jackpot argument gives the reverse
inequality.

The parameters range over a compact set and $U_n$ depends
continuously on them. So does $P_{n+1}(Y,d)$, since for each tuple
of draws we multiply the maximum of their rewards and $d$ by
the product of their masses. Thus $1/c_n$ is attained in the
enlarged space. The jackpot construction gives a limiting
realization in the original model.

\emph{Algebraicity of the optimum.}
For a list of equally likely rewards, the proof of rationality
moved a maximizing point along a line, keeping every tight
linear constraint tight. Now the probabilities themselves are
variables. Even the contribution of one outcome to the prophet's
expectation contains a product of masses. The corresponding
question is whether we can increase the objective slightly
while preserving a finite collection of polynomial relations.

Include the objective $t=1/c_n$ among the coordinates of the
maximizer just obtained. Fix each comparison made in evaluating
a maximum, recording ties as equalities. The conditions on the
masses and rewards, the recursion, $U_n\le1$ and the identity
$t=P_{n+1}(Y,d)+na$ are now polynomial sign conditions over
$\mathbb Q$.

Suppose $t$ is transcendental. We shall show that every
sufficiently close value of the objective is feasible.
Consider any sequence $t_m\to t$. We want to replace $t$ by
$t_m$ for all large $m$, changing the other coordinates by
amounts that tend to zero. Strict inequalities will then persist.
The issue is what happens at ties, and more generally at
polynomial equalities. A small perturbation of the coefficients
of a polynomial can destroy a real root of even multiplicity.
We avoid this problem by continuing only \emph{simple}
roots, adjoining the coordinates one at a time
(see also~\cite{realclosed}).

More precisely, to each element of the field generated so
far we assign a real sequence converging to that element.
Each addition or multiplication identity must hold eventually.
The starting index may depend on the identity. On $\mathbb Q(t)$
evaluate each rational function at $t_m$, ignoring initial zero denominators.
This works because two rational functions agreeing at a
transcendental number are identical, and each denominator
is eventually nonzero.

Suppose we have made such an assignment on a field $F$, and
let $x$ be the next coordinate. We need $x_m\to x$ in such a
way that every polynomial relation over $F$ at $x$ holds
eventually after substitution. If $x$ is transcendental over $F$,
there is no nonzero relation to preserve and we can take $x_m=x$.

Otherwise it suffices to preserve the minimal polynomial $p$ of
$x$ over $F$. Replace its coefficients by their sequences to
obtain $p_m$. In characteristic zero the root $x$ is simple.
Thus $p$ has opposite signs at the endpoints of arbitrarily
small intervals about $x$. For each fixed such interval $p_m$
eventually has the same endpoint signs and hence a real root
inside. Choose for $x_m$ a root of $p_m$ closest to $x$ in
$[x-1,x+1]$ whenever one exists, setting $x_m=x$ otherwise.
Then $x_m\to x$ and $p_m(x_m)=0$ eventually.

Every polynomial over $F$ vanishing at an algebraic $x$ is
divisible by $p$, so this preserves every required relation.
In either case we can now extend the assignment to rational
expressions in $x$ over $F$. Denominators with nonzero limits
remain nonzero eventually, and cross multiplication shows that
two expressions for the same element of $F(x)$ agree eventually.

There are only finitely many sign conditions, so after the
last extension they hold simultaneously for all large $m$.
Since this holds for every sequence tending to $t$, the feasible
values contain a neighborhood of $t$, contradicting maximality.
Thus $1/c_n$ and
hence $c_n$ are algebraic.
\end{proof}

By Proposition~\ref{prop:lp}, discretizing the law costs at most
$n/K$ in the objective. To make this comparable to the
horizon error in Corollary~\ref{cor:horizon}, we take a
list of length $N^2$ for $N$ draws and define
\[
 R_N=1/\Omega_{N,N^2}\qquad(N\ge2).
\]
With $n=N$ and $K=N^2$ there are $N^2+1$ programs.
Each of the $N$ rows introduces $2K+1$ auxiliary variables
with two lower bounds apiece. Including the two continuation
values per row and ordering the list by adjacent comparisons
gives $O(N^3)$ variables and constraints per program. The
powers in \eqref{eq:lpobj} and their differences have common
denominator $K^N$ and numerators between $0$ and $K^N$.
They take $O(N\log N)$ bits per coefficient, and the recursion
coefficients take only $O(\log N)$ bits.

\subsection{Two and three ordinary offers}
For the first few horizons we can see directly where
the ratio begins to drop. One draw and a rare jackpot
already force $3/4$. With two draws a rule based only
on ranks still guarantees this much. With three, a
second possible nonzero reward changes the answer.
\begin{proposition}\label{prop:two}
$c_2=3/4$.
\end{proposition}
\begin{proof}
Put $p=\PP(X>d)$. If $p=0$, taking $d$ gives the maximum.
Otherwise give the draws independent uniform ranks as in
\eqref{eq:randomrank}, with the smallest ranks paying most.
On the last draw we take any reward above $d$,
that is, any rank below $p$. On the first draw we use a
cutoff $0<v_0\le p$. If the constant
arrives with $j$ ordinary draws left, reject it with probability
$r_j$, where $r_0=0$.

Consider the two extremes of the comparison of tails.
Below $d$ we need only take \emph{something} with probability
at least $3/4$. At a level exceeded by a draw with small
probability $v$, the prophet succeeds with probability
$2v-v^2$. For $v\le v_0$, each draw we reach beats this
level with probability $v$ independently of the decision
to reach it, and we always accept such a draw. Our chance
of success is therefore $v$ times the expected number of
draws we see. To match three quarters of the prophet's
probability down to $v=0$, we want this expectation to be
at least $3/2$. Rejecting the constant helps here, at
the risk of missing all three offers. We will choose
$v_0,r_1,r_2$ by balancing these requirements.

For $0\le k\le1$ let
\[
 A_k=\int_0^\infty \min(k,\PP(X>y))\,\mathrm{d}y.
\]
The ranks up to $k$ and those paying more than $y$ form
initial intervals of lengths $k$ and $\PP(X>y)$. Thus $A_k$
is the expected reward from a single draw, counting zero if
its rank exceeds $k$. The two comparisons with optimal play are,
for $z\ge0$ and $0\le r\le1$,
\[
 \mathcal M_X(z)\ge A_k+(1-k)z,\qquad
 \max(d,z)\ge(1-r)d+rz.
\]
Substitution in \eqref{eq:finitebellman} bounds $U_2$ below by
the average of three row sums. Each entry is the contribution
to expected reward from one offer given the position of $d$.
\[
\begin{array}{lccc}
\toprule
 \text{Position of the constant} & \text{First draw} & \text{Second draw} & \text{Constant}\\
\midrule
 \text{First}  & r_2 A_{v_0} & r_2(1-v_0)A_p & (1-r_2)d\\
 \text{Second} & A_{v_0} & (1-v_0)r_1 A_p & (1-v_0)(1-r_1)d\\
 \text{Third}  & A_{v_0} & (1-v_0)A_p & (1-v_0)(1-p)d\\
\bottomrule
\end{array}
\]
For example, when the constant arrives second, the player reaches the last draw only if the first rank exceeds $v_0$ and the constant is then rejected. This has probability $(1-v_0)r_1$.

For $y\ge d$ put $v=\PP(X>y)\le p$. Replacing $A_k$ by
$\min(v,k)$ and $d$ by zero gives the probability of beating
$y$. Averaging over the three positions and writing
$w_2=(1-v_0)(r_2+r_1)$, we obtain
\[
 L(v)=\frac{(2+r_2)\min(v,v_0)+(w_2+1-v_0)v}{3}.
\]
For $0\le y<d$, every accepted reward beats $y$. The rule can take nothing only if it rejects the constant in one of the first two positions and misses both ordinary draws. This has probability $(1-p)w_2/3$.

We can now choose the rule by looking just at the highest
rewards, where $v$ is close to zero. Since $L$ is linear
up to $v_0$, we try to match the tangent $3v/2$ to the
desired bound $\tfrac34[1-(1-v)^2]$ at zero. This requires
\[
 r_2+w_2=3/2+v_0\le1+2(1-v_0),
\]
where the inequality follows from $r_2,r_1\le1$.

Thus the largest cutoff we can hope to use this way is
$v_0=\min(p,1/2)$. We can actually use it by splitting
the sum equally, $w_2=r_2=(3+2v_0)/4$, which gives
\[
 r_1=\frac{v_0}{1-v_0}\,r_2 .
\]
The cap $v_0\le1/2$ ensures $0\le r_1\le r_2\le1$. This choice also controls the lower levels. Indeed, $(1-p)w_2\le(1-v_0)r_2=(3-v_0-2v_0^2)/4\le3/4$, so the probability of taking nothing is at most $1/4$.

The interval $v_0<v\le p$ can occur only when $v_0=1/2$. Then $w_2=1$ and the slope of $L$ drops to $1/2$. Combining the two pieces gives, for $0\le v\le p$,
\[
 L(v)=\tfrac32v-(v-\tfrac12)_+
 \ \ge\ \tfrac32v-\tfrac34v^2
 =\tfrac34[1-(1-v)^2].
\]
Indeed $(v-1/2)_+\le v^2/2$ by $(1-v)^2\ge0$.
Integrating the two tail bounds gives $U_2\ge3P_3/4$.
The two-draw jackpot family in the proof of
Corollary~\ref{cor:equal} gives the reverse bound $c_2\le3/4$.
\end{proof}

To choose an example for three draws, take $d=1$.
As in the proof of Proposition~\ref{prop:lp},
a jackpot $H=\eta/p$ of probability $p$ adds $\eta$ to
each continuation value update in the limit $p\downarrow0$.
With zero otherwise, consider the constant arriving second
in this three-draw game, while two draws remain. Rejection is
then worth $2\eta$ in the limit. Taking $\eta=1/2$ gives
indifference here and a limiting ratio of $3/4$.

Now transfer a probability $\alpha$ from zero to an
intermediate prize $x_1>1$, as in~\cite{separation}.
We can keep the player indifferent at the constant
by lowering $\eta$. We are also free to place $x_1$
right at the threshold for taking the first draw when
the constant is still to come. A prize at this threshold
can raise the prophet's maximum without giving the
player any gain over continuation at that decision.

For an upper bound, credit the player with the full mean
$\eta$ of the jackpot contribution at every update. Thus for
$z\ge0$,
\[
 \mathcal M_X(z)=z+\alpha(x_1-z)_++p(H-z)_+
 \le z+\alpha(x_1-z)_++\eta=:\mathcal M(z).
\]
Write $U_k,V_k$ for the values computed with $\mathcal M$.

For $0\le z\le x_1$ we have
$\mathcal M(z)=(1-\alpha)z+m$, where $m=\eta+\alpha x_1$.
The first indifference condition is
\[
 V_1=m,\qquad V_2=(2-\alpha)m=1.
\]
This fixes $m=1/(2-\alpha)<1$ for $0\le\alpha<1$.
For the second condition we need the pending value with
two draws left. The recursion gives
\[
 U_1=1+\frac{m-\alpha}2,\qquad
 x_1=U_2=\frac{2\big((1-\alpha)U_1+m\big)+1}3 .
\]
To see the effect of the intermediate prize, keep these two
indifferences as $\alpha$ varies near zero. Since $1<U_1<x_1$
at zero, the affine formulas remain valid. Also
$V_3=1+m-\alpha>1$ and $\mathcal M(x_1)=x_1+\eta$.
For the prophet, separate the three possible maxima $H$, $x_1$
and $1$ for $p$ small enough that $H>x_1$. The jackpot contributes
$3\eta$ in the limit, and the chance of seeing $x_1$ but no jackpot
tends to $1-(1-\alpha)^3$. Thus the online bound and the limiting
prophet value are
\[
 4U_3=3(x_1+\eta)+1+m-\alpha,\qquad
 P_\infty=3\eta+1+(x_1-1)(1-(1-\alpha)^3).
\]
At $\alpha=0$ we have $m=\eta=1/2$, $x_1=3/2$ and
$4U_3=3P_\infty$. Differentiating at zero gives
$m'=1/4$, $x_1'=-11/12$, $\eta'=-5/4$, whence
\[
 (3P_\infty-4U_3)'(0)=3(-9/4)-(-29/4)=1/2.
\]
Thus small positive choices work.

\begin{proposition}\label{prop:three}
$c_3\le1714857508/2289148885<3/4$.
\end{proposition}
\begin{proof}
Take $d=1$. Let each draw pay $x_1=63289/43120$ with probability
$\alpha=1/28$, a jackpot $H=\eta/p$ with probability $p$, and
zero otherwise, where $\eta=551367/1207360$ and $0<p<1/4$.
Then $H>x_1$. Since $\mathcal M_X\le\mathcal M$ on nonnegative
values and both updates are nondecreasing, induction in
\eqref{eq:finitebellman} bounds the actual spent and pending
values by $V_k$ and $U_k$, respectively. Substitution gives $V_2=1$,
$1<U_1<U_2=x_1$ and $V_3>1$, so the player's value satisfies
\[
 U_{3,H}\le U_3=\frac{3({x_1}+\eta)+V_3}4=\frac{8749273}{4829440}.
\]
For the prophet's expected reward $P_{4,H}$ we obtain
\begin{align*}
 P_{4,H}
 &=\eta(3-3p+p^2)+(1-p)^3x_1-(1-\alpha-p)^3(x_1-1)\\
 &\longrightarrow 3\eta+1+(x_1-1)\big(1-(1-\alpha)^3\big)
 =\frac{457829777}{189314048}
 \qquad(p\downarrow0).
\end{align*}
Passing to the limit in $c_3P_{4,H}\le U_3$ gives $c_3\le1714857508/2289148885<3/4$.
\end{proof}

\begin{proof}[Proof of Theorem~\ref{thm:finite}]
Parts (a)--(c) follow from Propositions~\ref{prop:one},
\ref{prop:two} and~\ref{prop:lp} and Corollary~\ref{cor:horizon}.
For (d), since $\Omega_{n,K}\ge1$, Proposition~\ref{prop:lp} gives
\[
 0\le\frac1{\Omega_{n,K}}-c_n=\frac{c_n^{-1}-\Omega_{n,K}}{\Omega_{n,K}c_n^{-1}}\le\frac nK .
\]
Choosing $n=N$ and $K=N^2$ and applying Corollary~\ref{cor:horizon}
yields $0\le R_N-C\le1.41/(N+1)+1/N$.
\end{proof}

\section{Validated numerics}\label{app:numerics}
The two computations require different kinds of control.
In the upper example a polynomial need only lie above the
solution. We can correct its slope by the largest deficit
on each time step, provided we bound this deficit over
the \emph{whole} step. For the lower bound the probability
of taking nothing has to be small enough for every rate.
Near $\lambda_a$ we also need the curvature of the function
$\mathcal{H}$ in \eqref{eq:short-residual}. We therefore enclose the
solution and its rate derivatives together.
The generator \texttt{repro/iid.py} proposes polynomials, interval
endpoints and subdivisions. Lean checks the inequalities by integer
arithmetic and proves that the steps cover the required intervals.
For example, each step in the online upper bound starts with
bounds at least as large as those carried forward from the
preceding step.
The proof uses only the verified inequalities and interval coverage.

\subsection{Interval and polynomial bounds}\label{app:interval}
For the lower bound we use closed intervals with endpoints given by integers divided by a fixed scale. At each operation we round the lower endpoint down and the upper endpoint up. For sums we add the corresponding endpoints. For products we take the extremes of the four endpoint products. Before division we check that the denominator interval is strictly positive, so we can take the extremes of the endpoint quotients. Induction over the operations shows that the resulting interval contains every value of the expression on the input intervals.

For the online upper bound in Appendix~\ref{sec:upper}, write $p$ for a polynomial in the local time $x\in[0,1]$. Successively separating off the constant term gives the recursive upper bound
\[
 B(0)=0,\qquad B(a+xq)=a+\max(0,B(q)).
\]
Indeed, $xq(x)\le\max(0,B(q))$, and negation gives the lower bound $-B(-p)$. These bounds check the range $[0,1]$ of each trial cutoff, give a choice of $\epsilon$ on each quantile piece and bound both slope corrections over the whole step.

In polynomial compositions we bound both coefficient precision and degree. Since $x^j\ge0$, rounding each coefficient of a product upwards gives an upper bound. We can also replace the tail $x^{18}q(x)$ of a composition by $x^{18}B(q)$ to bound its degree. Negation gives the corresponding lower bound. In Horner's rule the multiplier at each stage is the cutoff $z(x)$, already checked to be nonnegative, so each multiplication preserves the direction of the bound.

\subsection{Elementary functions}\label{app:elementary}
For the common cutoff we reduce $0\le y\le4$ to $0\le y/4\le1$. The degree-$14$ exponential sum at $y/4$ gives a lower bound for $e^{y/4}$, and adding twice the first omitted term gives an upper bound by geometric comparison. Squaring twice encloses $e^y$, and reciprocals give $e^{-y}$. For $\log(1+y)$, put $z=y/(1+y)$ and check $0\le z<1$. Then
\[
 0\le\log(1+y)-\sum_{j=1}^{48}\frac{z^j}{j}
 \le\frac{z^{49}}{49(1-z)}
\]
since $1/j\le1/49$ in the tail of the series for $-\log(1-z)$.

For the two cutoffs in Appendix~\ref{sec:critical}, we check $|y|\le1$ and use the degree-$36$ Taylor polynomial for $e^y$ with error at most $3/37!<10^{-40}$. For $\log y$ we check $3/5\le y\le1$ and put $z=(y-1)/(y+1)$. Then $|z|\le1/4$ and $\log y=\log(1+z)-\log(1-z)$. Writing $L(z)=\sum_{j=1}^{67} z^j/j$, we obtain
\[
 \left|\log y-\big(L(z)-L(-z)\big)\right|
 \le\frac{2(1/4)^{68}}{1-1/4}<10^{-40}
\]
by summing the two tails separately. For both functions, evaluate
the approximating polynomial exactly at the endpoints, round
outwards, and widen the enclosure by $10^{-40}$ at each end.
Monotonicity then covers the entire input interval.

\subsection{Bernstein bounds}\label{app:bernstein}
A polynomial $p(z)=\sum_{i=0}^mp_iz^i$ of degree at most $m$ has the Bernstein representation
\[
 p(z)=\sum_{j=0}^mb_j\binom mjz^j(1-z)^{m-j},\qquad b_j=\sum_{i=0}^j p_i\binom ji\Big/\binom mi,
\]
as one sees by expanding $z^i(z+(1-z))^{m-i}$.
Since the basis functions are nonnegative on $[0,1]$ and
sum to one, $\min_j b_j\le p\le\max_j b_j$ there.

For the quantile in Appendix~\ref{sec:instance}, $p$ is
the derivative on one piece. We need only the signs of
the $b_j$, so we may clear denominators. The constant
term is $b_0$. After subtracting $b_0(1-z)^m$ and
dividing by $z$, the new constant term is $m b_1$.
Repeating with the degree reduced by one each time gives
the successive $\binom mjb_j$ by integer arithmetic alone.

\subsection{Enclosing solutions of differential equations}\label{app:ode}
On a step $I=[s_0,s_0+\Delta]$ of $y'=F(s,y)$, $\Delta>0$,
we use two boxes (products of closed intervals). A narrow box
$Y_0$ contains $y(s_0)$. A second box $Y$ must contain the
entire path on $I$. We need the larger box only for the Taylor
remainder. Using it for the lower coefficients too would lose
the accuracy of the initial enclosure at every step.

Assume $F$ is continuous and uniformly Lipschitz in the state
on the boxes below. Write $\mathcal F(I,Y)$ for an enclosure of
its range on $I\times Y$.

\emph{A priori box.} We check the inclusion
\[
 Y_0+[0,\Delta]\mathcal F(I,Y)\subseteq Y .
\]
To justify the derivative bound before knowing that the
solution stays in $Y$, project each state coordinate onto its
interval in $Y$ before evaluating $F$. The resulting field is
bounded and globally Lipschitz in the state, so its equation
has a unique solution throughout $I$. Its derivative belongs to
$\mathcal F(I,Y)$ everywhere. By the mean value theorem applied
coordinatewise, the path lies in $Y_0+[0,\Delta]\mathcal F(I,Y)$,
hence in $Y$ by the inclusion above. Projection therefore
fixes the path, which solves the original equation.

\emph{Taylor step.} Suppose $F$ is analytic on a neighborhood of $[s_0,s_0+\Delta]\times Y$. At a point $s$ in this interval, write $y_j=y^{(j)}(s)/j!$. Comparing coefficients of $h^{j-1}$ in $y'(s+h)=F(s+h,y(s+h))$ gives
\[
 j y_j=[h^{j-1}]F\bigl(s+h,y_0+y_1h+\cdots+y_{j-1}h^{j-1}\bigr)
 \qquad(j\ge1).
\]
Thus we can compute the coefficients in order, using products and quotients of series and the identity $(e^u)'=u'e^u$.

For each component, Taylor's theorem gives the endpoint value as the polynomial of degree $p-1$ at $s_0$ evaluated at $s_0+\Delta$, plus $\Delta^p$ times the degree-$p$ coefficient at an intermediate point. We enclose coefficients of degrees $0$ through $p-1$ at $s_0$ using $Y_0$. For degree $p$ we use all of $[s_0,s_0+\Delta]\times Y$, since the intermediate point can differ from one component to the next.

\emph{Parameter derivatives.} In Appendix~\ref{sec:critical}
the independent variable is a rescaled rank $r$. We include
the rate $\lambda$ in the state, with derivative zero in $r$.
A change of rate now affects only the initial data, where the
derivative of the rate coordinate is one. Differentiating at
fixed $r$ gives the equation for $u=\partial_\lambda y$,
\[
 u'=D_yF(r,y)u
\]
with initial data obtained by differentiating the initial state.
Here the prime denotes differentiation in $r$.

To justify the differentiation, recall that all denominators
stay positive, so the field is smooth near the boxes. By
Gronwall's inequality a change in rate changes the solution by
at most a constant times the change in rate. Consequently the
uniform first-order Taylor error $o(\|\Delta y\|)$ on a compact
box, divided by the change in rate, tends uniformly to zero.
The difference quotient therefore satisfies the equation for
$u$ up to a uniformly vanishing error. A second application of
Gronwall's inequality proves uniform convergence to $u$.
Repeating the argument for $(y,u)$ gives the second derivative.
We enclose all coordinates by the same box and Taylor tests
and apply the chain rule to \eqref{eq:short-residual}.

\paragraph{The middle interval in rank coordinates.}
For Appendix~\ref{sec:critical} write $v(r)=(\lambda-\delta)r$ on the first rank segment $[0,\lambda-\delta]$ and $v(r)=\lambda-\delta+\delta r$ on the second, $[\lambda-\delta,\lambda]$. Both now have $0\le r\le1$. A prime denotes differentiation in $r$ at fixed $\lambda$, while rate derivatives hold $r$ fixed. At rank $v(r)$ we need the pending admission time $\theta$ and the probability of being active after rejection at the generally different time $\sigma=S(v(r))$. Incorporating the change of variable in \eqref{eq:mid}, put
\[
 \Omega=\frac{g e^{-v}v'-p_{\rm r}(\sigma)\sigma'}{1-\theta}.
\]
In this coordinate, the first three state equations are
\[
 \theta'=\Omega/k,\qquad k'=-v\Omega,\qquad
 Z'=e^{\lambda\theta}\Omega+e^{\lambda \sigma}(\lambda-v)p_{\rm r}(\sigma)\sigma'.
\]
On the first segment $v'=\lambda-\delta$ and $\sigma'=0$,
so the three equations above suffice, starting from
$(\theta,k,Z)=(0,1,0)$.

At the join there are two different initial conditions
to consider. The variables $\theta,k,Z$ continue from
their terminal values, whereas $(b,\Phi,p_{\rm r})$ must
start at $(0,1,0)$ because the new time $\sigma$ is still
zero. On this second segment $v'=\delta$,
$\sigma'=\tau\Pi'(r)$ and $a(\sigma)=v(r)$. The equations
for $b,\Phi,p_{\rm r}$ at $\sigma(r)$ therefore read
\[
 b'=\sigma'(1-\sigma)\Phi e^b/g,\qquad \Phi'=-\sigma'b\Phi,\qquad
 p_{\rm r}'=\sigma'(\Phi-vp_{\rm r}).
\]
Although these equations run on the second rank segment, $\sigma\le\tau<\theta(\lambda-\delta)$ ensures that $b(\sigma)$ uses only the first segment of the pending schedule. As in Appendix~\ref{sec:critical}, we compute $\widetilde p_{\rm r}$ provisionally. The check $h>\tau$ then identifies it with $p_{\rm r}$ at every required time.

\paragraph{Two trial rules at rate $0.407$.}
The illustrative comparisons in Appendix~\ref{sec:critical}
can be reproduced with the same Taylor estimate. Write
$u=1-\theta$, $q=g e^{-v}$ and $y=e^{\lambda\theta}$.
With $g=\cstar$, start $(u,k,q,y,Z)$ at $(1,1,g,1,0)$
and integrate in rank $v$ from zero to $\lambda=0.407$,
\[
 u'=-w/k,\qquad k'=-vw,\qquad q'=-q,\qquad
 y'=\lambda y w/k,\qquad Z'=yw.
\]
Use $w=q$ for the common cutoff and $w=q/u$ for $S\equiv0$.
At the endpoint set $T=1-u$, $A=kyq/g$ and
$h=1-\lambda^{-1}\log(1+\lambda q/A)$. In both cases
$0<T<h<1$. The miss probabilities are $hA$ and
$(q/g)Z+A(h-T)$ respectively, the second by
\eqref{eq:short-residual} with no delayed ranks.
Subtracting $1-g$ gives intervals
$[1.7720,1.7721]\cdot10^{-4}$ and
$[6.69,6.70]\cdot10^{-8}$.
For these enclosures use $128$ equal steps of width $b$,
a degree-four polynomial and degree-five remainder, enlarging
each initial interval by $4b$ at both ends for the a priori
box. Round outwards at scale $10^{32}$. For $\log(1+x)$
use the alternating sums through terms $102$ and $101$
($0<x<1/2$). Neither trial enters the lower bound.

\subsection{Mean value enclosures and bisection}\label{app:mvt}
For $F$ continuously differentiable on an interval $I$ with midpoint $m_I$, the mean value theorem gives $F(I)\subseteq F(m_I)+(I-m_I)F'(I)$, where $F'(I)$ encloses the range of $F'$. When this enclosure does not settle the inequality, we bisect $I$ and repeat the test on both halves. Since every bisection preserves the union, the tests on the final subintervals cover the entire initial interval.

\subsection{Parameters of the certificates}\label{app:params}
\emph{Upper bound (Proposition~\ref{prop:upper}).} The polynomial coefficients for the online calculation have common denominator $10^{48}\cdot2^{40}\cdot68!$. The factor $68!$ clears the integration denominators of the monomials through degree $67$, including those in the prophet calculation. For each of the three pieces we round the lower bounds for the discount $e^{-\alpha}$ and the weighted integral down to multiples of $10^{-46}$.

\emph{Common ordinary cutoff.} The scale is $10^{18}$. We start with a mesh of width $1/1000$ on $[0,4]$. Each step of width $w$ adds a trapezoidal increment with error at most $w^3/6$. On the two ranges where the endpoint tests are needed, we bisect until both tests hold.

\emph{Middle interval.} The scale is $10^{40}$. We start with rate intervals of width $0.005$ and bisect as in Appendix~\ref{app:mvt}. We enlarge each final rate interval by $10^{-14}$ at both ends for the derivative bounds. On each of the two rescaled rank intervals we take four equal steps with a degree-$6$ Taylor polynomial and a degree-$7$ remainder. This step size and degree also apply to the midpoint evaluations.

\emph{The three evaluations near the minimum.}
For $\mathcal{H}(\lambda_a)$ and $\mathcal{H}(\lambda_a\pm10^{-16})$ we need
to distinguish differences of order $10^{-34}$. Keeping the
scale of $10^{40}$, we take $32$ equal steps on each rescaled
rank interval with a degree-$19$ polynomial and a degree-$20$
remainder.

\clearpage
\section{Data for the upper-bound instance}\label{app:data}
The constant offer and the limiting rate in Appendix~\ref{sec:instance} are $d=82195942055079696\cdot10^{-17}$ and $\lambda=40714698330848896\cdot10^{-17}$. The intermediate stream has rate $\lambda_{\rm int}=\lambda$, so a jackpot of size $H>Q(1)$ brings the total rate to $\lambda_H=\lambda_{\rm int}+1/H$. The same integers and the three columns below specify the instance in \texttt{IID/UpperData.lean}.

Read each column downwards. Its first entry gives the right
endpoint $e_{i+1}=E_i/2^{40}$, with $e_0=0$. The certificate
checks $0=e_0<e_1<e_2<e_3=1$. The remaining entries are the
coefficients in the Chebyshev basis, with $\mathcal T_0(z)=1$,
$\mathcal T_1(z)=z$ and $\mathcal T_{k+1}(z)=2z\mathcal T_k(z)-\mathcal T_{k-1}(z)$.
For $e_i\le u\le e_{i+1}$ and $z=(u-e_i)/(e_{i+1}-e_i)$ set
\[
 p_i(z)=10^{-17}\sum_{k=0}^{22}\gamma_{i,k}\mathcal T_k(2z-1),
 \qquad Q(u)=\begin{cases}
 p_i(z)+(p_{i+1}(0)-p_i(1))z,&i=0,1,\\
 p_2(z),&i=2.
 \end{cases}
\]
The linear correction fixes the left endpoint and joins the next
piece at the right. On each piece the derivative in $z$ has strictly
positive Bernstein coefficients by exact arithmetic. It is a convex
combination of those coefficients (Appendix~\ref{app:bernstein}),
so $Q$ increases strictly throughout. Endpoint evaluation verifies
$Q(0)>d>0$ and the bounds on $Q(0),Q(1)$ in Appendix~\ref{sec:instance}.
For $\mu_Q$ integrate the corrected pieces with weights $e_{i+1}-e_i$,
using $\int_0^1\mathcal T_k(2z-1)\,\mathrm{d}z=1/(1-k^2)$
for even $k$ and zero for odd $k$.
\begin{center}\small
\renewcommand{\arraystretch}{0.87}
\begin{tabular}{@{}rrrr@{}}
\toprule
 & $i=0$ & $i=1$ & $i=2$\\
\midrule
$E_i$ & $234549440524$ & $947984945417$ & $1099511627776$\\
\midrule
$\gamma_{i,0}$ & $124458974293645680$ & $133550061618896928$ & $142418796520246784$\\
$\gamma_{i,1}$ & $2082188586049930$ & $7105917689935262$ & $1644865148745070$\\
$\gamma_{i,2}$ & $23943497696517$ & $122296994796331$ & $6763934499028$\\
$\gamma_{i,3}$ & $-18635955996$ & $1879918613425$ & $58071647288$\\
$\gamma_{i,4}$ & $10268946649$ & $506139822998$ & $931437721$\\
$\gamma_{i,5}$ & $-225048854$ & $-27172655725$ & $-1266751$\\
$\gamma_{i,6}$ & $9390515$ & $3205067339$ & $168456$\\
$\gamma_{i,7}$ & $-318043$ & $-247661786$ & $-1703$\\
$\gamma_{i,8}$ & $11834$ & $22085206$ & $17$\\
$\gamma_{i,9}$ & $-434$ & $-1813244$ & $1$\\
$\gamma_{i,10}$ & $-2$ & $153122$ & $-11$\\
$\gamma_{i,11}$ & $-2$ & $-12698$ & $6$\\
$\gamma_{i,12}$ & $19$ & $1078$ & $14$\\
$\gamma_{i,13}$ & $-28$ & $-111$ & $-28$\\
$\gamma_{i,14}$ & $4$ & $11$ & $12$\\
$\gamma_{i,15}$ & $-5$ & $12$ & $10$\\
$\gamma_{i,16}$ & $0$ & $-1$ & $1$\\
$\gamma_{i,17}$ & $-8$ & $3$ & $1$\\
$\gamma_{i,18}$ & $7$ & $7$ & $6$\\
$\gamma_{i,19}$ & $-11$ & $-4$ & $-10$\\
$\gamma_{i,20}$ & $8$ & $11$ & $3$\\
$\gamma_{i,21}$ & $11$ & $8$ & $19$\\
$\gamma_{i,22}$ & $5$ & $4$ & $3$\\
\bottomrule
\end{tabular}
\end{center}

\clearpage
\section{Admission times after rejection on the middle interval}\label{app:critical-schedule}
The last $\delta$ units of rank become eligible after rejection according to \eqref{eq:postshape}, with admission time $S(v)$ measured from the start of the game. The latest such time is $\tau$. The schedule uses $\Pi(r)=r+r(1-r)\psi(2r-1)$ with $\psi(z)=\sum_{j=0}^7\psi_jz^j$.
The exact parameters in \texttt{IID/MiddleShape.lean} are
\[
 \delta=0.086853194394216737,\qquad \tau=0.040255414859911021,
\]
and the polynomial coefficients are
\[
 \begin{aligned}
 \psi_0&=0.053302213869335827, &\psi_4&=0.0000002479146480528759,\\
 \psi_1&=-0.000009994709330567861, &\psi_5&=0.000000017693642101018596,\\
 \psi_2&=0.000064824151979805465, &\psi_6&=0.000000001314362819344151,\\
 \psi_3&=0.0000032325519286954419, &\psi_7&=0.0000000001008844259671639.
 \end{aligned}
\]

\phantomsection\pdfbookmark[0]{AI usage disclosure and revision notes}{ai-disclosure}
\section*{AI usage disclosure and revision notes}
The author developed the main approach, and discussed mathematical ideas
with large language models to help rule out some alternative approaches.
The author used AI assistance in proving mathematical results and
formalizing the proofs in Lean. The author also used large language models
to help write the manuscript. The author takes full responsibility for
the correctness of the mathematical results and their formalization.
The Lean source code and development history are available at
\url{https://github.com/NavneelSinghal/prophet-inequalities}.

Future revisions are
expected to improve the presentation further.

\clearpage
\markboth{References}{}
\phantomsection\label{refs}\pdfbookmark[0]{References}{references}
\small\raggedright

\end{document}